\documentclass[a4paper,onecolumn,11pt]{quantumarticle}
\pdfoutput=1
\usepackage[utf8]{inputenc}
\usepackage[english]{babel}
\usepackage[T1]{fontenc}
\usepackage{amsmath}

\usepackage{complexity}
\usepackage{hyperref}
\usepackage{booktabs}
\usepackage{tabularx}
\usepackage{array}
\usepackage{braket}
\usepackage{tikz}
\usepackage{lipsum}
\usepackage{amsthm}
\usepackage{amssymb}
\newtheorem{theorem}{Theorem}
\usepackage{amssymb}
\usepackage{algorithm}
\usepackage{algpseudocode}
\usepackage{graphicx}
\usepackage{braket}
\usepackage{physics}
\usepackage{hyperref}
\usepackage{cleveref}
\usepackage{quantikz}
\usepackage{bm}
\usepackage{thmtools}
\usepackage{thm-restate}
\newtheorem{lemma}[theorem]{Lemma}
\newtheorem{proposition}[theorem]{Proposition}
\newtheorem{corollary}[theorem]{Corollary}
\newtheorem{definition}[theorem]{Definition}

\newtheorem{assumption}[theorem]{Assumption}
\newtheorem{problem}[theorem]{Problem}
\usetikzlibrary{calc,positioning,fit,backgrounds,arrows.meta,%
                decorations.pathreplacing,calligraphy}

\begin{document}

\title{Quantum Differential Equation Learning with Applications to Neural ODEs}

\author{Abhinav Muraleedharan}
\email{abhi@cs.toronto.edu}
\affiliation{Department of Computer Science, University of Toronto, Toronto, ON Canada}
\author{Nathan Wiebe}
\email{nawiebe@cs.toronto.edu}
\affiliation{Department of Computer Science, University of Toronto, Toronto, ON Canada}
\affiliation{Pacific Northwest National Laboratory, Richland WA, USA}

\maketitle

\begin{abstract}

We present efficient quantum algorithms for learning the parameters of an unknown differential equation from input--output data generated by a dynamical system. Our algorithms estimate the Pauli coefficients of the underlying generator for unitary, general linear, and nonlinear dynamics from a block encoding of the input data. Our first contribution is to derive a closed-form solution to the learning problem for each problem which eliminates the need for a hybrid-quantum classical optimization algorithm for learning. Our second result provides the optimal propagator from the data and recover the generator through its matrix logarithm for the case of a linear differential equation. Our third result generalizes this to nonlinear  dynamics by imposing the Carleman consistency relations as constraints, which reduces learning to a single regularized regression. When the data are well conditioned, the cost of learning is polylogarithmic in the dimension $D$ and quadratic in the inverse precision $1/\epsilon$ for unitary and linear dynamics. For nonlinear dynamics with a bounded generator, it is also polylogarithmic in the evolution time and polynomial in $1/\epsilon$. Finally, we show that the decision version of the unitary learning problem is \BQP-complete, so no efficient classical algorithm is expected to solve it efficiently unless \BQP=\BPP. Our algorithms  can be used to certify quantum differential equation solvers and also has a natural applications in machine learning, for training Neural ODEs. We apply these ideas to then give quantum inference algorithms that sample from the output distributions of certain class of Neural ODEs of width $D$ and depth $T$ in time $\mathrm{poly}(T,1/\epsilon,\log D)$. Together, these results give an end-to-end quantum framework for Neural ODEs, covering both training from data and inference, that can in some settings offer an advantage over classical algorithms.

\end{abstract}

\tableofcontents

\section{Introduction}

Substantial progress
has been made in recent years in quantum algorithms for
simulating quantum dynamics~\cite{lloyd1996universal,childs2012hamiltonian,
berry2015simulating,low2017optimal}, and in turn recent work has led to
comparably performant algorithms for general linear differential
equations~\cite{berry2014high,berry2017quantum,an2023linear,
babbush2023exponential}.
More recently, techniques based on Carleman linearization and nonlinear
embeddings have enabled quantum algorithms for classes of nonlinear
differential equations~\cite{leyton2008quantum,lloyd2020quantum,
liu2021efficient,krovi2023improved}.
 
The majority of existing quantum algorithms for both simulation and solving differential equations address what would be called in the machine learning community ``the forward problem''.  In such a forward problem the
differential equation, and the initial state is given, and the task is to prepare a quantum state
encoding a solution state at some final time. In many settings, however, the differential equation itself is unknown and has to be learned from trajectory data. In this work, we mainly focus on the learning (or inverse) problem, and present quantum algorithms for learning the parameters of the differential equation from trajectory data. 
 
There are two reasons to study the inverse problem. The first comes from quantum
simulation itself. A quantum ODE solver outputs a state encoding an exponentially
large solution vector that cannot be read out in full, so it is hard to check
whether the solver implemented the intended dynamics or a version distorted by
hardware error. Our algorithms learn the generator that the solver actually
implements, using polylogarithmically many calls to it, and therefore give a way
to certify the correctness of quantum ODE solvers. The second application comes from machine learning. A residual network
updates its hidden state by
$\mathbf{h}_{t+1}=\mathbf{h}_t+f(\mathbf{h}_t,\theta_t)$, which is a forward Euler
step of $\dot{\mathbf{h}}=f(\mathbf{h},t,\theta)$, and Neural
ODEs~\cite{chen2018neural} take this continuum limit as the model itself. The
forward pass of such a network involves solving a differential equation, and training it
amounts to learning the differential equation from data, which is exactly the inverse problem we consider here.
We make this concrete by considering \emph{Quantum Neural ODEs}, whose hidden
state evolves under
$\dot{\mathbf{h}}=\mathbf{A}_1\mathbf{h}+\mathbf{A}_2(\mathbf{h}\otimes\mathbf{h})$
with sparse, efficiently computable weights $\theta$. This form is less restrictive than it
may appear as with auxiliary variables it can represent polynomial activations and
time-dependent weights, and therefore it is capable of modelling several deep learning architectures.
 
The most distinctive feature of our approach is that training
requires no quantum--classical optimization loop unlike variational quantum machine learning
algorithms~\cite{cerezo2021variational} which train models by repeatedly estimating gradients
from measurements and updating parameters classically. This procedure is costly in
measurements~\cite{schuld2019evaluating} and frequently stalls on barren
plateaus~\cite{mcclean2018barren,cerezo2021cost}. In our setting, by contrast, we derive closed-form solutions to the learning problem and design quantum algorithms that prepare quantum states encoding these solutions directly. We then extract the solutions from copies of these states using shadow tomography~\cite{huang2020predicting}.

For unitary dynamics, the best-fitting propagator is obtained from singular value transformation of the data correlation matrix, and the generator follows from its matrix
logarithm. For general linear dynamics the propagator is non-normal, so its
logarithm is no longer determined by its singular values. To handle this case we
develop a quantum algorithm for block encoding the principal logarithm of a non-normal matrix,
which may be of independent interest. 
For nonlinear dynamics, we impose
the Carleman consistency conditions as linear constraints. This
reduces learning to a single regularized pseudoinverse whose condition number is
independent of the width. In each case the learned parameters are read out as a
short list of Pauli coefficients using classical
shadows~\cite{huang2020predicting}. For the learning algorithms to be efficient, the dataset matrices have to be sparse, and efficiently described by sparse matrix access oracles. This raises another question, as to whether the learning problem could be solved just as efficiently by classical
algorithms. Using a novel construction, we show that even for the simplest unitary case it cannot, unless
$\BPP=\BQP$. Deciding whether the Pauli coefficients of a learned unitary generator exceed a given
threshold is \BQP-complete, and this remains true even when the data oracles are polynomial-size
classical circuits.

The same framework also handles inference, that is, the forward pass of a trained network on inputs. We show how to sample from the output distribution of a Quantum Neural ODE of width $D$ and depth $T$,
including a normalization layer, in time $\mathrm{poly}(T,\log D,1/\epsilon)$ divided by the norm of
the final-layer amplitudes.
This gives another application for quantum ODE solvers, and one that avoids two difficulties that
limit their use for simulating physical systems. The first is the readout problem. A quantum ODE solver
outputs the solution as amplitudes of a quantum state, and recovering the full classical solution
vector from this state needs a number of measurements that grows with its dimension. This cancels the
exponential speedup unless only a few properties of the solution are needed. But in most simulation applications, one is interested in the solution itself. For the forward pass in trained neural networks, we
never need the output vector itself. The output of the network is a probability distribution over
class labels, and measuring the final state samples a label from this distribution directly. The
second difficulty is related to dequantization. Many classical physical systems that quantum ODE solvers target have local interactions, and as a result several claimed exponential
speedups for such systems~\cite{schade2024quantum} can be dequantized~\cite{sakamoto2026quantum}. Neural ODEs
need not have such structure as the connectivity of a trained network is set by the data it was trained on, not
by an underlying geometry, so the weight matrices are sparse but need not be local in any sense that a
classical algorithm could exploit. Therefore, locality-based dequantization arguments need not apply to
neural ODEs. In fact, the evidence for classical hardness is stronger than for a decision problem. Since this class of neural ODEs contains sparse Hamiltonian simulation, its
output distributions include those of arbitrary polynomial-size quantum circuits. An efficient
classical algorithm that samples exactly from these distributions would therefore collapse the
polynomial hierarchy~\cite{bremner2011classical}, and sampling them to small additive error is hard
under the same conjectures that underlie random circuit sampling~\cite{bouland2019complexity}.

The rest of the paper is organized as follows. Section~\ref{sec:prelim} reviews block encodings, quantum singular value transformation and Neural ODEs, and Section~\ref{sec:main-results} gives an overview of our main results. In Section~\ref{sec:inference}, we present quantum algorithms to sample from the output distributions of Quantum Neural ODEs. In Section~\ref{sec:unitary-learning}, we focus on learning unitary Neural ODEs, and in Section~\ref{sec:linear-learning}, we address the learning problem for general linear Neural. Finally, in Section~\ref{sec:nonlinear-learning}, we present algorithms for learning nonlinear Neural ODEs, first from short time horizon data (Section~\ref{sec:short-horizon}) and then in the general case (Section~\ref{sec:long-horizon}). We conclude with a discussion in Section~\ref{sec:discussion}.

\section{Preliminaries}
\label{sec:prelim}

\subsection{Notation}
We use bold uppercase letters (e.g., $\mathbf{A}$, $\mathbf{H}$) to denote matrices and bold lowercase letters (e.g., $\mathbf{x}$, $\mathbf{h}$) to denote vectors. Scalar quantities are denoted by lowercase italic letters (e.g., $t$, $\epsilon$). The spectral norm of a matrix $\mathbf{A}$ is denoted $\|\mathbf{A}\|$, and the Frobenius norm is $\|\mathbf{A}\|_F$. The tensor product of two vectors $\mathbf{x}$ and $\mathbf{y}$ is written $\mathbf{x} \otimes \mathbf{y}$, and $\mathbf{x}^{\otimes k}$ denotes the $k$-fold tensor product $\mathbf{x} \otimes \cdots \otimes \mathbf{x}$. We use Dirac notation $\ket{\psi}$ for quantum states, and $\braket{\psi}$ for the squared norm. The Moore--Penrose pseudoinverse of a matrix $\mathbf{X}$ is denoted $\mathbf{X}^+$. Throughout, $\widetilde{\mathcal{O}}(\cdot)$ suppresses polylogarithmic factors. We write $[N] := \{1, 2, \ldots, N\}$.

\subsection{Block Encodings and Quantum Singular Value Transformation}
\label{sec:block-encoding}

Block encodings provide a general framework for representing non-unitary matrices as submatrices of larger unitary operators on a quantum computer.

\begin{definition}[Block Encoding~\cite{gilyen2019quantum}]
\label{def:block-encoding}
A unitary $\mathbf{U}_A$ acting on $(a + n)$ qubits is an $(\alpha, a, \epsilon)$-block encoding of an $n$-qubit operator $\mathbf{A}$ if
\begin{equation}
\left\| \mathbf{A} - \alpha \left( \bra{0}^{\otimes a} \otimes \mathbf{I} \right) \mathbf{U}_A \left( \ket{0}^{\otimes a} \otimes \mathbf{I} \right) \right\| \leq \epsilon.
\end{equation}
The parameter $\alpha \geq \|\mathbf{A}\|$ is called the \emph{normalization factor}, $a$ is the number of ancilla qubits, and $\epsilon$ is the approximation error.
\end{definition}

Quantum Singular Value Transformation (QSVT)~\cite{gilyen2019quantum} enables the application of polynomial transformations to the singular values of a block-encoded matrix.

\begin{theorem}[QSVT~\cite{gilyen2019quantum}]
\label{thm:qsvt}
Let $\mathbf{U}_A$ be an $(\alpha, a, \epsilon)$-block encoding of $\mathbf{A}$, and let $p: \mathbb{R} \to \mathbb{R}$ be a degree-$d$ polynomial satisfying $|p(x)| \leq 1$ for all $x \in [-1, 1]$. Then there exists a $(1, a+1, 4d\sqrt{\epsilon/\alpha})$-block encoding of $p(\mathbf{A}/\alpha)$ that uses $d$ applications of $\mathbf{U}_A$ and $\mathbf{U}_A^\dagger$, plus $O((a+1)d)$ additional one- and two-qubit gates.
\end{theorem}

For sparse matrices, block encodings can be efficiently constructed from oracle access to the non-zero matrix elements in each row.  Specifically, this access model works by assuming that a computable function $f$ exists such that $f(x,d)$ provides the $d^{\rm th}$ non-zero matrix element in row $x$ of $\mathbf{A}$ and that a unitary bit oracle $O_f: \ket{x}\ket{d}\ket{0}\mapsto \ket{x}\ket{d} \ket{f(x,d)}$ exists.  Similarly, we assume that an other quantum oracle exists to compute the values of these non-zero matrix elements
$O_{\rm val}\ket{x}\ket{y}\ket{0}\mapsto \ket{x}\ket{y}\ket{\mathbf{A}_{x,y}}$ for a binary encoding of $\mathbf{A}_{x,y}$ that is often chosen to be a fixed point representation of $\mathbf{A}_{x,y}/\|\mathbf{A}\|_{\max}$

1\begin{lemma}[Sparse Matrix Block Encoding~\cite{gilyen2019quantum}, Lemma 48]
\label{lem:sparse-block}
Let $\mathbf{A} \in \mathbb{C}^{N \times N}$ be $s$-sparse (at most $s$ nonzero entries per row and per column) with $\|\mathbf{A}\|_{\max}\le 1$. Given query access to the entries and sparsity structure of $\mathbf{A}$, an $(s, \lceil \log N \rceil + 3, \epsilon)$-block encoding of $\mathbf{A}$ can be constructed using $O(1)$ queries and $O(\text{polylog}(N/\epsilon))$ additional gates.
\end{lemma}

More generally, for non-square matrices with different row and column sparsity:

\begin{lemma}[Non-Square Block Encoding]
\label{lem:nonsquare-block}
Let $\mathbf{A} \in \mathbb{C}^{N_1 \times N_2}$ with row sparsity $s_r$ and column sparsity $s_c$ and $\|\mathbf{A}\|_{\max}\le 1$. Given query access to $\mathbf{A}$, an $(\alpha_A, w + 3, \epsilon_A)$-block encoding of $\mathbf{A}$ can be constructed with $\alpha_A = \sqrt{s_r s_c}$, where $2^w \geq \max\{N_1, N_2\}$, using $O(1)$ queries.
\end{lemma}

Block encodings compose naturally under matrix multiplication:

\begin{lemma}[Product of Block Encodings~\cite{gilyen2019quantum}, Lemma 53]
\label{lem:product-block}
If $\mathbf{U}_A$ is an $(\alpha_A, a_A, \epsilon_A)$-block encoding of $\mathbf{A}$ and $\mathbf{U}_B$ is an $(\alpha_B, a_B, \epsilon_B)$-block encoding of $\mathbf{B}$, then $(\mathbf{I}_{a_B} \otimes \mathbf{U}_A)(\mathbf{I}_{a_A} \otimes \mathbf{U}_B)$ is an $(\alpha_A \alpha_B, a_A + a_B, \alpha_A \epsilon_B + \alpha_B \epsilon_A)$-block encoding of $\mathbf{A}\mathbf{B}$.
\end{lemma}

\subsection{Teacher--Student Learning Framework}

The teacher--student learning framework, explored in a sequence of foundational papers~\cite{saad1995exact,SaadSolla1995a,saad1995line,biehl1995learning,riegler1995line}, provides an analytically tractable setting for studying the dynamics and generalization properties of learning algorithms. In this framework, a \textit{teacher network} $f_T(\mathbf{x})$ generates data according to some fixed but unknown mapping. The generated data, potentially corrupted by additive noise, is then presented to a \textit{student network} $f_S(\mathbf{x}; \theta)$ whose parameters $\theta$ are adjusted during training.

The central objective is to minimize the \textit{generalization error}, defined as the expected squared discrepancy between teacher and student outputs over the entire input distribution:
\begin{equation}
\label{eq:gen-error}
\epsilon_g = \mathbb{E}_{\mathbf{x} \sim p(\mathbf{x})} \left[ \left( f_T(\mathbf{x}) - f_S(\mathbf{x}; \theta) \right)^2 \right].
\end{equation}
This stands in contrast to the \textit{training error}, which is computed over a finite dataset $\mathcal{D} = \{(\mathbf{x}_i, y_i)\}_{i=1}^N$ where $y_i = f_T(\mathbf{x}_i) + \xi_i$ and $\xi_i$ denotes noise:
\begin{equation}
\epsilon_t = \frac{1}{N} \sum_{i=1}^N \left( y_i - f_S(\mathbf{x}_i; \theta) \right)^2.
\end{equation}

The teacher--student paradigm has been extensively applied to analyze learning
dynamics~\cite{watkin1993statistical,engel2001statistical} in
perceptrons~\cite{seung1992statistical},
committee machines~\cite{schwarze1992generalization},
and multilayer networks~\cite{saxe2014exact,goldt2019dynamics}
under various training algorithms. It provides a controlled setting to study convergence behavior, capacity limits, and the statistical mechanics of learning. In this manuscript, we use the teacher--student framework to formalize the learning problems associated with Quantum Neural ODEs. The teacher here is a physical dynamical system or a neural network generating the data, and the student is a Quantum Neural ODE model whose parameters we wish to learn.

\subsection{Neural ODEs}
\label{sec:neural-odes}

Residual neural networks and related architectures evolve a hidden state through discrete transformations:
\begin{equation}
\mathbf{h}_{t+1} = \mathbf{h}_t + \mathbf{f}(\mathbf{h}_t, \theta_t), \qquad t \in \{0, 1, \ldots, T-1\},
\end{equation}
where $\mathbf{h}_t \in \mathbb{R}^D$ is the hidden state at layer $t$, and $f(\cdot, \theta_t)$ is a parameterized function (e.g., a neural network layer with weights $\theta_t$). The input to the network is $\mathbf{h}_0$ and the output is $\mathbf{h}_T$. Taking the continuum limit yields the Neural ODE~\cite{chen2018neural}:
\begin{equation}
\label{eq:neural-ode}
\frac{d\mathbf{h}(t)}{dt} = f(\mathbf{h}(t), t, \theta),
\end{equation}
where the depth parameter $t$ now varies continuously in $[0, T]$. Note that even neural networks without skip layers can be written as ODEs. Consider a feed forward network of the following form:
\begin{align}
    \mathbf{h}_{t+1} = \mathbf{g}(\mathbf{h}_t,t)
\end{align}
Subtract $\mathbf{h}_t$ from both sides, and define: $\mathbf{f}(\mathbf{h}_t,t) = \mathbf{g}(\mathbf{h}_t,t) - \mathbf{h}_t$. Taking the continuum limit would yield an ODE anaologous to Eq~\eqref{eq:neural-ode}. The network output can be obtained by integrating this ODE:
\begin{equation}
\label{eq:neural-ode-solution}
\mathbf{h}(T) = \mathbf{h}(0) + \int_0^T f(\mathbf{h}(t), t, \theta) \, dt.
\end{equation}

From the neural ODE perspective, the computation of forward pass in modern neural networks can be seen as a numerical scheme to estimate the continuous integral defined in the above expression. For classification tasks, we are interested in sampling from softmax distribution induced by the hidden vector state at time $T$.

\section{Summary of Main Results}
\label{sec:main-results}

Throughout, $D=2^{n}$ is the width of the network, $T$ its depth, $C$ the number of classes,
$k$ the Carleman truncation order, $m$ the Taylor order of the propagator used in learning nonlinear neural ODEs, $L$ (and $L'$) the number of unknown Pauli coefficients, $\epsilon$ the target error
and $\delta_s$ the failure probability. Costs are
counted as queries to block encodings of the model or data matrices and to state-preparation
unitaries. For $s$-sparse matrices with efficiently computable entries, each query costs
$\mathrm{polylog}(D/\epsilon)$ gates (Lemma~\ref{lem:sparse-block}), so a query count that is
$\mathrm{poly}(\log D)$ gives a gate count that is $\mathrm{poly}(\log D)$. The results in this section are stated informally, and $\widetilde{\mathcal O}(\cdot)$ hides factors that are polylogarithmic in $1/\epsilon$ and in the condition numbers; the dependence on the number of coefficients and on the failure probability is kept explicit. The precise statements are given in the theorems referenced in Table~\ref{tab:main-results}.

\begin{table}[!htbp]
\centering
\caption{Informal summary of the main results. Inference costs are expected query counts.
Learning costs are for estimating all coefficients with probability at least $1-\delta_s$.}
\label{tab:main-results}
\footnotesize
\renewcommand{\arraystretch}{1.55}
\setlength{\tabcolsep}{4pt}
\begin{tabularx}{\linewidth}{
    @{}
    >{\raggedright\arraybackslash}p{0.2\linewidth}
    >{\raggedright\arraybackslash}X
    >{\raggedright\arraybackslash}p{0.21\linewidth}
    >{\raggedright\arraybackslash}p{0.08\linewidth}
    @{}
}
\toprule
\textbf{Problem} & \textbf{Queries} & \textbf{Qubits} & \textbf{Ref.} \\
\midrule
Inference
& $\widetilde{\mathcal{O}}\big(\Gamma_f\,Tk\,(\|\mathbf A_1\|+\|\mathbf A_2\|)\,C_{\max}\big)$,
$\Gamma_f:=\alpha_{\hat{\mathbf W}}(1+\sigma_f)\sqrt{k+c_0^{2}C}/\|f_C(\mathbf z(T))\|$
& $\mathcal{O}(k\log D)$
& Thm.~\ref{thm:qnode-inference} \\
\midrule
Learning unitary Neural ODEs
& $\displaystyle\widetilde{\mathcal{O}}\!\left(\frac{\alpha^{2}\,\kappa(\mathbf X\mathbf Y^{\dagger})\,\log(L/\delta_s)}{t^{2}\epsilon^{2}\,\delta}\right)$
& $\mathcal{O}(\log D)$
& Thm.~\ref{thm:unitary-shadow} \\
Learning linear Neural ODEs
& $\displaystyle\widetilde{\mathcal{O}}\!\left(\frac{\alpha_{\log}^{2}\,\alpha_{\widehat{\mathbf M}}\,\kappa_L^{2}\,\kappa_{\mathbf X}\,\log(L/\delta_s)}{t^{2}\epsilon^{2}}\right)$
& $\mathcal{O}(\log D)+a_{\mathbf X}+a_{\mathbf Y}$
& Thm.~\ref{thm:linear-shadow} \\
Learning nonlinear Neural ODEs
& $\widetilde{\mathcal{O}}\big(\alpha_F\,\kappa_F^{2}\,(1/\epsilon)^{2+\mathcal O(\log(k/\tau))}\log((L+L')/\delta_s)\big)$ 
& $\mathcal{O}(mk\log D)$
& Thm.~\ref{thm:endtoend} \\
\bottomrule
\end{tabularx}
\end{table}

\subsection{Inference}

Given a Neural ODE
$\dot{\mathbf{h}}=\mathbf{A}_1\mathbf{h}+\mathbf{A}_2(\mathbf{h}\otimes\mathbf{h})$, an output layer
$\mathbf{W}_O$ with logits $\mathbf{z}(T)=\mathbf{W}_O\mathbf{h}(T)$ and an input $\mathbf{x}$, the task
is to sample a label from $p_i\propto f(z_i(T))^{2}$. Here, $f(x)$ is called the normalization layer in the machine learning literature. For instance, $f(x)=x$ yields the spherical softmax normalization layer~\cite{de2015exploration},
and $f(x)=e^{\beta x/2}$ the softmax normalization layer (Problem~\ref{prob:inference-quantum-neural-ode}). Our main strategy to solve the inference problem is to apply a quantum algorithm for simulating nonlinear dynamics to the hidden state dynamics of the neural ODE, and then apply a nonunitary map to sample from the desired probability distribution. The complexity of inference thus depends on the truncation order of the Carleman linearization of the Neural ODE, on the growth of the Carleman propagator, and on the overhead of applying the nonunitary map for the final normalization layer. The informal version of our main result is given below.

\begin{theorem}[Inference, informal]
\label{thm:informal-inference}
Under Assumption~\ref{assump:simulability}, a label can be sampled within total variation distance
$\epsilon$ of the network's output distribution using an expected
\begin{equation}
    \widetilde{\mathcal O}\Big(\Gamma_f\,Tk\big(\|\mathbf A_1\|+\|\mathbf A_2\|\big)C_{\max}\Big),
    \qquad
    \Gamma_f=\frac{\alpha_{\hat{\mathbf W}}(1+\sigma_f)\sqrt{k+c_0^{2}C}}{\|f_C(\mathbf z(T))\|},
\end{equation}
queries and $\mathcal O(k\log D)$ qubits, where $C_{\max}$ bounds the norm of the Carleman propagator, $\alpha_{\hat{\mathbf W}}$ is the normalization of the block encoding of the output layer, $c_0$ and $\sigma_f$ are the constant Taylor coefficient and the sum of the Taylor coefficients of $f$, and $f_C(\mathbf z(T))$ is the vector of target amplitudes
(Theorem~\ref{thm:qnode-inference}).
\end{theorem}

Under the Carleman convergence conditions, $k=\mathcal O(\log(T/\epsilon))$ and $C_{\max}$ is
polynomial in $T$ and $1/\epsilon$~\cite{jennings2025quantum}. For sparse weights with bounded
entries, the norms $\|\mathbf A_i\|$ and $\alpha_{\hat{\mathbf W}}$ are at most the sparsity. The only
remaining factor is the readout factor $\Gamma_f$, which depends on the output layer.
For the spherical softmax, $c_0=0$ and $\sigma_f=1$, so $\Gamma_f=\mathcal O(\sqrt k/\|\mathbf z_C(T)\|)$:
the cost is independent of both $D$ and $C$ whenever $\|\mathbf z_C(T)\|=\Omega(1)$
(Corollary~\ref{cor:spherical}). For the softmax, $\Gamma_f$ is at most
$\alpha_{\hat{\mathbf W}}e^{\beta/2}\sqrt{(k+C)/\mathcal Z(T)}$ with $\mathcal Z(T)=\sum_j e^{\beta z_j(T)}$, and the cost carries an additional factor $\beta$
(Corollary~\ref{cor:softmax}). For logits in the unit ball, $\mathcal Z(T)\ge Ce^{-\beta}$, so this
overhead is at most $e^{\beta}\sqrt{1+k/C}$, which is constant for constant $\beta$. In these regimes the total
query complexity is $\mathrm{poly}(T,1/\epsilon,\log D)$. If the weights of the neural ODE are efficiently computable and described by polynomial-depth quantum circuits, and if the input state can be prepared by a polynomial-depth quantum circuit, then the gate complexity is also $\mathrm{poly}(T,1/\epsilon,\log D)$. This follows because each
block-encoding query costs $\mathrm{poly}(\log D)$ gates by Lemma~\ref{lem:sparse-block}, and the input
state is prepared once per round of amplitude amplification. Measuring the output register then samples
from the model's output distribution, up to error $\mathcal O(\epsilon)$. Since the case $\mathbf A_2=\mathbf 0$ with an anti-Hermitian $\mathbf A_1$ already contains sparse Hamiltonian simulation, an efficient
classical algorithm that samples exactly from these output distributions would collapse the polynomial
hierarchy~\cite{bremner2011classical}. Inference in this class of neural ODEs is therefore a candidate
for quantum advantage in machine learning.  Unlike most applications of quantum differential equation solvers, for this application, the quantity of interest is not encoded in the quantum state. We are only interested in sampling from the network's output distribution, which can be done by performing a basis measurement. 

\subsection{Learning}
From the inference results, we know that we can construct quantum circuits corresponding to a certain
class of exponentially large neural ODEs, and that we can sample from their output distributions in polynomial time. But how do we
learn the parameters of these neural ODEs? Indeed, one could use a hybrid optimization strategy that adjusts
the parameters of the model based on loss function estimates computed with the quantum circuit for
inference. But such schemes have several problems. First, each loss or gradient estimate is obtained by sampling, which costs
$\mathcal O(1/\epsilon^2)$ circuit runs for additive precision $\epsilon$ at every step of the
optimization. Second, the loss landscape is non-convex, so there is no guarantee that optimization
converges to good parameters in a polynomial number of steps. Finally, variational quantum models
suffer from barren plateaus, where gradients vanish exponentially in the number of
qubits~\cite{larocca2025barren}. Therefore, we avoid a hybrid quantum-classical optimization loop and instead develop a fully coherent, end-to-end learning algorithm. Rather than optimizing the parameters through repeated
loss evaluations, we prepare a quantum state that encodes the parameters directly from the training
data. We call this state the parameter resource state. From the resource state, we then learn the parameters using shadow tomography. 

We first consider learning a unitary neural ODE
from input-output pairs, and then extend the approach to general linear neural ODEs and to nonlinear neural ODEs using Carleman linearization.  Here the optimal propagator is a matrix function of the data correlation matrix, so the generator can be via a singular value transformation followed by a matrix logarithm. The cost below is polylogarithmic in $D$ whenever the data are well conditioned, so all Pauli coefficients of an exponentially large generator are learned with polynomial resources.

\begin{theorem}[Learning unitary Neural ODEs, informal]
\label{thm:informal-unitary}
Let $\mathbf{Y}=e^{-i\mathbf{H}t}\mathbf{X}$ with $\mathbf{H}=\sum_{j=1}^{L}\theta_j\mathbf{P}_j$ and
$\|\mathbf Ht\|\le\pi/2-\delta$ (Problem~\ref{prblm:unitary_learning}). Given sparse access to the
data with normalization $\alpha$, a block encoding of $\mathbf Ht$ can be prepared with
$\widetilde{\mathcal O}(\kappa(\mathbf X\mathbf Y^{\dagger})/\delta)$ queries, and all $L$
coefficients can be estimated to error $\epsilon$, with probability at least $1-\delta_s$, with
\begin{equation}
    \widetilde{\mathcal O}\!\left(\frac{\alpha^{2}\,\kappa(\mathbf X\mathbf Y^{\dagger})\,\log(L/\delta_s)}{t^{2}\epsilon^{2}\,\delta}\right)
\end{equation}
queries (Theorems~\ref{thm:learn-unitary-dynamics} and~\ref{thm:unitary-shadow}).
\end{theorem}

A natural question is whether the learning problem could also be solved efficiently by a classical algorithm with the same sparse access to the data. To answer this question, we formulate a decision version of the learning problem and show that the decision version is computationally hard to solve. Specifically, we prove that deciding whether the sum of learned Pauli-Coefficients is above a certain threshold is a \BQP complete. Our hardness result is given below:

\begin{theorem}[Hardness, informal]
\label{thm:informal-bqp}
Deciding a threshold on the sum of $Z$-type Pauli coefficients of the generator of a unitary
learning instance is \BQP-complete, even when the data are specified by polynomial-size classical
circuits (Theorems~\ref{thm:theta-z} and~\ref{thm:bqp-complete}). Hence no classical
polynomial-time algorithm solves it unless $\BPP=\BQP$.
\end{theorem}

Beyond unitary dynamics, most models of interest, including dissipative systems and general neural ODEs, have a non-normal generator. For non-unitary data $\mathbf{Y}=e^{\mathbf{A}t}\mathbf{X}$, the least-squares propagator
$\mathbf{Y}\mathbf{X}^{+}$ is non-normal, so its logarithm is not a function of its singular values.
We compute it from the integral representation
$\log\mathbf{M}=(\mathbf{M}-\mathbf{I})\int_0^1[s(\mathbf{M}-\mathbf{I})+\mathbf{I}]^{-1}ds$,
using Gauss--Legendre quadrature, QSVT inverses and a linear combination of unitaries. The resulting quantum algorithm for the principal logarithm of a non-normal matrix may be of independent interest. Our main result for learning linear ODEs is given below:

\begin{theorem}[Matrix logarithm and linear learning, informal]
\label{thm:informal-linear}
Let $\mathbf M$ have positive definite Hermitian part and let
$\kappa=(1+\max(\|\mathbf M\|,1))/\min(\lambda_{\min}(\tfrac{\mathbf M+\mathbf M^{\dagger}}{2}),1)$.
Then a block encoding of $\log\mathbf M$ can be prepared with
$\widetilde{\mathcal O}(\alpha_{\mathbf M}\kappa^{2})$ queries to an $\alpha_{\mathbf M}$-block
encoding of $\mathbf M$. Moreover, let $\mathbf X$ and $\mathbf Y=e^{\mathbf At}\mathbf X$ be data
matrices of a linear Neural ODE $\dot{\mathbf x}=\mathbf A\mathbf x$ with $L$ Pauli terms, let
$\kappa_{\mathbf X}=\alpha_{\mathbf X}/\sigma_{\min}(\mathbf X)$,
$\alpha_{\widehat{\mathbf M}}=2\alpha_{\mathbf Y}/\sigma_{\min}(\mathbf X)$, and let $\kappa_L$ and
$\alpha_{\log}$ be as in Theorem~\ref{thm:learn-linear-dynamics}. Then the $L$ complex Pauli
coefficients can be learned to error $\epsilon$, with probability at least $1-\delta_s$, using
\begin{equation}
    \widetilde{\mathcal O}\!\left(\frac{\alpha_{\log}^{2}\,\alpha_{\widehat{\mathbf M}}\,\kappa_L^{2}\,\kappa_{\mathbf X}\,\log(L/\delta_s)}{t^{2}\epsilon^{2}}\right)
\end{equation}
queries to the block encodings of $\mathbf X$ and $\mathbf Y$.
\end{theorem}

Now, we turn our attention to the general learning problem, where the goal is to learn the generator of a nonlinear ODE from trajectory data. We consider quadratic nonlinearity, and for quadratic neural ODEs, Carleman linearization turns this learning problem into learning a linear generator
$\mathbf A_C$ on the lifted vectors $[\mathbf{x},\mathbf{x}^{\otimes2},\ldots,\mathbf{x}^{\otimes k}]$ subject to Carleman constraints. Because of the presence of these extra Carleman constraints, the learning problem for learning nonlinearn neural ODEs is different from the simple linear case, therefore we develop novel techniques to address this.  Our main idea is to impose the Carleman structure as linear constraints
$\mathbf{\Pi}\,\mathrm{vec}(\mathbf{A}_C)=\mathbf{0}$, approximate $e^{\mathbf A_Ct}$ by its Taylor
polynomial of order $m$, and add a ridge penalty $\lambda$. This gives a single regularized
least-squares problem, whose solution can be written down in closed form. The closed form solution is then prepared as a quantum state, and the Pauli coefficients of $\mathbf A_1$ and $\mathbf A_2$ are read out from it with classical shadows.

Since training is reduced to a single regularized pseudoinverse, there is no quantum-classical optimization loop and difficulties arising from it. The condition number of this pseudoinverse does not directly depend on the width of the network. When the operator norm of $\mathbf A_Ct$ stays bounded, the evolution time enters only polylogarithmically, so the cost remains polynomial even for data recorded at long times.

\begin{theorem}[Learning nonlinear Neural ODEs, informal]
\label{thm:informal-nonlinear}
The regularized problem has a unique closed-form solution. A state proportional to it can be
prepared with $\widetilde{\mathcal O}(\alpha_F\kappa_F^{2})$ queries, where
$\kappa_F\le\sqrt{1+(\sigma_{\max}(\mathbf X)^{2}\Phi_\Sigma^{2}+\mu^{2}\pi_{\max}^{2})/\lambda}$. Suppose that $\|\mathbf A_Ct\|$ is bounded, so that a Taylor order $m=\mathcal O(\log(1/\epsilon))$ suffices, that the prepared state has the
tensor-power form of Eq.~\eqref{eq:psiA}, that every coefficient to be learned is at least a fraction $\tau$ of the norm of all coefficients, and that the norm $\|\mathbf A_Ct\|_F$ is known. Then all $L+L'$ coefficients of $\mathbf A_1$ and
$\mathbf A_2$ are recovered to relative error $\epsilon$, with probability at least $1-\delta_s$, with
\begin{equation}
    \widetilde{\mathcal O}\!\left(\alpha_F\,\kappa_F^{2}\,\Bigl(\frac{1}{\epsilon}\Bigr)^{2+\mathcal O(\log(k/\tau))}\log\frac{L+L'}{\delta_s}\right),
    \qquad k=\mathcal O\bigl(\log(t/\epsilon)\bigr),
\end{equation}
queries (Theorem~\ref{thm:endtoend}). For short time horizons, a first-order Taylor approximation suffices, and the corresponding resource state can be prepared with $\widetilde{\mathcal O}(\alpha_L\kappa_L^{2})$ queries (Theorem~\ref{thm:resource-short}).
\end{theorem}

The learning costs are $\mathrm{polylog}(D)$ when the data are well conditioned and the dynamics is
benign over the sampling time. For unitary data this means that $\alpha$,
$\kappa(\mathbf X\mathbf Y^{\dagger})$, $1/\delta$ and $1/t$ are $\mathrm{polylog}(D)$. For linear data,
$\kappa_{\mathbf X}$ and $\alpha_{\widehat{\mathbf M}}$ measure the conditioning of $\mathbf X$, and
$\kappa_L$ and $\alpha_{\log}$ are small when $e^{\mathbf At}$ neither grows nor decays too strongly.
For nonlinear data, the accuracy enters through the Taylor order $m=\mathcal O(\log(1/\epsilon))$, which appears in two places. First, recovering the coefficients from the readout costs the factor $(2k^{3}/\tau^{2})^{m}=(1/\epsilon)^{\mathcal O(\log(k/\tau))}$ of Theorem~\ref{thm:endtoend}. Second, $\kappa_F$ depends only on the data spectrum, the constraint weight and the
lifting norm $\Phi_\Sigma\le\sqrt m\,(e\,d_C/m)^{m}$, which for this $m$ is at most $(1/\epsilon)^{\mathcal O(\log d_C)}$, where the sparsity satisfies $d_C\le k(L+L')$. Since the Carleman order grows only as $k=\mathcal O(\log(t/\epsilon))$, both exponents are $\mathcal O\bigl(\log\log(t/\epsilon)+\log(L+L')+\log(1/\tau)\bigr)$. For a fixed accuracy, the cost is therefore polynomial in the number of Pauli terms and polylogarithmic in the evolution time. All of
this assumes efficient data oracles, for instance data produced by a quantum process or described by polynomial depth quantum circuits. 
\section{Quantizing the forward pass}
\label{sec:inference}
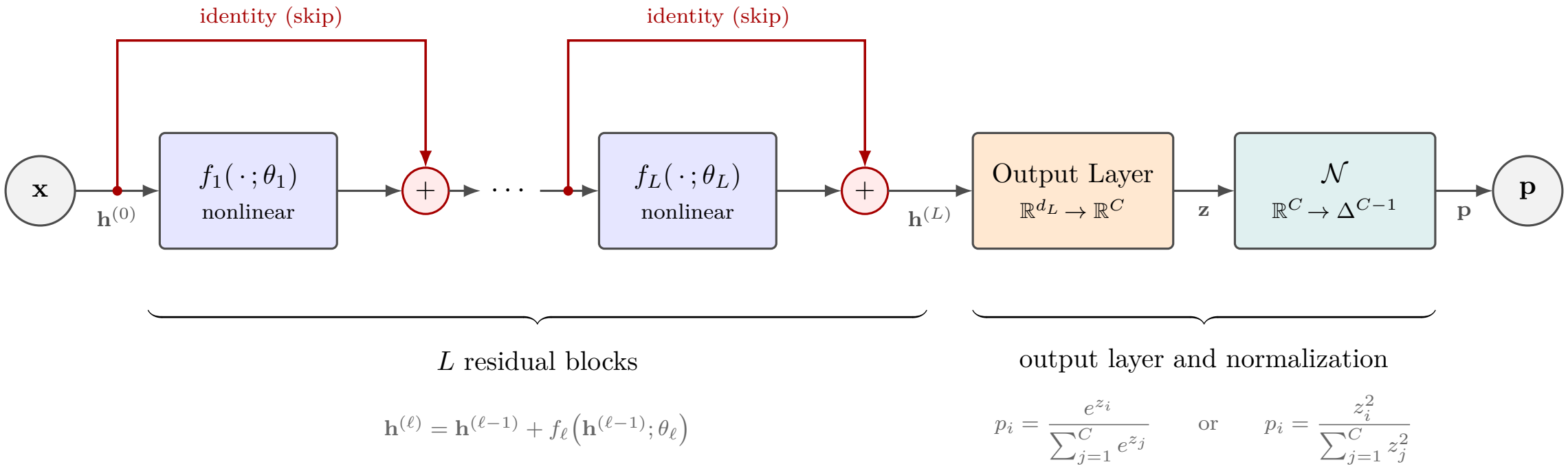
\begin{figure}[t]
\centering
\resizebox{\linewidth}{!}{%
\begin{tikzpicture}[
  x=1cm, y=1cm,
  blk/.style={draw=black!70, thick, rounded corners=2pt, fill=blue!10,
              minimum width=2.3cm, minimum height=1.5cm, align=center,
              font=\small, inner sep=3pt},
  outblk/.style={blk, minimum width=2.6cm, fill=orange!18},
  normblk/.style={blk, minimum width=2.6cm, fill=teal!12},
  term/.style={draw=black!70, thick, circle, fill=black!5,
               minimum size=0.9cm, font=\small, inner sep=1pt},
  sumnode/.style={circle, draw=red!65!black, thick, minimum size=6mm,
                  inner sep=0pt, fill=red!8, font=\small},
  wire/.style={-{Latex[length=2.2mm]}, black!70, thick},
  skip/.style={draw=red!65!black, line width=0.9pt, -{Latex[length=2.2mm]}},
  wlbl/.style={font=\scriptsize, text=black!70, below=2pt},
  sub/.style={font=\scriptsize, text=black!60},
  every node/.style={outer sep=0pt}
]
 
\node[term]    (x)   at (0,0)     {$\mathbf{x}$};
\node[blk]     (f1)  at (2.7,0)   {$f_1(\,\cdot\,;\theta_1)$\\[1pt]
                                   \scriptsize nonlinear};
\node[sumnode] (s1)  at (5.0,0)   {$+$};
\node          (dts) at (6.1,0)   {$\cdots$};
\node[blk]     (fL)  at (8.4,0)   {$f_L(\,\cdot\,;\theta_L)$\\[1pt]
                                   \scriptsize nonlinear};
\node[sumnode] (sL)  at (10.7,0)  {$+$};
\node[outblk]  (out) at (13.4,0)  {Output Layer\\[1pt]
                                   \scriptsize $\mathbb{R}^{d_L}\!\to\mathbb{R}^{C}$};
\node[normblk] (nrm) at (16.8,0)  {$\mathcal{N}$\\[1pt]
                                   \scriptsize $\mathbb{R}^{C}\!\to\Delta^{C-1}$};
\node[term]    (p)   at (19.3,0)  {$\mathbf{p}$};
 
\draw[wire] (x)   -- node[wlbl] {$\mathbf{h}^{(0)}$}   (f1);
\draw[wire] (f1)  -- (s1);
\draw[wire] (s1)  -- (dts);
\draw[wire] (dts) -- (fL);
\draw[wire] (fL)  -- (sL);
\draw[wire] (sL)  -- node[wlbl] {$\mathbf{h}^{(L)}$}   (out);
\draw[wire] (out) -- node[wlbl] {$\mathbf{z}$}          (nrm);
\draw[wire] (nrm) -- node[wlbl] {$\mathbf{p}$}          (p);
 
\coordinate (t1) at (1.0,0);
\coordinate (tL) at (6.85,0);
\fill[red!65!black] (t1) circle (1.8pt);
\fill[red!65!black] (tL) circle (1.8pt);
\draw[skip] (t1) -- (1.0,1.95) -- (5.0,1.95) -- (s1);
\draw[skip] (tL) -- (6.85,1.95) -- (10.7,1.95) -- (sL);
\node[sub, text=red!65!black, above=1pt] at (3.0,1.95)  {identity (skip)};
\node[sub, text=red!65!black, above=1pt] at (8.8,1.95)  {identity (skip)};
 
\draw[decorate, decoration={calligraphic brace, amplitude=5pt, mirror},
      black!55, line width=0.7pt] (1.4,-1.55) -- (11.5,-1.55);
\draw[decorate, decoration={calligraphic brace, amplitude=5pt, mirror},
      black!55, line width=0.7pt] (12.1,-1.55) -- (18.1,-1.55);
 
\node[font=\small] at (6.45,-2.2)  {$L$ residual blocks};
\node[font=\small] at (15.1,-2.2)  {output layer and normalization};
 
\node[sub, align=center] at (6.45,-3.1)
  {$\mathbf{h}^{(\ell)}=\mathbf{h}^{(\ell-1)}
    +f_\ell\!\left(\mathbf{h}^{(\ell-1)};\theta_\ell\right)$};
\node[sub, align=center] at (15.1,-3.1)
  {$p_i=\dfrac{e^{z_i}}{\sum_{j=1}^{C}e^{z_j}}
    \qquad\text{or}\qquad
    p_i=\dfrac{z_i^{2}}{\sum_{j=1}^{C}z_j^{2}}$};
 
\end{tikzpicture}}
\caption{Forward pass of a classical classification network. An input vector
$\mathbf{x}\in\mathbb{R}^{d}$ initializes the hidden state
$\mathbf{h}^{(0)}$, which is propagated through $L$ residual blocks. Each block
applies a general nonlinear transformation $f_\ell(\,\cdot\,;\theta_\ell)$ and
adds it to the identity (skip) path, so that
$\mathbf{h}^{(\ell)}=\mathbf{h}^{(\ell-1)}+f_\ell(\mathbf{h}^{(\ell-1)};\theta_\ell)$.
The final hidden representation $\mathbf{h}^{(L)}\in\mathbb{R}^{d_L}$ is mapped
 to the logits $\mathbf{z}\in\mathbb{R}^{C}$, which are unnormalized. A normalization layer
$\mathcal{N}:\mathbb{R}^{C}\to\Delta^{C-1}$, such as the softmax or the
spherical softmax, then maps the logits to a probability vector $\mathbf{p}$
over the $C$ classes.}
\label{fig:classical-forward-pass}
\end{figure}

In classical neural networks, the term ``forward pass'' refers to sampling from the output distribution of a neural network given an input data vector and the parameters of the network. In classification problems, for instance, the input vector is passed through a series of hidden
layer transformations and is mapped, in the final layer, to an output layer of
dimension $\mathbb{R}^{C}$, where $C$ is the number of classes. The resulting
output logits are then normalized by an appropriate normalizing layer, such as
the softmax or the spherical softmax yielding a probability distribution. The output labels are predicted by sampling from this probability distribution. This computational problem can be formally stated as follows: 
\begin{problem}[Inference problem for Classification Networks]
\label{prob:inference}
Let the following be given.
\begin{itemize}
  \item \textbf{Trained network.} Parameters $\theta$, fixed after training,
  together with the hidden stack
  $\mathbf{h}^{(L)}:\mathbb{R}^{D}\to\mathbb{R}^{D}$ defined by
  $\mathbf{h}^{(0)}=\mathbf{x}$ and
  $\mathbf{h}^{(\ell)}=\mathbf{h}^{(\ell-1)}
   +f_\ell(\mathbf{h}^{(\ell-1)};\theta_\ell)$ for $\ell=1,\dots,L$.

  \item \textbf{Output layer.} A map
  $\mathcal{A}:\mathbb{R}^{D}\to\mathbb{R}^{C}$
  whose image $\mathbf{z}=(z_1,\dots,z_C)$ is the vector of \emph{logits}. The
  logits are unnormalized, $z_i\in\mathbb{R}$, and $C$ is the
  number of classes.

  \item \textbf{Normalization layer.} A map
  $\mathcal{N}:\mathbb{R}^{C}\to\Delta^{C-1}$ onto the probability simplex
  $\Delta^{C-1}=\{\mathbf{p}\in\mathbb{R}^{C}\mid p_i\geq 0,\
  \sum_{i=1}^{C}p_i=1\}$, so that $p_i\geq 0$ and $\sum_{i=1}^{C}p_i=1$ hold by
  construction. Examples of normalization map, $\mathcal{N}$ are the softmax and the spherical softmax functions:
  \begin{equation}
    p_i
    \;=\;
    \frac{e^{z_i}}{\sum_{j=1}^{C}e^{z_j}}
    \qquad\text{or}\qquad
    p_i
    \;=\;
    \frac{z_i^{2}}{\sum_{j=1}^{C}z_j^{2}},
    \quad \mathbf{z}\neq\mathbf{0},
    \label{eq:spec-normalization}
  \end{equation}
 
  \item \textbf{Query.} An input data vector $\mathbf{x}\in\mathbb{R}^{d}$.
\end{itemize}

\noindent
Define $\mathbf{p}(\mathbf{x})=\mathcal{N}\!\left(\mathcal{A}
\left(\mathbf{h}^{(L)}(\mathbf{x})\right)\right)\in\Delta^{C-1}$ for the
distribution over the $C$ classes induced by $\mathbf{x}$. The task is to
produce a label
\begin{equation}
  \hat{y}\;\sim\;\mathrm{Cat}\!\left(\mathbf{p}(\mathbf{x})\right),
  \qquad\text{that is,}\qquad
  \Pr\!\left[\hat{y}=i\right]=p_i(\mathbf{x})
  \quad\text{for } i=1,\dots,C,
  \label{eq:inference-problem}
\end{equation}
with $\hat{y}\in\{1,\dots,C\}$, such that repeated queries on the same
$\mathbf{x}$ are independent draws.
\end{problem}
Our goal is to ``quantize'' the forward pass for exponentially large deep neural networks. To do this, we take the continuum limit of the neural network, from which we get a nonlinear ODE which defines the evolution of hidden states. These Nonlinear ODEs can be simulated using quantum algorithms provided that the nonlinear ODEs satisfy certain constraints \cite{jennings2025quantum}. Therefore, using quantum algorithms for solving nonlinear differential equations, we can prepare a quantum state proportional to the hidden state at the output layer of an exponentially large classical neural network. 

 The quantization of a neural ode depends on the nature of the nonlinear differential equation we obtain by taking its continuum limit. Specifically, let's consider a quadratic nonlinear ODE model over the reals.  We choose the differential equation to be real rather than the more general complex to make the use of existing differential equation results more directly applicable and also because if we intend to use these models to describe arbitrary data sets, then complex numbers are not needed.  Further, any complex variable can be encoded as a pair of real variables via $(x+iy)\ket{\psi}/\sqrt{x^2+y^2} \mapsto (x\ket{\psi,0} + y\ket{\psi,1})/\sqrt{x^2+y^2}$ enacts an isometry between $\mathbb{C}$ and $\mathbb{R}^2$ which shows that we can replace any complex variables with real ones. 

\begin{definition}[Quadratic nonlinear ODE model]
\label{def:quadratic-nonlinear-ode}
Let $\mathbf{x}(t) \in \mathbb{R}^d$ denote the state vector evolving according to
\begin{equation}
\label{eq:quadratic-nonlinear-ode}
    \dot{\mathbf{x}} = \mathbf{A}_1 \mathbf{x} + \mathbf{A}_2  (\mathbf{x} \otimes \mathbf{x}),
\end{equation}
where $\mathbf{A}_1 \in \mathbb{R}^{d \times d}$ and $\mathbf{A}_2 \in \mathbb{R}^{d \times d^2}$ are the linear and quadratic coefficient matrices, respectively, and $\otimes$ denotes the Kronecker product.
\end{definition}
Note that this form captures a wide range of neural network architectures. For example, a residual network with ReLU activations can be expressed in this form by first constructing a polynomial approximation to ReLU function and introducing extra auxillary variables to construct a quadratic nonlinear ODE in higher dimensional space.  Even time dependent $\mathbf{A}_1(t)$, and $\mathbf{A}_2(t)$ can be embedded into a higher dimensional quadratic nonlinear system by introducing appropriate auxillary systems \cite{muraleedharan2025simulating}.\\

\subsection{Background on Quantum Algorithms for solving Nonlinear Differential Equations}

When trying to simulate nonlinear dynamics on qunatum computers, we run into a problem because of the linearity of the Schr\"{o}dinger equation. However, certain classes of non-linear dyamical systems can be approximately simulated through a procedure known as Carlemann linearization.  The procedure works as follows.  Consider a non-linear differential equation $\frac{\partial \mathbf{x}}{\partial t} = \mathbf{A}\mathbf{x} + \mathbf{B} \mathbf{x}\otimes \mathbf{x}$.  We can linearize this equation by introducing a vector of variables $\mathbf{w} = \mathbf{x}\otimes \mathbf{x}$.  In this case, the differential equation reduces to the linear differential equation $\frac{\partial \mathbf{x}}{\partial t} = \mathbf{A}\mathbf{x} + \mathbf{B} \mathbf{w}$.  However, we require that $\mathbf{w}(t)$ remain consistent with $\mathbf{x}(t)\otimes \mathbf{x}(t)$ for all time.  This can be enforced by ensuring that $\frac{\partial \mathbf{w}(t)}{\partial t} = (\mathbf{A}\mathbf{x})\otimes \mathbf{x} + (\mathbf{B} \mathbf{w})\otimes \mathbf{x} +  \mathbf{x}\otimes (\mathbf{A}\mathbf{x}) +  \mathbf{x}\otimes (\mathbf{B} \mathbf{w}) $.  This also is a non-linear differential equation, but it too can be linearized using the same strategy.  This linearization process does not generically lead to a convergent series; however, there is a growing body of literature showing sufficient conditions for the convergence of the  Carlemann linearization process and proving error bounds for the linearized dynamics. These convergence criteria and the respective truncation order are summarized in Table~\ref{table:carlemann-truncation-order}.
\newcommand{\Pre}{\Pi_j}   

\begin{table}[ht]
\centering
\renewcommand{\arraystretch}{2.0}
\setlength{\tabcolsep}{8pt}
\begin{tabular}{@{}lll@{}}
\hline
System & Bound on $\|\eta_j(t)\|$ & Converges? \\
\hline
Stable
  & $\dfrac{1-e^{\xi_P t}}{-\xi_P}\,k\,\|F_2\|_P\,\|P^{-1}\|^{j/2}\,\|x(0)\|_P^{\,k+1}$
  & yes if $R_P<1$ \\
Conservative
  & $\dfrac{j}{2(k+1)}\,p^{\,j}\,R_\delta^{\,k+1}$
  & yes if $R_\delta<1$ \\
Nonres.\ Poincar\'e
  & $\Pre\,R_\Delta^{\,k-j}\dbinom{k-1}{j-1}$
  & yes if $R_\Delta<1$ \\
Siegel (general)
  & $\dfrac{k!\,\Xi_\nu(k-j)}{k\,(j-1)!}\,\Pre\,\rho_\Delta^{\,k-j}$
  & no (in general) \\
Siegel ($F_2$ structured)
  & $\sqrt{2}\,\Pre\,R_\Delta^{\,k-j}\dbinom{k-1}{j-1}$
  & yes if $R_\Delta<1$ \\
Resonant, oscillating $F_2$
  & $\Pre\,R_\omega^{\,k-j}\dbinom{k-1}{j-1}$
  & yes if $R_\omega<1$ \\
\hline
\end{tabular}
\caption{Per-block Carleman truncation error \cite{jennings2025quantum}
$\eta_j(t)=x(t)^{\otimes j}-y^{[j]}(t)$ at truncation level $k$.
Common prefactor
$\Pi_j=kt\,\|Q\|^{j}\|\tilde F_2\|\,\|\tilde x_{\max}\|^{\,j+1}$;
$R_\delta=\frac{2e\|\tilde x_{\max}\|\|Q^{-1}F_2Q^{\otimes2}\|}{\delta(F_1)}$,
$R_\Delta=\frac{8s\|\tilde F_2\|\|\tilde x_{\max}\|}{\Delta}=2\rho_\Delta$,
$\rho_\Delta=\frac{4s\|\tilde F_2\|\|\tilde x_{\max}\|}{\Delta}$,
$R_\omega=\frac{32s\|\tilde F_2\|\|\tilde x_{\max}\|}{\omega}$,
$\Xi_\nu(n)=\sum_{l=0}^{n}[(n-l)!]^{\nu}(l!)^{\nu-1}$.}
\label{table:carlemann-truncation-order}
\end{table}

\begin{assumption}[Simulability of the quadratic model]
\label{assump:simulability}
The coefficient matrices $(\mathbf{A}_1,\mathbf{A}_2)$ of
Definition~\ref{def:quadratic-nonlinear-ode} satisfy:
\begin{enumerate}
    \item[(A1)] \emph{Non-expansive spectrum.} $\mathbf{A}_1$ is diagonalizable
    and $\mathrm{Re}(\lambda(\mathbf{A}_1))\le 0$.
    \item[(A2)] \emph{Carleman convergence.} $(\mathbf{A}_1,\mathbf{A}_2)$ meets one
    of the convergence criteria of Table~\ref{table:carlemann-truncation-order},
    i.e.\ the corresponding ratio $R_\bullet<1$ with
    $R_\bullet\in\{R_P,\,R_\delta,\,R_\Delta,\,R_\omega\}$. Consequently a
    truncation order
    $k = \Theta\!\big(\log(T\hat{g}/\epsilon)/\log(1/R_\bullet)\big)
       = O\!\big(\log(T\hat{g}/\epsilon)\big)$
    suffices for a Carleman truncation error at most $\epsilon$.
    \item[(A3)] \emph{Oracle access.} We are given $(\alpha_1,\alpha_2)$-block
    encodings of $\mathbf{A}_1,\mathbf{A}_2$ and a unitary preparing
    $\ket{\mathbf{x}(0)} = \frac{\mathbf{x}(0)}{\|\mathbf{x}(0)\|}$.
\end{enumerate}
\end{assumption}

Assumption~(A3) provides block encodings of $\mathbf{A}_1$ and $\mathbf{A}_2$, whereas the solvers below
query a block encoding of the truncated Carleman matrix $\mathbf{A}_C$. This block encoding can be
assembled from those of $\mathbf{A}_1$ and $\mathbf{A}_2$. See~\cite{demirdjian2026quantum} for explicit
block-encoding constructions for Carleman-linearized polynomial systems, illustrated there for the
lattice Boltzmann equation. When the above assumptions are satisfied, we can use quantum linear-systems-based differential-equation solvers to prepare a quantum state proportional to the truncated Carleman state vector. 

\begin{theorem}[Quantum simulation of the quadratic nonlinear ODE]
\label{thm:quantum-quadratic-ode}
Under Assumption~\ref{assump:simulability}, for every $T>0$ and
$\epsilon\in(0,1)$ there exists a quantum algorithm that solves the truncated
Carleman system $\dot{\mathbf{y}}^{[k]}=\mathbf{A}_c\,\mathbf{y}^{[k]}$ with the
quantum linear-system--based ODE solver of \cite{berry2024quantum} and
outputs a state $\ket{\phi}$ such that 
$\|(\bra{0}\otimes I)\ket{\phi} -\ket{\mathbf{y}(T)}\|$ where $ \ket{\mathbf{y}(T)}\propto\sum_{j\le k}\ket{j}\otimes\mathbf{x}(T)^{\otimes j}$. 
Then, the algorithm uses
\begin{equation}
\label{eq:main-complexity}
   \mathcal{O}\left(\left( a_c\int_0^td\tau \| e^{\tau \mathbf{A}_c}\|+R\max_{\tau\in[0,t]}\|e^{\tau \mathbf{A}_c} \|\right )\log(1/\epsilon)  \right) 
\end{equation}
queries to block encoding of the matrix $\mathbf{A}_C$ and 
\begin{equation}
\label{eq:main-complexity}
   \mathcal{O}\left(\left( a_c\int_0^td\tau \| e^{\tau \mathbf{A}_c}\|+R\max_{\tau\in[0,t]}\|e^{\tau \mathbf{A}_c} \|\right )\log(1/\epsilon) \log\left((ta_c + R) \max_{\tau \in [0,t]} e^{\tau \mathbf{A}_c}/\epsilon  \right)  \right)
\end{equation}
queries to the initial state preparation oracle. Here, $a_c = k(\|\mathbf{A}_1\| + \|\mathbf{A}_2\|)$. 
\end{theorem}
\begin{proof}
  Applying a QLSA-based quantum differential equation solver allows us to implement the following transformation:
    \begin{equation}
        \mathbf{U}_{QLSA}\ket{0}\ket{0}^{\otimes \log T} \ket{0} \rightarrow  \frac{\sqrt{p}_0}{\sqrt{\mathcal{N}_{A_C}}}\ket{0}\left(\sum_{m=0}^M \ket{m} \otimes e^{\frac{t}{M} m \mathbf{A}_c}\ket{\mathbf{y}(0)} + \sum_{m=M}^{M+R-1} \ket{m} \otimes e^{{t}\mathbf{A}_c}\ket{\mathbf{y}(0)} \right ) + \ket{junk}
    \end{equation}
    The unitary $\mathbf{U}_{QLSA}$ can be implemented using:
    
    \begin{equation}
        \mathcal{O}\left(\left( \|\mathbf{A}_c\|\int_0^td\tau \| e^{\tau \mathbf{A}_c}\|+R\max_{\tau\in[0,t]}\|e^{\tau \mathbf{A}_c} \|\right )\log(1/\epsilon)  \right)
    \end{equation}
queries to unitary that prepares $\ket{\mathbf{y}(0)}$, and 
\begin{equation}
   \mathcal{O}\left(\left( \|\mathbf{A}_c\|\int_0^td\tau \| e^{\tau \mathbf{A}_c}\|+R\max_{\tau\in[0,t]}\|e^{\tau \mathbf{A}_c} \|\right ) \log\left((\|\mathbf{A}_c\|t + R) \max_{\tau \in [0,t]} e^{\tau \mathbf{A}_c}/\epsilon  \right) \log(1/\epsilon) \right)
\end{equation}
   queries to block encoding of the Carelmann Matrix $\mathbf{A}_c$ (Theorem 5, \cite{simon2026efficient}).Next, let us bound the norm of the Carlemann Matrix $\mathbf{A}_c$. Recall that the Carlemann matrix is a bidiagonal block matrix, where the norm of the block matrix grows linearly with respect to the truncation level. Therefore, we can upper bound the norm, $\|\mathbf{A}_c \| \leq k(\|\mathbf{A}_1\| + \|\mathbf{A}_2\|)$. Note that the term $p_0$ can be lower bounded by a constant, so it can be omitted from the final complexity statement. \\
   \end{proof}
   The efficiency of the algorithm is mainly dependent on the term $ \| e^{\tau \mathbf{A}_c}\|$. This quantity depends on the structure of the Carleman matrix, specifically the non-normality and the sign of real part of the eigenvalues. When the Carleman convergence conditions are satisfied, this quantity is polynomial in simulation time $t$, and $1/\epsilon$ \cite{jennings2025quantum}. 

When the linear term in the nonlinear differential equation is anti-hermitian, we can prepare the Carlemann State with improved complexity. Specifically, we  invoke the Nonlinear Schrodingerization technique of~\cite{muraleedharan2025simulating} to reduce the nonlinear Schrodinger Equation to a linear Schrodinger Equation in higher-dimensional space and simulate the resultant system using Hamiltonian Simulation methods. 
Consider the nonlinear Schr\"{o}dinger equation with a quadratic nonlinearity:
\begin{equation}
\label{eq:NSE}
\dot{\mathbf{z}}(t)= -i\mathbf{H}_1\mathbf{z}(t)+ \mathbf{H}_2 \mathbf{z}(t)^{\otimes 2},
\end{equation}
where $\mathbf{H}_1 \in \mathbb{C}^{N \times N}$ is Hermitian, $\mathbf{H}_2 \in \mathbb{C}^{N \times N^2}$ is a rectangular matrix, and the nonlinearity satisfies the dissipativity condition:
\begin{equation}
\label{eq:dissipativity}
    \operatorname{Re}\!\left(\mathbf{z}(t)^T \mathbf{H}_2 {\mathbf{z}(t)}^{\otimes 2}\right) \leq 0, \qquad \forall\, t \in [0, T].
\end{equation}
This condition ensures that the nonlinear term does not cause the norm of the state to grow, which is essential for the convergence of the Carleman linearization scheme underlying the quantum algorithm. Now, define the Carlemann vector: 
\begin{equation}
    \mathbf{w}(t) = \sum_{i=1}^k\ket{i-1} \otimes \left(\mathbf{\ket{0}}^{\otimes k-i}\mathbf{z}(t)^{\otimes i}\right)
\end{equation}
The normalized quantum state can be defined as:
\begin{equation}
\label{normalized-carlemann-state}
     \ket{\mathbf{w}(t)} = \frac{1}{C}\sum_{i=1}^k\ket{i-1} \otimes \left(\mathbf{\ket{0}}^{\otimes k-i}\mathbf{z}(t)^{\otimes i}\right),
\end{equation} where the normalization constant $C$ is given by:
\begin{equation}
    C= \sqrt{\sum_i\|\mathbf{z}(t)\|^{2i}}
\end{equation}
Applying Theorem 44 from \cite{muraleedharan2025simulating}, we can prepare a quantum state proportional to the above Carlemann state vector. We restate the main theorem below: 

\begin{theorem}[Quantum Algorithm for Nonlinear Schr\"{o}dinger Dynamics~\cite{muraleedharan2025simulating}]
\label{thm:nonlinear-dynamics}
Consider the nonlinear Schr\"{o}dinger equation~\eqref{eq:NSE} obtained from the quadratic nonlinear ODE satisfying Carlemann convergence conditions. Let $ \|\mathbf{z}(0)\|_2^2 = \gamma <1$ (the initial squared norm), and assume $\|\mathbf{z}(t)\|_2^2 \leq \gamma, \forall t\in[0,t_s]$. Let $\eta \in \mathcal{O}\!\left(q\,k\sqrt{\frac{\|\mathbf{H}_2\|\,t_s}{\epsilon}}\right)$, where $q \in \mathcal{O}({\rm polylog}(N))$, when the Carlemann Truncation converges and $k$ is the Carlemann Truncation Order. Then there exists a quantum algorithm that prepares the following state:
\begin{equation}
\label{subnormalized-state}
    \ket{\mathbf{\psi}(t)} = \frac{1}{\aleph}\sum_{i=1}^k\ket{i-1} \otimes \left(\frac{\mathbf{\ket{0}}^{\otimes k-i} \otimes\mathbf{z}(t)^{\otimes i}}{\eta^{k-i}}\right)
\end{equation}
with, 
\begin{equation}
\aleph = \sqrt{\sum_{i=1}^{k}\frac{\|\mathbf{z}(0)\|^{2i}}{\eta^{2(k-i)}}}
\end{equation}
using:
\begin{enumerate}
    \item $Q_1$ queries to the oracles for $\mathbf{H}_1$ and $\mathbf{H}_2$, where
     \begin{equation}
     Q_1 = \mathcal{O}\!\left( \alpha k^2 T + k\log\!\left(\frac{\|\mathbf{H}_2\| k^2 T}{\epsilon}\left(1 + \frac{\gamma(1-\gamma^k)}{ (1-\gamma)}\right) \right) \right),
     \end{equation}
    \item $Q_2$ qubits, where $Q_2 = \mathcal{O}(k \log(Nk))$,
    \item a single query to the state preparation oracle which prepares $\ket{\psi(0)}$.
\end{enumerate}
Here, the Carleman truncation order $k \in \mathcal{O}(\log(t/\epsilon))$ if the system obeys any of the conditions in Table 1. The parameter $\alpha = d \cdot \max_{jk}\{|\mathbf{H}_1(j,k)|, |\mathbf{H}_2(j,k)|\}$, where $d$ is the maximum number of nonzero elements in any row or column of $\mathbf{H}_1$ and $\mathbf{H}_2$.
\end{theorem}
Note that in Eq~\eqref{subnormalized-state}, the normalization constant is not shared among different tensor powers of the solution. We can obtain the normalized quantum state in Eq~\eqref{normalized-carlemann-state} by applying a nonunitary diagonal matrix on the state defined in Eq~\eqref{subnormalized-state}. 
Specifically, define the matrix $\mathbf{D} = \sum_{i=1}^k \frac{1}{\eta^{i-1}}\ket{i-1}\bra{i-1} \otimes \mathbf{I}$. The action of $\mathbf{D}$ on the state $\ket{\psi(t)}$ in Eq.~\eqref{subnormalized-state} yields:
\begin{align}
    \mathbf{D}\ket{\psi(t)}
    &= \frac{1}{\aleph}\sum_{i=1}^{k}\frac{1}{\eta^{i-1}}\,\ket{i-1}\otimes\left(\frac{\ket{\mathbf{0}}^{\otimes k-i}\otimes \mathbf{z}(t)^{\otimes i}}{\eta^{k-i}}\right)\nonumber\\
    &= \frac{1}{\aleph}\sum_{i=1}^{k}\frac{1}{\eta^{(i-1)+(k-i)}}\,\ket{i-1}\otimes\left(\ket{\mathbf{0}}^{\otimes k-i}\otimes \mathbf{z}(t)^{\otimes i}\right)\nonumber\\
    &= \frac{1}{\aleph\,\eta^{k-1}}\sum_{i=1}^{k}\ket{i-1}\otimes\left(\ket{\mathbf{0}}^{\otimes k-i}\otimes \mathbf{z}(t)^{\otimes i}\right).
\end{align}
 Comparing the resulting vector with Eq.~\eqref{normalized-carlemann-state}, we identify it as the (unnormalized) Carleman state, so that
\begin{equation}
\label{eq:D-action-result}
    \mathbf{D}\ket{\psi(t)} = \frac{C}{\aleph\,\eta^{k-1}}\,\ket{\mathbf{w}(t)},
\end{equation}
where $\ket{\mathbf{w}(t)}$ is the target normalized state of Eq.~\eqref{normalized-carlemann-state} and $C=\sqrt{\sum_{i=1}^{k}\|\mathbf{z}(t)\|^{2i}}$.

Because $\ket{\psi(t)}$ is itself a normalized quantum state, the constant $\aleph$ in Eq.~\eqref{subnormalized-state} is fixed, and it is:
\begin{equation}
\label{eq:aleph}
    \aleph = \sqrt{\sum_{i=1}^{k}\frac{\|\mathbf{z}(0)\|^{2i}}{\eta^{2(k-i)}}}.
\end{equation}
Since $\mathbf{D}$ is non-unitary, it is realized as a block encoding---e.g.\ via a linear-combination-of-unitaries or a controlled-rotation circuit acting on the index register---and the normalized output $\ket{\mathbf{w}(t)}$ is obtained by post-selecting on an extra ancilla qubit. For $\eta\ge1$ the diagonal entries $\{\eta^{-(i-1)}\}_{i=1}^{k}$ satisfy $\|\mathbf{D}\|=\max_{1\le i\le k}\eta^{-(i-1)}=1$, and we take the block encoding to be subnormalized by $\|\mathbf{D}\|=1$, which is optimal. The probability of success is then
\begin{equation}
\label{eq:psucc-def}
    p_{\mathrm{succ}} = \frac{\bigl\|\mathbf{D}\ket{\psi(t)}\bigr\|^{2}}{\|\mathbf{D}\|^{2}} = \bigl\|\mathbf{D}\ket{\psi(t)}\bigr\|^{2}.
\end{equation}
\begin{equation}
    \bigl\|\mathbf{D}\ket{\psi(t)}\bigr\|^{2}
    = \frac{\sum_{i=1}^{k}\|\mathbf{z}(t)\|^{2i}}{\eta^{2(k-1)}\sum_{i=1}^{k}\|\mathbf{z}(0)\|^{2i}\,\eta^{-2(k-i)}}
    = \frac{\sum_{i=1}^{k}\|\mathbf{z}(t)\|^{2i}}{\sum_{i=1}^{k}\|\mathbf{z}(0)\|^{2i}\,\eta^{2(i-1)}},
\end{equation}
where the last equality redistributes the factor $\eta^{2(k-1)}$ into the sum via $\eta^{2(k-1)}\eta^{-2(k-i)}=\eta^{2(i-1)}$, giving the success probability:
\begin{align}
p_{\mathrm{succ}}
&= \frac{\displaystyle\sum_{i=1}^{k}\|\mathbf{z}(t)\|^{2i}}
        {\displaystyle\sum_{i=1}^{k}\|\mathbf{z}(0)\|^{2i}\,\eta^{2(i-1)}} \\[4pt]
&= \frac{\displaystyle\sum_{i=1}^{k}\big(\|\mathbf{z}(t)\|^{2}\big)^{i}}
        {\|\mathbf{z}(0)\|^{2}\displaystyle\sum_{i=1}^{k}\big(\|\mathbf{z}(0)\|^{2}\eta^{2}\big)^{i-1}}
   &&\text{(factor out }\|\mathbf{z}(0)\|^{2}\text{)} \\[4pt]
&\ge \frac{\|\mathbf{z}(t)\|^{2}}
          {\|\mathbf{z}(0)\|^{2}\displaystyle\sum_{i=1}^{k}\big(\|\mathbf{z}(0)\|^{2}\eta^{2}\big)^{i-1}}
   &&\text{(keep only }i=1\text{ in the numerator)} \\[4pt]
&\ge \frac{\|\mathbf{z}(t)\|^{2}}
          {\|\mathbf{z}(0)\|^{2}\displaystyle\sum_{i=0}^{\infty}\big(\|\mathbf{z}(0)\|^{2}\eta^{2}\big)^{i}}
   &&\big(\|\mathbf{z}(0)\|^{2}\eta^{2}<1\big) \\[4pt]
&= \frac{\|\mathbf{z}(t)\|^{2}}{\|\mathbf{z}(0)\|^{2}}\Big(1-\|\mathbf{z}(0)\|^{2}\eta^{2}\Big).
\end{align}
Using fixed amplitude amplification~\cite{yoder2014fixed}, we can boost the outcome to constant probability using
\begin{equation}
    \mathcal{O}\!\left(\frac{1}{\sqrt{p_{\mathrm{succ}}}}\right)
    \in \mathcal{O}\left(\frac{\|\mathbf{z}(0)\|}{\|\mathbf{z}(t)\|} \frac{1}{\sqrt{\Big(1-\|\mathbf{z}(0)\|^{2}\eta^{2}\Big)}} \right)
\end{equation}
rounds, each invoking the state-preparation routine of Theorem~\ref{thm:nonlinear-dynamics} and the block encoding of $\mathbf{D}$ once.\\

Now, we state Problem \ref{prob:inference} for quantizable neural ODEs. We call a neural ODE quantizable if the Carleman approximation converges for the neural ODE inference problem. 

\begin{problem}[Inference Problem for Quantum Neural ODEs]
\label{prob:inference-quantum-neural-ode}
A Quantum Neural ODE instance is a tuple
$(\mathbf{A}_1,\mathbf{A}_2,\mathbf{W}_O,f,T,\mathbf{x})$, where:
\begin{itemize}
  \item \textbf{Hidden Layer Dynamics.} $\mathbf{A}_1\in\mathbb{R}^{D\times D}$
  and $\mathbf{A}_2\in\mathbb{R}^{D\times D^2}$ define the quadratic neural
  ODE of Definition~\ref{def:quadratic-nonlinear-ode},
  \begin{equation}
      \dot{\mathbf{h}} = \mathbf{A}_1\mathbf{h}
      + \mathbf{A}_2(\mathbf{h}\otimes\mathbf{h}),
      \qquad \mathbf{h}(0)=\mathbf{x},
  \end{equation}
  satisfying the simulability conditions of
  Assumption~\ref{assump:simulability}, with hidden state
  $\mathbf{h}(T)\in\mathbb{R}^{D}$ at time $T$.
  \item \textbf{Output layer.} A matrix
  $\mathbf{W}_O\in\mathbb{R}^{D\times D}$ whose rows $C+1,\dots,D$ are
  zero, where $C\le D$ is the number of classes. The logit vector is
  $\mathbf{z}=\mathbf{W}_O\,\mathbf{h}(T)\in\mathbb{R}^{D}$, with
  $z_j=0$ for $j>C$.
  \item \textbf{Amplitude map.} A real analytic function
  $f(x)=\sum_{i\ge0}c_i x^i$ with computable Taylor coefficients. The
  normalization layer induced by $f$ acts on the support of the logit
  vector:
  \begin{equation}
  \label{eq:Nf}
      p_i
      \;=\;\frac{f(z_i)^{2}}{\sum_{j=1}^{C}f(z_j)^{2}},
      \qquad i=1,\dots,C.
  \end{equation}
  The two instantiations used in this work are the \textbf{spherical
  softmax}, given by $f(x)=x$ (so that $p_i \propto z_i^2$), and the
  \textbf{softmax} at inverse temperature $\beta\in\mathbb{R}^{+}$, given
  by $f(x)=e^{\beta x/2}$ (so that $p_i \propto e^{\beta z_i}$).
\end{itemize}
The task is to produce a label function $\rm Cat$ that yields labels via
\begin{equation}
  \hat{y}\;\sim\;\mathrm{Cat}\!\left(\mathbf{p}(\mathbf{x})\right),
  \qquad\text{i.e.}\qquad
  \Pr\!\left[\hat{y}=i\right]=p_i(\mathbf{x}),
  \quad i=1,\dots,C,
  \label{eq:inference-problem}
\end{equation}
such that repeated queries on the same $\mathbf{x}$ are independent draws.
\end{problem}

To solve problem~\ref{prob:inference-quantum-neural-ode}, we first prepare a quantum state whose components include tensor powers of the hidden state vector at time $T$. Then, we apply a non-unitary operator that combines these tensor product terms into a state proportional to the activations in the normalization layer. We define this non-unitary operator below:

\begin{definition}[Readout Operators]
\label{def:readout}
Let $f(z)=\sum_{i\ge0}c_iz^i$ be the function of the normalization layer, and let $k'\ge1$ be the
readout truncation order. Define the constant vector $\mathbf c_0:=c_0\sum_{j=1}^{C}\ket{j-1}$, and,
for $i=1,\dots,k'$, the Taylor selector matrices:
\[
    \mathbf P_i:=c_i\sum_{j=1}^{C}\ket{j-1}\bra{j-1}^{\otimes i}\in\mathbb R^{D\times D^{i}},
    \qquad\text{so that}\qquad
    \mathbf P_i\,\mathbf z^{\otimes i}=c_i\sum_{j=1}^{C}z_j^{\,i}\ket{j-1}.
\]
For $\mathbf z\in\mathbb R^{D}$, define the target and truncated amplitudes
\[
    f_C(\mathbf z):=\sum_{j=1}^{C}f(z_j)\ket{j-1},
    \qquad
    \hat f_{k'}(\mathbf z):=\mathbf c_0+\sum_{i=1}^{k'}\mathbf P_i\,\mathbf z^{\otimes i}
    =\sum_{j=1}^{C}\Big(\sum_{i=0}^{k'}c_iz_j^{\,i}\Big)\ket{j-1},
\]

and $\sigma_f:=\sum_{i=1}^{k'}|c_i|$. Finally, let
$\nu>0$ be a known lower bound on the norm of the target amplitudes,
\[
    0<\nu\le\|f_C(\mathbf z(T))\| .
\]
\end{definition}
For a real analytic function $f(x)$, we can bound the truncation order of the Taylor series in order to guarantee that the truncated amplitudes $\hat f_{k'}$ approximate the target amplitudes $f_C$ uniformly on the unit ball. The bound depends only on how far the Taylor series of $f$ converges beyond the unit disk, and on how large $f$ is there.
\begin{lemma}[Truncated tensor expansion of an analytic amplitude map]
\label{lemma:truncated-f}
Let $f(x)=\sum_{i\ge0}c_ix^i$ be real analytic on a neighborhood of
$[-\|\mathbf{z}\|_\infty,\|\mathbf{z}\|_\infty]$, and let
$\mathbf{z}\in\mathbb{R}^{D}$ be supported on its first $C$ coordinates.
Define $\mathbf{c}_0= [c_0\cdots c_0]^T$ and, for $i\ge1$,
\begin{equation}
    \mathbf{P}_i \;:=\; c_i\sum_{j=1}^{D}\ket{j-1}\bra{j-1}^{\otimes i}
    \;\in\;\mathbb{R}^{D\times D^{i}},
\end{equation}
so that the componentwise action of $f$ on the support of $\mathbf{z}$ is
\begin{equation}
    f_C(\mathbf{z})\;:=\;\sum_{j=1}^{C}f(z_j)\ket{j-1}
    \;=\mathbf{c}_0+\sum_{i\ge1}\mathbf{P}_i\,\mathbf{z}^{\otimes i},
\end{equation}
where the second equality uses $z_j=0$ for $j>C$, so that the tensor
terms vanish off the support automatically. Each $\mathbf{P}_i$ has a
single nonzero entry per row in pairwise distinct columns, with
$\mathbf{P}_i\mathbf{P}_i^\top=c_i^{2}\,\mathbf{I}_D$ and
$\|\mathbf{P}_i\|_2=|c_i|$. For any truncation order $k'$, the truncated
approximant
$\hat f_{k'}(\mathbf{z}):=c_0\mathbf{1}_C
+\sum_{i=1}^{k'}\mathbf{P}_i\,\mathbf{z}^{\otimes i}$ satisfies
\begin{equation}
\label{eq:tail}
    \bigl\|\hat f_{k'}(\mathbf{z})-f_C(\mathbf{z})\bigr\|_2
    \;\le\;\sqrt{C}\,\tau_{k'},
    \qquad
    \tau_{k'}:=\sum_{i>k'}|c_i|\,\|\mathbf{z}\|_\infty^{\,i}.
\end{equation}
In particular:
\begin{enumerate}
    \item[(i)] if $f$ is a polynomial, then $k'=\deg f$ gives
    $\tau_{k'}=0$ and the readout is exact;
    \item[(ii)] if $f(x)=e^{\beta x/2}$, then writing
    $a:=|\beta/2|\,\|\mathbf{z}\|_\infty$, the choice
    $k'=\bigl\lceil\max\{2ea,\;1+\log_2(\sqrt C/\varepsilon)\}\bigr\rceil-1
    =\mathcal{O}\!\bigl(\beta\|\mathbf{z}\|_\infty
    +\log(\sqrt C/\varepsilon)\bigr)$
    gives $\sqrt C\,\tau_{k'}\le\sqrt C\,2^{-k'}\le\varepsilon$.
\end{enumerate}
\end{lemma}

\begin{proof}
Each coordinate depends only on its own variable:
$f(z_j)=\sum_{i\ge0}c_i z_j^{\,i}$ and
$z_j^{\,i}=\bra{j-1}^{\otimes i}\mathbf{z}^{\otimes i}$, so
$\mathbf{P}_i$ reproduces the degree-$i$ term on every coordinate, and for
$j>C$ the terms vanish since $z_j=0$. The $j$-th entry of the
truncation error is the Taylor tail $-\sum_{i>k'}c_i z_j^{\,i}$, which is
zero for $j>C$ and bounded in magnitude by $\tau_{k'}$ for $j\le C$;
summing the squares over the $C$ support coordinates
gives~\eqref{eq:tail}.\\
Claim (i) is immediate since $c_i=0$ for
$i>\deg f$.\\
For (ii), with $c_i=(\beta/2)^i/i!$ we have
$\tau_{k'}\le\sum_{i>k'}a^i/i!
\le 2\bigl(ea/(k'+1)\bigr)^{k'+1}\le 2^{-k'}$,
where the middle step is the geometric tail bound together with  Stirling's approximation 
$(k'+1)!\ge((k'+1)/e)^{k'+1}$, valid because $k'+1\ge 2ea$, and the last
step uses $ea/(k'+1)\le\tfrac12$. Finally
$k'+1\ge 1+\log_2(\sqrt C/\varepsilon)$ gives
$2^{-k'}\le\varepsilon/\sqrt C$, hence
$\sqrt C\,2^{-k'}\le\varepsilon$.
\end{proof}

We have all the ingredients ready to state the main quantum algorithm for inference. Before we state the algorithm explicitly, let us discuss an example to build up intuition. Consider a two-dimensional hidden state vector at the final layer, $\mathbf h=(h_1,h_2)^{\top}$, Let the logits vector be obtained after applying a linear map,
$\mathbf z=(z_1,z_2)^{\top}=\mathbf W_O\mathbf h$. Recall that our goal is to sample from distributions like the softmax distribution, which is, $p_j=e^{\beta z_j}/(e^{\beta z_1}+e^{\beta z_2})$. For this, we need to prepare quantum state with amplitudes proportional to  $f(z_j)=e^{\beta z_j/2}$, such as the quantum state defined below: 

\begin{equation}
\label{eq:quantum_state_example}
    \ket{\psi} = \frac{1}{\sqrt{e^{\beta z_1}+e^{\beta z_2}} }\begin{bmatrix}
        e^{\beta z_1/2} \\
        e^{\beta z_2/2}
    \end{bmatrix}
\end{equation}
Instead of preparing the exact quantum state in Eq~\eqref{eq:quantum_state_example}, we will prepare a state closer to it by Taylor expanding the exponential function and truncating it at some order.  Inorder to simplify the exposition,lets consider a Taylor approximation of the exponential function, truncated at order 2, $f(z)\approx 1+c_1z+c_2z^2$ with $c_i=(\beta/2)^i/i!$.  Now we observe that the
truncated Taylor expansion contains powers of the hidden state vector elements $h_i$, and if we were to use a quantum nonlinear ODE solver to prepare a quantum state encoding the hidden state at time $T$, these powers would already be present in it. Therefore, a linear transformation acting on the tensor products of the hidden state vectors would be able to produce a vector proportional to the desired softmax state defined in  Eq~\eqref{eq:quantum_state_example}. To make this
explicit, collect the constant, the hidden state and its second tensor power in the vector
\begin{equation}
\label{eq:idea-v}
    \mathbf{v}:=\begin{bmatrix} \mathbf{c}_0\\ \mathbf{h}\\ \mathbf{h}\otimes\mathbf{h}\end{bmatrix}
    =\bigl[\,c_0,\;c_0,\;h_1,\;h_2,\;h_1^{2},\;h_1h_2,\;h_2h_1,\;h_2^{2}\,\bigr]^{\top}\in\mathbb{R}^{8}.
\end{equation}
Now, we apply two linear maps on the vector $\mathbf{v}$ to obtain the truncated softmax vector. First, we apply the output layer $\mathbf{W}_O$ on every tensor level of $\mathbf{v}$, using the block-diagonal matrix $\bar{\mathbf{W}}$. This maps the hidden state $\mathbf{h}$ to the logits $\mathbf{z}=\mathbf{W}_O\mathbf{h}$, and the tensor product $\mathbf{h}\otimes\mathbf{h}$ to $\mathbf{z}\otimes\mathbf{z}=\mathbf{W}_O^{\otimes2}(\mathbf{h}\otimes\mathbf{h})$. Then, we apply the matrix $\mathbf{L}_{\mathbf{z}}$, which picks out the diagonal entries $z_1^{2}$ and $z_2^{2}$ from $\mathbf{z}\otimes\mathbf{z}$, and multiplies each tensor level by its Taylor coefficient.
Mathematically, we have:
\begin{equation}
\label{eq:idea-example}
    \underbrace{\begin{bmatrix}
        1 & 0 & c_1 & 0   & c_2 & 0 & 0 & 0\\
        0 & 1 & 0   & c_1 & 0   & 0 & 0 & c_2
    \end{bmatrix}}_{\mathbf L_{\mathbf z} \in \mathbb{R}^{2 \times 8}}
    \underbrace{\begin{bmatrix}
        \mathbf I_2 & & \\
        & \mathbf W_O & \\
        & & \mathbf W_O^{\otimes 2}
    \end{bmatrix}}_{\bar{\mathbf W} \in \mathbb{R}^{8\times 8}}
    \underbrace{\begin{bmatrix} c_0\\ c_0\\ h_1\\ h_2\\ h_1^2\\ h_1h_2\\ h_2h_1\\ h_2^2\end{bmatrix}}_{\mathbf v}
    =\begin{bmatrix} c_0+c_1z_1+c_2z_1^2\\ c_0+c_1z_2+c_2z_2^2\end{bmatrix}
    \approx\begin{bmatrix} e^{\beta z_1/2}\\ e^{\beta z_2/2}\end{bmatrix}.
\end{equation}
For our quantum algorithm, we generalize this idea to hidden states of arbitrary dimensions, and arbitrary functions in the normalization layer. For any function $f(z)=\sum_{i\ge0}c_iz^i$, truncated at order $k'$, collect the constant vector $\mathbf c_0:=(c_0,\dots,c_0)^{\top}\in\mathbb R^{C}$ and the tensor powers of the hidden state into
\begin{equation}
\label{eq:idea-vector}
    \mathbf v(T):=
    \begin{bmatrix}
        \mathbf c_0\vphantom{\mathbf h^{\otimes k}}\\
        \mathbf h(T)\vphantom{\mathbf h^{\otimes k}}\\
        \mathbf h(T)^{\otimes 2}\\
        \vdots\\
        \mathbf h(T)^{\otimes k}
    \end{bmatrix}
    \begin{matrix}
        \leftarrow\ \text{constant vector}\vphantom{\mathbf h^{\otimes k}}\\
        \leftarrow\ \text{degree }1\vphantom{\mathbf h^{\otimes k}}\\
        \leftarrow\ \text{degree }2\vphantom{\mathbf h^{\otimes k}}\\
        \vdots\\
        \leftarrow\ \text{degree }k\vphantom{\mathbf h^{\otimes k}}
    \end{matrix}
\end{equation}
and apply
\begin{equation}
\label{eq:idea-L}
    \mathbf L:=
    \begin{bmatrix}
        \mathbf I_C &
        \mathbf P_1\mathbf W_O &
        \mathbf P_2\mathbf W_O^{\otimes 2} &
        \cdots &
        \mathbf P_{k'}\mathbf W_O^{\otimes k'} &
        \mathbf{0} & \cdots & \mathbf{0}
    \end{bmatrix},
\end{equation}
where $\mathbf P_i$ (Lemma~\ref{lemma:truncated-f}) keeps the diagonal entries of $\mathbf z^{\otimes i}$,
$\mathbf P_i\,\mathbf z^{\otimes i}=c_i\sum_j z_j^{\,i}\ket{j-1}$. Then
\begin{equation}
\label{eq:idea-Lv}
    \mathbf L\,\mathbf v(T)
    =\sum_{j=1}^{C}\Big(\sum_{i=0}^{k'}c_i\,z_j(T)^{i}\Big)\ket{j-1}
    =\hat f_{k'}\big(\mathbf z(T)\big)\;\approx\;f_C\big(\mathbf z(T)\big).
\end{equation}
\paragraph{Outline of the quantum algorithm.}
This construction already reveals the structure of the quantum algorithm, which at a high level consists of the following steps:
\begin{enumerate}
    \item prepare the state $\ket{\mathbf{v}(T)}\propto\mathbf v(T) = [\mathbf{c}_0,\mathbf{h}(T),\cdots,\mathbf{h}(T)^{\otimes k}]^T$ with a quantum ODE solver.
    \item apply a block encoding of $\mathbf L/\alpha_L$, where $\alpha_L$ is the block encoding constant, and post-select on success.
    \item measure the class register, which returns $j$ with probability
    $\hat f_{k'}(z_j)^2/\|\hat f_{k'}\|^2\approx p_j(\mathbf x)$.
\end{enumerate}
Step~2 succeeds with probability $\|\mathbf L\mathbf v\|^2/(\alpha_L^2\|\mathbf v\|^2)$, so amplitude
amplification needs
\begin{equation}
\label{eq:idea-rounds}
    \mathcal O\!\left(\frac{\alpha_L\,\|\mathbf v(T)\|}{\|\mathbf L\mathbf v(T)\|}\right)
    \;\approx\;
    \mathcal O\!\left(\frac{\alpha_L\,\|\mathbf v(T)\|}{\|f_C(\mathbf z(T))\|}\right)
\end{equation}
repetitions of steps~1--2. This ratio is the prefactor in front of the solver cost in both
query bounds. 

\begin{algorithm}
\caption{Quantum inference with the linear-systems-based Carleman solver}
\label{alg:qnode-inference-qlsa}
\begin{algorithmic}[1]
\Require Block encodings of $\mathbf A_1$, $\mathbf A_2$ and $\mathbf W_O$; the initial state
preparation oracle; $\|\mathbf h(0)\|$; truncation orders $k'\le k$; Taylor coefficients
$c_0,\dots,c_{k'}$; $M$ and $R=M$; the solver precision $\epsilon_{\mathrm{sol}}$ of
Theorem~\ref{thm:nonlinear-dynamics}.
\Ensure A label $\hat y\in[C]$.
\Statex \textbf{Registers:} augmentation qubit $b$; solver ancillas $\mathrm{sol}$; time register
($\lceil\log(M+R)\rceil$ qubits); index register ($\lceil\log k\rceil$ qubits); $k-1$ padding
registers and a system register ($\lceil\log D\rceil$ qubits each); block-encoding ancillas
$\mathrm{anc}$. All start in $\ket0$.
\Statex \textit{Stage 1: forward simulation of the augmented system (unitary $V$)}
\State Apply $\tilde U_{\mathrm{in}}$, which prepares $\ket{\tilde{\mathbf y}(0)}$.
\State Apply $U_{\mathrm{sol}}$ with the generator $\mathbf B =\ket0\bra0_b\otimes\mathbf A_C^{(k)}$.
\Statex \textit{Stage 2: non-unitary readout (block encoding $U_G$ of $\mathbf G:=\mathbf S\hat{\mathbf W}$)}
\State Apply the block encoding of $\hat{\mathbf W}$. \Comment{keep the runway; $\mathbf h^{\otimes i}\mapsto\mathbf z^{\otimes i}$}
\State Apply the block encoding of $\mathbf S$. \Comment{apply $\mathbf P_i$; add the constant $\mathbf c_0$}
\Statex \textit{Stage 3: amplitude amplification and measurement}
\State Run QSearch~\cite[Thm.~3]{brassard2000quantum} with the algorithm $U:=U_GV$ and the good
subspace $\Pi_{\mathrm{succ}}$ that projects the qubit $b$, the solver ancillas, the index
register, the padding registers and the block-encoding ancillas onto $\ket0$.
\State Discard the time register, read the system register of the accepted outcome as
$\ket{j-1}$, and \Return $\hat y=j$.
\end{algorithmic}
\end{algorithm}

Now, we present our main results for quantifying the complexity of quantum algorithms that solve Problem~\ref{prob:inference-quantum-neural-ode}. We distinguish two regimes,
according to the structure of the linear coefficient matrix $\mathbf{A}_1$.
In the general case, the hidden-state tensor powers are prepared with the
QLSA-based Carleman solver of Theorem~\ref{thm:quantum-quadratic-ode}, whose
output is a \emph{history state}: the final Carleman vector appears, in $R$
identical copies, in the last $R$ (``runway'') slots of a clock register.
When $\mathbf{A}_1$ is anti-Hermitian, we may instead invoke the nonlinear
Schr\"odingerization algorithm of Theorem~\ref{thm:nonlinear-dynamics}, whose
output carries no clock register but is \emph{non-uniformly weighted} across
Carleman blocks by inverse powers of $\eta$. Consequently, the non-unitary
readout map that converts the prepared state into the normalization-layer
state differs between the two cases. \\

\subsection{Inference with the linear-systems-based Carleman solver}

\begin{theorem}[Quantum inference for Quantum Neural ODEs]
\label{thm:qnode-inference}
Consider an instance
$(\mathbf{A}_1,\mathbf{A}_2,\mathbf{W}_O,f,T,\mathbf{x})$ of
Problem~\ref{prob:inference-quantum-neural-ode} satisfying
Assumption~\ref{assump:simulability}. Let $k$
be the Carleman truncation order, $\mathbf{A}_C^{(k)}$ be the Carleman matrix constructed from $\mathbf{A}_1$, and $\mathbf{A}_2$, let $\max\{\|e^{\tau\mathbf A_C}\|,1\}\le C_{\max}$, and let $\alpha_{\hat{\mathbf{W}}} \geq \|\mathbf{W}_O\|$. Further, let $k'\le k$ the taylor series truncation order of
Lemma~\ref{lemma:truncated-f}, and 
let
$\sigma_f:=\sum_{i\le k'}|c_i|$ denote the sum of the
Taylor series coefficients of $f$. There exists a quantum algorithm which can sample a label $\hat y\sim \widehat{\mathrm{Cat}}(\mathbf{p}(\mathbf{x}))$  such that the total variational distance satisfies ${\rm dist}({\mathrm{Cat}}(\mathbf{p}(\mathbf{x})),\widehat{\mathrm{Cat}}(\mathbf{p}(\mathbf{x})))\le \epsilon$ using  
    \begin{equation}
    \label{eq:Q1-case1}
        Q_1^{(i)}=\mathcal O\!\left(
    \frac{\alpha_{\hat{\mathbf W}}(1+\sigma_f)\sqrt{k+c_0^2C}}{\|f_C(\mathbf W_O\mathbf h(T))\|}
    \Big(Tk\big(\|\mathbf A_1\|+\|\mathbf A_2\|\big)C_{\max}
    \log\left(\frac{(1+\sigma_f)}{\epsilon}\right)+k\Big)\right)
    \end{equation}
    expected number of queries to the block encodings of $\mathbf{A}_1$, $\mathbf{A}_2$, and
    $\mathbf{W}_O$, and to the initial state preparation oracle, together
    with $Q_2^{(i)}=\mathcal O\big(k\log D+\log(Tk(\|\mathbf A_1\|+\|\mathbf A_2\|))\big)$ qubits.

\end{theorem}

\begin{proof}
Our main objective is to prepare a quantum state containing the powers of the hidden state vector at
depth $T$, together with an extra constant term. These are exactly the ingredients of the truncated
Taylor series $\hat f_{k'}(\mathbf z(T))$ of Definition~\ref{def:readout}: once they are available in a
single state, a linear map combines them into a vector proportional to $\hat f_{k'}(\mathbf z(T))$, and
measuring the resulting quantum state samples from the desired distribution.
\\

There are two truncations in the algorithm, and we choose both truncation orders so that the amplitudes produced by the algorithm are within $\epsilon$ of the target amplitudes $f_C(\mathbf z(T))$. First, we pick the Taylor series truncation order $k'$ by applying Lemma~\ref{lemma:truncated-f}, such that
\begin{equation}
    \sup_{\|\mathbf z\|\le1}\big\|\hat f_{k'}(\mathbf z)-f_C(\mathbf z)\big\|\le\frac{\epsilon}{4}.
    \label{eq:choice-kprime}
\end{equation}
Then, we choose the Carleman truncation order $k\ge k'$ from Table~\ref{table:carlemann-truncation-order}. Let $\bar{\mathbf y}(t):=e^{t\mathbf A_C^{(k)}}\mathbf y(0)$ be the solution of the Carleman system truncated at order $k$, and let $\bar{\mathbf y}_i(t)$ be its block of degree $i$, which approximates $\mathbf h(t)^{\otimes i}$. The linear map uses only the blocks of degree $i\le k'$, and only at time $T$, so we choose $k$ such that
\begin{equation}
    \max_{1\le i\le k'}\big\|\mathbf h(T)^{\otimes i}-\bar{\mathbf y}_i(T)\big\|\le\frac{\epsilon}{4\,\sigma_f}.
    \label{eq:choice-k}
\end{equation}

$\mathbf g:=\mathbf c_0+\sum_{i=1}^{k'}\mathbf P_i\mathbf W_O^{\otimes i}\bar{\mathbf y}_i(T)$, and, using
$\|\mathbf P_i\|\le|c_i|$ and $\|\mathbf W_O^{\otimes i}\|\le1$,
\begin{align}
    \big\|\mathbf g-f_C(\mathbf z(T))\big\|
    &\le\Big\|\sum_{i=1}^{k'}\mathbf P_i\mathbf W_O^{\otimes i}\big(\bar{\mathbf y}_i(T)-\mathbf h(T)^{\otimes i}\big)\Big\|
     +\big\|\hat f_{k'}(\mathbf z(T))-f_C(\mathbf z(T))\big\|
     \nonumber\\
    &\le\sum_{i=1}^{k'}|c_i|\,\big\|\bar{\mathbf y}_i(T)-\mathbf h(T)^{\otimes i}\big\|+\frac{\epsilon}{4}
     \le\sigma_f\cdot\frac{\epsilon}{4\sigma_f}+\frac{\epsilon}{4}
     =\frac{\epsilon}{2},
    \label{eq:amplitude-error}
\end{align}
where the first step uses $\hat f_{k'}(\mathbf z(T))=\mathbf c_0+\sum_{i}\mathbf P_i\mathbf W_O^{\otimes i}\mathbf h(T)^{\otimes i}$.

Now, let us define the augmented state vector $\tilde{\mathbf y}(t)$, which contains the solution of the truncated Carleman system and an extra constant term:
\begin{align}
    \tilde{\mathbf y}(t)
    &:=\ket0_b\otimes\mathbf y(t)
      +\ket1_b\otimes\ket0_{\mathrm{idx}}\ket0^{\otimes k-1}\otimes\mathbf c_0,
    \qquad
    \mathbf y(t):=\sum_{i=1}^{k}\ket{i-1}_{\mathrm{idx}}\otimes\ket0^{\otimes k-i}\otimes\mathbf h(t)^{\otimes i},
    \label{eq:aug-vector} \nonumber
\end{align}
Let $\mathbf A_C^{(k)}$ be the Carleman matrix truncated at order $k$, and let the matrix $\mathbf{B}$ be defined as follows:
\begin{equation}
        \mathbf B
    =\begin{bmatrix}\mathbf A_C^{(k)}&\mathbf 0\\\mathbf 0&\mathbf 0\end{bmatrix}
      =\ket0\bra0_b\otimes\mathbf A_C^{(k)} .
    \label{eq:aug-generator}
\end{equation}
Exponentiating $\mathbf B$ acts as the Carleman propagator on the first component, and as the
identity on the second:
\begin{align}
    e^{t\mathbf B}=\ket0\bra0_b\otimes e^{t\mathbf A_C}+\ket1\bra1_b\otimes\mathbf I,
    \qquad\text{so that}\qquad
    e^{t\mathbf B}\,\tilde{\mathbf y}(0)=\tilde{\mathbf y}(t).
    \label{eq:aug-propagator}
\end{align}
Hence the second component stays equal to $\mathbf c_0$ at all times, and the relative weight of the
constant term and the tensor powers is fixed by the dynamics. The norm of the augmented vector is
\begin{align*}
    \|\tilde{\mathbf y}(t)\|^2=\|\mathbf y(t)\|^2+c_0^2C,
    \qquad
    \|\mathbf y(t)\|^2=\sum_{i=1}^{k}\|\mathbf h(t)\|^{2i}.
\end{align*}
Let $\tilde U_{\mathrm{in}}$ be the initial state preparation unitary,
$\tilde U_{\mathrm{in}}\ket{\mathbf 0}=\ket{\tilde{\mathbf y}(0)}:=\tilde{\mathbf y}(0)/\|\tilde{\mathbf y}(0)\|$. 

Now, we perform the following sequence of transformations. First, we prepare the augmented initial
state:
\begin{align}
    \ket0_{\mathrm{sol}}\ket0_{\mathrm{time}}\ket{\mathbf 0}
    &\xrightarrow{\;\mathbf I\otimes\tilde U_{\mathrm{in}}\;}
    \ket0_{\mathrm{sol}}\ket0_{\mathrm{time}}\ket{\tilde{\mathbf y}(0)} .
    \label{eq:step2-init}
\end{align}
Now we apply $U_{\mathrm{QLSA}}$, the solver of Theorem~\ref{thm:quantum-quadratic-ode} run with the
generator $\mathbf B$. Its block encoding of $\mathbf B$ applies
the block encoding of $\mathbf A_C$ controlled on $\ket0_b$, with the same normalization. Recall that
$U_{\mathrm{QLSA}}$ prepares a history state as shown below:
\begin{align}
    U_{\mathrm{QLSA}}\ket0_{\mathrm{sol}}\ket0_{\mathrm{time}}\ket{\tilde{\mathbf y}(0)}
    &\rightarrow\frac{\sqrt{p_{\mathrm{sol}}}}{\sqrt{N'}}\,\ket0_{\mathrm{sol}}
    \Big(\sum_{m=0}^{M-1}\ket m_{\mathrm{time}}\otimes e^{\frac{T}{M}m\mathbf B}\ket{\tilde{\mathbf y}(0)}
    \nonumber\\
    &\hspace{8em}+\sum_{m=M}^{M+R-1}\ket m_{\mathrm{time}}\otimes e^{T\mathbf B}\ket{\tilde{\mathbf y}(0)}\Big)+\ket\perp , \\ \nonumber
    &= \sqrt{\frac{p_{\mathrm{sol}}}{N_{\mathrm{sol}}}}\,\ket0_{\mathrm{sol}}
    \Big(\sum_{m=0}^{M-1}\ket m_{\mathrm{time}}\otimes\tilde{\mathbf y}(t_m)
    +\sum_{m=M}^{M+R-1}\ket m_{\mathrm{time}}\otimes\tilde{\mathbf y}(T)\Big)+\ket\perp \\ 
    &:=\ket{\psi_1}
\end{align}
Here, $p_{\mathrm{sol}}$ is lower bounded by a constant, 
with $t_m=mT/M$ and $N_{\mathrm{sol}}=\sum_{m}\|\tilde{\mathbf y}(t_m)\|^2$. The constant term and the
tensor powers share the prefactor $\sqrt{p_{\mathrm{sol}}/N_{\mathrm{sol}}}$. Implementing $U_{\mathrm{sol}}$ would require
\begin{equation}
\label{eq:cost-qlsa-call}
    \mathcal O\Big(\Big(\|\mathbf B\|\int_0^T\|e^{\tau\mathbf B}\|\,d\tau
      +R\max_{\tau\in[0,T]}\|e^{\tau\mathbf B}\|\Big)\log\frac{1}{\epsilon_{\mathrm{sol}}}\Big)
\end{equation}
queries to the block encoding of $\mathbf B$ (Theorem~\ref{thm:quantum-quadratic-ode}). Since
$\|\mathbf B\|=\|\mathbf A_C^{(k)}\|\le k(\|\mathbf{A}_1\| +\|\mathbf{A}_2\| )$, $\|e^{\tau\mathbf B}\|=\max\{\|e^{\tau\mathbf A_C}\|,1\}\le C_{\max}$
 $R=M=\Theta(T\Omega)$, and choosing $\epsilon_{sol} = \epsilon/2\sigma_f$ this is
$\mathcal O\big(Tk(\|\mathbf{A}_1\| +\|\mathbf{A}_2\| )C_{\max}\log(2\sigma_f/\epsilon)\big)$ queries to the block encodings of
$\mathbf A_1$ and $\mathbf A_2$.
\\ 

The history state contains the augmented vector at every time step. We need only the successful
solver components in the runway window $m\ge M$, where $\tilde{\mathbf y}(t_m)=\tilde{\mathbf y}(T)$. For terms in this window, we need to  apply the output layer $\mathbf W_O$ to every tensor factor of the first component. For this, define the following matrix: 
\begin{align*}
    \hat{\mathbf W}:=\ket0\bra0_{\mathrm{sol}}\otimes\sum_{m=M}^{M+R-1}\ket m\bra m_{\mathrm{time}}\otimes
    \Big(&\ket0\bra0_b\otimes\sum_{i=1}^{k}\ket{i-1}\bra{i-1}_{\mathrm{idx}}\otimes
    \big(\ket0\bra0\big)^{\otimes k-i}\otimes\mathbf W_O^{\otimes i}\\
    &+\ket1\bra1_b\otimes\mathbf I\Big).
\end{align*}
The projector $\ket0\bra0_{\mathrm{sol}}$ removes $\ket\perp$, and the projector on the time register
removes the slots $m<M$. On the first component, the degree-$i$ block $\mathbf h(T)^{\otimes i}$ is mapped
to $\mathbf z(T)^{\otimes i}$, where $\mathbf z(T)=\mathbf W_O\mathbf h(T)$; the constant component is left
unchanged. Assume direct access to a block encoding of $\hat{\mathbf W}$ with block encoding constant $\alpha_{\hat{\mathbf W}}$. 
Hence
\begin{align}
    \frac{\hat{\mathbf W}\ket{\psi_1}}{\alpha_{\hat{\mathbf W}}}
    &=\frac{1}{\alpha_{\hat{\mathbf W}}}\sqrt{\frac{p_{\mathrm{sol}}}{N_{\mathrm{sol}}}}\,\ket0_{\mathrm{sol}}
    \sum_{m=M}^{M+R-1}\ket m_{\mathrm{time}}\otimes
    \Big(\ket0_b\otimes\sum_{i=1}^{k}\ket{i-1}_{\mathrm{idx}}\otimes\ket0^{\otimes k-i}\otimes\mathbf z(T)^{\otimes i}
    \nonumber\\
    &\hspace{12em}+\ket1_b\otimes\ket0_{\mathrm{idx}}\ket0^{\otimes k-1}\otimes\mathbf c_0\Big).
    \label{eq:psi2}
\end{align}
Now we need to construct another nonunitary matrix so that by multiplying with it, we can construct the desired truncated Taylor series. The nonunitary matrix is defined below:
\begin{align*}
    \mathbf S:=\frac{1}{1+\sigma_f}\Big(\ket0\bra0_b\otimes\sum_{i=1}^{k'}\ket0\bra{i-1}_{\mathrm{idx}}\otimes
    \ket0^{\otimes k-1}\bra0^{\otimes k-i}\otimes\mathbf P_i
    +\ket0\bra1_b\otimes\mathbf I\Big).
\end{align*}
Here, $\sigma_f = \sum_i c_i \geq \sum_i\|\mathbf{P}_i\|$, is the sum of Taylor coefficients of the function $f$.  On the first component, the $i$-th term selects the block of degree $i$ ($\bra{i-1}$), resets the
index register ($\ket0$), removes the padding ($\bra0^{\otimes k-i}$), and applies $\mathbf P_i$ to
$\mathbf z(T)^{\otimes i}$; blocks of degree $i>k'$ are discarded. The last term moves the constant
component onto $\ket0_b$. Its coefficient is one, because the constant component already carries
$\mathbf c_0$ with weight one relative to the tensor powers. Applying $\mathbf S$ to Eq~\eqref{eq:psi2}
and using Definition~\ref{def:readout},
\begin{align}
   \frac{\mathbf{S}\hat{\mathbf W}\ket{\psi_1}}{\alpha_{\hat{\mathbf W}}}
    &=\frac{1}{\alpha_{\hat{\mathbf W}}(1+\sigma_f)}\sqrt{\frac{p_{\mathrm{sol}}}{N_{\mathrm{sol}}}}\,\ket0_{\mathrm{sol}}
    \sum_{m=M}^{M+R-1}\ket m_{\mathrm{time}}\ket0_b\ket0_{\mathrm{idx}}\ket0^{\otimes k-1}
    \otimes\Big(\mathbf c_0+\sum_{i=1}^{k'}\mathbf P_i\,\mathbf z(T)^{\otimes i}\Big)\nonumber\\
    &=\frac{1}{\alpha_{\hat{\mathbf W}}(1+\sigma_f)}\sqrt{\frac{p_{\mathrm{sol}}}{N_{\mathrm{sol}}}}\,\ket0_{\mathrm{sol}}
    \sum_{m=M}^{M+R-1}\ket m_{\mathrm{time}}\ket0_b\ket0_{\mathrm{idx}}\ket0^{\otimes k-1}
    \otimes\hat f_{k'}\big(\mathbf z(T)\big).
    \label{eq:final-state}
\end{align}
Since $\mathbf{S}$, and $\hat{\mathbf{W}}$ are nonunitary matrices, we have to implement these as block encodings, and the success probability of applying this nonunitary block encoding to the quantum state is: 
\begin{align}
    p^{\mathrm{id}}
    =\frac{p_{\mathrm{sol}}\,R\,\|\hat f_{k'}(\mathbf z(T))\|^2}{\alpha_{\hat{\mathbf W}}^2(1+\sigma_f)^2\,N_{\mathrm{sol}}}.
    \label{eq:pid}
\end{align}
Here $p_{sol}$ is a constant, so it can be omitted, and $N_{sol} = \bigl(\sum_{m=0}^{M-1}\big(\|\mathbf y(t_m)\|^2+c_0^2C\big)+\|\mathbf y(T)\|^2+c_0^2C\bigr)$. We can easily upper bound $N_{sol}$ by:
\begin{equation}
    N_{sol} = \bigl(\sum_{m=0}^{M-1}\big(\|\mathbf y(t_m)\|^2+c_0^2C\big)+\|\mathbf y(T)\|^2+c_0^2C\bigr) \leq M \left(\max_{0\leq t \leq T} \|\mathbf y(T)\|^2 + \|\mathbf y(T)\|^2 + c_0^2C\right)
\end{equation}
Since $R=M$, this means that $ N_{sol}/R \leq \left(\max_{0\leq t \leq T} \|\mathbf y(T)\|^2 + \|\mathbf y(T)\|^2 + c_0^2C\right)$
Substituting this upper bound in the denominator in Equation~\eqref{eq:pid} yields:
\begin{align}
    p^{\mathrm{id}}
    \geq\frac{\|\hat f_{k'}(\mathbf z(T))\|^2}{\alpha_{\hat{\mathbf W}}^2(1+\sigma_f)^2 \left(\max_{0\leq t \leq T} \|\mathbf y(T)\|^2 + \|\mathbf y(T)\|^2 + c_0^2C\right)}.
    \label{eq:pid}
\end{align}
Since the success probability $p^{\mathrm{id}}$ is not known apriori, we apply QSearch from \cite{brassard2000quantum} to boost the overall success probability of the algorithm. Let $U:=U_G\,U_{\mathrm{QLSA}}\,\tilde U_{\mathrm{in}}$, where $U_G$ is the product of the block encodings of $\hat{\mathbf W}$ and $\mathbf S$. QSearch halts with probability one, after an expected number of
applications of $U$ and $U^{\dagger}$ bounded by
\begin{align*}
    \mathcal O\Big(\frac{1}{\sqrt{p^{\mathrm{id}}}}\Big)
    \in\mathcal O\Big(\frac{\Lambda}{\|\hat f_{k'}(\mathbf z(T))\|}\Big)
    \in\mathcal O\Big(\frac{\alpha_{\hat{\mathbf W}}(1+\sigma_f)\sqrt{k+c_0^2C}}{\|f_C(\mathbf z(T))\|}\Big),
\end{align*}
using $\|\hat f_{k'}\|\ge\tfrac34\|f_C\|$. Each application uses:
\begin{itemize}
    \item $\tilde U_{\mathrm{in}}$ once: $k$ queries to the initial state preparation oracle;
    \item $U_{\mathrm{QLSA}}$ once: the number of queries in Eq~\eqref{eq:cost-qlsa-call};
    \item $U_G$ once: one query to the block encoding of $\hat{\mathbf W}$, and no queries for $\mathbf S$.
\end{itemize}
Multiplying the number of rounds by the cost per round gives
\begin{align*}
    Q_1\in\mathcal O\!\left(
    \frac{\alpha_{\hat{\mathbf W}}(1+\sigma_f)\sqrt{k+c_0^2C}}{\|f_C(\mathbf W_O\mathbf h(T))\|}
    \Big(Tk\big(\|\mathbf A_1\|+\|\mathbf A_2\|\big)C_{\max}
    \log\left(\frac{(1+\sigma_f)}{\epsilon}\right)+k\Big)\right).
\end{align*}
In total, the algorithm uses
$\mathcal O\big(k\log D+\log(Tk(\|\mathbf A_1\|+\|\mathbf A_2\|))\big)$ qubits.
\end{proof}

\subsection{Inference with the nonlinear Schr\"odinger Equation solver}
\label{sec:nse}

When the linear coefficient matrix is anti-Hermitian, $\mathbf A_1=-i\mathbf H_1$ with $\mathbf H_1$
Hermitian, the neural ODE can be written as the nonlinear Schr\"odinger equation (Eq~\eqref{eq:NSE}),
and the Carleman vector at time $T$ can be prepared directly, without a history state, by the
algorithm of Theorem~\ref{thm:nonlinear-dynamics}. Its output weights the Carleman blocks
non-uniformly, by inverse powers of a rescaling parameter $\eta$. Therefore the nonunitary map that combines the tensor product terms has to change. As in the previous algorithm, we carry the
constant term of the Taylor series inside the evolved state. 

\begin{algorithm}[t]
\caption{Quantum inference with the nonlinear Schr\"odinger Eq solver}
\label{alg:qnode-inference-nse}
\begin{algorithmic}[1]
\Require Block encodings of $\mathbf H_1$, $\mathbf H_2$ and of the readout operator $\hat{\mathbf W}$
(normalization $\alpha_{\hat{\mathbf W}}$); the state preparation oracle for $\ket{\psi(0)}$;
$\|\mathbf h(0)\|$; the Taylor coefficients of $f$; the rescaling parameter $\eta$; the target accuracy
$\epsilon$ and the lower bound $\nu$ of Definition~\ref{def:readout}.
\Ensure A label $\hat y\in[C]$.
\Statex \textbf{Registers:} augmentation qubit $b$; solver ancillas $\mathrm{nse}$; index register
($\lceil\log k\rceil$ qubits); $k-1$ padding registers and a system register ($\lceil\log D\rceil$ qubits
each); block-encoding ancillas $\mathrm{anc}$. All start in $\ket0$.
\Statex \textit{Stage 0: choose the truncation orders, the weights and the solver precision }
\State Choose $k'$, and $k\ge k'$.
\State Set $w_1/w_0=|c_0|\sqrt C/(\aleph\eta^{k-1})$ with $w_0^2+w_1^2=1$, and
$\epsilon_{\mathrm{nse}}=3\epsilon\nu/(16\Lambda)$.
\Statex \textit{Stage 1: augmented initial state ($\tilde U_{\mathrm{in}}$)}
\State Rotate $b$ to $w_0\ket0_b+w_1\ket1_b$.
\State Controlled on $\ket0_b$: prepare $\ket{\psi(0)}$ with one query to its state preparation oracle.
\State Controlled on $\ket1_b$: prepare $\hat{\mathbf c}=\mathbf c_0/(|c_0|\sqrt C)$ in the system register.
\Statex \textit{Stage 2: forward simulation ($U_{\mathrm{NSE}}$)}
\State Simulate $\tilde{\mathbf H}=\ket0\bra0_b\otimes\mathbf H_S$ up to time $T$ with precision
$\epsilon_{\mathrm{nse}}$.
\Statex \textit{Stage 3: non-unitary readout ($U_G$, block encoding of $\mathbf S\hat{\mathbf W}$)}
\State Apply the block encoding of $\hat{\mathbf W}$. 
\State Apply the block encoding of $\mathbf S$. 
\Statex \textit{Stage 4: amplitude amplification and measurement}
\State Run QSearch~\cite[Thm.~3]{brassard2000quantum} with the algorithm
$U:=U_G\,U_{\mathrm{NSE}}\,\tilde U_{\mathrm{in}}$ and the good subspace $\Pi_{\mathrm{succ}}$ that
projects the qubit $b$, the solver ancillas, the index register, the padding registers and the
block-encoding ancillas onto $\ket0$.
\State Read the system register of the accepted outcome as $\ket{j-1}$, and \Return $\hat y=j$.
\end{algorithmic}
\end{algorithm}

\begin{theorem}[Quantum inference for Quantum Neural ODEs with anti-Hermitian linear part]
\label{thm:nse}
Consider an instance $(\mathbf{A}_1,\mathbf{A}_2,\mathbf{W}_O,f,T,\mathbf{x})$ of
Problem~\ref{prob:inference-quantum-neural-ode} satisfying Assumption~\ref{assump:simulability}, with
$\mathbf A_1=-i\mathbf H_1$ for a Hermitian $\mathbf H_1$, and $\mathbf H_2:=\mathbf A_2$ satisfying the
dissipativity condition Eq~\ref{eq:dissipativity}. Let $\|\mathbf h(t)\|^2\le\gamma<1$ for all
$t\in[0,T]$, let $\eta\ge1$ be the rescaling parameter of Theorem~\ref{thm:nonlinear-dynamics} with
$\gamma\eta^2<1$, let $k$ be the Carleman truncation order, and let $\alpha_{\hat{\mathbf W}}\ge\|\mathbf W_O\|$.
Further, let $k'\le k$ be the Taylor series truncation order of Lemma~\ref{lemma:truncated-f}, let
$\sigma_f:=\sum_{i\le k'}|c_i|$ denote the sum of the Taylor series coefficients of $f$, and let $\nu$ be
as in Definition~\ref{def:readout}. There exists a quantum algorithm which can sample a label
$\hat y\sim\widehat{\mathrm{Cat}}(\mathbf p(\mathbf x))$ such that the total variational distance satisfies
${\rm dist}(\mathrm{Cat}(\mathbf p(\mathbf x)),\widehat{\mathrm{Cat}}(\mathbf p(\mathbf x)))\le\epsilon$ using
\begin{equation}
\label{eq:Q1-case2}
    Q_1^{(ii)}=\mathcal O\!\left(
    \frac{\Lambda}{\|f_C(\mathbf W_O\mathbf h(T))\|}
    \Big(\alpha k^{2}T
    +k\log\Big(\frac{\|\mathbf H_2\|\,k^{2}T\,\Lambda}{\epsilon\,\nu\,(1-\gamma)}\Big)+k\Big)\right),
\end{equation}
with $\Lambda:=\alpha_{\hat{\mathbf W}}(1+\sigma_f)\sqrt{c_0^2C+\gamma/(1-\gamma\eta^2)}$, expected number of queries to the block encodings of $\mathbf H_1$, $\mathbf H_2$ and $\mathbf W_O$, and to
the initial state preparation oracle, together with $Q_2^{(ii)}=\mathcal O\big(k\log(Dk)\big)$ qubits. Here
$\alpha$ is as in Theorem~\ref{thm:nonlinear-dynamics}.
\end{theorem}
 
\begin{proof}
As in the proof of Theorem~\ref{thm:qnode-inference}, our main objective is to prepare a quantum state
containing the powers of the hidden state vector at depth $T$, together with an extra constant term.
The only difference is that, since the linear part of the ODE is anti-Hermitian, we prepare the tensor
powers with the nonlinear Schr\"odinger solver of Theorem~\ref{thm:nonlinear-dynamics} instead of a
linear systems solver.

We choose the Taylor series truncation order $k'$ and the Carleman truncation order $k$ exactly as in
the proof of Theorem~\ref{thm:qnode-inference}, by Eq~\ref{eq:choice-kprime} and Eq~\ref{eq:choice-k}.
Then, by Eq~\ref{eq:amplitude-error}, the vector produced by the readout,
$\mathbf g:=\mathbf c_0+\sum_{i=1}^{k'}\mathbf P_i\mathbf W_O^{\otimes i}\bar{\mathbf y}_i(T)$, is within $\epsilon/2$
of the target amplitudes $f_C(\mathbf z(T))$.

Now, recall that Theorem~\ref{thm:nonlinear-dynamics} reduces Eq~\ref{eq:NSE}, by Carleman linearization
and symmetrization, to a linear Schr\"odinger equation $\tfrac{d}{dt}\boldsymbol\psi=-i\mathbf H_S\boldsymbol\psi$
with a Hermitian matrix $\mathbf H_S$. Its solution is the rescaled Carleman state
\begin{equation}
    \ket{\psi(t)}=e^{-it\mathbf H_S}\ket{\psi(0)}
    =\frac{1}{\aleph}\sum_{i=1}^{k}\ket{i-1}_{\mathrm{idx}}\otimes
    \frac{\ket0^{\otimes k-i}\otimes\bar{\mathbf y}_i(t)}{\eta^{\,k-i}},
    \qquad
    \aleph=\sqrt{\sum_{i=1}^{k}\frac{\|\mathbf h(0)\|^{2i}}{\eta^{2(k-i)}}},
    \label{eq:nse-state}
\end{equation}
of Eq~\ref{subnormalized-state}. To carry the constant term, we append a zero block to this linear
system, just as we did for $\mathbf B$ in Eq~\ref{eq:aug-generator}:
\begin{equation}
    \tilde{\mathbf H}
    =\begin{bmatrix}\mathbf H_S&\mathbf 0\\\mathbf 0&\mathbf 0\end{bmatrix}
    =\ket0\bra0_b\otimes\mathbf H_S .
    \label{eq:aug-hamiltonian}
\end{equation}
Since we only add a zero diagonal block, $\tilde{\mathbf H}$ is still Hermitian, and
\begin{align}
    e^{-it\tilde{\mathbf H}}=\ket0\bra0_b\otimes e^{-it\mathbf H_S}+\ket1\bra1_b\otimes\mathbf I .
    \label{eq:aug-unitary}
\end{align}
Hence the constant component is left unchanged by the evolution. Let
$\hat{\mathbf c}:=\mathbf c_0/(|c_0|\sqrt C)$ be the normalized constant vector, and define the augmented
initial state
\begin{equation}
    \ket{\tilde\psi(0)}
    :=w_0\,\ket0_b\otimes\ket{\psi(0)}
     +w_1\,\ket1_b\otimes\ket0_{\mathrm{idx}}\ket0^{\otimes k-1}\otimes\hat{\mathbf c},
    \qquad
    w_0^2+w_1^2=1,
    \qquad
    \frac{w_1}{w_0}=\frac{|c_0|\sqrt C}{\aleph\,\eta^{k-1}} .
    \label{eq:aug-initial-nse}
\end{equation}
The weights are known, since $\aleph$ depends only on $\|\mathbf h(0)\|$ and $\eta$, and their ratio is
chosen so that the constant term has weight one relative to the tensor powers after the readout. Let
$\tilde U_{\mathrm{in}}$ be the initial state preparation unitary,
$\tilde U_{\mathrm{in}}\ket{\mathbf 0}=\ket{\tilde\psi(0)}$.

Now, we perform the following sequence of transformations. First, we prepare the augmented initial
state:
\begin{align}
    \ket0_{\mathrm{nse}}\ket{\mathbf 0}
    &\xrightarrow{\;\mathbf I\otimes\tilde U_{\mathrm{in}}\;}
    \ket0_{\mathrm{nse}}\ket{\tilde\psi(0)} .
    \label{eq:nse-step-init}
\end{align}
Now we apply $U_{\mathrm{NSE}}$, the algorithm of Theorem~\ref{thm:nonlinear-dynamics},  with the
Hermitian matrix $\tilde{\mathbf H}$. Using Eq~\ref{eq:aug-unitary},
\begin{align}
    U_{\mathrm{NSE}}\ket0_{\mathrm{nse}}\ket{\tilde\psi(0)}
    &\rightarrow\ket0_{\mathrm{nse}}\Big(w_0\,\ket0_b\otimes\ket{\psi(T)}
     +w_1\,\ket1_b\otimes\ket0_{\mathrm{idx}}\ket0^{\otimes k-1}\otimes\hat{\mathbf c}\Big)+\ket\perp
    =:\ket{\phi_1},
    \label{eq:phi1-nse}
\end{align}
where $(\bra0_{\mathrm{nse}}\otimes\mathbf I)\ket\perp=0$. Implementing $U_{\mathrm{NSE}}$ with
$\epsilon_{\mathrm{nse}}=\epsilon/2\sigma_f$ requires
\begin{equation}
\label{eq:cost-nse-call}
    \mathcal O\Big(\alpha k^{2}T+k\log\Big(\frac{2\sigma_f\,\|\mathbf H_2\|\,k^{2}T}{\epsilon}
    \Big(1+\frac{\gamma(1-\gamma^{k})}{1-\gamma}\Big)\Big)\Big)
\end{equation}
queries to the block encodings of $\mathbf H_1$ and $\mathbf H_2$ (Theorem~\ref{thm:nonlinear-dynamics}); the
zero block does not change the norm, the sparsity, or the largest entry of the Hamiltonian, and hence
does not change the cost.

The solver output weights the block of degree $i$ by $\eta^{-(k-i)}$. We need to undo these weights,
and apply the output layer $\mathbf W_O$ to every tensor factor of the first component. For this, define
the following matrix:
\begin{align*}
    \hat{\mathbf W}:=\ket0\bra0_{\mathrm{nse}}\otimes
    \Big(\ket0\bra0_b\otimes\sum_{i=1}^{k}\frac{1}{\eta^{\,i-1}}\,\ket{i-1}\bra{i-1}_{\mathrm{idx}}\otimes
    \big(\ket0\bra0\big)^{\otimes k-i}\otimes\mathbf W_O^{\otimes i}
    +\ket1\bra1_b\otimes\mathbf I\Big).
\end{align*}
On the first component, the factor $\eta^{-(i-1)}$ combines with the weight $\eta^{-(k-i)}$ of the block
into the same factor $\eta^{-(k-1)}$ for every $i$. Assume direct access to a block encoding of
$\hat{\mathbf W}$ with block encoding constant $\alpha_{\hat{\mathbf W}}$. Hence
\begin{align}
    \frac{\hat{\mathbf W}\ket{\phi_1}}{\alpha_{\hat{\mathbf W}}}
    &=\frac{1}{\alpha_{\hat{\mathbf W}}}\,\ket0_{\mathrm{nse}}
    \Big(\frac{w_0}{\aleph\,\eta^{k-1}}\,\ket0_b\otimes\sum_{i=1}^{k}\ket{i-1}_{\mathrm{idx}}\otimes\ket0^{\otimes k-i}
    \otimes\mathbf W_O^{\otimes i}\bar{\mathbf y}_i(T)
    \nonumber\\
    &\hspace{12em}+w_1\,\ket1_b\otimes\ket0_{\mathrm{idx}}\ket0^{\otimes k-1}\otimes\hat{\mathbf c}\Big).
    \label{eq:psi2-nse}
\end{align}
Now we apply the same non-unitary matrix $\mathbf S$ as in the proof of
Theorem~\ref{thm:qnode-inference}. By the choice of $w_1/w_0$ in Eq~\ref{eq:aug-initial-nse},
$w_1\hat{\mathbf c}=\frac{w_0}{\aleph\eta^{k-1}}\mathbf c_0$, so the constant component carries $\mathbf c_0$
with the same prefactor as the tensor powers, and
\begin{align}
    \frac{\mathbf S\hat{\mathbf W}\ket{\phi_1}}{\alpha_{\hat{\mathbf W}}}
    &=\frac{w_0}{\alpha_{\hat{\mathbf W}}(1+\sigma_f)\,\aleph\,\eta^{k-1}}\,\ket0_{\mathrm{nse}}
    \ket0_b\ket0_{\mathrm{idx}}\ket0^{\otimes k-1}\otimes(\mathbf c_0+\sum_{i=1}^{k'}\mathbf P_i\mathbf W_O^{\otimes i}\bar{\mathbf y}_i(T)) \\ \nonumber
    &=\frac{w_0}{\alpha_{\hat{\mathbf W}}(1+\sigma_f)\,\aleph\,\eta^{k-1}}\,\ket0_{\mathrm{nse}}
    \ket0_b\ket0_{\mathrm{idx}}\ket0^{\otimes k-1}\otimes\mathbf{g}
\end{align}

Since $\mathbf S$ and $\hat{\mathbf W}$ are non-unitary matrices, we have to implement them as block
encodings, and the success probability of applying them to the quantum state is
\begin{align}
    p^{\mathrm{id}}
    =\frac{w_0^2\,\|\mathbf g\|^2}{\alpha_{\hat{\mathbf W}}^2(1+\sigma_f)^2\,\aleph^2\eta^{2(k-1)}}
    =\frac{\|\mathbf g\|^2}{\alpha_{\hat{\mathbf W}}^2(1+\sigma_f)^2\big(c_0^2C+\aleph^2\eta^{2(k-1)}\big)},
    \label{eq:pid-nse}
\end{align}
where we used $w_0^2=\aleph^2\eta^{2(k-1)}/(\aleph^2\eta^{2(k-1)}+c_0^2C)$. We can upper bound the
remaining term by a geometric series, using $\|\mathbf h(0)\|^2\le\gamma$ and $\gamma\eta^2<1$:
\begin{align*}
    \aleph^2\eta^{2(k-1)}
    =\sum_{i=1}^{k}\|\mathbf h(0)\|^{2i}\eta^{2(i-1)}
    \le\frac{\gamma}{1-\gamma\eta^2}.
\end{align*}
Substituting this upper bound in the denominator of Eq~\ref{eq:pid-nse} yields
\begin{align}
    p^{\mathrm{id}}\ge\frac{\|\mathbf g\|^2}{\Lambda^2},
    \qquad
    \Lambda=\alpha_{\hat{\mathbf W}}(1+\sigma_f)\sqrt{c_0^2C+\frac{\gamma}{1-\gamma\eta^2}} .
    \label{eq:pid-bound-nse}
\end{align}

Since the success probability $p^{\mathrm{id}}$ is not known a priori, we apply QSearch
from~\cite{brassard2000quantum} to boost the overall success probability of the algorithm. Let
$U:=U_G\,U_{\mathrm{NSE}}\,\tilde U_{\mathrm{in}}$, where $U_G$ is the product of the block encodings of
$\hat{\mathbf W}$ and $\mathbf S$. QSearch halts with probability one, after an expected number of
applications of $U$ and $U^{\dagger}$ bounded by
\begin{align*}
    \mathcal O\Big(\frac{1}{\sqrt{p^{\mathrm{id}}}}\Big)
    \in\mathcal O\Big(\frac{\Lambda}{\|\mathbf g\|}\Big)
    \in\mathcal O\Big(\frac{\Lambda}{\|f_C(\mathbf z(T))\|}\Big),
\end{align*}
using $\|\mathbf g\|\ge\tfrac34\|f_C\|$. Each application uses:
\begin{itemize}
    \item $\tilde U_{\mathrm{in}}$ once: one query to the state preparation oracle of
    Theorem~\ref{thm:nonlinear-dynamics};
    \item $U_{\mathrm{NSE}}$ once: the number of queries in Eq~\ref{eq:cost-nse-call};
    \item $U_G$ once: one query to the block encoding of $\hat{\mathbf W}$, and no queries for $\mathbf S$.
\end{itemize}
Multiplying the number of rounds by the cost per round, and using
$1+\gamma(1-\gamma^{k})/(1-\gamma)\le1/(1-\gamma)$ and $2\sigma_f\le2(1+\sigma_f)$, gives
Eq~\ref{eq:Q1-case2}. In total, the algorithm uses the $\mathcal O(k\log(Dk))$ qubits of the solver, the
qubit $b$, and $\mathcal O(k\log D)$ ancillas for the block encodings, that is $\mathcal O(k\log(Dk))$ qubits.
\end{proof}

For a desired normalization function, substituting the corresponding taylor coefficients in Theorem~\ref{thm:qnode-inference} gives us the  query complexity for implementing the normalization layer. For born rule smapling, the map is identity, and the query complexity for inference is stated below. 
 
\begin{corollary}[Spherical softmax: $f(x)=x$]
\label{cor:spherical}
Let $f(x)=x$, let $\mathbf z_C(T):=\sum_{j=1}^{C}z_j(T)\ket{j-1}$ be the vector of the first $C$ logits,
take the Taylor series truncation order $k'=1$, and choose the Carleman truncation order $k\ge1$ by
Eq~\ref{eq:choice-k}. Then the algorithm of Theorem~\ref{thm:qnode-inference} samples a label $\hat y$
whose law is $\epsilon$-close in total variation distance to the spherical softmax distribution
$p_j=z_j(T)^{2}/\|\mathbf z_C(T)\|^{2}$, using
\begin{equation}
\label{eq:Q1-spherical-case1}
    Q_1^{(i)}=\mathcal O\!\left(
    \frac{\alpha_{\hat{\mathbf W}}\sqrt k}{\|\mathbf z_C(T)\|}
    \Big(Tk\big(\|\mathbf A_1\|+\|\mathbf A_2\|\big)C_{\max}\log(2/\epsilon)+k\Big)\right)
\end{equation}
queries to the block encodings of $\mathbf A_1$, $\mathbf A_2$ and $\mathbf W_O$ and to the initial state
preparation oracle, together with
$\mathcal O\big(k\log D+\log(Tk(\|\mathbf A_1\|+\|\mathbf A_2\|))\big)$ qubits.
\end{corollary}

\begin{proof}
We evaluate the quantities that enter Theorem~\ref{thm:qnode-inference} for $f(x)=x$.

\emph{Target distribution.} The target amplitudes are $f(z_j(T))=z_j(T)$, so
\begin{align*}
    f_C(\mathbf z(T))=\mathbf z_C(T),
    \qquad
    p_j=\frac{f(z_j(T))^{2}}{\|f_C(\mathbf z(T))\|^{2}}=\frac{z_j(T)^{2}}{\|\mathbf z_C(T)\|^{2}},
\end{align*}
which is the spherical softmax distribution.

\emph{Taylor coefficients.} The function $f(x)=x$ is its own Taylor series, so
\begin{align*}
    c_0=0,
    \qquad
    c_1=1,
    \qquad
    c_i=0\ \ (i\ge2),
    \qquad
    \sigma_f=1 .
\end{align*}

\emph{Truncation order.} With $k'=1$ the truncated amplitudes are exact,
$\hat f_1(\mathbf z)=\mathbf P_1\mathbf z=\mathbf z_C=f_C(\mathbf z)$, so
\begin{align*}
    \sup_{\|\mathbf z\|\le1}\big\|\hat f_{1}(\mathbf z)-f_C(\mathbf z)\big\|=0\le\frac{\epsilon}{4},
\end{align*}
and the condition Eq~\ref{eq:choice-kprime} holds. The only remaining truncation is that of the
Carleman system, which Eq~\ref{eq:choice-k} controls through the block of degree one. Since $c_0=0$, the
constant vector vanishes, $\mathbf c_0=\mathbf 0$, and the constant component of the augmented state is not
needed. Hence Theorem~\ref{thm:qnode-inference} applies, and gives total variation distance at most
$\epsilon$ from the spherical softmax distribution.

\emph{Query complexity.} Substituting $1+\sigma_f=2$, $c_0=0$ and
$\|f_C(\mathbf z(T))\|=\|\mathbf z_C(T)\|$ into the prefactor and the logarithm of Eq~\ref{eq:Q1-case1},
\begin{align*}
    \frac{\alpha_{\hat{\mathbf W}}(1+\sigma_f)\sqrt{k+c_0^{2}C}}{\|f_C(\mathbf W_O\mathbf h(T))\|}
    =\frac{2\,\alpha_{\hat{\mathbf W}}\sqrt k}{\|\mathbf z_C(T)\|},
    \qquad
    \log\frac{1+\sigma_f}{\epsilon}=\log\frac2\epsilon ,
\end{align*}
which gives Eq~\ref{eq:Q1-spherical-case1}. The number of qubits is that of
Theorem~\ref{thm:qnode-inference}.
\end{proof}

Since $c_0=0$, the number of classes $C$ does not appear in Eq~\ref{eq:Q1-spherical-case1}. The cost is
therefore independent of both the dimension $D$ and the number of classes $C$ whenever
$\|\mathbf z_C(T)\|=\Omega(1)$. Measuring the system register returns class $j$ with probability
$z_j(T)^{2}/\|\mathbf z_C(T)\|^{2}$: for the spherical softmax, the readout is simply the Born rule.
For softmax normalization layer, query complexity is proportional to the exponential of inverse temperature $\beta$.

\begin{corollary}[Softmax: $f(x)=e^{\beta x/2}$]
\label{cor:softmax}
Let $f(x)=e^{\beta x/2}$ with inverse temperature $\beta>0$, and let
$\mathcal Z(T):=\sum_{j=1}^{C}e^{\beta z_j(T)}$. Choose the Taylor series truncation order
\begin{equation}
\label{eq:kprime-softmax}
    k'=\Big\lceil\max\Big\{\frac{e^{2}\beta}{2},\ \frac{\beta}{2}+\ln\frac{4\sqrt C}{\epsilon}\Big\}\Big\rceil
    =\mathcal O\Big(\beta+\log\frac{\sqrt C}{\epsilon}\Big),
\end{equation}
and the Carleman truncation order $k\ge k'$ by Eq~\ref{eq:choice-k}. Then the algorithm of
Theorem~\ref{thm:qnode-inference} samples a label $\hat y$ whose law is $\epsilon$-close in total
variation distance to the softmax distribution $p_j=e^{\beta z_j(T)}/\mathcal Z(T)$, using
\begin{equation}
\label{eq:Q1-softmax-case1}
    Q_1^{(i)}=\mathcal O\!\left(
    \alpha_{\hat{\mathbf W}}\,e^{\beta/2}\sqrt{\frac{k+C}{\mathcal Z(T)}}
    \Big(Tk\big(\|\mathbf A_1\|+\|\mathbf A_2\|\big)C_{\max}\Big(\beta+\log\frac1\epsilon\Big)+k\Big)\right)
\end{equation}
queries to the block encodings of $\mathbf A_1$, $\mathbf A_2$ and $\mathbf W_O$ and to the initial state
preparation oracle, together with
$\mathcal O\big(k\log D+\log(Tk(\|\mathbf A_1\|+\|\mathbf A_2\|))\big)$ qubits.
\end{corollary}

\begin{proof}
We evaluate the quantities that enter Theorem~\ref{thm:qnode-inference} for $f(x)=e^{\beta x/2}$.

\emph{Target distribution.} The target amplitudes are $f(z_j(T))=e^{\beta z_j(T)/2}$, so
\begin{align*}
    \|f_C(\mathbf z(T))\|^{2}=\sum_{j=1}^{C}e^{\beta z_j(T)}=\mathcal Z(T),
    \qquad
    p_j=\frac{f(z_j(T))^{2}}{\|f_C(\mathbf z(T))\|^{2}}=\frac{e^{\beta z_j(T)}}{\mathcal Z(T)},
\end{align*}
which is the softmax distribution at inverse temperature $\beta$.

\emph{Taylor coefficients.} The Taylor coefficients are $c_i=(\beta/2)^i/i!$, so
\begin{align*}
    c_0=1,
    \qquad
    1+\sigma_f=\sum_{i=0}^{k'}\frac{(\beta/2)^{i}}{i!}\le e^{\beta/2}.
\end{align*}

\emph{Truncation order.} For each class with $|z_j|\le1$, the Lagrange form of the Taylor remainder
gives
\begin{align*}
    \Big|e^{\beta z_j/2}-\sum_{i=0}^{k'}\frac{(\beta z_j/2)^{i}}{i!}\Big|
    \le\frac{(\beta/2)^{k'+1}}{(k'+1)!}\,e^{\beta/2}
    \le\Big(\frac{e\beta/2}{k'+1}\Big)^{k'+1}e^{\beta/2}
    \le e^{-(k'+1)}\,e^{\beta/2},
\end{align*}
where the second step uses $(k'+1)!\ge((k'+1)/e)^{k'+1}$, and the third uses
$k'+1\ge e^{2}\beta/2$ from Eq~\ref{eq:kprime-softmax}. Summing the squares over the $C$ classes, and
using $k'+1\ge\beta/2+\ln(4\sqrt C/\epsilon)$ from Eq~\ref{eq:kprime-softmax},
\begin{align*}
    \sup_{\|\mathbf z\|\le1}\big\|\hat f_{k'}(\mathbf z)-f_C(\mathbf z)\big\|
    \le\sqrt C\,e^{\beta/2}\,e^{-(k'+1)}
    \le\frac{\epsilon}{4},
\end{align*}
which is the condition Eq~\ref{eq:choice-kprime} on $k'$. Hence Theorem~\ref{thm:qnode-inference}
applies, and gives total variation distance at most $\epsilon$ from the softmax distribution.

\emph{Query complexity.} Substituting $1+\sigma_f\le e^{\beta/2}$, $c_0=1$ and
$\|f_C(\mathbf z(T))\|=\sqrt{\mathcal Z(T)}$ into the prefactor and the logarithm of
Eq~\ref{eq:Q1-case1},
\begin{align*}
    \frac{\alpha_{\hat{\mathbf W}}(1+\sigma_f)\sqrt{k+c_0^{2}C}}{\|f_C(\mathbf W_O\mathbf h(T))\|}
    \le\alpha_{\hat{\mathbf W}}\,e^{\beta/2}\sqrt{\frac{k+C}{\mathcal Z(T)}},
    \qquad
    \log\frac{1+\sigma_f}{\epsilon}\le\frac{\beta}{2}+\log\frac1\epsilon ,
\end{align*}
which gives Eq~\ref{eq:Q1-softmax-case1}. The number of qubits is that of
Theorem~\ref{thm:qnode-inference}.
\end{proof}

We now explain why sampling from the output distribution of a Quantum Neural ODE is expected to be classically hard. The reason is that the model class already contains unitary dynamics, and sampling from the output of unitary dynamics is hard. Take $\mathbf A_2=\mathbf 0$ and an anti-Hermitian linear part $\mathbf A_1=-i\mathbf H$ with $\mathbf H$ sparse and Hermitian. Then the Neural ODE is the Schr\"odinger equation, $\mathbf h(T)=e^{-i\mathbf HT}\mathbf x$, and it satisfies Assumption~\ref{assump:simulability}: $\mathbf A_1$ is diagonalizable with purely imaginary eigenvalues, the Carleman linearization is exact at order $k=1$, and $C_{\max}=1$. Take further the output layer to be the identity, $\mathbf W_O=\mathbf I$, let every component of the hidden state be its own class, so that $C=D$, and let the normalization layer be the spherical softmax. The output distribution is then $p_j=|h_j(T)|^2/\|\mathbf h(T)\|^2$, which is exactly the Born rule: sampling a class is the same as measuring the state $e^{-i\mathbf HT}\ket{\mathbf x}$ in the computational basis. The output distributions of Quantum Neural ODEs therefore include the output distributions of arbitrary polynomial-size quantum circuits. A classical algorithm that samples exactly from these distributions would collapse the polynomial hierarchy~\cite{bremner2011classical}. In contrast, Corollary~\ref{cor:spherical} samples from these distributions with a number of queries polynomial in $T$, $1/\epsilon$ and $\log D$. Inference in Quantum Neural ODEs is thus at least as hard classically as sampling from quantum circuits, while it remains efficient on a quantum computer.
\\

Now that we have addressed the inference problem for Quantum Neural ODE, in the next sections, we present algorithms for learning the parameters of Quantum Neural ODEs from data.  
\section{Quantum Learning Problem}
\label{sec:unitary-learning}
We now focus on the training problem. Let us first consider a simple, but illustrative case-learning a unitary Neural ODE from input–output data pairs. Specifically, consider a supervised learning problem where we have access to a dataset $\mathcal{D} = \{\mathbf{x}_i, \mathbf{y}_i \}_{i=1}^N$ consisting of pairs of vectors $\mathbf{x}_i \in \mathbb{R}^D$, and $\mathbf{y}_i\in \mathbb{R}^D$, and it is guaranteed that the output vector $\mathbf{y}_i$ is generated by the application of a unitary time evolution operator $\mathbf{U} = e^{-i\mathbf{H}t}$ to the input $\mathbf{x}_i$. Further assume that the generator $\mathbf{H}$, is $k$ local, and we know the terms in the Hamiltonian, but the coefficients are unknown. Our goal is to learn the coefficients corresponding to Pauli terms of the Hamiltonian matrix $\mathbf{H}$, from the given dataset. Problems like these are encountered in Hamiltonian learning, computer graphics, and statistics \cite{gower2004procrustes,ozyecsil2017survey}. More formally, the problem can be stated as follows: 
\begin{problem}
\label{prblm:unitary_learning}
    Assume access to a dataset $\mathcal{D} = \{\mathbf{x}_i, \mathbf{y}_i\}_{i=1}^N$ where $\mathbf{x}_i, \mathbf{y}_i \in \mathbb{R}^D$, with $D = 2^n$ for an $n$-qubit system. Suppose the output is generated via a unitary dynamical process: 
    \begin{equation}
        \mathbf{y}_i = \mathbf{U}\,\mathbf{x}_i, \qquad \mathbf{U} = e^{-i\mathbf{H}t},
    \end{equation}
    where the Hamiltonian takes the form
    \begin{equation}
        \mathbf{H} = \sum_{j=1}^{L} \theta_j \mathbf{P}_j,
    \end{equation}
    with $\mathbf{P}_j \in \{I, X, Y, Z\}^{\otimes n}$ being known $k$-local Pauli operators (i.e., each $\mathbf{P}_j$ acts non-trivially on at most $k$ qubits), and $\boldsymbol{\theta} = (\theta_1, \ldots, \theta_L)^\top \in \mathbb{R}^L$ being unknown real coefficients. The evolution time $t > 0$ is assumed to be known. Find an estimate $\hat{\boldsymbol{\theta}} \in \mathbb{R}^L$ of the coefficient vector $\boldsymbol{\theta}$ such that the empirical loss
    \begin{equation}
        \mathcal{L}(\boldsymbol{\theta}) = \frac{1}{N}\sum_{i=1}^{N} \left\|\mathbf{y}_i - e^{-i\mathbf{H}(\boldsymbol{\theta})\,t}\,\mathbf{x}_i\right\|_2^2
    \end{equation}
    is minimized.
  
\end{problem}

Mathematically, we aim to solve the following optimization problem:
\begin{equation}
    \mathbf{H} = {\rm argmin}_{\mathbf{H}} \sum_{i=1}^N \|e^{-i\mathbf{H}t} \mathbf{x}_i -\mathbf{y}_i\|_2
\end{equation}
We can write the sum in the above expression, as a frobenius norm of a larger matrix. To do that, let us define the data matrix $\mathbf{X}  = [\mathbf{x}_1,\cdots,\mathbf{x}_N] \in \mathbb{R}^{D\times N}$, which is matrix with column vectors representing the input data vectors. Similary, define the  Output matrix, $\mathbf{Y}  = [\mathbf{y}_1,\cdots,\mathbf{y}_N] \in \mathbb{R}^{D\times N}$ which is a stack of output vectors. The objective function can now be written as, $\|\mathbf{U}\mathbf{X} - \mathbf{Y} \|_F^2$, where $\mathbf{U} = e^{-i\mathbf{H}t} \in \mathbb{C}^{D\times D}$ is the unitary matrix specified by the generator $\mathbf{H}$. 
Now, we can rewrite the optimization problem as a constrained optimization problem as written below:
\begin{equation}
\label{unitary_constrained_least_squares_problem}
\begin{aligned}
\min_{\mathbf U} \quad & \| \mathbf U \mathbf X - \mathbf Y \|_F^2 \\
\text{s.t.}\quad & \mathbf U \mathbf U^{\dagger} = \mathbf I .
\end{aligned}
\end{equation}
We now derive a closed form solution to the above constrained optimization problem. 
\begin{figure}[t]
\centering
\begin{quantikz}[row sep={0.75cm,between origins}]
\lstick{$\ket{0}^{\otimes (w+3)}$}
  & \qwbundle{w+3} & \qw & \gate[2]{\mathbf{U}(\mathbf{X})} & \meter{} \rstick{$\ket{0}^{\otimes(w+3)}$} \\
\lstick{$\ket{\psi}$}
  & \qwbundle{w} & \gate[2]{\mathbf{U}(\mathbf{Y}^\dagger)} & & \rstick{$\dfrac{\mathbf{M}}{\alpha}\ket{\psi}$} \qw \\
\lstick{$\ket{0}^{\otimes (w+3)}$}
  & \qwbundle{w+3} & & \qw & \meter{} \rstick{$\ket{0}^{\otimes(w+3)}$}
\end{quantikz}
\caption{Block encoding of the correlation matrix $\mathbf{M} = \mathbf{X}\mathbf{Y}^\dagger$ from the sparse-access block encodings of the data matrices (Lemma~53 of \cite{gilyen2019quantum}). The two block encodings act on \emph{disjoint} $(w+3)$-qubit ancilla registers and touch the $w$-qubit system register in sequence; post-selecting both ancilla registers on $\ket{0\cdots 0}$ implements $\mathbf{M}/\alpha$ with $\alpha = \alpha_{\mathbf{x}}\alpha_{\mathbf{y}}$, for a total of $2w+6$ ancillas.}
\label{fig:blockM}
\end{figure}
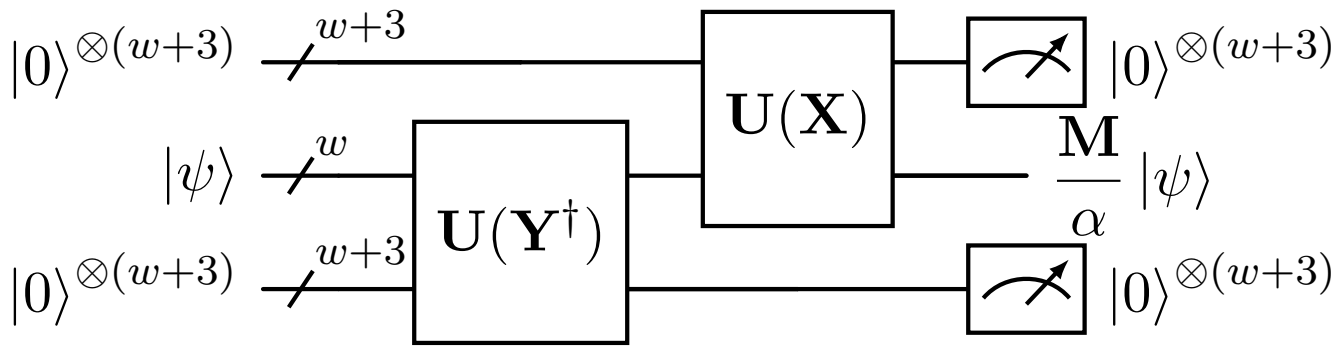
\begin{proposition}[Solution to the Unitary Procrustes Problem]
\label{prop:procrustes}
Let $\mathbf{X}$, and $\mathbf{Y}$ be the dataset input and output matrices. Assume that the matrix, $\mathbf{X}$ is full rank. Let $\mathbf{X}\mathbf{Y}^\dagger = \mathbf{W}\Lambda\mathbf{V}^\dagger$ be the singular value decomposition of the matrix product. Then the optimal unitary matrix that minimizes Eq~\ref{unitary_constrained_least_squares_problem} is $\mathbf{U}^\star = \mathbf{V}\mathbf{W}^\dagger$.
\end{proposition}

\begin{proof}
Expanding the Frobenius norm:
\begin{align}
    \|\mathbf{U}\mathbf{X} - \mathbf{Y}\|_F^2 
    &= \operatorname{Tr}\!\left[(\mathbf{U}\mathbf{X} - \mathbf{Y})(\mathbf{U}\mathbf{X} - \mathbf{Y})^\dagger\right] \nonumber \\
    &= \operatorname{Tr}[\mathbf{U}\mathbf{X}\mathbf{X}^\dagger\mathbf{U}^\dagger] - \operatorname{Tr}[\mathbf{U}\mathbf{X}\mathbf{Y}^\dagger] - \operatorname{Tr}[\mathbf{Y}\mathbf{X}^\dagger\mathbf{U}^\dagger] + \operatorname{Tr}[\mathbf{Y}\mathbf{Y}^\dagger].
\end{align}
Using the unitary constraint $\mathbf{U}\mathbf{U}^\dagger = \mathbf{I}$ and the cyclic property of trace, we get:
\begin{equation}
    \operatorname{Tr}[\mathbf{U}\mathbf{X}\mathbf{X}^\dagger\mathbf{U}^\dagger] = \operatorname{Tr}[\mathbf{X}\mathbf{X}^\dagger] = \|\mathbf{X}\|_F^2.
\end{equation}
Therefore:
\begin{equation}
    \|\mathbf{U}\mathbf{X} - \mathbf{Y}\|_F^2 = \|\mathbf{X}\|_F^2 + \|\mathbf{Y}\|_F^2 - 2\operatorname{Re}\!\left(\operatorname{Tr}[\mathbf{U}\mathbf{X}\mathbf{Y}^\dagger]\right).
\end{equation}

Since $\|\mathbf{X}\|_F^2$, and $\|\mathbf{Y}\|_F^2$ are always non-negative, minimizing $ \|\mathbf{U}\mathbf{X} - \mathbf{Y}\|_F^2 $ is equivalent to maximizing $\operatorname{Re}(\operatorname{Tr}[\mathbf{U}\mathbf{X}\mathbf{Y}^\dagger])$. Substituting the SVD $\mathbf{X}\mathbf{Y}^\dagger = \mathbf{W}\Lambda\mathbf{V}^\dagger$ and applying the cyclic property of trace, we get: 
\begin{equation}
    \operatorname{Re}\!\left(\operatorname{Tr}[\mathbf{U}\mathbf{W}\Lambda\mathbf{V}^\dagger]\right) = \operatorname{Re}\!\left(\operatorname{Tr}[\mathbf{V}^\dagger\mathbf{U}\mathbf{W}\Lambda]\right).
\end{equation}
Let $\mathbf{Z} = \mathbf{V}^\dagger\mathbf{U}\mathbf{W}$. Since $\mathbf{U}$, $\mathbf{V}$, and $\mathbf{W}$ are unitary, $\mathbf{Z}$ is also unitary. We need to maximize:
\begin{equation}
    \operatorname{Re}\!\left(\operatorname{Tr}[\mathbf{Z}\Lambda]\right) = \sum_{j=1}^D \sigma_j \operatorname{Re}(Z_{jj}),
\end{equation}
where $\sigma_j \geq 0$ are the singular values. Since $\mathbf{Z}$ is unitary, $|Z_{jj}| \leq 1$, and equality $\operatorname{Re}(Z_{jj}) = 1$ for all $j$ is achieved when $\mathbf{Z} = \mathbf{I}$. Therefore $\mathbf{V}^\dagger\mathbf{U}^\star\mathbf{W} = \mathbf{I}$, giving $\mathbf{U}^\star = \mathbf{V}\mathbf{W}^\dagger$.
\end{proof}
The Hamiltonian can be then recovered via the matrix logarithm:
\begin{equation}
    \mathbf{H} = \frac{i}{t} \log(\mathbf{U}^\star) = \frac{i}{t} \log(\mathbf{V}\mathbf{W}^\dagger).
\end{equation}
Since $\mathbf{U}^\star$ is unitary, its eigenvalues $\lambda_j = e^{i\phi_j}$ lie on the unit circle, and the principal logarithm is always well-defined: $\log(\mathbf{U}^\star) = i\sum_j \phi_j \ket{v_j}\bra{v_j}$ with phases $\phi_j \in (-\pi, \pi]$. The recovered Hamiltonian is $\mathbf{H} = -\frac{1}{t}\sum_j \phi_j \ket{v_j}\bra{v_j}$, which equals the true Hamiltonian modulo the $2\pi/t$ branch-cut ambiguity inherent to extracting a generator from a single-time-point unitary. This ambiguity can be resolved by using data at two incommensurate evolution times, or by assuming a known bound on $\|\mathbf{H}\|$.
\subsection{Quantum Algorithm}
\begin{algorithm}
\caption{Learning Algorithm for the Unitary Learning Problem}
\label{alg:hamiltonian}
\begin{algorithmic}[1]
    \Require Dataset $\mathcal{D} = \{(\mathbf{x}_i,\mathbf{y}_i)\}_{i=1}^N$, evolution time $t>0$, margin $\delta$ with $\|\mathbf{H}\|t\le\pi/2-\delta$
    \Ensure Estimated coefficients $\hat{\boldsymbol{\theta}}$
    \State Block encode the data matrices: $\mathbf{U}(\mathbf X)$, $\mathbf{U}(\mathbf Y^\dagger)$
    \State Multiply them to obtain a block encoding $\mathbf{U}(\mathbf{M})$ of $\mathbf M = \mathbf X \mathbf Y^\dagger$
    \State Apply QSVT with an odd polynomial $p_1\approx\operatorname{sgn}$ to obtain $\mathbf{U}(\mathbf{P})$, $\mathbf{P}\approx p_1^{(SV)}(\mathbf M/\alpha)\approx\mathbf W\mathbf V^\dagger=\mathbf{U}^\dagger$
    \State Combine controlled $\mathbf{U}(\mathbf{P})$, $\mathbf{U}(\mathbf{P})^\dagger$ by LCU into $\mathbf{W}_{\sin}$, a block encoding of $\mathbf{S}=(\mathbf{P}-\mathbf{P}^\dagger)/2i\approx\sin(\mathbf{H}t)$
    \State Apply QSVT with an odd polynomial $p_2\approx\tfrac{2}{\pi}\arcsin$ to obtain a unitary block encoding, $\mathbf{U}(\mathbf{H})$ of the generator $\mathbf{H}$.
    \State Prepare the parameter resource state with $\mathbf{U}(\mathbf{H})$ and estimate the $L$ Pauli coefficients using Shadow Tomography
    \State \Return $\hat{\boldsymbol{\theta}}$
\end{algorithmic}
\end{algorithm}

\begin{figure}[t]
\centering
\begin{quantikz}[row sep={0.7cm,between origins}, column sep=0.5em]
\lstick{$\ket{0}$} & \gate[2]{\Pi_{\varphi}} & \qw \\
& \qwbundle{} & \qw
\end{quantikz}
\raisebox{0.72cm}{$\;:=\;$}
\begin{quantikz}[row sep={0.7cm,between origins}, column sep=0.5em]
\lstick{$\ket{0}$} & \targ{} & \gate{e^{-i\varphi Z}} & \targ{} & \qw \\
& \octrl{-1}\qwbundle{} & \qw & \octrl{-1} & \qw
\end{quantikz}

\vspace{1.2em}

\begin{quantikz}[row sep={0.75cm,between origins}, column sep=0.5em]
\lstick{$\ket{0}_{q_1}$}
  & \gate[2]{\Pi_{\varphi_0}} & \qw & \gate[2]{\Pi_{\varphi_1}} & \qw & \gate[2]{\Pi_{\varphi_2}} & \midstick[3,brackets=none]{$\cdots$} & \qw & \gate[2]{\Pi_{\varphi_{d_1}}} & \qw \\
\lstick{$\ket{0}^{\otimes(2w+6)}$}
  & \qwbundle{2w+6} & \gate[2]{\mathbf{U}(\mathbf{M})} & \qw & \gate[2]{\mathbf{U}(\mathbf{M})^{\dagger}} & \qw & & \gate[2]{\mathbf{U}(\mathbf{M})} & \qw & \qw \\
\lstick{system}
  & \qwbundle{w} & & \qw & & \qw & & & \qw & \qw
\end{quantikz}

\vspace{1.2em}

\begin{quantikz}[row sep={0.75cm,between origins}, column sep=0.6em]
\lstick{$\ket{0}_{q_L}$}
  & \gate{H} & \octrl{1} & \ctrl{1} & \gate{e^{i\frac{\pi}{2}Z}} & \gate{H} & \qw \\
\lstick{$\ket{0}^{\otimes(2w+8)}$}
  & \qwbundle{2w+8} & \gate[2]{\mathbf{U}(\mathbf{P})^{\dagger}} & \gate[2]{\mathbf{U}(\mathbf{P})} & \qw & \qw & \qw \\
\lstick{system}
  & \qwbundle{w} & & & \qw & \qw & \qw
\end{quantikz}

\vspace{1.2em}

\begin{quantikz}[row sep={0.75cm,between origins}, column sep=0.5em]
\lstick{$\ket{0}_{q_2}$}
  & \gate[2]{\Pi_{\vartheta_0}} & \qw & \gate[2]{\Pi_{\vartheta_1}} & \qw & \gate[2]{\Pi_{\vartheta_2}} & \midstick[3,brackets=none]{$\cdots$} & \qw & \gate[2]{\Pi_{\vartheta_{d_2}}} & \qw \\
\lstick{$\ket{0}^{\otimes(2w+9)}$}
  & \qwbundle{2w+9} & \gate[2]{\mathbf{W}_{\sin}} & \qw & \gate[2]{\mathbf{W}_{\sin}^{\dagger}} & \qw & & \gate[2]{\mathbf{W}_{\sin}} & \qw & \qw \\
\lstick{system}
  & \qwbundle{w} & & \qw & & \qw & & & \qw & \qw
\end{quantikz}
\caption{The QSVT stages of Algorithm~\ref{alg:hamiltonian}.
\emph{Legend}: the projector-controlled phase
$\Pi_{\varphi} = e^{i\varphi(2\Pi - \mathbb{1})}$, with
$\Pi = \ket{0\cdots0}\!\bra{0\cdots0}\otimes\mathbb{1}_{\mathrm{sys}}$ on the
block-encoding ancillas, is implemented by a
$C_{\Pi}\mathrm{NOT}$--$e^{-i\varphi Z}$--$C_{\Pi}\mathrm{NOT}$ sandwich on
the auxiliary qubit, which begins and ends in $\ket{0}$.
\emph{Top}: sign-function stage. The alternating sequence interleaves
$d_1 = \mathcal{O}(\kappa(\mathbf{X}\mathbf{Y}^\dagger)\log(1/\epsilon))$
applications of $\mathbf{U}(\mathbf{M})$ and $\mathbf{U}(\mathbf{M})^\dagger$
with projector phases encoding the odd polynomial $p_{\mathrm{sgn}}$; with
one undrawn real-part ancilla this yields $\mathbf{U}(\mathbf{P})$, a block
encoding of $\mathbf{P} = \mathbf{W}\mathbf{V}^\dagger$ ($2w+8$ ancillas).
\emph{Middle}: since $\mathbf{U}^\star = \mathbf{V}\mathbf{W}^\dagger$ is
unitary, its singular values are all $1$; the LCU gadget combines the
controlled encodings of $\mathbf{U}^\star$ and $(\mathbf{U}^\star)^\dagger$
into $\mathbf{W}_{\sin}$, a block encoding of the Hermitian operator
$(\mathbf{U}^{\star\dagger} - \mathbf{U}^\star)/2i = \sin(\mathbf{H}t)$
($2w+9$ ancillas).
\emph{Bottom}: quantum eigenvalue transformation on $\mathbf{W}_{\sin}$ with
phases encoding an odd polynomial approximation of
$\tfrac{2}{\pi}\arcsin(x)$ of degree
$d_2 = \mathcal{O}(\Delta^{-1}\log(1/\epsilon))$ for
$\|\mathbf{H}\|t \leq \pi/2 - \Delta$
(Corollary~71 of \cite{gilyen2019quantum}), producing the
$(\tfrac{\pi}{2},\, a,\, \epsilon)$ block encoding
$\mathbf{U}(\mathbf{H})$ of $\mathbf{H}t$ with $a = 2w+10$}
\label{fig:double-qsvt}
\end{figure}
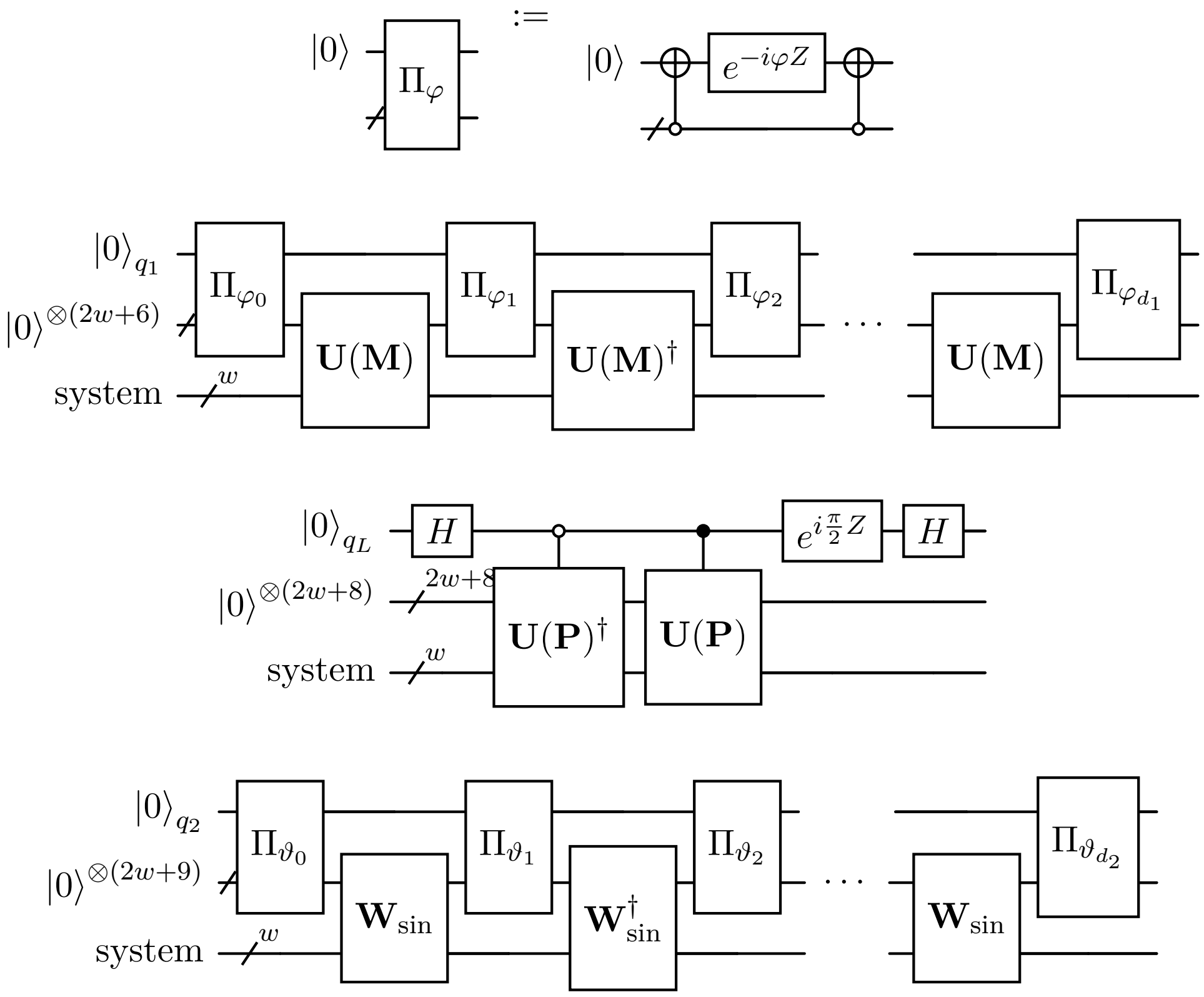

We are now in a position to state the main result of this section. We first show how to prepare a parameter resource state, which encodes the entries of the unknown Hamiltonian matrix. The information encoded in the parameter resource state can then be extracted using shadow tomography or mean estimation techniques. Our definition of the parameter resource state is identical to the definition of pseudo-choi state introduced in \cite{castaneda2025hamiltonian}. 
\begin{theorem}[Quantum Algorithm for Preparing Block Encoding of the Generator from Data]
\label{thm:learn-unitary-dynamics}
Let $\mathcal{D} = \{(\mathbf{x}_i, \mathbf{y}_i)\}_{i=1}^N$ be a dataset of input-output pairs related by a unitary dynamical process, $\mathbf{y}_i = e^{-i\mathbf{H}t}\mathbf{x}_i$, where $\mathbf{H}$ is a $D\times D$ Hermitian matrix. Further, assume $\|\mathbf{H}t\| \leq \pi/2-\delta$. Given query access to the elements of $\mathbf{X}$ and $\mathbf{Y}$, with row and column sparsities $s_{r_{\mathbf{x}}}, s_{c_{\mathbf{x}}}$ and $s_{r_{\mathbf{y}}}, s_{c_{\mathbf{y}}}$ respectively, and letting $\alpha = \alpha_{\mathbf{x}}\alpha_{\mathbf{y}}$ where $\alpha_{\mathbf{x}} = \sqrt{s_{r_{\mathbf{x}}} s_{c_{\mathbf{x}}}}$ and $\alpha_{\mathbf{y}} = \sqrt{s_{r_{\mathbf{y}}} s_{c_{\mathbf{y}}}}$.
There exists a quantum algorithm that prepares a $(\alpha\pi/2,2\log(D)+10,\epsilon)$ block encoding of the generator $\mathbf{H}t$ using 
\begin{equation}
    \tilde{\mathcal{O}}\!\left(\frac{\kappa(\mathbf{X}\mathbf{Y}^{\dagger}) \log^2(1/\epsilon)}{\delta}\right)
\end{equation}
queries to the data matrix access oracles.
\end{theorem}

\begin{proof}
We begin by constructing block encodings of the data matrices. Given query access to the entries of $\mathbf{X}$ and $\mathbf{Y}$, Lemma~48 of~\cite{gilyen2019quantum} provides an $(\alpha_{\mathbf{x}}, w+3, \epsilon_{\mathbf{x}})$ block encoding of $\mathbf{X}$ and an $(\alpha_{\mathbf{y}}, w+4, \epsilon_{\mathbf{y}})$ block encoding of $\mathbf{Y}^\dagger$, each requiring $\mathcal{O}(1)$ queries to the respective data access oracles, where $2^w \geq \max\{D, N\}$. We then multiply these two block encodings using Lemma~53 to obtain an $(\alpha, w+3, \alpha_{\mathbf{x}}\epsilon_{\mathbf{y}} + \alpha_{\mathbf{y}}\epsilon_{\mathbf{x}})$ block encoding of the correlation matrix $\mathbf{M} = \mathbf{X}\mathbf{Y}^\dagger \in \mathbb{C}^{D\times D}$ . 

With the block encoding of $\mathbf{M}$ in hand, we apply quantum singular value transformation (QSVT) to obtain a product of left and right singular matrices. Recall that $\mathbf{M}$ admits a singular value decomposition $\mathbf{M} = \mathbf{W}\Lambda\mathbf{V}^\dagger$, and our goal is to prepare a block encoding of the matrix $\mathbf{W}\mathbf{V}^\dagger$, which corresponds to applying the sign function (or equivalently, a step function that maps all positive singular values to $1$) to the singular values of $\mathbf{M}$. We can apply this transformation using QSVT. Given a degree-$d$ polynomial that approximates the step function over the spectrum of $\mathbf{M}$, Theorem~56 from \cite{gilyen2019quantum} produces a $(\alpha, 2w+8, 4d\sqrt{(\alpha_{\mathbf{x}}\epsilon_{\mathbf{y}} + \alpha_{\mathbf{y}}\epsilon_{\mathbf{x}})/\alpha} + \delta_s)$ block encoding of $\mathbf{P} = \mathbf{W}\mathbf{V}^\dagger$.  The construction interleaves $d$ applications of $\mathbf{U}(\mathbf{M})$ and its conjugate transpose with single-qubit rotations determined by the polynomial coefficients, resulting in $\mathcal{O}(d)$ total oracle queries. The degree $d$ scales as $\mathcal{O}\left(\frac{\log(1/\epsilon_1)}{\delta'}\right)$ \cite{martyn2021grand}, because sharper approximations to the sign function near the origin require higher-degree polynomials. Here, $\delta' \in \mathcal{O}(\frac{\sigma_{min}}{\sigma_{max}})$, and therefore $d \in \mathcal{O}(\kappa(\mathbf{X}\mathbf{Y}^{\dagger})\log(1/\epsilon_1))$.

The next stage extracts the Hamiltonian from the unitary $\mathbf{U}^\star = \mathbf{V}\mathbf{W}^\dagger = \mathbf{P}^\dagger$ via the matrix logarithm.  Operationally, computing the matrix logarithm of a block-encoded unitary reduces to applying a function of its eigenvalues, which is again a task for QSVT. Specifically, Corollary~71 of~\cite{gilyen2019quantum} constructs a $(2/\pi, a, \epsilon)$ block encoding of $\mathbf{H}$ using $d' = \mathcal{O}(\frac{\log(1/\epsilon_2)}{\delta})$ calls to the block encoding of $\mathbf{P}$ and its conjugate transpose. Since each such call internally costs $\mathcal{O}(d)$ oracle queries from the previous stage, the total query cost incurred by the logarithm step is $\mathcal{O}\!\left(\frac{\kappa(\mathbf{X}\mathbf{Y}^{\dagger}) \log(1/\epsilon_1)\log(1/\epsilon_2)}{\delta}\right)$. To achieve the desired final error, we set $\epsilon_2 = \epsilon/2$, and $\epsilon_1 = \epsilon/4d' = \delta\epsilon/4\log(2/\epsilon)$. Substituting these error tolerances,  gives us the final query complexity
\begin{align}
    Q &\in \mathcal{O}\!\left(\frac{\kappa(\mathbf{X}\mathbf{Y}^{\dagger}) \log(4\log(2/\epsilon)/\delta\epsilon)\log(2/\epsilon)}{\delta}\right) \\ \nonumber
    &\in \mathcal{O}\left(\frac{\kappa(\mathbf{X}\mathbf{Y}^{\dagger})\log(1/\delta\epsilon)\log^2(1/\epsilon) }{\delta} \right) \\ \nonumber
    &\in \tilde{\mathcal{O}}\left(\frac{\kappa(\mathbf{X}\mathbf{Y}^{\dagger})\log^2(1/\epsilon) }{\delta} \right)
\end{align}

\end{proof}

By querying the block encoding of the Hamiltonian, we can prepare a quantum state that encodes the parameters of the Hamiltonian $\mathbf{H}$. 
\begin{lemma}
\label{lemma:parameter-resource-state}
    Assume access to $\mathbf{U}_{\mathbf{H}}$ from Theorem~\ref{thm:learn-unitary-dynamics} and let $\ket{\phi} = \frac{1}{\sqrt{D}}\sum_i \ket{i}\ket{i}$.  Then, the parameter resource state $\ket{\psi_H} =  \frac{1}{\beta}\left({\ket{0} \left( \frac{\mathbf{H}t}{\alpha\pi/2}  \otimes \mathbf{I}\right)\ket{\mathbf{\phi}} + \ket{1}\ket{\mathbf{\phi}}}\right)$ can be prepared using $\mathcal{O}(1)$ queries to $\mathbf{U}_{\mathbf{H}}$ . 
\end{lemma}

\begin{proof}
    
First, apply Hadamard on the first qubit. 

\begin{align}
    \ket{0}\ket{0}^{\otimes a}\ket{\phi} \xrightarrow{H\otimes I^{\otimes a} \otimes I^{\otimes 2\log(D)}}
   \frac{1}{\sqrt{2}} \left( \ket{0}\ket{0}^{\otimes a}\ket{\phi} + \ket{1}\ket{0}^{\otimes a}\ket{\phi} \right) \\ \nonumber    
\end{align}
Apply controlled Unitary $\mathbf{U}_{\mathbf{H}}$ on the resulting the state. 
\begin{align}
    \frac{1}{\sqrt{2}} \left( \ket{0}\ket{0}^{\otimes a}\ket{\phi} + \ket{1}\ket{0}^{\otimes a}\ket{\phi} \right) \xrightarrow{c-\mathbf{U}_{\mathbf{H}} \otimes I^{\otimes \log(D)}}
   \frac{1}{\sqrt{2}} \left( \ket{0}(\mathbf{U}_{\mathbf{H}} \otimes \mathbf{I})(\ket{0}^{\otimes a}\ket{\phi}) + \ket{1}\ket{0}^{\otimes a}\ket{\phi}   \right) \\ \nonumber    
\end{align}
Now, define the projector, $\mathbf{P} = \mathbf{I} \otimes \ket{0}^{\otimes a}\bra{0}^{\otimes a} \otimes \mathbf{I}^{\otimes 2 \log(D)}$. Applying the projector, we get: 

\begin{align}
\mathbf{P}
\left[
\frac{1}{\sqrt{2}}
\left(
\ket{0}(\mathbf{U}_{\mathbf{H}} \otimes \mathbf{I})
(\ket{0}^{\otimes a}\ket{\phi}) 
+
\ket{1}\ket{0}^{\otimes a}\ket{\phi}
\right)
\right]
&=
\frac{1}{\sqrt{2}}
\left(
\ket{0}\ket{0}^{\otimes a}
\frac{\mathbf{H}t \otimes \mathbf{I}}{\alpha\pi/2}\ket{\phi}
+
\ket{1}\ket{0}^{\otimes a}\ket{\phi}
\right)
\\ \nonumber
&=
\frac{\ket{0}^{\otimes a}}{\sqrt{2}}
\left(
\ket{0}\frac{\mathbf{H}t \otimes \mathbf{I}}{\alpha \pi/2}\ket{\phi}
+
\ket{1}\ket{\phi}
\right).
\end{align}
The success probability of this postselection operation is:
\begin{align}
    p_{succ} &=   \frac{\bra{\phi} (\mathbf{H}^2t^2 \otimes \mathbf{I})\ket{\phi}}{\alpha^2} + \frac{1}{2}  \\ \nonumber
    &= \frac{Tr( 2\mathbf{H}^2t^2  )}{\alpha^2\pi^2 D}  + \frac{1}{2} \\ \nonumber 
    &= \frac{ 2\|\mathbf{H}\|_F^2t^2 }{\alpha^2\pi^2 D}  + \frac{1}{2}
\end{align}
Therefore, conditioned on measuring the ancilla register in the state
$\ket{0}^{\otimes a}$, the post-selected state is:
\begin{align}
\label{eq:parameter-resource-state}
\ket{\psi_H}
&=
 \frac{1}{\beta}\left({\ket{0} \left( \frac{\mathbf{H}t}{\alpha\pi/2}  \otimes \mathbf{I}\right)\ket{\mathbf{\phi}} + \ket{1}\ket{\mathbf{\phi}}}\right)
\end{align}
where $\beta = {\sqrt{1+\frac{4\|\mathbf{H}\|_F^2t^2}{\alpha^2\pi^2D}}}$
\end{proof}
The parameter resource state encodes the pauli coefficients of the hamiltonian. These coefficients can be estimated using shadow tomography or mean estimation techniques. For estimating parameters, define the readout operators, $\{\mathbf{O}_i\}_{i=1}^M$:
\begin{equation}
    \mathbf{O}_i = \ket{0}\bra{1}\otimes (\mathbf{P}_i\otimes \mathbf{I}) \ket{\phi}\bra{\phi}
\end{equation}
Here, $\{\mathbf{P}_i\}_{i=1}^M$ is the set of mutually orthogonal Pauli Matrices. It is straightforward to show that pauli coefficients can be estimated by computing the expected value, $c_i = \bra{\psi_{H}}\mathbf{O}_i \ket{\psi_{H}}$.
\begin{align}
    \bra{\psi_{H}}\mathbf{O}_i \ket{\psi_{H}} &= \bra{\psi_H}(\ket{0}\bra{1}\otimes (\mathbf{P}_i\otimes \mathbf{I}) \ket{\phi}\bra{\phi} )\left( \frac{\ket{0} ( \frac{\mathbf{H}t}{\alpha\pi/2}  \otimes \mathbf{I})\ket{\mathbf{\phi}} + \ket{1}\ket{\mathbf{\phi}}}{\sqrt{1+\frac{4\|\mathbf{H}\|_F^2t^2}{\alpha^2\pi^2D}}}\right) \\ \nonumber
\end{align}
Substituting Eq~\eqref{eq:parameter-resource-state}, we get:
\begin{align}
    \bra{\psi_H}\mathbf{O}_i\ket{\psi_H}
&=\bra{\psi_H}\Bigl(\ket{0}\bra{1}\otimes(\mathbf{P}_i\otimes\mathbf{I})\ket{\phi}\bra{\phi}\Bigr)
      \left(\frac{\ket{0}\bigl(\frac{\mathbf{H}t}{\alpha\pi/2}\otimes\mathbf{I}\bigr)\ket{\phi}+\ket{1}\ket{\phi}}
      {\sqrt{1+\frac{4\|\mathbf{H}\|_F^2t^2}{\alpha^2\pi^2D}}}\right).
\end{align}
Since $\braket{1}{0}=0$, the operator $\ket{0}\bra{1}$ removes the first term of the state, and
$\braket{1}{1}=\braket{\phi}{\phi}=1$ leaves the second term as
\begin{align}
    \mathbf{O}_i\ket{\psi_H}
    &=\frac{1}{\beta}\,\ket{0}\,(\mathbf{P}_i\otimes\mathbf{I})\ket{\phi}\,\braket{\phi}{\phi}
     =\frac{1}{\beta}\,\ket{0}\,(\mathbf{P}_i\otimes\mathbf{I})\ket{\phi}.
\end{align}
Taking the inner product with $\ket{\psi_H}$, we get:
\begin{align}
    \bra{\psi_H}\mathbf{O}_i\ket{\psi_H}
    &=\frac{1}{\beta^{2}}\,\bra{\phi}\Bigl(\frac{\mathbf{H}t}{\alpha\pi/2}\otimes\mathbf{I}\Bigr)
      (\mathbf{P}_i\otimes\mathbf{I})\ket{\phi}\\
    &=\frac{2t}{\alpha\pi\beta^{2}}\,\bra{\phi}\bigl(\mathbf{H}\mathbf{P}_i\otimes\mathbf{I}\bigr)\ket{\phi}\\
    &=\frac{2t}{\alpha\pi\beta^{2}}\cdot\frac{\tr(\mathbf{H}\mathbf{P}_i)}{D}\\
    &=\frac{2t}{\alpha\pi\beta^{2}}\cdot\frac1D\sum_j\theta_j\,\tr(\mathbf{P}_j\mathbf{P}_i)\\
    &=\frac{2t}{\alpha\pi\beta^{2}}\,\theta_i,
\end{align}
Substituting $\beta^2$, the expected value of
the readout operator is
\begin{align}
\label{eq:ci}
    c_i=\bra{\psi_H}\mathbf{O}_i\ket{\psi_H}
    =\frac{\frac{2t}{\alpha\pi}\,\theta_i}{1+\bigl(\frac{2t\|\mathbf{\theta}\|_2}{\alpha\pi}\bigr)^{2}} 
\end{align}
For shadow tomography, the observables have to be hermitian, so we define:
\begin{equation}
    \mathbf{O}_{i,+} = \frac{1}{2} \left(\ket{0}\bra{1}\otimes (\mathbf{P}_i\otimes \mathbf{I}) \ket{\phi}\bra{\phi} +\ket{1}\bra{0}\otimes  \ket{\phi}\bra{\phi}(\mathbf{P}_i\otimes \mathbf{I})\right)
\end{equation}
\begin{equation}
    \mathbf{O}_{i,-} = \frac{1}{2i} \left(\ket{0}\bra{1}\otimes (\mathbf{P}_i\otimes \mathbf{I}) \ket{\phi}\bra{\phi} -\ket{1}\bra{0}\otimes  \ket{\phi}\bra{\phi}(\mathbf{P}_i\otimes \mathbf{I})\right)
\end{equation}
It is easy to see that: 
\begin{equation}
 \bra{\psi_{H}}\mathbf{O}_i \ket{\psi_{H}}= \bra{\psi_{H}}  \mathbf{O}_{i,+} \ket{\psi_{H}} +i \bra{\psi_{H}}  \mathbf{O}_{i,-} \ket{\psi_{H}}
\end{equation}
Therefore, we can estimate $\bra{\psi_{H}}\mathbf{O}_i \ket{\psi_{H}}$ from expectation values of the hermitian observables, $ \mathbf{O}_{i,+}$, and $ \mathbf{O}_{i,-}$. Before we apply Shadow tomography to estimate the expectation values of these observables, we need to first check how large the shadow norm is for these observables. Luckily, for the clifford version of Shadow Tomography, the shadow norm of these observables can be upper bounded by a constant~\cite{castaneda2025hamiltonian}. Therefore, the asymptotic complexity mainly depends on the cost of state preparation, and the cost of estimating observables through measurements. 
\begin{theorem}
\label{thm:unitary-shadow}
    Let $0<\delta_s<1$ be the target probability of failure. There exists a quantum algorithm which solves Problem~\ref{prblm:unitary_learning} using
    \begin{equation}
    \mathcal{O}\left(\frac{\alpha^2\beta^4\,\kappa(\mathbf{X}\mathbf{Y}^{\dagger})\log(L/\delta_s)\log^2\!\bigl(\alpha/(t\epsilon)\bigr)}{t^2\epsilon^2\,\delta}\right)
    \end{equation}
    queries to the block encodings of the dataset matrices $\mathbf{X}$ and $\mathbf{Y}$, where $\beta^2 = 1+\bigl(\frac{2t\|\boldsymbol{\theta}\|_2}{\alpha\pi}\bigr)^{2} \in [1,2]$.
\end{theorem}
\begin{proof}
From Eq.~\eqref{eq:ci},
\begin{align}
    c_i=\bra{\psi_H}\mathbf{O}_i\ket{\psi_H}
    =\frac{2t}{\alpha\pi\beta^2}\,\theta_i .
\end{align}
Since $\mathbf{H}$ is Hermitian, $\theta_i\in\mathbb{R}$, so $c_i$ is real and $c_i=\bra{\psi_H}\mathbf{O}_{i,+}\ket{\psi_H}$; only the $L$ Hermitian observables $\{\mathbf{O}_{i,+}\}_{i=1}^{L}$ need to be estimated.
In order to estimate the unknown coefficients $\theta_i$ up to an error $\epsilon$, it suffices to estimate the expectation values $c_i$ up to a target error
\begin{equation}
    \epsilon_s = \frac{2t}{\alpha\pi\beta^2}\,\epsilon .
\end{equation}
The normalization $\beta^2$ is obtained from the same experiment, since each attempt at preparing $\ket{\psi_H}$ succeeds with probability $\beta^2/2$.
The number of copies of the state needed to estimate the expectation values of all $L$ observables with Clifford shadow tomography~\cite{huang2020predicting,castaneda2025hamiltonian} scales like
\begin{equation}
    N_s \in \mathcal{O}\left(\frac{\max_i\|\mathbf{O}_{i,+}\|_{\mathrm{shadow}}^2\,\log(L/\delta_s)}{\epsilon_s^2}\right).
\end{equation}
Since we are applying Clifford-based shadow tomography, the shadow norms of these observables are upper bounded by a constant. Substituting the expression for $\epsilon_s$, we get
\begin{equation}
    N_s \in \mathcal{O}\left(\frac{\alpha^2\pi^2\beta^4\log(L/\delta_s)}{4t^2\epsilon^2}\right)
    = \mathcal{O}\left(\frac{\alpha^2\beta^4\log(L/\delta_s)}{t^2\epsilon^2}\right).
\end{equation}
To keep the error from imperfect state preparation below the same scale, the parameter resource state is prepared to precision $\mathcal{O}(t\epsilon/\alpha)$. One preparation then requires $\mathcal{O}\!\left(\frac{\kappa(\mathbf{X}\mathbf{Y}^{\dagger})\log^2(\alpha/(t\epsilon))}{\delta}\right)$ queries to the unitaries block encoding the dataset matrices $\mathbf{X}$ and $\mathbf{Y}$ (Theorem~\ref{thm:learn-unitary-dynamics}), and succeeds with probability at least $1/2$. The total query complexity is therefore
\begin{equation}
    Q \in \mathcal{O}\left(\frac{\alpha^2\beta^4\,\kappa(\mathbf{X}\mathbf{Y}^{\dagger})\log(L/\delta_s)\log^2\!\bigl(\alpha/(t\epsilon)\bigr)}{t^2\epsilon^2\,\delta}\right).
\end{equation}
\end{proof}
We can obtain optimal scaling in terms of error using quantum mean estimation techniques~\cite{castaneda2025hamiltonian}. However, these protocols require many additional qubits, which may not be available in near-term quantum devices. We therefore focus on shadow tomography-based techniques, which, despite their suboptimal scaling with $\epsilon$, are more amenable to implementation on near-term quantum hardware.

\begin{figure}[t]
\centering
\begin{quantikz}[row sep={0.75cm,between origins}]
\lstick{$\ket{0}$}
  & \gate{H} & \octrl{1} & \qw &  \qw \\
\lstick{$\ket{0}^{\otimes a}$}
  & \qwbundle{a} & \gate[2]{\mathbf{U}(\mathbf{H})} & \meter{} \rstick{$\ket{0}^{\otimes a}$} \\
\lstick[2]{$\ket{\phi}$}
  & \qwbundle{\log D} & & \qw \\
  & \qwbundle{\log D} & \qw & \qw
\end{quantikz}
\caption{Preparation of the parameter resource state $\ket{\psi_H}$ of Eq.~\eqref{eq:parameter-resource-state}. The flag qubit is placed in $\ket{+}$, the composite block encoding $\mathbf{U}(\mathbf{H})$ from Figure~\ref{fig:double-qsvt} is applied to the ancillas and the system half of the maximally entangled state $\ket{\phi}$, controlled on the flag being $\ket{0}$ (open control), and the $a$ block-encoding ancillas are post-selected on $\ket{0}^{\otimes a}$, which succeeds with probability $\beta^2/2 \geq 1/2$. The reference half of $\ket{\phi}$ is untouched.}
\label{fig:resource}
\end{figure}
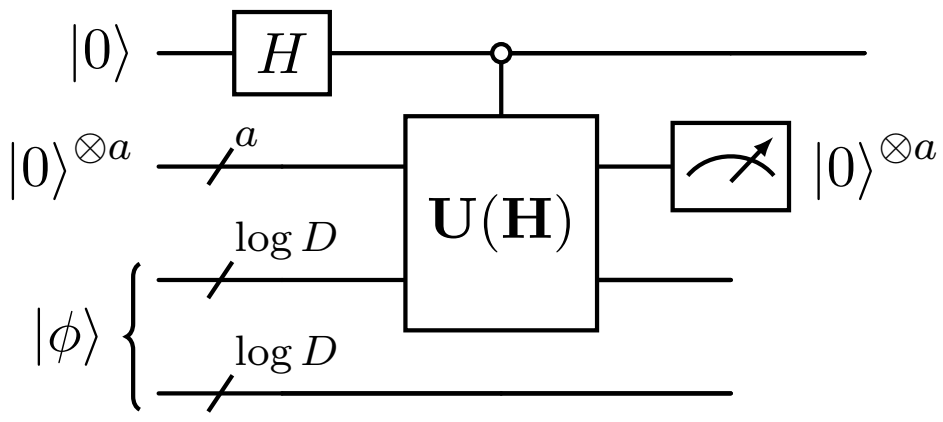
After learning the parameters from a Dataset, we can use them directly for inference. Note that our neural ODE model is unitary in this case, which means that the forward pass reduces to a Hamiltonian Simulation problem for which optimal quantum algorithms exist. Since we are learning the pauli coefficients of the Hamiltonian, the learned Hamiltonian can be block encoded using LCU based techniques, and Hamiltonian simulation algorithms based on QSVT can be applied for performing the "forward pass".  

\subsection{Hardness of the Unitary Learning Problem}
Having described the quantum algorithm for learning generators for a unitary dynamical process, we might wonder if there is a classical algorithm that can learn the parameters efficiently given access to the dataset. To answer this question, we pose a decision version of the learning problem, and prove that the decision version is \BQP-complete. Therefore, learning certain functions of the parameters is expected to be hard for classical algorithms.

Our learning algorithm (Algorithm~\ref{alg:hamiltonian}) accesses the unitary $\mathbf{U}$ only through the Hermitian matrix
\begin{equation}
\label{eq:sin-of-U}
    \mathbf{S}(\mathbf{U}) = \frac{\mathbf{U}^{\dagger} - \mathbf{U}}{2i},
\end{equation}
to which it applies the $\arcsin$ function. Therefore, the Hamiltonian learned by the algorithm is
\begin{equation}
\label{eq:learned-H}
    \widetilde{\mathbf{H}} = \frac{1}{t}\arcsin\!\big(\mathbf{S}(\mathbf{U})\big).
\end{equation}
If $\mathbf{U} = e^{-i\mathbf{H}t}$ with $\|\mathbf{H}t\| \le \pi/2$, then $\mathbf{S}(\mathbf{U}) = \sin(\mathbf{H}t)$ and $\widetilde{\mathbf{H}} = \mathbf{H}$. In general, $t\widetilde{\mathbf{H}}$ has the same eigenvectors as $\mathbf{U}$, and maps every eigenphase $\phi \in (-\pi,\pi]$ of $\mathbf{U}$ (eigenvalue $e^{-i\phi}$) to $\arcsin(\sin\phi)$, which equals $\phi$ when $|\phi|\le\pi/2$ and reflects $\phi$ about $\pm\pi/2$ otherwise. The decision problem below asks about the learned Hamiltonian $\widetilde{\mathbf{H}}$. The formal statement of the decision problem is given below:

\begin{problem}[Decision version: sum of Pauli coefficients]
\label{prblm:pcs}
Let $D = 2^{n}$, and assume sparse-access oracles to data
matrices $\mathbf{X}, \mathbf{Y} \in \mathbb{C}^{D\times N}$ whose entries and
sparsity patterns are computable in classical $\mathrm{poly}(n)$ time, with
$\alpha = \alpha_{\mathbf{x}}\alpha_{\mathbf{y}} \le \mathrm{poly}(n)$ and
$\kappa(\mathbf{X}\mathbf{Y}^{\dagger}) \le \mathrm{poly}(n)$; an evolution time
$t > 0$; and thresholds $a > b$ with $a - b \ge 1/\mathrm{poly}(n)$. We are promised that the output dataset matrix, $\mathbf{Y} = \mathbf{U}\mathbf{X}$ for a unitary
$\mathbf{U}$ whose eigenphases all lie at distance at least $\delta$ from $\pm\pi/2$, for some
$\delta \ge 1/\mathrm{poly}(n)$. Writing the learned Hamiltonian of Eq.~\eqref{eq:learned-H} as
$\widetilde{\mathbf{H}} = \sum_{\mathbf{P}\in\{I,X,Y,Z\}^{\otimes n}}\theta_{\mathbf{P}}\mathbf{P}$
and
\begin{equation}
\label{eq:Theta-Z}
    \Phi_{\mathcal{Z}}(\widetilde{\mathbf{H}}) = \frac{1}{D}\sum_{S\subseteq[n]}\Tr(\widetilde{\mathbf{H}}\mathbf{Z}_S^{\dagger}),
    \qquad \mathbf{Z}_S = \bigotimes_{j\in S}\mathbf{Z}_j ,
\end{equation}
either $\Phi_{\mathcal{Z}}(\widetilde{\mathbf{H}}) \ge a$ (\textsc{yes}) or
$\Phi_{\mathcal{Z}}(\widetilde{\mathbf{H}}) \le b$ (\textsc{no}). The goal is to decide which case holds.
\end{problem}

We will first show that Problem~\ref{prblm:pcs} is in \BQP, by developing a polynomial time quantum algorithm to decide between yes and no instances. The algorithm works by first creating a block encoding of the learned hamiltonian, and computing the first entry of the matrix, since that is equal to the sum of Pauli Z coefficients. The formal theorem statement is presented below:
\begin{theorem}
\label{thm:theta-z}
The sum $\Phi_{\mathcal{Z}}(\widetilde{\mathbf{H}})$ can be
estimated to additive error $\epsilon$ using
\begin{equation}
\label{eq:theta-z-cost}
    \mathcal{O}\!\left(\frac{\alpha\,\kappa(\mathbf{X}\mathbf{Y}^\dagger)\log^2(1/\epsilon)}{t\,\epsilon\,\delta}\right)
\end{equation}
queries to the data access oracles. In particular Problem~\ref{prblm:pcs} is in
$\BQP$.
\end{theorem}
\begin{proof}
First, note that:

\begin{align}
\bra{0}^{\otimes n}\widetilde{\mathbf{H}}\ket{0}^{\otimes n}
&= \operatorname{Tr}\!\left(
\frac{(I+Z)^{\otimes n}}{2^n}\widetilde{\mathbf{H}}
\right) \nonumber\\
&= \frac{1}{2^n}
\operatorname{Tr}\!\left(
\sum_{S\subseteq[n]}\mathbf{Z}_S\,\widetilde{\mathbf{H}}
\right),
\end{align}
where $(I+Z)^{\otimes n}=\sum_{S\subseteq[n]}\mathbf{Z}_S$.
Substituting
$\widetilde{\mathbf{H}}=\sum_{\mathbf{P}}\theta_{\mathbf{P}}\mathbf{P}$,
we obtain
\begin{align}
\bra{0}^{\otimes n}\widetilde{\mathbf{H}}\ket{0}^{\otimes n}
&= \frac{1}{2^n}
\sum_{S\subseteq[n]}\sum_{\mathbf{P}}
\theta_{\mathbf{P}}\,
\operatorname{Tr}(\mathbf{Z}_S\mathbf{P}) \nonumber\\
&= \sum_{S\subseteq[n]}\theta_{\mathbf{Z}_S}
= \Phi_{\mathcal{Z}}(\widetilde{\mathbf{H}}),
\end{align}
where $\operatorname{Tr}(\mathbf{P}\mathbf{P}')
=2^n\delta_{\mathbf{P},\mathbf{P}'}$.

Next, note that the proof of Theorem~\ref{thm:learn-unitary-dynamics} uses the norm bound $\|\mathbf{H}t\| \le \pi/2-\delta$ only to ensure that the polynomial approximation of $\arcsin$ is accurate on the spectrum of $\mathbf{S}(\mathbf{U})$, i.e., on $[-\cos\delta, \cos\delta]$. Under the promise of Problem~\ref{prblm:pcs}, the spectrum of $\mathbf{S}(\mathbf{U})$ lies in this interval, and the same algorithm, with the same query complexity, returns a block encoding of $\arcsin(\mathbf{S}(\mathbf{U})) = t\widetilde{\mathbf{H}}$.

Let $\mathbf{U}(\widetilde{\mathbf{H}})$ be this $(\alpha', a, \epsilon_{\mathrm{be}})$ block
encoding of $t\widetilde{\mathbf{H}}$,
$\alpha' = \alpha\pi/2$. To estimate the first entry including its sign, we use a Hadamard test. Prepare $\ket{+}\ket{0}^{\otimes a}\ket{0}^{\otimes n}$,
apply $\mathbf{U}(\widetilde{\mathbf{H}})$ controlled on the first qubit, apply a Hadamard gate to the first qubit, and measure it. The probability of the outcome $0$ is:
\begin{align}
\label{eq:hadamard-test}
  \Pr[0]
    &= \frac{1}{2}\left(1 + \operatorname{Re}\bra{0^{a}}\bra{0^{n}}\mathbf{U}(\widetilde{\mathbf{H}})\ket{0^{a}}\ket{0^{n}}\right) \nonumber\\
    &= \frac{1}{2}\left(1 + \frac{t}{\alpha'}\bra{0}^{\otimes n}\widetilde{\mathbf{H}}\ket{0}^{\otimes n}\right) + \mathcal{O}(\epsilon_{\mathrm{be}}) \nonumber\\
    &= \frac{1}{2}\left(1 + \frac{t}{\alpha'}\Phi_{\mathcal{Z}}(\widetilde{\mathbf{H}})\right) + \mathcal{O}(\epsilon_{\mathrm{be}}),
\end{align}
where we used that $\bra{0}^{\otimes n}\widetilde{\mathbf{H}}\ket{0}^{\otimes n}$ is real. Choosing
$\epsilon_{\mathrm{be}} = t\epsilon/(4\alpha')$ and estimating $\Pr[0]$ to
precision $t\epsilon/(4\alpha')$ by amplitude estimation costs
$\mathcal{O}(\alpha'/(t\epsilon))$ coherent uses of $\mathbf{U}(\widetilde{\mathbf{H}})$, each
of which costs $\mathcal{O}(\kappa\,\delta^{-1}\log^2(1/\epsilon_{\mathrm{be}}))$
oracle queries. Since $\Phi_{\mathcal{Z}}(\widetilde{\mathbf{H}}) = (\alpha'/t)(2\Pr[0]-1) + \mathcal{O}(\alpha'\epsilon_{\mathrm{be}}/t)$, this gives $\Phi_{\mathcal{Z}}(\widetilde{\mathbf{H}})$ to
within $\epsilon$. All
parameters are polynomial in $n$, so the procedure is a polynomial-size quantum circuit
that distinguishes the two promises with bounded error.
\end{proof}

To prove completeness, we need to show that any decision problem in \BQP\ can be encoded in Problem~\ref{prblm:pcs}. To show that,  we define the following Hamiltonian:
\begin{equation}
    \mathbf{H} = \mathbf{U}^{\dagger} \mathbf{Z}_1 \mathbf{U}
\end{equation}
Here, $\mathbf{U} = \mathbf{C}_{s}\mathbf{C}_{s-1}\cdots\mathbf{C}_{1} \in \mathbb{C}^{N\times N}$ is a unitary acting on $\log(N) =\log(2^n) = n$ qubits, $\{C_i\}_{i=1}^{s}$ is the sequence of $s \in \mathcal{O}(poly(n))$ one/2 qubit gates that define the unitary circuit. And $\mathbf{Z}_1 = \mathbf{Z}\otimes \mathbf{I}^{\otimes n-1}$. For this Hamiltonian, we have:
\begin{align}
    \bra{0}^{\otimes n} \mathbf{H}\ket{0}^{\otimes n} &= \bra{0}^{\otimes n}\mathbf{U}^{\dagger} \mathbf{Z}_1 \mathbf{U}\ket{0}^{\otimes n} \\
    &= \bra{0}^{\otimes n}\mathbf{U}^{\dagger} (\mathbf{I} - 2\mathbf{\Pi}_1) \mathbf{U}\ket{0}^{\otimes n} \\
    &= 1 - 2p_1
\end{align}
Equivalently, using eigenvalue decomposition of $\mathbf{H} = \sum_k \psi_k\ket{c_k}\bra{c_k}$, where $\psi_k \in \{+1,-1\}$ since $\mathbf{H}^2 = \mathbf{I}$, we get:
\begin{equation}
\label{eq:success_probability_formula}
   \bra{0}^{\otimes n} \mathbf{H}\ket{0}^{\otimes n} = \sum_k \psi_k|\langle0|c_k\rangle|^2 = 1 - 2p_1
\end{equation}
Therefore, the matrix element, $\bra{0}^{\otimes n} \mathbf{H}\ket{0}^{\otimes n}$ encodes the success probability of measuring the first qubit in quantum circuit $\mathbf{U}$. Now, consider the following unitary:
\begin{equation}
    \mathbf{W} = e^{i \mathbf{H}} = \mathbf{U}^{\dagger}e^{i\mathbf{Z}_1}\mathbf{U} = \mathbf{G}_{T}\cdots\mathbf{G}_{1}
\end{equation}
where $\mathbf{G}_1, \dots, \mathbf{G}_T$ are the $2s+1$ gates of $\mathbf{U}^{\dagger}e^{i\mathbf{Z}_1}\mathbf{U}$, padded with at most two identity gates so that $T \equiv 1 \pmod 4$.
The unitary $\mathbf{W}$ has the following eigenvalue decomposition:
\begin{equation}
    \mathbf{W} \ket{c_k} = e^{i\psi_k}\ket{c_k}
\end{equation}
Now, define the following dataset:
\begin{equation}
    \mathbf{X} = \mathbf{I}
\end{equation}
and
\begin{equation}
\label{eq:clock-Y}
    \mathbf{Y} = \sum_{i=0}^{T-1} \ket{i\oplus1}\bra{i} \otimes\mathbf{G}_{i+1} + \sum_{i=T}^{2^{w_c}-1} \ket{i}\bra{i} \otimes\mathbf{I}
\end{equation}
where $\oplus$ denotes addition modulo $T$, and the clock register has $w_c = \lceil\log_2 T\rceil$ qubits. The second sum makes $\mathbf{Y}$ act as the identity on the unused clock states, so that $\mathbf{Y}$ is unitary.
We will show that learning the Hamiltonian for this particular learning problem enables us to estimate the probability $p_1$, for an arbitrary quantum circuit $\mathbf{U}$. First, let us analyze the eigendecomposition of the matrix $\mathbf{Y}$. Define the set $M = \{-\frac{T-1}{2},\cdots,\frac{T-1}{2}\}$, with $\sum_{m\in M} m =0$.
\begin{lemma}[ Eigendecomposition of $\mathbf{Y}$]\label{lem:eigen}
The $T \cdot 2^n$ vectors $\{\ket{w_{k,m}}\}$ are the eigenvectors of the unitary $\mathbf{Y}$ on the clock states $0,\dots,T-1$, and
$\mathbf{Y} \ket{w_{k,m}} = e^{i\nu_{k,m}} \ket{w_{k,m}}$ for all
$k$ and $m \in M$. On the unused clock states, $\mathbf{Y}$ has eigenvalue $1$. Let $\mathbf{V}_ 0 = \mathbf{I}$, and $\mathbf{V}_j = \mathbf{G}_j\cdots\mathbf{G}_1$.

\begin{equation}\label{eq:nu}
\nu_{k,m} := \frac{\psi_k + 2\pi m}{T},
\qquad
\ket{w_{k,m}} := \frac{1}{\sqrt{T}} \sum_{j=0}^{T-1}
e^{-ij\nu_{k,m}}\, \ket{j} \otimes \mathbf{V}_j \ket{c_k}.
\end{equation}
\end{lemma}

\begin{proof}
{Eigenvector property.} We have:
\[
\mathbf{Y}\bigl( \ket{j} \otimes \mathbf{V}_j \ket{c_k} \bigr)
= \begin{cases}
\ket{j+1} \otimes \mathbf{V}_{j+1}\ket{c_k}, & 0 \le j \le T-2, \\
\ket{0} \otimes \mathbf{V}_{T} \ket{c_k}
= e^{i\psi_k} \ket{0} \otimes \ket{c_k}, & j = T-1,
\end{cases}
\]

Now,
\begin{align}
\mathbf{Y}\ket{w_{k,m}}
&= \frac{1}{\sqrt T}\Biggl[ \sum_{j=0}^{T-2} e^{-ij\nu_{k,m}}
\ket{j+1} \otimes \mathbf{V}_{j+1}\ket{c_k}
+ e^{-i(T-1)\nu_{k,m}} e^{i\psi_k} \ket{0} \otimes  \ket{c_k}\Biggr] \\ \nonumber
&= \frac{1}{\sqrt T}\Biggl[ \sum_{j=1}^{T-1} e^{-i(j-1)\nu_{k,m}}
\ket{j} \otimes \mathbf{V}_{j}\ket{c_k}
+ e^{-i(T-1)\nu_{k,m}} e^{i\psi_k} \ket{0} \otimes  \ket{c_k}\Biggr] \\ \nonumber
&= \frac{1}{\sqrt T}\Biggl[ \sum_{j=1}^{T-1} e^{i\nu_{k,m}} e^{-ij\nu_{k,m}}
\ket{j} \otimes \mathbf{V}_{j}\ket{c_k}
+ e^{-i(T-1)\nu_{k,m}} e^{i\psi_k} \ket{0} \otimes  \ket{c_k}\Biggr] \\ \nonumber
\end{align}
When $\nu_{k,m} = \frac{\psi_k + 2\pi m}{T}$, the second term simplifies as:
\begin{align}
   e^{-i(T-1)\nu_{k,m}} e^{i\psi_k} \ket{0} \otimes  \ket{c_k} &=   e^{-i(T-1)\nu_{k,m}} e^{i(T\nu_{k,m} - 2\pi m)} \ket{0} \otimes  \ket{c_k} \\  \nonumber
   &=   e^{-iT\nu_{k,m}} e^{i\nu_{k,m}}e^{iT\nu_{k,m}}e^{ - i2\pi m} \ket{0} \otimes  \ket{c_k}  \\
   &= e^{i\nu_{k,m}}\ket{0} \otimes  \ket{c_k}
\end{align}

Recombining the terms $\ell = 0,\dots,T-1$ yields
$\mathbf{Y}\ket{w_{k,m}} = e^{i\nu_{k,m}}\ket{w_{k,m}}$.

Since $\mathbf{Y}$ is unitary, eigenvectors with distinct eigenvalues are orthogonal. Two eigenvalues $e^{i\nu_{k,m}}$ and $e^{i\nu_{k',m'}}$ coincide only if $\psi_k = \psi_{k'}$ and $m = m'$, since otherwise $\nu_{k,m} - \nu_{k',m'}$ is a nonzero number in $(-2\pi, 2\pi)$. In that case, since each $\mathbf{V}_j$ is unitary and $\{\ket{c_k}\}$ is orthonormal,
\[
\braket{w_{k,m}}{w_{k',m}}
= \frac{1}{T}\sum_{j=0}^{T-1} \bra{c_k}\mathbf{V}_j^{\dagger}\mathbf{V}_j\ket{c_{k'}}
= \delta_{kk'} .
\]
The $T\cdot 2^n$ orthonormal vectors therefore span the clock states $0,\dots,T-1$. On the unused clock states, $\mathbf{Y}$ acts as the identity by Eq.~\eqref{eq:clock-Y}.
\end{proof}

The eigenphases $\nu_{k,m}$ are spread over almost the whole interval $(-\pi,\pi)$, so the $\arcsin$ in Eq.~\eqref{eq:learned-H} reflects many of them about $\pm\pi/2$. The following lemma shows that the reflected phases still encode $\psi_k$.
\begin{lemma}[Reflected eigenphases]\label{lem:reflected}
Let $T$ be odd and $\psi \in \{+1,-1\}$, and let $\nu_m = (\psi + 2\pi m)/T$ for $m \in M$. Let $g(x) = \arcsin(\sin x)$. Then
\begin{equation}
    \frac{1}{T}\sum_{m\in M} g(\nu_m) = (-1)^{(T-1)/2}\,\frac{\psi}{T^2} .
\end{equation}
\end{lemma}

\begin{proof}
First, note that the function, $g$ acts in the following manner: For $x \in (-\pi,\pi)$, it leaves $x$ unchanged when $|x| \le \pi/2$, and reflects $x$ about $\pm\pi/2$ otherwise:
\begin{equation}
    g(x) = \begin{cases}
        \pi - x, & \pi/2 < x < \pi, \\
        x, & |x| \le \pi/2, \\
        -\pi - x, & -\pi < x < -\pi/2.
    \end{cases}
\end{equation}
All phases lie in this range, since $|\nu_m| \le (1 + \pi(T-1))/T < \pi$.

 Since $g$ is odd, the sum for $\psi = -1$ is the negative of the sum for $\psi = 1$. From now on, we consider the case where $\psi =1$, and $\nu_m = (1 + 2\pi m)/T$.

We now pair each $m = 1,\dots,(T-1)/2$ with $-m$. The terms $2\pi m$ cancel within a pair, so every pair has the same total phase:
\begin{equation}
    \nu_m + \nu_{-m} = \frac{1 + 2\pi m}{T} + \frac{1 - 2\pi m}{T} = \frac{2}{T}.
\end{equation}
The remaining term $m = 0$ has $\nu_0 = 1/T \le \pi/2$, so it is unchanged and contributes $g(\nu_0) = 1/T$.

Each pair is either kept or reflected as a whole. To see this, we solve the two reflection conditions for $m$:
\begin{align}
    \nu_m > \frac{\pi}{2} \quad&\Longleftrightarrow\quad m > \frac{T}{4} - \frac{1}{2\pi}, \\
    \nu_{-m} < -\frac{\pi}{2} \quad&\Longleftrightarrow\quad m > \frac{T}{4} + \frac{1}{2\pi}.
\end{align}
Since $T$ is odd, $T/4$ equals $q + 1/4$ or $q + 3/4$ for an integer $q$, and since $1/(2\pi) < 1/4$, both thresholds lie strictly between $q$ and $q+1$. The two conditions therefore agree for every integer $m$: both phases of the pair $\{m,-m\}$ are reflected when $m > T/4$, and neither is when $m < T/4$.

The contribution of a pair now follows from the definition of $g$. If the pair is kept, it contributes its total phase:
\begin{equation}
    g(\nu_m) + g(\nu_{-m}) = \nu_m + \nu_{-m} = \frac{2}{T}.
\end{equation}
If the pair is reflected, the terms $\pm\pi$ cancel and the sign flips:
\begin{align}
    g(\nu_m) + g(\nu_{-m}) &= (\pi - \nu_m) + (-\pi - \nu_{-m}) \nonumber \\
    &= -(\nu_m + \nu_{-m}) \nonumber \\
    &= -\frac{2}{T}.
\end{align}

Finally, we count the pairs. Among $m = 1,\dots,(T-1)/2$, the kept pairs are those with $m < T/4$, so there are $\lfloor T/4 \rfloor$ of them, and the remaining $(T-1)/2 - \lfloor T/4 \rfloor$ pairs are reflected. For $T = 4q+1$, there are $q$ kept and $q$ reflected pairs; for $T = 4q+3$, there are $q$ kept and $q+1$ reflected pairs. Adding the term $m = 0$, we get:
\begin{align}
    \sum_{m\in M} g(\nu_m)
    &= \frac{1}{T} + \frac{2}{T}\,\#\{\text{kept pairs}\} - \frac{2}{T}\,\#\{\text{reflected pairs}\} \nonumber \\
    &= \begin{cases}
        \dfrac{1}{T} + \dfrac{2}{T}\,(q - q) = \dfrac{1}{T}, & T = 4q+1, \\[8pt]
        \dfrac{1}{T} + \dfrac{2}{T}\,\big(q - (q+1)\big) = -\dfrac{1}{T}, & T = 4q+3,
    \end{cases} \nonumber \\
    &= \frac{(-1)^{(T-1)/2}}{T}.
\end{align}
Dividing by $T$ proves the claim.
\end{proof}

Now, we compute the learned Hamiltonian of the dataset. We set $t = 1$. From Lemma~\ref{lem:eigen}, the matrix $\mathbf{S}(\mathbf{Y}) = (\mathbf{Y}^{\dagger} - \mathbf{Y})/2i$ has eigenvectors $\ket{w_{k,m}}$ with eigenvalues $(e^{-i\nu_{k,m}} - e^{i\nu_{k,m}})/2i = -\sin\nu_{k,m}$, and eigenvalue $0$ on the unused clock states. Since $g$ is odd, the learned Hamiltonian of Eq.~\eqref{eq:learned-H} is:
\begin{align}
    \widetilde{\mathbf{H}}_{\mathbf{Y}} &= \arcsin\!\big(\mathbf{S}(\mathbf{Y})\big) \nonumber \\
    &= \sum_{k,m} \arcsin(-\sin\nu_{k,m}) \ket{w_{k,m}}\bra{w_{k,m}} \nonumber \\
    &= -\sum_{k,m} g(\nu_{k,m}) \ket{w_{k,m}}\bra{w_{k,m}}
\end{align}
Now, with $\ket{\mathbf{0}} = \ket{0}\otimes\ket{0}^{\otimes n}$, we have:
\begin{align}
\label{matrix-element}
   \bra{\mathbf{0}}\widetilde{\mathbf{H}}_{\mathbf{Y}}\ket{\mathbf{0}} &= -\sum_{k,m} g(\nu_{k,m}) |\langle\mathbf{0}|w_{k,m}\rangle|^2
\end{align}
From Lemma~\ref{lem:eigen}, we have:
\begin{equation}
    \ket{w_{k,m}} = \frac{1}{\sqrt{T}} \sum_{j=0}^{T-1}
e^{-ij\nu_{k,m}}\, \ket{j} \otimes \mathbf{V}_j \ket{c_k}
\end{equation}
Taking the inner product with $\ket{\mathbf{0}}$, only the $j = 0$ term contributes, and we get:
\begin{align}
    \langle\mathbf{0}|w_{k,m}\rangle &= \frac{1}{\sqrt{T}} \bra{0}^{\otimes n}\mathbf{V}_0 \ket{c_k} \\
    &= \frac{1}{\sqrt{T}} \bra{0}^{\otimes n}\ket{c_k}
\end{align}
The magnitude of the overlap, is given by:
\begin{equation}
\label{overlap}
     |\langle\mathbf{0}|w_{k,m}\rangle|^2 = \frac{|\bra{0}^{\otimes n}\ket{c_k}|^2}{{T}}
\end{equation}
Using Lemma~\ref{lem:reflected} with $T \equiv 1 \pmod 4$, we get:
\begin{align}
\label{matrix-element-simplification}
   \bra{\mathbf{0}}\widetilde{\mathbf{H}}_{\mathbf{Y}}\ket{\mathbf{0}}
   &= -\sum_{k,m} g(\nu_{k,m})\, |\langle \mathbf{0} | w_{k,m} \rangle|^2 \nonumber \\
   &= -\sum_{k} |\bra{0}^{\otimes n}\ket{c_k}|^2\, \frac{1}{T}\sum_{m\in M} g(\nu_{k,m}) \nonumber \\
   &= -\sum_{k} \frac{\psi_k\, |\bra{0}^{\otimes n}\ket{c_k}|^2}{T^2} \nonumber 
\end{align}
From Eq.~\eqref{eq:success_probability_formula},
 $\sum_{k} \psi_k |\bra{0}^{\otimes n}\ket{c_k}|^2 = 1 - 2p_1$. Therefore, we have:

\begin{align}
   \bra{\mathbf{0}}\widetilde{\mathbf{H}}_{\mathbf{Y}}\ket{\mathbf{0}}
   &= -\frac{1 - 2p_1}{T^2} \nonumber \\
   &= \frac{2p_1 - 1}{T^2},
\end{align}

Now, we have all ingredients for our \BQP completeness theorem.

\begin{theorem}[Problem~\ref{prblm:pcs} is $\BQP$-complete]
\label{thm:bqp-complete}
Problem~\ref{prblm:pcs} is $\BQP$-complete. Consequently there is no classical polynomial-time algorithm that
decides whether the sum of Pauli coefficients of the learned Hamiltonian of a
unitary learning instance exceeds a threshold, unless $\mathsf{PromiseBPP} = \mathsf{PromiseBQP}$.
\end{theorem}

\begin{proof}
Membership in $\BQP$ is obtained from Theorem~\ref{thm:theta-z}. For hardness, let
$\mathcal{L}$ be any promise problem in $\BQP$, and let $\mathbf{U}$ be the
polynomial-size verifier circuit for an instance $x$, acting on $n=\mathrm{poly}(|x|)$
qubits initialised to $\ket{0}^{\otimes n}$, accepting when its first qubit is
measured as $1$ with probability $p_1\ge 2/3$ (\textsc{yes}) or $p_1\le 1/3$
(\textsc{no}). We map $x$ to the instance of Problem~\ref{prblm:pcs}.

Define the Hamiltonian, $\mathbf{H} = \mathbf{U}^\dagger\mathbf{Z}_1\mathbf{U}$
we have $\mathbf{H}^2 = \mathbf{I}$, and
$\mathbf{W} = e^{i\mathbf{H}} = \mathbf{U}^\dagger e^{i\mathbf{Z}_1}\mathbf{U}$ is a
product of polynomially many one- and two-qubit gates, whose eigenvalues
$e^{i\psi_k}$, $\psi_k \in \{+1,-1\}$, are as assumed in Lemma~\ref{lem:eigen}. Without loss of generality, we can pad with at most two identity
gates, so that the length $T$ of the sequence $\mathbf{G}_{T}\cdots\mathbf{G}_1$
 satisfies $T \equiv 1 \pmod 4$. The clock register has $w_c = \lceil\log_2 T\rceil$ qubits, $D = N = 2^{w_c+n}$,
$\mathbf{X} = \mathbf{I}_D$, $\mathbf{Y}$ is the clock unitary of
Eq.~\eqref{eq:clock-Y}, and $t = 1$. Every
column of $\mathbf{Y}$ contains a single clock block holding one one- or two-qubit
gate or the identity, so $\mathbf{Y}$ has at most four nonzero entries per row and column, each
computable in classical polynomial time from the circuit. Further, $\alpha_{\mathbf{x}} = 1$, $\alpha_{\mathbf{y}}\le 4$, and
$\kappa(\mathbf{X}\mathbf{Y}^\dagger) = 1$ because $\mathbf{Y}$ is unitary. The
thresholds are $a = \tfrac{1}{3T^2}$ and $b = -\tfrac{1}{3T^2}$. \\

Since $\mathbf{X}=\mathbf{I}$ and $\mathbf{Y}$ is unitary, the data
are generated exactly by $\mathbf{U}^\star = \mathbf{Y}$, which is also the
Procrustes solution of Proposition~\ref{prop:procrustes}. By
Lemma~\ref{lem:eigen} the eigenphases of $\mathbf{Y}$ are $\nu_{k,m} = (\psi_k + 2\pi m)/T$, together with the phase $0$ on the unused clock states. Every eigenphase lies at distance at least $(\pi/2-1)/T$ from $\pm\pi/2$, since $|\nu_{k,m} \mp \pi/2| = |\psi_k + \pi(2m \mp T/2)|/T$ and $2m \mp T/2$ is a half-integer for odd $T$; the phase $0$ lies at distance $\pi/2$. The promise of Problem~\ref{prblm:pcs} therefore holds with $\delta = (\pi/2-1)/T \ge 1/\mathrm{poly(n)}$. Therefore, the first entry of the learned Hamiltonian encodes the success probability of the quantum circuit.
\begin{equation}
\label{eq:Theta-HY}
    \Phi_{\mathcal{Z}}(\widetilde{\mathbf{H}}_{\mathbf{Y}})
    = \bra{\mathbf{0}}\widetilde{\mathbf{H}}_{\mathbf{Y}}\ket{\mathbf{0}}
    = \frac{2p_1-1}{T^2}
\end{equation}
When the success probability $p_1 \geq 2/3$, the quantity, $\Phi_{\mathcal{Z}}(\widetilde{\mathbf{H}}_{\mathbf{Y}})$, is greater than $1/3T^2$. Similarly, when the success probability is less than $1/3$, the sum of Pauli coefficients is less than $-1/3T^2$. The map $x\mapsto(n+w_c,\mathbf{X},\mathbf{Y},t,a,b)$ is computable in classical
polynomial time, so it is a reduction from $\mathcal{L}$ to Problem~\ref{prblm:pcs}.
As $\mathcal{L}\in\BQP$ was arbitrary, Problem~\ref{prblm:pcs} is $\BQP$-hard, and
together with Theorem~\ref{thm:theta-z} it is $\BQP$-complete.
\end{proof}

Our \BQP-completeness result shows that learning quantities that are proportional to functions of the Pauli coefficients of the Hamiltonian is computationally hard. In the hard instances, the eigenphases of $\mathbf{Y}$ extend beyond $\pm\pi/2$, so the learned Hamiltonian $\widetilde{\mathbf{H}}_{\mathbf{Y}}$ is a reflected version of the principal-logarithm generator. The result therefore shows that the output of our learning algorithm already encodes \BQP-complete quantities. The hardness result does not require quantumly generated data, as the sparse oracles in our construction are completely specified by polynomial-size classical circuits.

This result has two implications for learning. First, it separates the quantum and classical complexity of learning from dynamics data. Given access to the data, our quantum algorithm decides Problem~\ref{prblm:pcs} with $\mathrm{poly}(n)$ queries and gates, even though the generator acts on a space of dimension $D = 2^n$. A classical algorithm that did the same in polynomial time would also decide every problem in \BQP, including the simulation of arbitrary polynomial-size quantum circuits, and the best known classical algorithms for such problems take time exponential in $n$. Unless $\mathsf{PromiseBPP} = \mathsf{PromiseBQP}$, no classical algorithm can therefore match the quantum algorithm, and under the standard belief that simulating general quantum circuits requires exponential classical time, the separation is exponential. Second, the separation does not come from the way the data are accessed. In many proposed quantum speedups for learning, the advantage relies on quantum access to the data, and it disappears once the classical algorithm is given comparable sampling access~\cite{tang2019quantum}. Here, every entry of $\mathbf{X}$ and $\mathbf{Y}$ is computed by a polynomial-size classical circuit, so a classical algorithm has at least the same access to the data as the quantum algorithm. The hardness comes entirely from extracting a property of the generator of a process that is easy to describe.

\section{General Linear Neural ODE learning Problem}
\label{sec:linear-learning}
We now consider the more general linear setting where the data is produced by non-unitary dynamical systems. Concretely, assume there exists a generator (normal matrix) $\mathbf{A}\in\mathbb{C}^{D\times D}$ such that for the evolution time $t>0$
\begin{equation}
\mathbf{y}_i = e^{\mathbf{A}t}\mathbf{x}_i,\qquad i=1,\dots,N,
\end{equation}
or in matrix form,
\begin{equation}
\mathbf{Y}= \mathbf{M}\mathbf{X},\quad\text{with }\mathbf{M}=e^{\mathbf{A}t}\in\mathbb C^{D\times D}.
\end{equation}
We are given data matrices $\mathbf{X},\mathbf{Y}\in\mathbb{R}^{D\times N}$ and wish to estimate $\mathbf{A}$ (or equivalently $\mathbf{M}$). Formally, the problem can be stated as follows:
\begin{problem}
\label{prblm:linear_ode_learning}
    Assume access to a dataset $\mathcal{D} = \{\mathbf{x}_i, \mathbf{y}_i\}_{i=1}^N$ where $\mathbf{x}_i, \mathbf{y}_i \in \mathbb{R}^D$, with $D = 2^n$ for an $n$-qubit system. Suppose the output is generated via
    \begin{equation}
        \mathbf{y}_i = \mathbf{M}\,\mathbf{x}_i, \qquad \mathbf{M} = e^{\mathbf{A}t},
    \end{equation}
    where the Generator Matrix takes the form
    \begin{equation}
        \mathbf{A} = \sum_{j=1}^{L} \theta_j \mathbf{P}_j,
    \end{equation}
    with $\mathbf{P}_j \in \{I, X, Y, Z\}^{\otimes n}$ being known $k$-local Pauli operators, and $\boldsymbol{\theta} = (\theta_1, \ldots, \theta_L)^\top \in \mathbb{C}^L$ being unknown \emph{complex} coefficients. The evolution time $t > 0$ is assumed to be known. Find an estimate $\hat{\boldsymbol{\theta}} \in \mathbb{C}^L$ of the coefficient vector $\boldsymbol{\theta}$ such that the empirical loss
    \begin{equation}
        \mathcal{L}(\boldsymbol{\theta}) = \frac{1}{N}\sum_{i=1}^{N} \left\|\mathbf{y}_i - e^{\mathbf{A}(\boldsymbol{\theta})\,t}\,\mathbf{x}_i\right\|_2^2
    \end{equation}
    is minimized.
\end{problem}

In contrast to the unitary Hamiltonian learning setting of Problem~\ref{prblm:unitary_learning}, the coefficients $\theta_j$ in Problem~\ref{prblm:linear_ode_learning} are allowed to be \emph{complex}. This is necessary because we no longer require $\mathbf{A}$ to be anit-Hermitian: the Pauli expansion $\mathbf{A} = \sum_j \theta_j \mathbf{P}_j$ with complex $\theta_j$ describes an arbitrary $D \times D$ matrix, so the parameter vector $\boldsymbol{\theta}$ encodes \emph{both} the Hermitian (dissipative) and anti-Hermitian (oscillatory) parts of the generator simultaneously. Writing $\theta_j = a_j + i b_j$ with $a_j, b_j \in \mathbb{R}$, we can decompose:
\begin{equation}
    \mathbf{A} \;=\; \underbrace{\sum_j a_j \mathbf{P}_j}_{=:\,\mathbf{A}_H \text{ (Hermitian)}} \;+\; i\underbrace{\sum_j b_j \mathbf{P}_j}_{=:\,\mathbf{A}_{aH}\text{ (also Hermitian)}},
\end{equation}
 The learning task therefore amounts to recovering $2L$ real parameters from the data. If we treat $\mathbf{M}$ as an unconstrained linear map (no orthogonality or unitarity constraint), the empirical risk minimization
\begin{equation}
\min_{\mathbf{M}}\ \|\mathbf{M}\mathbf{X}-\mathbf{Y}\|_F^2
\end{equation}
is a standard linear least-squares problem.

Let $\mathbf{X}^+$ denote the Moore--Penrose pseudoinverse of $\mathbf{X}$. The minimizer (with minimal Frobenius norm among all minimizers) is
\begin{equation}
\widehat{\mathbf{M}} \;=\; \mathbf{Y}\mathbf{X}^+.
\end{equation}
When $\mathbf{X}\mathbf{X}^\top$ is invertible (e.g. $\operatorname{rank}(\mathbf X)=D$ and $N\ge D$), the pseudoinverse simplifies to $\mathbf{X}^+ = \mathbf{X}^\dagger(\mathbf{X}\mathbf{X}^\dagger)^{-1}$ . In general, the matrix pseudo inverse of $\mathbf{X} = \mathbf{U}\mathbf{D}\mathbf{V}^*$ is given by: $\mathbf{X}^{+} = \mathbf{V}\mathbf{D}^{+}\mathbf{U}^*$. 
After computing the matrix $\widehat{\mathbf{M}}$, the generator $\mathbf{A}$ can be estimated by taking the matrix logarithm:
\begin{equation}
   \widehat{\mathbf{A}} = \log(\widehat{\mathbf{M}}) = \log(\mathbf{Y}\mathbf{X}^{+} )
\end{equation}
Therefore, for learning general linear ODEs, we need quantum primitives for computing the psuedo inverse of the matrix, and principle matrix logarithm from its corresponding block encodings. The construction of matrix pseudo inverse was discussed in \cite{gilyen2019quantum}. So, let us focus on the construction of block encoding of matrix logarithm from its corresponding matrix block encoding, for general square matrices. 

\begin{theorem}[Quantum Algorithm for Block Encoding General Matrix Logarithms]
\label{thm:matrixlog}
Let $\mathbf{M} \in \mathbb{C}^{N \times N}$ be a square matrix such that the real part of every eigenvalue of $\mathbf{M}$ is strictly positive, and let $\mathbf{U}(\mathbf{M})$ be an $(\alpha_{\mathbf{M}}, a, 0)$-block encoding of $\mathbf{M}$, and let $\mathbf{U}(\mathbf{M})^{\dagger}$ be its conjugate transpose. Define $\delta := \|\mathbf{M} - \mathbf{I}\|$ and $\kappa_{\max} := \sup_{t \in [0,1]} \kappa\bigl(t\mathbf{M} + (1-t)\mathbf{I}\bigr)$. Let $\alpha=\lambda_{\min}\bigl(\tfrac{\mathbf{M}+\mathbf{M}^*}{2}\bigr)>0$ and
$\beta=\|\mathbf{M}\|_2$. Set $\alpha'=\min(\alpha,1)$ and
$\kappa=(1+\max(\beta,1))/a$. Then, for any target precision $\varepsilon > 0$, there exists a quantum algorithm that outputs a $\bigl(2(\alpha_{\mathbf{M}} + 1)\kappa_{\max},\, a + \mathcal{O}(\log\log(\delta \kappa_{\max}/\varepsilon)),\, \varepsilon\bigr)$-block encoding of $\log(\mathbf{M})$ using
 \begin{equation}
        \mathcal{Q} \in \mathcal{O}\!\left( \alpha_{\mathbf{M}}\ \kappa^2\log\left(\frac{9\kappa}{\alpha'\varepsilon}\right) \log(\alpha_{\mathbf{M}} \kappa / \varepsilon) \right)
\end{equation}
queries to $\mathbf{U}(\mathbf{M})$ and $\mathbf{U}(\mathbf{M})^{\dagger}$.
\end{theorem}
\begin{proof}
    Recall that the matrix logarithm can be written as:
    \begin{equation}
        \log(\mathbf{M}) = (\mathbf{M} -\mathbf{I}) \int_0^1 [t(\mathbf{M -I}) + \mathbf{I}]^{-1} dt
    \end{equation}
    Our strategy is to implement this integral by constructing block encodings of the matrix difference$(\mathbf{M} -\mathbf{I})$, and multiplying it with a discrete sum approximating $\int_0^1 [t(\mathbf{M -I}) + \mathbf{I}]^{-1} dt$. Rather than discretizing via a Riemann sum, we use a high-order \emph{Gaussian quadrature rule}, which yields exponentially faster convergence in the number of nodes for analytic integrands.
    \begin{align}
        \int_0^1 [t(\mathbf{M -I}) + \mathbf{I}]^{-1} dt &\approx \sum_{k=1}^N w_k [t_k(\mathbf{M} - \mathbf{I}) + \mathbf{I}]^{-1} \\ \nonumber
        &= \sum_{k=1}^N w_k [t_k\mathbf{M} + (1-t_k)\mathbf{I}]^{-1} \\ \nonumber
        &= \sum_{k=1}^N w_k \mathbf{B}_k^{-1}
    \end{align}
    where $\{(t_k, w_k)\}_{k=1}^{N}$ are the nodes and weights of the $N$-point Gauss--Legendre quadrature rule on $[0,1]$, satisfying $w_k > 0$ and $\sum_k w_k = 1$.

    We can block encode $\mathbf{B}_k$, using a simple LCU circuit. Specifically, define the following Prep and Select Oracles:
    \begin{align}
        \mathbf{PREP}_k \ket{0} &= \sqrt{t_k}\ket{0} + \sqrt{1-t_k}\ket{1} \\ \nonumber
        \mathbf{SELECT} &= \ket{0}\bra{0} \otimes \mathbf{U}(\mathbf{M}) + \ket{1}\bra{1} \otimes \mathbf{U}(\mathbf{I})
    \end{align}
    Here, $\mathbf{U}(\mathbf{I})$ is a block encoding of the identity matrix, defined as:
    \begin{equation}
        \mathbf{U}(\mathbf{I}) = \begin{bmatrix}
            \frac{\mathbf{I}}{\alpha_{\mathbf{M}}} & \sqrt{\mathbf{I} - \frac{\mathbf{I}}{\alpha_{\mathbf{M}}^2}} \\
            \sqrt{\mathbf{I} - \frac{\mathbf{I}}{\alpha_{\mathbf{M}}^2}} & -\frac{\mathbf{I}}{\alpha_{\mathbf{M}}}
        \end{bmatrix}
    \end{equation}
    The rescaled block encoding of the identity matrix ensures a common block encoding factor for the sum, resulting in accurate block encoding of the matrix $\mathbf{B}_k$. The action of $\mathbf{PREP}_k^{\dagger} \cdot \mathbf{SELECT} \cdot \mathbf{PREP}_k$ block encodes the matrix $\mathbf{B}_k$.

    Next, we construct a block encoding of $\mathbf{B}_k^{-1}$ from the block encoding of $\mathbf{B}_k$. Since every eigenvalue of $\mathbf{M}$ has strictly positive real part, the convex combination $\mathbf{B}_k = t_k \mathbf{M} + (1-t_k)\mathbf{I}$ has all of its eigenvalues in the open right half-plane for every $t_k \in [0,1]$, and hence is invertible. Applying the Quantum Singular Value Transformation with an odd polynomial $P_{1/x}$ of degree $d_{\mathrm{inv}} = \mathcal{O}(\alpha\kappa_{\max} \log(\kappa_{\max}/\varepsilon_{\mathrm{inv}}))$ that approximates $1/x$ on the interval $[1/(\alpha\kappa_{\max}), 1]$ to precision $\varepsilon_{\mathrm{inv}}/\alpha$~\cite[Thm.~41, Cor.~69]{gilyen2019quantum}, we obtain a $(2\kappa_{\max},\, a_{\mathrm{B}}+3,\, \varepsilon_{\mathrm{inv}})$-block encoding $\mathbf{U}(\mathbf{B}_k^{-1})$ of $\mathbf{B}_k^{-1}$. Each construction of $\mathbf{U}(\mathbf{B}_k^{-1})$ uses
    \begin{equation}
        \mathcal{O}\bigl(\alpha_{\mathbf{M}} \kappa_{\max} \log(\kappa_{\max}/\varepsilon_{\mathrm{inv}})\bigr)
    \end{equation}
    queries to $\mathbf{U}(\mathbf{M})$ and $\mathbf{U}(\mathbf{M})^{\dagger}$.

    We now combine the $N$ block encodings $\{\mathbf{U}(\mathbf{B}_k^{-1})\}_{k=1}^{N}$ into a single block encoding of the weighted sum $\mathbf{S} := \sum_{k=1}^{N} w_k \mathbf{B}_k^{-1}$ using a second LCU circuit. Define the preparation and selection oracles
    \begin{align}
        \mathbf{PREP}_{\mathrm{LCU}} \ket{0}^{\otimes \lceil \log_2 N \rceil} &= \sum_{k=1}^{N} \sqrt{w_k} \ket{k}, \\
        \mathbf{SELECT}_{\mathrm{LCU}} &= \sum_{k=1}^{N} \ket{k}\bra{k} \otimes \mathbf{U}(\mathbf{B}_k^{-1}).
    \end{align}
    Since $\sum_k w_k = 1$, the PREP oracle is properly normalized. By the standard LCU lemma~\cite[Lem.~52]{gilyen2019quantum}, the circuit $\mathbf{PREP}_{\mathrm{LCU}}^{\dagger} \cdot \mathbf{SELECT}_{\mathrm{LCU}} \cdot \mathbf{PREP}_{\mathrm{LCU}}$ is a $(2\kappa_{\max},\, a_{\mathrm{B}} + 3 + \lceil \log_2 N \rceil,\, \varepsilon_{\mathrm{inv}})$-block encoding of $\mathbf{S}$, invoking each $\mathbf{U}(\mathbf{B}_k^{-1})$ exactly once in the \textbf{SELECT} step.

Next, we bound the quadrature error. Let
$\alpha=\lambda_{\min}\bigl(\tfrac{\mathbf{M}+\mathbf{M}^*}{2}\bigr)>0$ and
$\beta=\|\mathbf{M}\|_2$. Set $\alpha'=\min(\alpha,1)$ and
$\kappa=(1+\max(\beta,1))/\alpha'$.

We use the standard convergence theorem for Gauss-Legendre
quadrature~\cite[Thm.~19.3]{trefethen2019approximation}. If the integrand is analytic in
the Bernstein ellipse $E_\rho$ and bounded there by $M_\rho$, then the error on
$[0,1]$ is at most $\tfrac{32}{15}M_\rho\rho^{-2N}/(\rho^2-1)$. 

Choose $\rho=1+1/(4\kappa)$. For every $t$ inside this ellipse,
$\operatorname{Re}\bigl(v^*\mathbf{B}(t)v\bigr)\ge\tfrac{a}{2}\|v\|^2$ for all
$v$. Hence $\|\mathbf{B}(t)^{-1}\|\le 2/\alpha'$, so $M_\rho\le 2/\alpha'$. Since
$\rho^2-1\ge 1/(2\kappa)$ and $\rho^{-2N}\le e^{-N/(4\kappa)}$, we get:
\begin{equation}
    \label{eq:gauss-error}
    \Bigl\| \mathbf{S} - \int_0^1 \mathbf{B}(t)^{-1}\,dt \Bigr\|_2
    \le \frac{9\kappa}{\alpha'}\, e^{-N/(4\kappa)}.
\end{equation}
 Therefore, choosing
\[
    N \ge 4\kappa\log\left(\frac{9\kappa}{\alpha'\,\varepsilon}\right)
\]
ensures that the quadrature error is at most $\varepsilon$.

    Finally, we block-encode the product $(\mathbf{M} - \mathbf{I}) \mathbf{S}$. A block encoding of $\mathbf{M} - \mathbf{I}$ is obtained by a simple two-term LCU of $\mathbf{U}(\mathbf{M})$ and $-\mathbf{U}(\mathbf{I})$ with equal weights, yielding a $(\alpha_{\mathbf{M}} + 1,\, a + 1,\, 0)$-block encoding of $\mathbf{M} - \mathbf{I}$ at the cost of a single query to $\mathbf{U}(\mathbf{M})$. Applying the product lemma for block encodings~\cite[Lem.~53]{gilyen2019quantum} to $\mathbf{U}(\mathbf{M} - \mathbf{I})$ and $\mathbf{U}(\mathbf{S})$ yields a block encoding of $(\mathbf{M} - \mathbf{I}) \mathbf{S}$ with subnormalization
    \begin{equation}
        \beta = 2(\alpha_{\mathbf{M}} + 1) \kappa_{\max}
    \end{equation}
    and propagated error
    \begin{equation}
        \varepsilon_{\mathrm{prod}} \leq (\alpha_{\mathbf{M}} + 1) \cdot \varepsilon_{\mathrm{inv}}.
    \end{equation}
    Setting $\varepsilon_{\mathrm{inv}} = \varepsilon / (3(\alpha_{\mathbf{M}} + 1))$ makes $\varepsilon_{\mathrm{prod}} \leq \varepsilon / 3$. 

    Combining the quadrature error from~\eqref{eq:gauss-error} with the propagated product error via the triangle inequality,
    \begin{align}
        \bigl\| (\mathbf{M} - \mathbf{I})\mathbf{S} - \log(\mathbf{M}) \bigr\| &\leq \|\mathbf{M} - \mathbf{I}\| \cdot \Bigl\| \mathbf{S} - \int_0^1 \mathbf{B}(t)^{-1} dt \Bigr\| + \varepsilon_{\mathrm{prod}} \\
        &\leq \frac{\varepsilon}{12} + \frac{\varepsilon}{3} < \varepsilon,
    \end{align}
    so the final circuit is an $\varepsilon$-accurate block encoding of $\log(\mathbf{M})$ with subnormalization $\beta = 2(\alpha_{\mathbf{M}} + 1) \kappa_{\max}$.

    Each of the $N$ inversion circuits $\mathbf{U}(\mathbf{B}_k^{-1})$ costs $\mathcal{O}(\alpha_{\mathbf{M}} \kappa_{\max} \log(\kappa_{\max}/\varepsilon_{\mathrm{inv}}))$ queries to $\mathbf{U}(\mathbf{M})^{(\dagger)}$, and each is invoked once in the outer LCU. The final product with $\mathbf{U}(\mathbf{M} - \mathbf{I})$ adds $\mathcal{O}(1)$ additional queries. Substituting $N = \mathcal{O}( 4\kappa\log\left(\frac{9\kappa}{\alpha'\varepsilon}\right))$ and $\varepsilon_{\mathrm{inv}} = \Theta(\varepsilon / \alpha_{\mathbf{M}})$, the total query count is
    \begin{equation}
        \mathcal{Q} \in \mathcal{O}\!\left( \alpha_{\mathbf{M}}\, \kappa_{\max}\kappa \log\left(\frac{9\kappa}{\alpha'\varepsilon}\right) \log(\alpha_{\mathbf{M}} \kappa_{\max} / \varepsilon) \right)
    \end{equation}
    queries to $\mathbf{U}(\mathbf{A})$ and $\mathbf{U}(\mathbf{A})^{\dagger}$. Since $\kappa \geq \kappa_{\max}$, we can upper bound the query complexity:
    \begin{equation}
        \mathcal{Q} \in \mathcal{O}\!\left( \alpha_{\mathbf{M}}\ \kappa^2\log\left(\frac{9\kappa}{\alpha'\varepsilon}\right) \log(\alpha_{\mathbf{M}} \kappa / \varepsilon) \right)
    \end{equation}
    This completes the proof.
\end{proof}

\subsection{Resource State Preparation}

Now, we are in a position to introduce the learning algorithm for learning general linear ODEs. Our strategy here is to first block encode the empirical evolution operator and then apply the matrix logarithm to prepare a block encoding of the generator of the dynamics. Then, we prepare a resource state which encodes the Pauli coefficients of the generator. These Pauli coefficients can then be estimated using Shadow Tomography. 

\begin{algorithm}[t]
\caption{Learning the complex Pauli coefficients of a linear ODE (Theorem~\ref{thm:learn-linear-dynamics} and Lemma~\ref{lem:complex-readout})}
\label{alg:linear-ode}
\begin{algorithmic}[1]
\Require Block encodings $\mathbf{U}(\mathbf{X})$, $\mathbf{U}(\mathbf{Y})$ of the data matrices; evolution time $t$;
  Pauli strings $\{\mathbf{P}_j\}_{j=1}^{L}$; accuracy $\epsilon$; failure probability $\delta$
\Ensure Estimates $\hat\theta_j=\hat a_j+i\,\hat b_j$ of the coefficients of $\mathbf{A}=\sum_j\theta_j\mathbf{P}_j$
\Statex \textit{Stage 1: block-encode the generator (classical data $\to$ quantum operator)}
\State Block-encode the pseudoinverse $\mathbf{X}^{+}$ by QSVT 
\State Multiply with $\mathbf{U}(\mathbf{Y})$ to block-encode the empirical propagator $\widehat{\mathbf{M}}=\mathbf{Y}\mathbf{X}^{+}$
\State Apply the matrix logarithm (Theorem~\ref{thm:matrixlog}) to block-encode $\mathbf{A}/\alpha=\log(\widehat{\mathbf{M}})/(\alpha t)$ as $\mathbf{U}_{\mathbf{A}}$
\Statex \textit{Stage 2: prepare copies of the parameter resource state}
\Function{PrepareResourceState}{}
  \State Prepare $n$ Bell pairs $\ket{\phi}=D^{-1/2}\sum_i\ket{i}\ket{i}$ and an ancilla in $\ket{+}$
  \State Controlled on the ancilla being $\ket{0}$, apply $\mathbf{U}_{\mathbf{A}}$ to the first half of $\ket{\phi}$
  \State Measure the block-encoding flag qubits.
  \State \Return $\ket{\psi_A}=\beta^{-1}\bigl(\ket{0}(\tfrac{\mathbf{A}}{\alpha}\otimes\mathbf{I})\ket{\phi}+\ket{1}\ket{\phi}\bigr)$
\EndFunction
\Statex \textit{Stage 3: measure (classical shadows)}
\State $N_{\mathrm{sh}}\gets\widetilde{\mathcal{O}}\bigl(L/\epsilon^{2}\bigr)$
\For{$s=1,\ldots,N_{\mathrm{sh}}$}
  \State $\ket{\psi_A}\gets$ \Call{PrepareResourceState}{}
  \State Applying clifford shadows, measure every qubit and store the snapshot $\hat\rho_s$
\EndFor
\Statex \textit{Stage 4: classical post-processing (Lemma~\ref{lem:complex-readout})}
\State $\hat p_1\gets\operatorname{MedianOfMeans}\bigl(\{\mathrm{Tr}[(\ket{1}\bra{1}\otimes\mathbf{I})\hat\rho_s]\}_s\bigr)$ 
\State $\hat\gamma\gets\alpha/\hat p_1$ 
\For{$j=1,\ldots,M$}
  \State $\hat r_j\gets\operatorname{MedianOfMeans}\bigl(\{\mathrm{Tr}[\mathbf{O}_j^{\mathrm{Re}}\hat\rho_s]\}_s\bigr)$, \quad $\hat m_j\gets\operatorname{MedianOfMeans}\bigl(\{\mathrm{Tr}[\mathbf{O}_j^{\mathrm{Im}}\hat\rho_s]\}_s\bigr)$
  \State $\hat a_j\gets\hat\gamma\,\hat r_j$, \quad $\hat b_j\gets-\hat\gamma\,\hat m_j$, \quad $\hat\theta_j\gets\hat a_j+i\,\hat b_j$
\EndFor
\State \Return $\{\hat\theta_j\}_{j=1}^{M}$
\end{algorithmic}
\end{algorithm}

\begin{theorem}[Quantum algorithm for preparing the parameter resource state of a linear ODE]
\label{thm:learn-linear-dynamics}
Let $\dot{\mathbf{x}} = \mathbf{A}\mathbf{x}$ be a linear ODE with unknown generator $\mathbf{A} \in \mathbb{C}^{D \times D}$, $D = 2^{n}$, expanded in a known Pauli basis as $\mathbf{A} = \sum_{i=1}^{L} \theta_i \mathbf{A}_i$.
Let $\mathcal{D} = \{(\mathbf{x}_i, \mathbf{y}_i)\}_{i=1}^{K}$ be a dataset with $\mathbf{y}_i = e^{\mathbf{A}t}\mathbf{x}_i$ for a known $t > 0$, and let $\mathbf{X} = [\mathbf{x}_1, \ldots, \mathbf{x}_K]$ and $\mathbf{Y} = [\mathbf{y}_1, \ldots, \mathbf{y}_K]$.
Assume (controlled) query access to an $(\alpha_{\mathbf{X}}, a_{\mathbf{X}}, 0)$-block encoding $\mathbf{U}(\mathbf{X})$ of $\mathbf{X}$, an $(\alpha_{\mathbf{Y}}, a_{\mathbf{Y}}, 0)$-block encoding $\mathbf{U}(\mathbf{Y})$ of $\mathbf{Y}$, and their conjugate transposes.
Write $\mathbf{M} := e^{\mathbf{A}t}$ and assume:
\begin{enumerate}
  \item $\operatorname{rank}(\mathbf{X}) = D$ 
  \item every eigenvalue $\lambda$ of $\mathbf{A}$ satisfies $t\,\lvert\operatorname{Im}\lambda\rvert < \pi$, so that the principal logarithm satisfies $\log \mathbf{M} = t\mathbf{A}$;
  \item the Hermitian part of $\mathbf{M}$ is positive definite, $\lambda_{\min}\!\bigl(\tfrac{\mathbf{M} + \mathbf{M}^{\dagger}}{2}\bigr) > 0$.
\end{enumerate}
Define
\begin{gather*}
  \kappa_{\mathbf{X}} = \frac{\alpha_{\mathbf{X}}}{\sigma_{\min}(\mathbf{X})}, \qquad
  \alpha_{\widehat{\mathbf{M}}} = \frac{2\alpha_{\mathbf{Y}}}{\sigma_{\min}(\mathbf{X})}, \qquad
  \mu \in  \lambda_{\min}\!\bigl(\tfrac{\mathbf{M} + \mathbf{M}^{\dagger}}{2}\bigr), \\
  \kappa_{L} = \frac{\|\mathbf{M}\|}{\mu}, \qquad
  \kappa_{\max} = \sup_{s \in [0,1]} \kappa\bigl(s\mathbf{M} + (1-s)\mathbf{I}\bigr), \\
  \widetilde{\kappa}_{\max} = \sup_{\mathbf{Z} :\, \|\mathbf{Z} - \mathbf{M}\| \leq \mu/2}\;\; \sup_{s \in [0,1]} \kappa\bigl(s\mathbf{Z} + (1-s)\mathbf{I}\bigr), \qquad
  \alpha_{\log} = 2(\alpha_{\widehat{\mathbf{M}}} + 1)\,\widetilde{\kappa}_{\max},
\end{gather*}
where $\sigma_{\min}(\mathbf{X})$ is the smallest nonzero singular value of $\mathbf{X}$. 
Let $\ket{\phi} := D^{-1/2}\sum_{j=1}^{D}\ket{j}\ket{j}$, and let $\widetilde{\mathbf{A}}$ be the estimate of the generator that the algorithm block-encodes. Define the parameter resource state
\begin{equation}
  \ket{\psi_{\widetilde{\mathbf{A}}}} := \frac{1}{\beta_{\widetilde{\mathbf{A}}}}\Bigl( \ket{0}\Bigl(\frac{t\widetilde{\mathbf{A}}}{\alpha_{\log}} \otimes \mathbf{I}\Bigr)\ket{\phi} + \ket{1}\ket{\phi} \Bigr),
  \qquad
  \beta_{\widetilde{\mathbf{A}}} := \sqrt{1 + \frac{t^{2}\,\|\widetilde{\mathbf{A}}\|_F^{2}}{\alpha_{\log}^{2}\, D}},
\end{equation}
and let $\ket{\psi_{\mathbf{A}}}$ and $\beta_{\mathbf{A}}$ denote the same expressions with $\widetilde{\mathbf{A}}$ replaced by the true generator $\mathbf{A}$.
Then, for any $\varepsilon \in (0,1)$, there exists a quantum algorithm that, with success probability at least $1/2$ per attempt, prepares $\ket{\psi_{\widetilde{\mathbf{A}}}}$, which satisfies $\bigl\|\ket{\psi_{\widetilde{\mathbf{A}}}} - \ket{\psi_{\mathbf{A}}}\bigr\| \leq \varepsilon$. Each attempt uses
\begin{align}
  \mathcal{Q}_{\mathbf{Y}} &= \mathcal{O}\!\left( \alpha_{\widehat{\mathbf{M}}}\,\kappa_L^{2}\, \log\!\Bigl(\frac{\kappa_L}{\mu\varepsilon}\Bigr) \log\!\Bigl(\frac{\alpha_{\widehat{\mathbf{M}}}\,\kappa_L}{\varepsilon}\Bigr) \right)
  \quad \text{queries to } \mathbf{U}(\mathbf{Y}) \text{ and } \mathbf{U}(\mathbf{Y})^{\dagger}, \\
  \mathcal{Q}_{\mathbf{X}} &= \mathcal{O}\!\left( \mathcal{Q}_{\mathbf{Y}}\; \kappa_{\mathbf{X}} \log\!\Bigl(\frac{\kappa_{\mathbf{X}}\,\alpha_{\widehat{\mathbf{M}}}}{\mu\varepsilon}\Bigr) \right)
  \quad \text{queries to } \mathbf{U}(\mathbf{X}) \text{ and } \mathbf{U}(\mathbf{X})^{\dagger},
\end{align}
and $a_{\mathbf{X}} + a_{\mathbf{Y}} + 2 + \mathcal{O}\bigl(\log\log(\delta\kappa_{\max}/\varepsilon)\bigr)$ ancilla qubits, where $\delta := \|\mathbf{M} - \mathbf{I}\|$.
\end{theorem}

\begin{proof}
The algorithm proceeds in four stages. First, we block-encode the empirical evolution operator $\widehat{\mathbf{M}} = \mathbf{Y} \mathbf{X}^{+}$ via QSVT-based pseudoinverse and product. Then, we extract the generator $\widehat{\mathbf{A}}t = \log \widehat{\mathbf{M}}$ via the integral-representation matrix logarithm using Theorem~\ref{thm:matrixlog}. Finally, we prepare the pseudo-Choi state of $\widehat{\mathbf{A}}$ by applying the block encoding of the generator on a pure state. 

To block-encode the pseudo inverse of the matrix $\mathbf{X}$, $\mathbf{X}^{+}$, we apply~\cite[Thm.~41]{gilyen2019quantum}, with an odd polynomial of degree $\mathcal{O}\bigl(\kappa_{\mathbf{X}} \log(\kappa_{\mathbf{X}}/\varepsilon_{+})\bigr)$ that approximates $\frac{1}{2\kappa_{\mathbf{X}} x}$ to accuracy $\varepsilon_{+}$ on $[1/\kappa_{\mathbf{X}},\, 1]$. This yields an $( \frac{2}{\sigma_{\min}(\mathbf{X})},\;\; a_{\mathbf{X}} + 1,\;\; \frac{2\varepsilon_{+}}{\sigma_{\min}(\mathbf{X})} )$ block encoding $\mathbf{U}(\mathbf{X}^{+})$ of the Moore--Penrose pseudoinverse with parameters using :
\begin{equation}
    \mathcal{O}\bigl(\kappa_{\mathbf{X}} \log(\kappa_{\mathbf{X}}/\varepsilon_{+})\bigr)
\end{equation}
calls to $\mathbf{U}(\mathbf{X})$ and $\mathbf{U}(\mathbf{X})^{\dagger}$.
By the product lemma~\cite[Lem.~53]{gilyen2019quantum}, $\mathbf{U}(\widehat{\mathbf{M}}) := \bigl(\mathbf{I} \otimes \mathbf{U}(\mathbf{Y})\bigr)\bigl(\mathbf{I} \otimes \mathbf{U}(\mathbf{X}^{+})\bigr)$ is a block encoding of $\mathbf{M}$ with subnormalization $\alpha_{\mathbf{Y}} \cdot 2/\sigma_{\min}(\mathbf{X}) = \alpha_{\widehat{\mathbf{M}}}$, $a_{\mathbf{X}} + a_{\mathbf{Y}} + 1$ ancillas, and error
\[
  \alpha_{\mathbf{Y}} \cdot \frac{2\varepsilon_{+}}{\sigma_{\min}(\mathbf{X})} + \frac{2}{\sigma_{\min}(\mathbf{X})} \cdot 0 = \alpha_{\widehat{\mathbf{M}}}\,\varepsilon_{+} =\varepsilon_{\widetilde{\mathbf{M}}}
\]
since $\mathbf{U}(\mathbf{Y})$ is exact. Each use of $\mathbf{U}(\widehat{\mathbf{M}})$ (or its inverse) costs one query to $\mathbf{U}(\mathbf{Y})^{(\dagger)}$ and $\mathcal{O}\bigl(\kappa_{\mathbf{X}} \log(\kappa_{\mathbf{X}}/\varepsilon_{+})\bigr)$ queries to $\mathbf{U}(\mathbf{X})^{(\dagger)}$.

Now, we choose $\varepsilon_{+}$ so that $\varepsilon_{\widetilde{\mathbf{M}}} \leq \mu/2$, and check that $\widetilde{\mathbf{M}}$ satisfies the hypotheses of Theorem~\ref{thm:matrixlog} with parameters within constant factors of those of $\mathbf{M}$.

By Weyl's inequality, $\lambda_{\min}\bigl(\tfrac{\widetilde{\mathbf{M}} + \widetilde{\mathbf{M}}^{\dagger}}{2}\bigr) \geq \lambda_{\min}\bigl(\tfrac{\mathbf{M} + \mathbf{M}^{\dagger}}{2}\bigr) - \varepsilon_{\widetilde{\mathbf{M}}} \geq \mu - \mu/2 = \mu/2 > 0$, so every eigenvalue of $\widetilde{\mathbf{M}}$ has strictly positive real part and $\min\bigl(\lambda_{\min}(\tfrac{\widetilde{\mathbf{M}} + \widetilde{\mathbf{M}}^{\dagger}}{2}), 1\bigr) \geq \mu/2$.
Also $\|\widetilde{\mathbf{M}}\| \leq \|\mathbf{M}\| + 1/2$, so the condition-number parameter of Theorem~\ref{thm:matrixlog} for $\widetilde{\mathbf{M}}$ is at most $3\kappa_L$.
Finally, $\widetilde{\mathbf{M}}$ lies within distance $\mu/2$ of $\mathbf{M}$, so by definition $\sup_{s \in [0,1]} \kappa\bigl(s\widetilde{\mathbf{M}} + (1-s)\mathbf{I}\bigr) \leq \widetilde{\kappa}_{\max}$. To see that $\widetilde{\kappa}_{\max} \leq 3\kappa_{\max}$, take any $\mathbf{Z}$ with $\|\mathbf{Z} - \mathbf{M}\| \leq \mu/2$ and any $s \in [0,1]$. The Hermitian part of $s\mathbf{M} + (1-s)\mathbf{I}$ is at least $s\mu + (1-s) \geq \mu$, so $\sigma_{\min}\bigl(s\mathbf{M} + (1-s)\mathbf{I}\bigr) \geq \mu$. Adding $s(\mathbf{Z} - \mathbf{M})$, of norm at most $\mu/2$, at most halves the smallest singular value and increases the largest by at most $\mu/2 \leq \sigma_{\min}\bigl(s\mathbf{M} + (1-s)\mathbf{I}\bigr)/2$, so the condition number grows by at most a factor $3$.

Applying Theorem~\ref{thm:matrixlog} to $\mathbf{U}(\widehat{\mathbf{M}})$ with target precision $\varepsilon_{L}$, using $\widetilde{\kappa}_{\max}$ as the upper bound on the condition number along the path from $\mathbf{I}$ to $\widetilde{\mathbf{M}}$, therefore yields a block encoding $\mathbf{U}_{\log}$ of $\log\widetilde{\mathbf{M}}$ with subnormalization $\alpha_{\log}$, error $\varepsilon_{L}$, and $a_{\mathbf{X}} + a_{\mathbf{Y}} + 1 + \mathcal{O}\bigl(\log\log(\delta\kappa_{\max}/\varepsilon_{L})\bigr)$ ancillas, using
\[
  \mathcal{O}\!\left( \alpha_{\widehat{\mathbf{M}}}\,\kappa_L^{2} \log\!\Bigl(\frac{\kappa_L}{\mu\varepsilon_{L}}\Bigr) \log\!\Bigl(\frac{\alpha_{\widehat{\mathbf{M}}}\,\kappa_L}{\varepsilon_{L}}\Bigr) \right)
\]
queries to $\mathbf{U}(\widehat{\mathbf{M}})$ and $\mathbf{U}(\widehat{\mathbf{M}})^{\dagger}$.

Next we bound how far $\log\widetilde{\mathbf{M}}$ is from $\log\mathbf{M} = t\mathbf{A}$ (assumption~(ii)).
For a matrix $\mathbf{Z}$ with no eigenvalues on $(-\infty, 0]$, the principal logarithm has the integral representation
\[
  \log\mathbf{Z} = \int_{0}^{1} (\mathbf{Z} - \mathbf{I})\bigl(\mathbf{I} + s(\mathbf{Z} - \mathbf{I})\bigr)^{-1} ds
  = \int_{0}^{1} \frac{1}{s}\Bigl[ \mathbf{I} - \bigl(\mathbf{I} + s(\mathbf{Z} - \mathbf{I})\bigr)^{-1} \Bigr] ds.
\]
Subtracting this expression for $\mathbf{Z} = \mathbf{M}$ from the one for $\mathbf{Z} = \widetilde{\mathbf{M}}$, the identity terms cancel, and the two inverses differ by
\[
  \bigl(\mathbf{I} + s(\mathbf{M} - \mathbf{I})\bigr)^{-1} - \bigl(\mathbf{I} + s(\widetilde{\mathbf{M}} - \mathbf{I})\bigr)^{-1}
  = \bigl(\mathbf{I} + s(\widetilde{\mathbf{M}} - \mathbf{I})\bigr)^{-1}\, s(\widetilde{\mathbf{M}} - \mathbf{M})\, \bigl(\mathbf{I} + s(\mathbf{M} - \mathbf{I})\bigr)^{-1},
\]
The factor $s$ cancels the $1/s$ in the integrand, which gives
\[
  \log\widetilde{\mathbf{M}} - \log\mathbf{M}
  = \int_{0}^{1} \bigl(\mathbf{I} + s(\widetilde{\mathbf{M}} - \mathbf{I})\bigr)^{-1}\,(\widetilde{\mathbf{M}} - \mathbf{M})\,\bigl(\mathbf{I} + s(\mathbf{M} - \mathbf{I})\bigr)^{-1} ds.
\]
The norm of an inverse is at most the reciprocal of the smallest eigenvalue of the Hermitian part. That eigenvalue is at least $\mu$ for $\mathbf{I} + s(\mathbf{M} - \mathbf{I})$ and at least $\mu/2$ for $\mathbf{I} + s(\widetilde{\mathbf{M}} - \mathbf{I})$, so
\[
  \bigl\|\log\widetilde{\mathbf{M}} - t\mathbf{A}\bigr\|
  \leq \frac{2}{\mu} \cdot \varepsilon_{\widetilde{\mathbf{M}}} \cdot \frac{1}{\mu}
  = \frac{2\,\varepsilon_{\widetilde{\mathbf{M}}}}{\mu^{2}}.
\]
We define the estimate $\widetilde{\mathbf{A}}$ of the generator by the block that $\mathbf{U}_{\log}$ actually encodes,
\[
  \left(\bra{0} \otimes \mathbf{I}\right)\mathbf{U}_{\log}\left(\ket{0} \otimes \mathbf{I}\right) = \frac{t\widetilde{\mathbf{A}}}{\alpha_{\log}},
\]
 The evolution time $t$ appears because $\mathbf{U}_{\log}$ encodes $\log\mathbf{M} = t\mathbf{A}$, not $\mathbf{A}$. Since this is the top-left block of a unitary, $\|t\widetilde{\mathbf{A}}\| \leq \alpha_{\log}$. By the triangle inequality,
\begin{equation}
  t\,\bigl\|\widetilde{\mathbf{A}} - \mathbf{A}\bigr\|
  \leq \bigl\|t\widetilde{\mathbf{A}} - \log\widetilde{\mathbf{M}}\bigr\| + \bigl\|\log\widetilde{\mathbf{M}} - t\mathbf{A}\bigr\|
  \leq \varepsilon_{L} + \frac{2\,\varepsilon_{\widetilde{\mathbf{M}}}}{\mu^{2}}.
\end{equation}

Now, we prepare a resource state encoding the generator $\widetilde{\mathbf{A}}$. 

Let $\ket{\phi} = \frac{1}{\sqrt{D}}\sum_{i=1}^{D} \ket{i}\ket{i}$ be the maximally entangled state on $2\log(D)$ qubits, which can be prepared with $\mathcal{O}(\log D)$ Hadamard and CNOT gates and no oracle queries. Initialize a control qubit, the $a$ block-encoding ancillas, and the $2\log(D)$-qubit system register, and apply a Hadamard to the control qubit:
\begin{align}
    \ket{0}\ket{0}^{\otimes a}\ket{\phi} \xrightarrow{\mathbf{H}_{\mathrm{had}} \otimes \mathbf{I}^{\otimes a} \otimes \mathbf{I}^{\otimes 2\log(D)}}
    \frac{1}{\sqrt{2}} \left( \ket{0}\ket{0}^{\otimes a}\ket{\phi} + \ket{1}\ket{0}^{\otimes a}\ket{\phi} \right).
\end{align}
Next, apply $\mathbf{U}_{\log}$ to the ancillas and the first $\log(D)$ qubits of the system register, controlled on the control qubit being $\ket{0}$:
\begin{align}
    \xrightarrow{\ket{0}\bra{0} \otimes \mathbf{U}_{\log} \otimes \mathbf{I}^{\otimes \log(D)} \,+\, \ket{1}\bra{1} \otimes \mathbf{I}}
    \frac{1}{\sqrt{2}} \left( \ket{0}\left(\mathbf{U}_{\log} \otimes \mathbf{I}\right)\left(\ket{0}^{\otimes a}\ket{\phi}\right) + \ket{1}\ket{0}^{\otimes a}\ket{\phi} \right).
\end{align}
Measuring the ancillas of $\mathbf{U}_{\log}$ and post-selecting on $\ket{0}$ leaves the system in the (unnormalized) state
\[
  \frac{1}{\sqrt{2}}\Bigl( \ket{0}\Bigl(\frac{t\widetilde{\mathbf{A}}}{\alpha_{\log}} \otimes \mathbf{I}\Bigr)\ket{\phi} + \ket{1}\ket{\phi} \Bigr).
\]
Since $\bra{\phi}(\mathbf{C} \otimes \mathbf{I})\ket{\phi} = \operatorname{Tr}(\mathbf{C})/D$ for any $D \times D$ matrix $\mathbf{C}$, its squared norm, which is the success probability, is
\[
  p_{\mathrm{succ}}
  = \frac{1}{2}\left( 1 + \frac{t^{2}\operatorname{Tr}\bigl(\widetilde{\mathbf{A}}^{\dagger}\widetilde{\mathbf{A}}\bigr)}{\alpha_{\log}^{2} D} \right)
  = \frac{1}{2}\left( 1 + \frac{t^{2}\|\widetilde{\mathbf{A}}\|_F^{2}}{\alpha_{\log}^{2} D} \right)
  = \frac{\beta_{\widetilde{\mathbf{A}}}^{2}}{2}
  \;\geq\; \frac{1}{2},
\]
and $p_{\mathrm{succ}} \leq 1$ because $t^{2}\|\widetilde{\mathbf{A}}\|_F^{2} \leq D\|t\widetilde{\mathbf{A}}\|^{2} \leq D\alpha_{\log}^{2}$.
Conditioned on success, the state is exactly $\ket{\psi_{\widetilde{\mathbf{A}}}}$.

We now bound the error. The unnormalized states $\beta_{\widetilde{\mathbf{A}}}\ket{\psi_{\widetilde{\mathbf{A}}}}$ and $\beta_{\mathbf{A}}\ket{\psi_{\mathbf{A}}}$ differ only in the first term, so
\[
  \bigl\| \beta_{\widetilde{\mathbf{A}}}\ket{\psi_{\widetilde{\mathbf{A}}}} - \beta_{\mathbf{A}}\ket{\psi_{\mathbf{A}}} \bigr\|
  = \Bigl\| \Bigl(\frac{t(\widetilde{\mathbf{A}} - \mathbf{A})}{\alpha_{\log}} \otimes \mathbf{I}\Bigr)\ket{\phi} \Bigr\|
  = \frac{t\,\|\widetilde{\mathbf{A}} - \mathbf{A}\|_F}{\alpha_{\log}\sqrt{D}}
  \leq \frac{t\,\|\widetilde{\mathbf{A}} - \mathbf{A}\|}{\alpha_{\log}}.
\]
For nonzero vectors, $\bigl\|\mathbf{u}/\|\mathbf{u}\| - \mathbf{w}/\|\mathbf{w}\|\bigr\| \leq 2\|\mathbf{u} - \mathbf{w}\|/\|\mathbf{w}\|$. Applying this with $\|\beta_{\mathbf{A}}\ket{\psi_{\mathbf{A}}}\| = \beta_{\mathbf{A}} \geq 1$ and the bound on $t\|\widetilde{\mathbf{A}} - \mathbf{A}\|$ above gives
\[
  \bigl\|\ket{\psi_{\widetilde{\mathbf{A}}}} - \ket{\psi_{\mathbf{A}}}\bigr\|
  \leq \frac{2t\,\|\widetilde{\mathbf{A}} - \mathbf{A}\|}{\alpha_{\log}}
  \leq \frac{2}{\alpha_{\log}}\Bigl( \varepsilon_{L} + \frac{2\,\varepsilon_{\widetilde{\mathbf{M}}}}{\mu^{2}} \Bigr).
\]
Choosing
\[
  \varepsilon_{L} = \frac{\alpha_{\log}\,\varepsilon}{4},
  \qquad
  \varepsilon_{+} = \min\Bigl\{ \frac{\mu}{2\alpha_{\widehat{\mathbf{M}}}},\; \frac{\mu^{2}\alpha_{\log}\,\varepsilon}{8\,\alpha_{\widehat{\mathbf{M}}}} \Bigr\},
  \quad\text{i.e.}\quad
  \varepsilon_{\widetilde{\mathbf{M}}} = \min\Bigl\{ \frac{\mu}{2},\; \frac{\mu^{2}\alpha_{\log}\,\varepsilon}{8} \Bigr\},
\]
makes each of the two terms at most $\varepsilon/2$, so $\bigl\|\ket{\psi_{\widetilde{\mathbf{A}}}} - \ket{\psi_{\mathbf{A}}}\bigr\| \leq \varepsilon$, and also satisfies the earlier requirement $\varepsilon_{\widetilde{\mathbf{M}}} \leq \mu/2$.

Finally, we count queries. Each attempt uses one controlled $\mathbf{U}_{\log}$. Since $\alpha_{\log} \geq 2$, we have $1/\varepsilon_{L} \leq 2/\varepsilon$, so $\mathbf{U}_{\log}$ uses
\[
  \mathcal{O}\!\left( \alpha_{\widehat{\mathbf{M}}}\,\kappa_L^{2} \log\!\Bigl(\frac{\kappa_L}{\mu\varepsilon}\Bigr) \log\!\Bigl(\frac{\alpha_{\widehat{\mathbf{M}}}\,\kappa_L}{\varepsilon}\Bigr) \right)
\]
uses of $\mathbf{U}(\widehat{\mathbf{M}})^{(\dagger)}$, each costing one query to $\mathbf{U}(\mathbf{Y})^{(\dagger)}$; this is $\mathcal{Q}_{\mathbf{Y}}$.
Since $\alpha_{\log} \geq 2\alpha_{\widehat{\mathbf{M}}}$, we have $1/\varepsilon_{+} \leq \max\{2\alpha_{\widehat{\mathbf{M}}}/\mu,\, 4/(\mu^{2}\varepsilon)\}$, so each use of $\mathbf{U}(\widehat{\mathbf{M}})^{(\dagger)}$ costs $\mathcal{O}\bigl(\kappa_{\mathbf{X}}\log(\kappa_{\mathbf{X}}\alpha_{\widehat{\mathbf{M}}}/(\mu\varepsilon))\bigr)$ queries to $\mathbf{U}(\mathbf{X})^{(\dagger)}$, which gives $\mathcal{Q}_{\mathbf{X}}$.
The ancillas are those of $\mathbf{U}_{\log}$ plus the control qubit, $a_{\mathbf{X}} + a_{\mathbf{Y}} + 2 + \mathcal{O}\bigl(\log\log(\delta\kappa_{\max}/\varepsilon)\bigr)$ in total, which proves the theorem.
\end{proof}

\subsection{Extracting Complex Pauli Coefficients}
\label{sec:linear-tomography}

From the pseudo choi state of the gnerator, we can estimate the pauli coefficients just like we did for the unitary learning problem. Unlike the unitary learning problem,  the coefficients $\theta_j \in \mathbb{C}$ in Problem~\ref{prblm:linear_ode_learning} are complex, so we cannot simply reuse the Hermitian-observable in the previous section. Writing $\theta_j = a_j + i b_j$, we read out $a_j$ and $b_j$ separately by introducing the two Hermitian observables

\begin{align}
\label{eq:obs-linear}
    \mathbf{O}_j^{\mathrm{Re}} &:= \tfrac{1}{2}\Big(\ket{0}\bra{1}\otimes(\mathbf{P}_j\otimes\mathbf{I})\ket{\phi}\bra{\phi}
      +\ket{1}\bra{0}\otimes\ket{\phi}\bra{\phi}(\mathbf{P}_j\otimes\mathbf{I})\Big),\\
    \mathbf{O}_j^{\mathrm{Im}} &:= \tfrac{1}{2i}\Big(\ket{0}\bra{1}\otimes(\mathbf{P}_j\otimes\mathbf{I})\ket{\phi}\bra{\phi}
      -\ket{1}\bra{0}\otimes\ket{\phi}\bra{\phi}(\mathbf{P}_j\otimes\mathbf{I})\Big).
\end{align}

\begin{lemma}[Recovery of complex Pauli coefficients]
\label{lem:complex-readout}
Let $\ket{\psi_A}$ be the parameter resource state from Theorem~\ref{thm:learn-linear-dynamics},
and let $\mathbf{O}_j^{\mathrm{Re}}, \mathbf{O}_j^{\mathrm{Im}}$ be the Hermitian observables
defined in Eq~\ref{eq:obs-linear}. Then
\begin{equation}
    a_j \;=\; \gamma\, \bra{\psi_A} \mathbf{O}_j^{\mathrm{Re}} \ket{\psi_A},
    \qquad
    b_j \;=\; -\gamma\, \bra{\psi_A} \mathbf{O}_j^{\mathrm{Im}} \ket{\psi_A},
    \qquad
    \gamma=\alpha\beta^{2},
\end{equation}

\end{lemma}

\begin{proof}
 For any operator $\mathbf{M}$ on
$n$ qubits, $\ket{\phi}=D^{-1/2}\sum_i\ket{i}\ket{i}$ satisfies
\begin{align}
    \bra{\phi}(\mathbf{M}\otimes\mathbf{I})\ket{\phi}
    =\frac{1}{D}\sum_{i,i'}\bra{i}\mathbf{M}\ket{i'}\braket{i}{i'}
    =\frac{1}{D}\,\mathrm{Tr}(\mathbf{M}),
\end{align}
and, by orthogonality of Pauli strings, $\mathrm{Tr}(\mathbf{P}_i\mathbf{P}_j)=D\,\delta_{ij}$, so
\begin{align}
    \mathrm{Tr}\bigl(\mathbf{A}^{\dagger}\mathbf{P}_j\bigr)
    =\sum_{i=1}^{L}\bar\theta_i\,\mathrm{Tr}(\mathbf{P}_i\mathbf{P}_j)
    =D\,\bar\theta_j .
\end{align}

 The two terms of $\ket{\psi_A}$ are orthogonal on the ancilla,
so
\begin{align}
    \bra{\psi_A}\bigl(\ket{1}\bra{1}\otimes\mathbf{I}\bigr)\ket{\psi_A}
    =\frac{\braket{\phi}{\phi}}{\beta^{2}}
    =\frac{1}{\beta^{2}} .
\end{align}

Further, note that:
\begin{align}
    \bra{\psi_A}\Bigl(\ket{0}\bra{1}\otimes(\mathbf{P}_j\otimes\mathbf{I})\ket{\phi}\bra{\phi}\Bigr)\ket{\psi_A}
    &=\frac{1}{\beta^{2}}\,\bra{\phi}\Bigl(\frac{\mathbf{A}}{\alpha}\otimes\mathbf{I}\Bigr)^{\dagger}
      (\mathbf{P}_j\otimes\mathbf{I})\ket{\phi}\,\braket{\phi}{\phi}\\
    &=\frac{1}{\alpha\beta^{2}}\,\bra{\phi}\bigl(\mathbf{A}^{\dagger}\mathbf{P}_j\otimes\mathbf{I}\bigr)\ket{\phi}\\
    &=\frac{1}{\alpha\beta^{2}D}\,\mathrm{Tr}\bigl(\mathbf{A}^{\dagger}\mathbf{P}_j\bigr)\\
    &=\frac{\bar\theta_j}{\alpha\beta^{2}},
\end{align}
using that $\alpha>0$ is real, $\braket{\phi}{\phi}=1$.
Therefore, 
\begin{align}
    \bra{\psi_A}\mathbf{O}_j^{\mathrm{Re}}\ket{\psi_A}
    &=\frac{a_j}{\alpha\beta^{2}},\\
    \bra{\psi_A}\mathbf{O}_j^{\mathrm{Im}}\ket{\psi_A}
    &=-\frac{b_j}{\alpha\beta^{2}},
\end{align}
where $\theta_j=a_j+i\,b_j$. Multiplying by $\gamma=\alpha\beta^{2}$ gives the stated identities,
and both observables are Hermitian by construction.
\end{proof}

With Lemma~\ref{lem:complex-readout} in hand, the complex coefficient learning problem reduces to estimating $2M$ real expectation values, which can be done with either shadow tomography or quantum mean estimation techniques. Shadow Tomography methods require a lower number of qubits when compared to mean estimation based techniques. 

\begin{theorem}[Shadow tomography for linear ODE learning]
\label{thm:linear-shadow}
Let $0<\delta_s<1$ be the target probability of failure. There exists a quantum algorithm which solves Problem~\ref{prblm:linear_ode_learning} using
\begin{equation}
  \mathcal{O}\!\left( \frac{\alpha_{\log}^{2}\,\beta_{\widetilde{\mathbf{A}}}^{4}\log(L/\delta_s)}{t^{2}\varepsilon^{2}}\;
  \alpha_{\widehat{\mathbf{M}}}\,\kappa_L^{2}\, \log^{2}\!\Bigl(\frac{\alpha_{\widehat{\mathbf{M}}}\,\kappa_L\,\alpha_{\log}}{\mu\, t\,\varepsilon}\Bigr) \right)
\end{equation}
queries to $\mathbf{U}(\mathbf{Y})$ and $\mathbf{U}(\mathbf{Y})^{\dagger}$, and
\begin{equation}
  \mathcal{O}\!\left( \frac{\alpha_{\log}^{2}\,\beta_{\widetilde{\mathbf{A}}}^{4}\log(L/\delta_s)}{t^{2}\varepsilon^{2}}\;
  \alpha_{\widehat{\mathbf{M}}}\,\kappa_L^{2}\,\kappa_{\mathbf{X}}\, \log^{3}\!\Bigl(\frac{\kappa_{\mathbf{X}}\,\alpha_{\widehat{\mathbf{M}}}\,\kappa_L\,\alpha_{\log}}{\mu\, t\,\varepsilon}\Bigr) \right)
\end{equation}
queries to $\mathbf{U}(\mathbf{X})$ and $\mathbf{U}(\mathbf{X})^{\dagger}$, where the parameters,  $\alpha_{\widehat{\mathbf{M}}}$, $\kappa_L$, $\kappa_{\mathbf{X}}$ and $\mu$ are as in Theorem~\ref{thm:learn-linear-dynamics}.
\end{theorem}

\begin{proof}
By Lemma~\ref{lem:complex-readout}, the expectation values of the readout observables are
\begin{equation}
  \bra{\psi_{\widetilde{\mathbf{A}}}}\mathbf{O}_j^{\mathrm{Re}}\ket{\psi_{\widetilde{\mathbf{A}}}} = \frac{t\,\widetilde{a}_j}{\alpha_{\log}\beta_{\widetilde{\mathbf{A}}}^{2}},
  \qquad
  \bra{\psi_{\widetilde{\mathbf{A}}}}\mathbf{O}_j^{\mathrm{Im}}\ket{\psi_{\widetilde{\mathbf{A}}}} = -\frac{t\,\widetilde{b}_j}{\alpha_{\log}\beta_{\widetilde{\mathbf{A}}}^{2}}.
\end{equation}
In order to estimate $\widetilde{a}_j$ and $\widetilde{b}_j$ up to an error $\varepsilon/2$, it suffices to estimate these expectation values up to a target error
\begin{equation}
  \varepsilon_s = \frac{t\,\varepsilon}{2\alpha_{\log}\beta_{\widetilde{\mathbf{A}}}^{2}}.
\end{equation}
The normalization $\beta_{\widetilde{\mathbf{A}}}^{2}$ is obtained from the same experiment, since each attempt at preparing $\ket{\psi_{\widetilde{\mathbf{A}}}}$ succeeds with probability exactly $\beta_{\widetilde{\mathbf{A}}}^{2}/2$.
The remaining error $\varepsilon/2$ accounts for the difference between $\widetilde{\mathbf{A}}$ and $\mathbf{A}$: running the algorithm of Theorem~\ref{thm:learn-linear-dynamics} at precision $t\varepsilon/\alpha_{\log}$ gives $\|\widetilde{\mathbf{A}} - \mathbf{A}\| \leq \varepsilon/2$, and hence $|\widetilde{\theta}_j - \theta_j| = |\operatorname{Tr}(\mathbf{P}_j(\widetilde{\mathbf{A}} - \mathbf{A}))|/D \leq \varepsilon/2$.

The number of copies of the state needed to estimate the expectation values of all $2L$ observables $\{\mathbf{O}_j^{\mathrm{Re}}, \mathbf{O}_j^{\mathrm{Im}}\}_{j=1}^{L}$ with Clifford shadow tomography~\cite{huang2020predicting,castaneda2025hamiltonian} scales like
\begin{equation}
  N_s \in \mathcal{O}\!\left( \frac{\max_j\|\mathbf{O}_j\|_{\mathrm{shadow}}^{2}\,\log(L/\delta_s)}{\varepsilon_s^{2}} \right).
\end{equation}
Since the shadow norms of these observables are upper bounded by a constant, substituting the expression for $\varepsilon_s$ gives
\begin{equation}
  N_s \in \mathcal{O}\!\left( \frac{\alpha_{\log}^{2}\,\beta_{\widetilde{\mathbf{A}}}^{4}\log(L/\delta_s)}{t^{2}\varepsilon^{2}} \right).
\end{equation}
Each preparation of the parameter resource state succeeds with probability at least $1/2$, so it requires $\mathcal{O}(1)$ attempts in expectation. By Theorem~\ref{thm:learn-linear-dynamics} at precision $t\varepsilon/\alpha_{\log}$, each attempt uses
\begin{equation}
  \mathcal{O}\!\left( \alpha_{\widehat{\mathbf{M}}}\,\kappa_L^{2}\, \log^{2}\!\Bigl(\frac{\alpha_{\widehat{\mathbf{M}}}\,\kappa_L\,\alpha_{\log}}{\mu\, t\,\varepsilon}\Bigr) \right)
\end{equation}
queries to $\mathbf{U}(\mathbf{Y})$ and $\mathbf{U}(\mathbf{Y})^{\dagger}$, and a factor $\mathcal{O}\bigl(\kappa_{\mathbf{X}}\log(\kappa_{\mathbf{X}}\alpha_{\widehat{\mathbf{M}}}\alpha_{\log}/(\mu t\varepsilon))\bigr)$ more queries to $\mathbf{U}(\mathbf{X})$ and $\mathbf{U}(\mathbf{X})^{\dagger}$. Multiplying by $N_s$ gives the stated query complexities.
\end{proof}

Our results indicate that we can efficiently learn the linear generator, provided the input data matrices are efficiently block encodeable, and the parameters entering Theorem~\ref{thm:linear-shadow} grow at most polylogarithmically in the dimension $N = D = 2^{n}$.
Concretely, the data must be well conditioned, so that $\kappa_{\mathbf{X}} = \alpha_{\mathbf{X}}/\sigma_{\min}(\mathbf{X})$ and $\alpha_{\widehat{\mathbf{M}}} = 2\alpha_{\mathbf{Y}}/\sigma_{\min}(\mathbf{X})$ are $\mathrm{polylog}(N)$. In addition to that, the parameter $\kappa_L = (1+\max(\|\mathbf{M}\|,1))/\mu$, and the the path condition number $\kappa_{\max}$ should be $\mathrm{polylog}(N)$  Finally, the ratio $\alpha_{\log}/t$, the inverse precision $1/\varepsilon$, and the number of coefficients $L$ must be $\mathrm{polylog}(N)$. Under these conditions, the total query complexity is $\mathrm{polylog}(N)$.

This advantage relies on $\mathbf{U}(\mathbf{X})$ and $\mathbf{U}(\mathbf{Y})$ being available as efficient oracles, for instance because the data are produced by a quantum process or have an efficient circuit description, rather than being loaded from $\Omega(N^{2})$ classical data. For generic data, the cost of loading the input would be at least linear in $N$, and therefore we do not expect an exponential quantum advantage in the generic setting. However, our algorithm can be applied to the certification of quantum ODE solvers, and more broadly to learning the generator of any dynamics that is itself implemented by a quantum circuit. In this setting, the user chooses the inputs, for example $\mathbf{X} = \mathbf{I}$ or any other matrix with an exact, efficient block encoding, which gives $\kappa_{\mathbf{X}} = 1$ and $\sigma_{\min}(\mathbf{X}) = 1$. The outputs are then $\mathbf{Y} = e^{\mathbf{A}t}\mathbf{X}$, and $\mathbf{U}(\mathbf{Y})$ is obtained by composing the solver's block encoding of the propagator with $\mathbf{U}(\mathbf{X})$. Our algorithm then returns the Pauli coefficients of the generator that the solver actually implements, using only $\mathrm{polylog}(N)$ calls to the solver whenever the dynamical parameters above are $\mathrm{polylog}(N)$. By comparing these coefficients with those of the intended generator we can certify the solver, or detect errors in implementation.

\section{General Nonlinear Learning Problem}
\label{sec:nonlinear-learning}
In the most general case, the training data is generated by a teacher network with a nonlinear residual network architecture, or an equivalent neural ODE. Let the nonlinear ODE be of the following form:
\begin{equation}
    \dot{\mathbf{x}} = \mathbf{A}_1\mathbf{x} + \mathbf{A}_2 (\mathbf{x} \otimes \mathbf{x})
\end{equation}
We assume that a Carlemann linearized system can be constructed for the nonlinear ODE. Specifically, let the data input and output vectors be defined as:
\begin{equation}
\bar{\mathbf{x}} = [\mathbf{x},\mathbf{x}^{\otimes 2} \cdots \mathbf{x}^{\otimes k}]^T , \bar{\mathbf{y}} = [\mathbf{y},\mathbf{y}^{\otimes 2} \cdots \mathbf{y}^{\otimes k}]^T
\end{equation}
The Carlemann linearized system can be written as:
\begin{equation}
    \bar{\mathbf{y}} \approx e^{\bar{\mathbf{A}}t}\bar{\mathbf{x}}
\end{equation}
We consider a padded system, so $\bar{\mathbf{A}} \in \mathbb{C}^{k d^k \times kd^k}$, is a block bidiagonal matrix. Note that, the matrix $\mathbf{A}_1 $, padded with zeros is given by: $(\bra{0} \otimes \mathbf{I})\bar{\mathbf{A}} (\ket{0} \otimes \mathbf{I})$. Similarly, the matrix $\mathbf{A}_2$, padded with additional zeros is given by: $(\bra{0} \otimes \mathbf{I})\bar{\mathbf{A}} (\ket{1} \otimes \mathbf{I})$. The learning problem, in this case is to learn the matrices $\mathbf{A}_1$, and $\mathbf{A}_2$, given access to a dataset of state vectors at time $t=0$ and state vectors at time $t=T$. The learning problem can be formally stated as follows:

\begin{problem} (Noise-Free Version)
\label{prblm:nonlinear_ode_learning}
    Assume access to a dataset $\mathcal{D} = \{\bar{\mathbf{x}}_i, \bar{\mathbf{y}}_i\}_{i=1}^N$ where $\bar{\mathbf{x}}_i, \bar{\mathbf{y}}_i \in \mathbb{R}^{kd^k}$. Suppose the output is generated via a neural ODE of the form:
    \begin{equation}
        \dot{\mathbf{x}} = \mathbf{A}_1 \mathbf{x} + \mathbf{A}_2 (\mathbf{x} \otimes \mathbf{x})
    \end{equation}
    where the Generator Matrices takes the form
    \begin{equation}
        \mathbf{A}_1 = \sum_{j=1}^{L} \theta_j \mathbf{P}_j, \ket{0}\otimes \mathbf{A}_2 = \sum_{i=1}^{L} \phi_i \mathbf{P}_i
    \end{equation}
    with $\mathbf{P}_j \in \{I, X, Y, Z\}^{\otimes n}$ being $k$-local Pauli operators, and $\boldsymbol{\theta} = (\theta_1, \ldots, \theta_L)^\top \in \mathbb{C}^L$, $\boldsymbol{\theta} = (\phi_1, \ldots, \phi_L)^\top \in \mathbb{C}^L$ being unknown \emph{complex} coefficient vectors.  The evolution time $t > 0$ is assumed to be known. Find an estimate $\hat{\boldsymbol{\theta}}, \hat{\boldsymbol{\phi}} \in \mathbb{C}^M$ of the coefficient vector $\boldsymbol{\theta}, \boldsymbol{\phi}$ such that the empirical loss
    \begin{equation}
        \mathcal{L}(\boldsymbol{\theta}) = \frac{1}{N}\sum_{i=1}^{N} \left\|\mathbf{y}_i - \mathbf{F}(\mathbf{\theta},\mathbf{\phi})\mathbf{x}_i\right\|_2^2
    \end{equation}
    is minimized with high probability over the dataset $\mathcal{D}$, for a prescribed accuracy $\varepsilon > 0$.
\end{problem}

\begin{align}
    \min_{\bar{\mathbf{A}}} \sum_i \|e^{\bar{\mathbf{A}}t}\mathbf{x}_i -\mathbf{y}_i \|_2^2 \\ \nonumber
    \text{s.t } \bar{\mathbf{A}} \in S
\end{align}
Here, $S$, is a set of all block upper triangular matrices satisfying the Carlemann Constraints.

Therefore, we cannot directly apply techniques introduced for learning linear ODE to solve the learning problem in the nonlinear case. If we directly apply the learning algorithms for learning linear ODEs for learning the carlemann generator, then the learned generator would not obey the Carlemann consistency relations that has to be satisfied. Therefore, we need a mechanism to enforce those constraints, to learn the correct generators.

There are two types of constraints that the Carlemann Matrix should satisfy. The first one is that the Carlemann Matrix should be a bidiagonal block matrix. Secondly, the entries in this block matrix are related to each other, and the free parameters are only present in the blocks in the first row of the Carlemann Matrix. Enforcing these constraints is easier for learning from short time horizon data, which we discuss in the next section.

\subsection{Learning From Short Time Horizon Data}
\label{sec:short-horizon}
It is possible to obtain a closed form solution for the problem, incorporating Carlemann constraints for short time horizons. In this setting, the matrix exponential can be approximated by a first order Taylor expansion, and the relation between individual subblocks can be added as an extra linear constraint. Specifically, define the data vector at any time $t_{k}$ as: $\bar{\mathbf{x}}_{t_i} = [\mathbf{x}_{t_i},\mathbf{x}^{\otimes 2} _{t_i}\cdots \mathbf{x}^{\otimes k}_{t_i}]^T $, and let us assume that we have a time series dataset containing $N$ such data vectors, $\mathcal{D} =\{\bar{\mathbf{x}}_{t_0},\bar{\mathbf{x}}_{t_1},\cdots \bar{\mathbf{x}}_{t_N}\}$. Further assume that the recordings are obtained at evenly spaced intervals, and $t_{k}-{t_{k-1}} = \delta t , \forall k $. From an applications perspective, this dataset could be coming from trajectories of a real physical system or from activation vectors at different layers of a residual neural network.

We now state the learning problem formally.

\begin{problem}[Nonlinear neural ODE learning, short time horizon]
\label{prblm:short}
Let the teacher ODE be of the form
\begin{equation}
    \dot{\mathbf{x}}=\mathbf{A}_1\mathbf{x}+\mathbf{A}_2(\mathbf{x}\otimes\mathbf{x}),
    \qquad
    \mathbf{A}_1\in\mathbb{C}^{D\times D},\quad
    \mathbf{A}_2\in\mathbb{C}^{D\times D^{2}},
    \qquad D=2^{n},
\end{equation}
and let $\bar{\mathbf{A}}\in\mathbb{C}^{D_C\times D_C}$ be its Carleman matrix at truncation
order $k$. Further assume that the matrices $\mathbf{A}_1$, and $\mathbf{A}_2$ are $d$ sparse. For a sampling interval $\delta t$, let
$\mathcal{D}=\{\bar{\mathbf{x}}_{t_0},\bar{\mathbf{x}}_{t_1},\ldots,\bar{\mathbf{x}}_{t_N}\}$ be a
time series of lifted state vectors
$\bar{\mathbf{x}}_{t_i}=[\mathbf{x}(t_i),\mathbf{x}(t_i)^{\otimes2},\ldots,\mathbf{x}(t_i)^{\otimes k}]^{\top}$,
zero padded to dimension $D^{k}$ per level, recorded at times $t_i=t_0+i\,\delta t$. Let
\begin{equation}
\label{eq:target-coeffs}
    \mathbf{A}_1=\sum_{j=1}^{L}\theta_j\,\mathbf{P}_j,\quad \mathbf{P}_j\in\mathcal{P}_n,
    \qquad
    \widehat{\mathbf{A}}_2:=\ket{0}\otimes\mathbf{A}_2=\sum_{j=1}^{L'}\varphi_j\,\widetilde{\mathbf{P}}_j,
    \quad \widetilde{\mathbf{P}}_j\in\mathcal{P}_{2n},
\end{equation}
be the Pauli expansions of the unknown coefficient matrices, with
$\boldsymbol\theta\in\mathbb{C}^{L}$, $\boldsymbol\varphi\in\mathbb{C}^{L'}$, and let
$\mathcal{U}$ be the set of block upper bidiagonal matrices satisfying the Carleman
constraints. Solve
\begin{equation}
\label{eq:short-problem}
    \min_{\bar{\mathbf{A}}\in\mathbb{C}^{D_C\times D_C}}\
    \sum_{i=1}^{N}\bigl\|(\mathbf{I}+\delta t\,\bar{\mathbf{A}})\,\bar{\mathbf{x}}_{t_{i-1}}-\bar{\mathbf{x}}_{t_i}\bigr\|_2^{2}
    \qquad\text{subject to}\qquad
    \bar{\mathbf{A}}\in\mathcal{U},
\end{equation}
and return estimates $\hat{\boldsymbol\theta},\hat{\boldsymbol\varphi}$ to prescribed accuracy
$\varepsilon>0$.
\end{problem}
The objective in Eq~\eqref{eq:short-problem} replaces the exact propagator $e^{\bar{\mathbf{A}}\delta t}$
by its first order Taylor expansion, which is accurate when
$\|\bar{\mathbf{A}}\|\,\delta t\ll1$.

It is possible to incorporate the Carleman consistency relations directly into the regression by rewriting the constrained optimization problem as a single augmented least--squares system. Starting from the linearized dynamics, define
\begin{equation}
\mathbf{W} := \mathbf{I} + \delta t\, \mathbf{\bar{A}}
\end{equation}
so that the observations satisfy
\begin{align}
 \mathbf{W} \bar{\mathbf{x}}_{k-1}  &\approx \bar{\mathbf{x}}_k \\ 
(\mathbf{I} +\delta t \bar{\mathbf{A}})\bar{\mathbf{x}}_{k-1}  &\approx \bar{\mathbf{x}}_k \\
\delta t \bar{\mathbf{A}}\bar{\mathbf{x}}_{k-1} &\approx \bar{\mathbf{x}}_k - \bar{\mathbf{x}}_{k-1}
\end{align}
Using the vectorization identity
\begin{equation}
\mathrm{vec}(\bar{\mathbf{A}} \mathbf{x}) = (\mathbf{x}^\top \otimes \mathbf{I})\,\mathrm{vec}(\bar{\mathbf{A}}),
\end{equation}
each datapoint yields a linear equation in the unknown parameter vector
\begin{equation}
\mathbf{a} := \mathrm{vec}(\bar{\mathbf{A}}),
\end{equation}
namely
\begin{equation}
\delta t( \bar{\mathbf{x}}_{k-1}^\top \otimes \mathbf{I})\, \mathbf{a} = \bar{\mathbf{x}}_k - \bar{\mathbf{x}}_{k-1}
\end{equation}

Let
\begin{equation}
\mathbf{L}(\bar{\mathbf{x}}_{k-1}) := \delta t(\bar{\mathbf{x}}_{k-1}^\top \otimes \mathbf{I}) \in \mathbb{C}^{kd^k \times k^2d^2{k}}
\end{equation}

Stacking all timesteps gives the linear system
\begin{equation}
\mathbf{L}\mathbf{a} = \mathbf{y},
\end{equation}
where
\begin{equation}
\mathbf{L} \in \mathbb{C}^{N (kD^k) \times (kD^k)^2} =
\begin{bmatrix}
\mathbf{L}(\bar{\mathbf{x}}_0) \\
\mathbf{L}(\bar{\mathbf{x}}_1) \\
\vdots \\
\mathbf{L}(\bar{\mathbf{x}}_{N-1})
\end{bmatrix},
\qquad
\mathbf{y} =
\begin{bmatrix}
\bar{\mathbf{x}}_1 - \bar{\mathbf{x}}_0 \\
\bar{\mathbf{x}}_2 - \bar{\mathbf{x}}_1 \\
\vdots \\
\bar{\mathbf{x}}_N - \bar{\mathbf{x}}_{N-1}
\end{bmatrix}.
\end{equation}

The learning problem is therefore
\begin{equation}
\min_{\mathbf{w}} \|\mathbf{L}\mathbf{a} - \mathbf{y}\|_2^2
\quad
\text{subject to}
\quad
\mathbf{\Pi} \mathbf{a} = \mathbf{0},
\end{equation}
where the matrix $\mathbf{\Pi} \in \mathbb{C}^{N_{con} \times (kD^k)^2 }$ encodes the Carleman algebraic relations between parameters. Recall that the matrix $\bar{\mathbf{A}}$ should be of following structure:
\begin{equation}
\bar{\mathbf{A}} =
\begin{bmatrix}
\mathbf{A}_1^{(1)} & \mathbf{B}_1^{(1)} & \mathbf{0} & \cdots & \mathbf{0} \\
\mathbf{0} & \mathbf{A}_1^{(2)} & \mathbf{B}_1^{(2)} & \cdots & \mathbf{0} \\
\mathbf{0} & \mathbf{0} & \mathbf{A}_1^{(3)} & \ddots & \mathbf{0} \\
\vdots & \vdots & \vdots & \ddots & \mathbf{B}_1^{(k-1)} \\
\mathbf{0} & \mathbf{0} & \mathbf{0} & \cdots & \mathbf{A}_1^{(k)}
\end{bmatrix}.
\end{equation}
The Carleman structure imposes algebraic relations between the blocks. For instance, $\mathbf{A}_1^{(j)} \in \mathbb{C}^{D^k \times D^k}$ is not a free parameter but is determined by $\mathbf{A}_1$ via the tensor product structure. Similarly, $\mathbf{B}_1^{(j)} \in \mathbb{C}^{D^k \times D^k}$ is determined by $\mathbf{A}_2$. These constraints reduce the number of free parameters from $O(k^2D^{2k})$ to $O(D^2 + D^3)$ (the dimensions of $\mathbf{A}_1$ and $\mathbf{A}_2$). The Carlemann constraints can be written as $\mathbf{\Pi} vec(\bar{\mathbf{A}}) = \mathbf{0}$, where $\mathbf{\Pi} \in \mathbb{R}^{n_{con} \times k^2 D^{2k} }$. Here, $n_{con}$ is the number of Carlemann constraints. 

\begin{align}
    vec(\bar{\mathbf{A}}) = \mathbf{P}\begin{bmatrix}
                            vec(\mathbf{A}_1^{(1)}) \\
                            vec(\mathbf{A}_1^{(2)}) \\
                            \vdots \\
                             vec(\mathbf{A}_1^{(k)}) \\
                             vec(\mathbf{B}_1^{(1)}) \\
                            vec(\mathbf{B}_1^{(2)}) \\
                            \vdots \\
                             vec(\mathbf{B}_1^{(k-1)}) \\
                             vec(\mathbf{0}) \\
                             \vdots \\
                             vec(\mathbf{0})
                            \end{bmatrix}
\end{align}
The Carleman constraint matrix can be written as: $ \mathbf{\Pi} \cdot\mathbf{P}^{\dagger}$, where $\mathbf{P}^{\dagger}$ is a permutation matrix, and the matrix $\mathbf{\Pi}$ is given by: 
\begin{align}
    \mathbf{\Pi} = \begin{bmatrix} 
        \mathbf{\Pi}_{A}& \mathbf{0} & \mathbf{0}\\ 
        \mathbf{0} & \mathbf{\Pi}_B & \mathbf{0}\\ 
        \mathbf{0} & \mathbf{0} & \mathbf
        I
    \end{bmatrix}
\end{align}
where the matrix $\mathbf{\Pi}_{\mathbf{A}} \in \mathbb{C}^{kD^{2k} \times kD^{2k}}$ enforces the constraint on the subspace corresponding to $\mathbf{A}_1^{(j)} $ matrices, and the matrix $\mathbf{\Pi}_{\mathbf{B}}$ constrains the $\mathbf{B}_1^{(j)} $ matrices. The identity block acts on the elements which are supposed to be zero. There are multiple valid constraint matrices that can enforce the carleman constraints, and they vary greatly in the spectral norm. The norm, and sparsity of $\mathbf{\Pi}$ affects the cost of quantum algorithm we develop, so we construct a constraint matrix whose norm stays small as the dimension and the truncation order grow.

Before giving the general construction, we show the construction of the constraint matrix, $\mathbf{\Pi}_{\mathbf{A}}$ for  the smallest nontrivial case, $D=2$ and $k=2$. Let
\begin{equation}
\label{eq:ex-A1}
\mathbf{A}_1=\begin{bmatrix}a_{11}&a_{12}\\a_{21}&a_{22}\end{bmatrix}.
\end{equation}
The level-2 block is the sum of two terms, one with $\mathbf{A}_1$ in each tensor slot. Dividing it into four $2\times2$ sub-blocks, we find
\begin{equation}
\label{eq:ex-A2}
\mathbf{A}_1^{(2)}=\mathbf{A}_1\otimes\mathbf{I}+\mathbf{I}\otimes\mathbf{A}_1
=\left[\begin{array}{c|c}
\mathbf{S}_{11} & \mathbf{S}_{12}\\ \hline
\mathbf{S}_{21} & \mathbf{S}_{22}
\end{array}\right]
=\left[\begin{array}{c|c}
\mathbf{A}_1+a_{11}\mathbf{I} & a_{12}\mathbf{I}\\ \hline
a_{21}\mathbf{I} & \mathbf{A}_1+a_{22}\mathbf{I}
\end{array}\right].
\end{equation}
The first term, $\mathbf{A}_1\otimes\mathbf{I}$, places a multiple of the identity in every sub-block, and the second term, $\mathbf{I}\otimes\mathbf{A}_1$, adds a copy of $\mathbf{A}_1$ to the two diagonal sub-blocks. As a result, each entry of $\mathbf{A}_1$ occurs several times in $\mathbf{A}_1^{(2)}$; the entry $a_{12}$, for example, occurs four times. The unknowns of the learning problem are the four entries of $\mathbf{A}_1$ and the sixteen entries of $\mathbf{A}_1^{(2)}$, which we stack column by column into
\begin{equation}
\label{eq:ex-v}
\mathbf{v}=\begin{bmatrix}\mathrm{vec}(\mathbf{A}_1)\\ \mathrm{vec}(\mathbf{A}_1^{(2)})\end{bmatrix}\in\mathbb{C}^{20},
\end{equation}
with entries $\mathrm{vec}(\mathbf{A}_1)=(n_1,\ldots,n_4)=(a_{11},a_{21},a_{12},a_{22})$ and $\mathrm{vec}(\mathbf{A}_1^{(2)})=(m_1,\ldots,m_{16})$. We need a matrix $\mathbf{\Pi}_{\mathbf{A}}$ such that $\mathbf{\Pi}_{\mathbf{A}}\mathbf{v}=\mathbf{0}$ holds exactly when the last sixteen entries of $\mathbf{v}$ are the lift of the first four.

The most direct choice compares every entry of $\mathbf{A}_1^{(2)}$ with the entries of $\mathbf{A}_1$ it should equal. Each of the four copies of $a_{12}$ then produces a row containing the unknown $n_3=a_{12}$, so the column of $n_3$ has four nonzero entries. In general an entry of $\mathbf{A}_1$ is copied about $jD^{j-1}$ times into $\mathbf{A}_1^{(j)}$, its column in the direct construction has about that many nonzero entries, and the norm of $\mathbf{\Pi}$ grows like $kD^{(k-1)/2}$. We instead use the structure visible in Eq~\eqref{eq:ex-A2}. The off-diagonal sub-blocks are multiples of the identity, $\mathbf{S}_{12}=a_{12}\mathbf{I}$ and $\mathbf{S}_{21}=a_{21}\mathbf{I}$, so each of them is fixed by stating that its off-diagonal entries vanish, that its first diagonal entry equals the corresponding entry of $\mathbf{A}_1$, and that its second diagonal entry equals its first. The first diagonal sub-block is compared with $\mathbf{A}_1$: it must equal $\mathbf{A}_1+a_{11}\mathbf{I}$. The second diagonal sub-block is not compared with $\mathbf{A}_1$ at all. It is compared with the first diagonal sub-block, from which it differs only by the multiple $(a_{22}-a_{11})\mathbf{I}$ of the identity. Written out, with each row labelled by the sub-block it constrains, the constraint $\mathbf{\Pi}_{\mathbf{A}}\mathbf{v}=\mathbf{0}$ is
\begin{equation}
\label{eq:ex-matrix}
\renewcommand{\arraystretch}{1.12}\setlength{\arraycolsep}{2.1pt}
\underbrace{\left[\;\scriptsize
\begin{array}{rrrr|rrrr|rrrr|rrrr|rrrr|l}
n_{1} & n_{2} & n_{3} & n_{4} & m_{1} & m_{2} & m_{3} & m_{4} & m_{5} & m_{6} & m_{7} & m_{8} & m_{9} & m_{10} & m_{11} & m_{12} & m_{13} & m_{14} & m_{15} & m_{16} & \\ \hline
\cdot & \cdot & \cdot & \cdot & \cdot & \cdot & \cdot & \cdot & \cdot & \cdot & \cdot & \cdot & \cdot & \cdot & \cdot & \cdot & 1 & \cdot & \cdot & \cdot & \mathbf{S}_{12}\\
\cdot & \cdot & \cdot & \cdot & \cdot & \cdot & \cdot & \cdot & \cdot & \cdot & \cdot & \cdot & \cdot & 1 & \cdot & \cdot & \cdot & \cdot & \cdot & \cdot & \mathbf{S}_{12}\\
\cdot & \cdot & -1 & \cdot & \cdot & \cdot & \cdot & \cdot & \cdot & \cdot & \cdot & \cdot & 1 & \cdot & \cdot & \cdot & \cdot & \cdot & \cdot & \cdot & \mathbf{S}_{12}\\
\cdot & \cdot & \cdot & \cdot & \cdot & \cdot & \cdot & \cdot & \cdot & \cdot & \cdot & \cdot & -1 & \cdot & \cdot & \cdot & \cdot & 1 & \cdot & \cdot & \mathbf{S}_{12}\\
\cdot & \cdot & \cdot & \cdot & \cdot & \cdot & \cdot & \cdot & \cdot & \cdot & 1 & \cdot & \cdot & \cdot & \cdot & \cdot & \cdot & \cdot & \cdot & \cdot & \mathbf{S}_{21}\\
\cdot & \cdot & \cdot & \cdot & \cdot & \cdot & \cdot & 1 & \cdot & \cdot & \cdot & \cdot & \cdot & \cdot & \cdot & \cdot & \cdot & \cdot & \cdot & \cdot & \mathbf{S}_{21}\\
\cdot & -1 & \cdot & \cdot & \cdot & \cdot & 1 & \cdot & \cdot & \cdot & \cdot & \cdot & \cdot & \cdot & \cdot & \cdot & \cdot & \cdot & \cdot & \cdot & \mathbf{S}_{21}\\
\cdot & \cdot & \cdot & \cdot & \cdot & \cdot & -1 & \cdot & \cdot & \cdot & \cdot & 1 & \cdot & \cdot & \cdot & \cdot & \cdot & \cdot & \cdot & \cdot & \mathbf{S}_{21}\\
\hline \cdot & \cdot & -1 & \cdot & \cdot & \cdot & \cdot & \cdot & 1 & \cdot & \cdot & \cdot & \cdot & \cdot & \cdot & \cdot & \cdot & \cdot & \cdot & \cdot & \mathbf{S}_{11}\\
\cdot & -1 & \cdot & \cdot & \cdot & 1 & \cdot & \cdot & \cdot & \cdot & \cdot & \cdot & \cdot & \cdot & \cdot & \cdot & \cdot & \cdot & \cdot & \cdot & \mathbf{S}_{11}\\
-2 & \cdot & \cdot & \cdot & 1 & \cdot & \cdot & \cdot & \cdot & \cdot & \cdot & \cdot & \cdot & \cdot & \cdot & \cdot & \cdot & \cdot & \cdot & \cdot & \mathbf{S}_{11}\\
1 & \cdot & \cdot & -1 & -1 & \cdot & \cdot & \cdot & \cdot & 1 & \cdot & \cdot & \cdot & \cdot & \cdot & \cdot & \cdot & \cdot & \cdot & \cdot & \mathbf{S}_{11}\\
\hline \cdot & \cdot & \cdot & \cdot & \cdot & \cdot & \cdot & \cdot & -1 & \cdot & \cdot & \cdot & \cdot & \cdot & \cdot & \cdot & \cdot & \cdot & 1 & \cdot & \mathbf{S}_{22}\\
\cdot & \cdot & \cdot & \cdot & \cdot & -1 & \cdot & \cdot & \cdot & \cdot & \cdot & \cdot & \cdot & \cdot & \cdot & 1 & \cdot & \cdot & \cdot & \cdot & \mathbf{S}_{22}\\
1 & \cdot & \cdot & -1 & -1 & \cdot & \cdot & \cdot & \cdot & \cdot & \cdot & \cdot & \cdot & \cdot & 1 & \cdot & \cdot & \cdot & \cdot & \cdot & \mathbf{S}_{22}\\
\cdot & \cdot & \cdot & \cdot & 1 & \cdot & \cdot & \cdot & \cdot & -1 & \cdot & \cdot & \cdot & \cdot & -1 & \cdot & \cdot & \cdot & \cdot & 1 & \mathbf{S}_{22}
\end{array}
\;\right]}_{\textstyle\mathbf{\Pi}_{\mathbf{A}}}
\ \
\underbrace{\left[\scriptsize\renewcommand{\arraystretch}{1.0}
\begin{array}{c}a_{11}\\ a_{21}\\ a_{12}\\ a_{22}\\ \hline 2a_{11}\\ a_{21}\\ a_{21}\\ 0\\ \hline a_{12}\\ a_{11}{+}a_{22}\\ 0\\ a_{21}\\ \hline a_{12}\\ 0\\ a_{11}{+}a_{22}\\ a_{21}\\ \hline 0\\ a_{12}\\ a_{12}\\ 2a_{22}\end{array}
\right]}_{\textstyle\mathbf{v}}
=\mathbf{0}.
\end{equation}
Each row can be checked directly against the entries of $\mathbf{v}$. Row~11, for instance, reads $m_1-2n_1=2a_{11}-2a_{11}=0$, which fixes the first diagonal entry of $\mathbf{S}_{11}$. Row~15 reads
\begin{equation}
m_{11}-m_1-n_4+n_1=(a_{11}+a_{22})-2a_{11}-a_{22}+a_{11}=0,
\end{equation}
which says that the first diagonal entry of $\mathbf{S}_{22}$ is that of $\mathbf{S}_{11}$ plus $a_{22}-a_{11}$. The last row compares the steps along the diagonals of $\mathbf{S}_{22}$ and $\mathbf{S}_{11}$, which must agree because the two sub-blocks differ by a multiple of the identity. Because the second copy of $\mathbf{A}_1$ is compared with the first copy rather than with $\mathbf{A}_1$, no column of this matrix has more than four nonzero entries. The kernel of $\mathbf{\Pi}_{\mathbf{A}}$ has dimension exactly $4$, so that $\mathbf{\Pi}_{\mathbf{A}}\mathbf{v}=\mathbf{0}$ holds precisely when $\mathbf{v}$ has the form Eq~\eqref{eq:ex-v} for some $\mathbf{A}_1$, and its norm is $\|\mathbf{\Pi}_{\mathbf{A}}\|_2=3.38$.

The general construction follows the same idea. We constrain each level $\mathbf{A}_1^{(j)}$ only to the level $\mathbf{A}_1^{(j-1)}$ just below it, and within a level we compare the first copy of $\mathbf{A}_1$ with $\mathbf{A}_1$, the second copy with the first, the third with the second, and so on. Every entry of $\bar{\mathbf{A}}$ then appears in only a handful of rows, which keeps the norm small.

This chaining is possible because consecutive levels are related by a simple identity. The lift $\mathbf{A}_1^{(j)}$ is a sum of $j$ terms, with $\mathbf{A}_1$ in each of the $j$ tensor slots once. The terms with $\mathbf{A}_1$ in the first $j-1$ slots add up to $\mathbf{A}_1^{(j-1)}\otimes\mathbf{I}$, and the remaining term has $\mathbf{A}_1$ in the last slot, so that
\begin{equation}
\label{eq:lift-recursion}
\mathbf{A}_1^{(j)}=\mathbf{A}_1^{(j-1)}\otimes\mathbf{I}+\mathbf{I}^{\otimes(j-1)}\otimes\mathbf{A}_1,
\qquad
\mathbf{A}_1^{(1)}=\mathbf{A}_1 .
\end{equation}
For $j=3$, for instance, $\mathbf{A}_1^{(2)}\otimes\mathbf{I}=\mathbf{A}_1\otimes\mathbf{I}\otimes\mathbf{I}+\mathbf{I}\otimes\mathbf{A}_1\otimes\mathbf{I}$ supplies the first two terms of $\mathbf{A}_1^{(3)}$, and $\mathbf{I}\otimes\mathbf{I}\otimes\mathbf{A}_1$ supplies the third. To read off what Eq~\eqref{eq:lift-recursion} says about individual entries, we cut $\mathbf{A}_1^{(j)}$ into a $D^{j-1}\times D^{j-1}$ grid of $D\times D$ sub-blocks $\mathbf{S}_{R,C}$, with $R,C=1,\ldots,D^{j-1}$. The first term of Eq~\eqref{eq:lift-recursion} contributes a multiple of the identity to every sub-block, and the second term contributes a copy of $\mathbf{A}_1$ to the diagonal sub-blocks only. Hence
\begin{equation}
\label{eq:subblocks}
\mathbf{S}_{R,C}=
\begin{cases}
b_{R,C}\,\mathbf{I}, & R\neq C,\\[2pt]
\mathbf{A}_1+b_{R,R}\,\mathbf{I}, & R=C,
\end{cases}
\qquad\text{where}\qquad
b_{R,C}:=\bigl[\mathbf{A}_1^{(j-1)}\bigr]_{R,C}.
\end{equation}
In words, every sub-block of level $j$ is a multiple of the identity, the multiple is a single entry of level $j-1$, and the diagonal sub-blocks carry in addition one copy of $\mathbf{A}_1$. This is the pattern we see in Eq~\eqref{eq:ex-A2}, and the constraints only need to enforce it, one sub-block at a time.

We now state the constraints. Throughout, $x$ and $y$ range over $1,\ldots,D$. For each level $j=2,\ldots,k$, $\mathbf{\Pi}_{\mathbf{A}}$ contains three kinds of rows, which we call constraints (C1), (C2) and (C3); in each case the rows of $\mathbf{\Pi}_{\mathbf{A}}$ are the left-hand sides of the equations. Constraint (C1) applies to an off-diagonal sub-block $\mathbf{S}=\mathbf{S}_{R,C}$, $R\neq C$, which should equal $b\,\mathbf{I}$ with $b=b_{R,C}$. It asks that the off-diagonal entries vanish, that the first diagonal entry equal $b$, and that each further diagonal entry equal the one before it:
\begin{equation}
\label{eq:R1}
\text{(C1)}\qquad
S_{xy}=0\ \ (x\neq y),
\qquad
S_{11}-b=0,
\qquad
S_{xx}-S_{x-1,x-1}=0\ \ (x\ge2).
\end{equation}
Constraint (C2) applies to the first diagonal sub-block $\mathbf{S}=\mathbf{S}_{1,1}$, which should equal $\mathbf{A}_1+b\,\mathbf{I}$ with $b=b_{1,1}$, and compares it with $\mathbf{A}_1$ itself. The off-diagonal entries must agree with those of $\mathbf{A}_1$, the first diagonal entry must be shifted by $b$, and the steps along the diagonal must agree with the steps along the diagonal of $\mathbf{A}_1$:
\begin{equation}
\label{eq:R2}
\text{(C2)}\qquad
S_{xy}-[\mathbf{A}_1]_{xy}=0\ \ (x\neq y),
\qquad
S_{11}-[\mathbf{A}_1]_{11}-b=0,
\end{equation}
\begin{equation*}
\bigl(S_{xx}-S_{x-1,x-1}\bigr)-\bigl([\mathbf{A}_1]_{xx}-[\mathbf{A}_1]_{x-1,x-1}\bigr)=0\ \ (x\ge2).
\end{equation*}
Constraint (C3) applies to every later diagonal sub-block $\mathbf{S}=\mathbf{S}_{R,R}$, $R\ge2$, which should equal $\mathbf{A}_1+b\,\mathbf{I}$ with $b=b_{R,R}$. Instead of comparing it with $\mathbf{A}_1$, we compare it with the diagonal sub-block just before it, $\mathbf{S}'=\mathbf{S}_{R-1,R-1}$, which should equal $\mathbf{A}_1+b'\,\mathbf{I}$ with $b'=b_{R-1,R-1}$. The two differ by a multiple of the identity, so the off-diagonal entries must agree, the first diagonal entries must differ by $b-b'$, and the steps along the diagonal must agree:
\begin{equation}
\label{eq:R3}
\text{(C3)}\qquad
S_{xy}-S'_{xy}=0\ \ (x\neq y),
\qquad
S_{11}-S'_{11}-b+b'=0,
\end{equation}
\begin{equation*}
\bigl(S_{xx}-S_{x-1,x-1}\bigr)-\bigl(S'_{xx}-S'_{x-1,x-1}\bigr)=0\ \ (x\ge2).
\end{equation*}
In the example Eq~\eqref{eq:ex-matrix}, the rows labelled $\mathbf{S}_{12}$ and $\mathbf{S}_{21}$ are constraint (C1), the rows labelled $\mathbf{S}_{11}$ are constraint (C2), and the rows labelled $\mathbf{S}_{22}$ are constraint (C3). Constraint (C2) is the only place where $\mathbf{A}_1$ enters, and it does so once per level. All other rows involve entries of the current level and the values $b$ taken from the level below. Writing the diagonal through its steps, rather than comparing each diagonal entry with its target value, is what keeps each entry in a small number of rows.

The blocks of $\mathbf{A}_2$ are handled in exactly the same way, because their lifts obey the same identity,
\begin{equation}
\mathbf{B}_1^{(j)}=\mathbf{B}_1^{(j-1)}\otimes\mathbf{I}+\mathbf{I}^{\otimes(j-1)}\otimes\mathbf{A}_2,
\qquad
\mathbf{B}_1^{(1)}=\mathbf{A}_2 .
\end{equation}
The only difference is that $\mathbf{A}_2$ is a $D\times D^2$ matrix, so it is made of $D$ square pieces rather than one. We define these pieces by
\begin{equation}
[\mathbf{M}_z]_{xy}:=[\mathbf{A}_2]_{x,(z,y)},\qquad z=1,\ldots,D,
\end{equation}
where $(z,y)$ indexes the column of $\mathbf{A}_2$ that corresponds to the input $\mathbf{e}_z\otimes\mathbf{e}_y$. We cut $\mathbf{B}_1^{(j)}$ into $D\times D$ sub-blocks $\mathbf{S}_{R,C}$ with $R=1,\ldots,D^{j-1}$ and $C=1,\ldots,D^{j}$, and write the column index as $C=(C',z)$. The identity above then gives
\begin{equation}
\mathbf{S}_{R,(C',z)}=
\begin{cases}
\mathbf{M}_z+b_{R,C}\,\mathbf{I}, & C'=R,\\[2pt]
b_{R,C}\,\mathbf{I}, & C'\neq R,
\end{cases}
\qquad\text{where}\qquad
b_{R,C}:=\bigl[\mathbf{B}_1^{(j-1)}\bigr]_{R,C}.
\end{equation}
This is the description in Eq~\eqref{eq:subblocks} again, with the pieces $\mathbf{M}_z$ in place of $\mathbf{A}_1$. We therefore let $\mathbf{\Pi}_{\mathbf{B}}$ consist of the constraints (C1)--(C3) for the levels $j=2,\ldots,k-1$, applied separately to the copies of each piece: the first copy of $\mathbf{M}_z$ is compared with $\mathbf{M}_z$, and every later copy with the previous copy of the same piece.

It is useful to compare the resulting matrix with the form of $\mathbf{\Pi}_{\mathbf{A}}$ given earlier. Ordering the columns by level and leaving out the padding rows, the chained construction gives
\begin{equation}
\label{eq:PiA-chain}
\mathbf{\Pi}_{\mathbf{A}}=
\begin{bmatrix}
-\mathbf{G}_2-\mathbf{F}_2 & \mathbf{H}_2 & & & \\
-\mathbf{F}_3 & -\mathbf{G}_3 & \mathbf{H}_3 & & \\
\vdots & & \ddots & \ddots & \\
-\mathbf{F}_k & & & -\mathbf{G}_k & \mathbf{H}_k
\end{bmatrix}.
\end{equation}
The block $\mathbf{H}_j$ collects the terms of (C1)--(C3) that involve entries of level $j$, the block $\mathbf{G}_j$ collects the terms $b$, which are entries of level $j-1$, and the block $\mathbf{F}_j$ collects the terms of (C2) that involve entries of $\mathbf{A}_1$. In the earlier form, the first block column contained the full lift maps from $\mathbf{A}_1$ to each level, and these are what made the norm large. In~\eqref{eq:PiA-chain} the first block column contains only the blocks $\mathbf{F}_j$, each of which has just $D^2$ nonzero rows, while the remaining coupling between levels runs along the subdiagonal. The matrix $\mathbf{\Pi}_{\mathbf{B}}$ has the same shape.

\begin{lemma}[Upper bound on the spectral norm of the Carleman constraint matrix]
\label{lem:Pi-norm}
Let $\mathbf{\Pi}$ be the constraint matrix, in which $\mathbf{\Pi}_{\mathbf{A}}$ consists of the constraints (C1)--(C3) for the blocks $\mathbf{A}_1^{(j)}$, $j=2,\ldots,k$, the matrix $\mathbf{\Pi}_{\mathbf{B}}$ consists of the same constraints for the blocks $\mathbf{B}_1^{(j)}$, $j=2,\ldots,k-1$, and every padding entry is set to zero by a row with a single entry $1$. Then (i) $\mathbf{\Pi}\,\mathrm{vec}(\bar{\mathbf{A}})=\mathbf{0}$ if and only if $\bar{\mathbf{A}}$ is the Carleman matrix of some $\mathbf{A}_1$ and $\mathbf{A}_2$; (ii) in every row of $\mathbf{\Pi}$ the absolute values of the entries sum to at most $4$, and in every column they sum to at most $2k$; and (iii)
\begin{equation}
\label{eq:Pi-norm-bound}
\|\mathbf{\Pi}\|_2\ \le\ 2\sqrt{2k}.
\end{equation}
\end{lemma}

\begin{proof}
We begin with part (i). If $\bar{\mathbf{A}}$ is a Carleman matrix, then its sub-blocks have the form~\eqref{eq:subblocks}, every equation in (C1)--(C3) holds, and the padding entries vanish, so $\mathbf{\Pi}\,\mathrm{vec}(\bar{\mathbf{A}})=\mathbf{0}$.

For the converse, suppose that $\mathbf{\Pi}\,\mathrm{vec}(\bar{\mathbf{A}})=\mathbf{0}$. Let $\mathbf{A}_1$ denote the level-1 block, and suppose that level $j-1$ is the lift of $\mathbf{A}_1$; for $j-1=1$ this holds trivially. Constraint (C1) states that every off-diagonal sub-block of level $j$ has zero off-diagonal entries and equal diagonal entries, the first of which is $b_{R,C}$. Hence
\begin{equation}
\mathbf{S}_{R,C}=b_{R,C}\,\mathbf{I}\qquad(R\neq C).
\end{equation}
Constraint (C2) states that $\mathbf{S}_{1,1}$ has the same off-diagonal entries as $\mathbf{A}_1$, that its first diagonal entry is $[\mathbf{A}_1]_{11}+b_{1,1}$, and that its diagonal steps are those of $\mathbf{A}_1$. Adding up the steps, every diagonal entry equals $[\mathbf{A}_1]_{xx}+b_{1,1}$, and therefore
\begin{equation}
\mathbf{S}_{1,1}=\mathbf{A}_1+b_{1,1}\,\mathbf{I}.
\end{equation}
In the same way, constraint (C3) states that each diagonal sub-block differs from the previous one by a multiple of the identity, and fixes that multiple. Applying it for $R=2,3,\ldots$ in turn gives
\begin{equation}
\mathbf{S}_{R,R}=\mathbf{S}_{R-1,R-1}+\bigl(b_{R,R}-b_{R-1,R-1}\bigr)\mathbf{I}=\mathbf{A}_1+b_{R,R}\,\mathbf{I}.
\end{equation}
These are exactly the sub-blocks in Eq~\eqref{eq:subblocks}, so by Eq~\eqref{eq:lift-recursion} level $j$ is the lift of $\mathbf{A}_1$. By induction on $j$, every level is the lift of $\mathbf{A}_1$. The same argument, with the pieces $\mathbf{M}_z$ in place of $\mathbf{A}_1$, shows that every block $\mathbf{B}_1^{(j)}$ is the lift of $\mathbf{A}_2$, and the remaining rows force all other entries of $\bar{\mathbf{A}}$ to vanish.

For part (ii), we first consider the rows. Every equation in (C1)--(C3) has at most four terms, each with coefficient $\pm1$. The only exception is the row $S_{11}-[\mathbf{A}_1]_{11}-b=0$ of (C2) at level $2$: there $b=[\mathbf{A}_1]_{11}$, and the two terms combine into a single entry equal to $-2$. In every case the absolute values in a row sum to at most $4$.

Next we consider the columns, that is, the number of rows in which a given entry of $\bar{\mathbf{A}}$ appears, weighted by the size of its coefficients. Take first an entry of some level $j\ge2$. If it lies in an off-diagonal sub-block, it appears in its own equation of (C1) and, if it is a diagonal entry, in the equation for the next diagonal entry of the same sub-block. If it lies in a diagonal sub-block, it appears in at most two equations of its own sub-block and in at most two equations of the next diagonal sub-block, through (C3). Within its own level it therefore appears in at most four rows. If $j<k$, the entry is also the value $b$ of exactly one sub-block of level $j+1$, where it appears in at most two further rows. The absolute column sum is therefore at most
\begin{equation}
4+2=6\le2k\quad\text{if }j<k,
\qquad
4\le2k\quad\text{if }j=k,
\end{equation}
where we used that $j<k$ forces $k\ge3$. Take next an entry of $\mathbf{A}_1$. It appears in at most two equations of (C2) at each of the levels $j=2,\ldots,k$, and, as a value $b$ for level $2$, in at most two further rows. Its absolute column sum is therefore at most
\begin{equation}
2(k-1)+2=2k .
\end{equation}
The entries of $\mathbf{A}_2$ and of its lifts are counted in exactly the same way, and each padding entry appears in a single row. This proves part (ii).

For part (iii), let $r=4$ and $c=2k$ be the row and column bounds of part (ii). For any vector $\mathbf{w}$ and any row $i$, the Cauchy--Schwarz inequality gives
\begin{equation}
\Bigl|\sum_{l}\Pi_{il}\,w_l\Bigr|^2
\le\Bigl(\sum_{l}|\Pi_{il}|\Bigr)\Bigl(\sum_{l}|\Pi_{il}|\,|w_l|^2\Bigr)
\le r\sum_{l}|\Pi_{il}|\,|w_l|^2 .
\end{equation}
Summing over all rows $i$ and exchanging the order of summation,
\begin{equation}
\|\mathbf{\Pi}\mathbf{w}\|_2^2
\le r\sum_{l}|w_l|^2\sum_{i}|\Pi_{il}|
\le r\,c\,\|\mathbf{w}\|_2^2
=8k\,\|\mathbf{w}\|_2^2 .
\end{equation}
Taking square roots gives Eq~\eqref{eq:Pi-norm-bound}.
\end{proof}

Now that we have defined the constraint matrix and derived an upper bound for its spectral norm, we are in a position to formulate an optimization problem that penalizes solutions that violate the carlemann constraints and the data constraints. In addition to the Carleman and the data constraints, we also add 
a ridge term $\lambda\|\mathbf{a}\|_2^{2}$, $\lambda>0$, which penalizes large-norm solutions. The augmented system can be written as: 
\begin{equation}
\label{eq:augmented}
    \tilde{\mathbf{L}}\,\mathbf{a}\approx\tilde{\mathbf{y}},
    \qquad
    \tilde{\mathbf{L}}:=
    \begin{bmatrix}
    \mathbf{L}\\
    \mu\mathbf{\Pi}\\
    \sqrt{\lambda}\,\mathbf{I}
    \end{bmatrix},
    \qquad
    \tilde{\mathbf{y}}:=
    \begin{bmatrix}
    \mathbf{y}\\
    \mathbf{0}\\
    \mathbf{0}
    \end{bmatrix}.
\end{equation}
This closed form solution to the optimization problem can be written as: 
\begin{theorem}[Closed-form solution of the short-horizon problem]
\label{thm:closed-form-short}
The objective
$\|\tilde{\mathbf{L}}\mathbf{a}-\tilde{\mathbf{y}}\|_2^{2}
=\|\mathbf{L}\mathbf{a}-\mathbf{y}\|_2^{2}+\mu^{2}\|\mathbf{\Pi}\mathbf{a}\|_2^{2}+\lambda\|\mathbf{a}\|_2^{2}$
is a convex quadratic with the unique minimizer
\begin{equation}
\label{eq:closed-form-short}
    \mathbf{a}^{\star}=\tilde{\mathbf{L}}^{+}\tilde{\mathbf{y}}
    =\bigl(\mathbf{L}^{\dagger}\mathbf{L}+\mu^{2}\mathbf{\Pi}^{\dagger}\mathbf{\Pi}+\lambda\mathbf{I}\bigr)^{-1}\mathbf{L}^{\dagger}\mathbf{y}.
\end{equation}
\end{theorem}

\begin{proof}
Stacking the three row groups of Eq~\eqref{eq:augmented} reproduces the three terms of the
objective, since $\tilde{\mathbf{y}}$ vanishes on the constraint and ridge rows. The normal
equations read
\begin{align}
    \tilde{\mathbf{L}}^{\dagger}\tilde{\mathbf{L}}\,\mathbf{a}
    &=\tilde{\mathbf{L}}^{\dagger}\tilde{\mathbf{y}},\\
    \bigl(\mathbf{L}^{\dagger}\mathbf{L}+\mu^{2}\mathbf{\Pi}^{\dagger}\mathbf{\Pi}+\lambda\mathbf{I}\bigr)\mathbf{a}
    &=\mathbf{L}^{\dagger}\mathbf{y}.
\end{align}
The matrix on the left is at least $\lambda\mathbf{I}\succ0$, hence invertible, which gives the
unique solution Eq~\eqref{eq:closed-form-short}. 
\end{proof}

The cost of implementing the matrix inversion on a quantum computer is governed by the
condition number of $\tilde{\mathbf{L}}$, which we bound next.

\begin{lemma}[Condition number of the short-horizon system]
\label{lem:kappa-short}
Let $\mathbf{X}:=[\bar{\mathbf{x}}_{t_0},\ldots,\bar{\mathbf{x}}_{t_{N-1}}]$ be the matrix of
input data vectors and $\pi_{\max}:=2\sqrt{2k}$. Then
\begin{equation}
    \sigma_{\min}(\tilde{\mathbf{L}})\ \ge\ \sqrt\lambda,
    \qquad
    \sigma_{\max}(\tilde{\mathbf{L}})\ \le\ \sqrt{\delta t^{2}\sigma_{\max}(\mathbf{X})^{2}+\mu^{2}\pi_{\max}^{2}+\lambda},
\end{equation}
and consequently
\begin{equation}
\label{eq:kappa-short}
    \kappa(\tilde{\mathbf{L}})\ \le\
    \sqrt{1+\frac{\delta t^{2}\sigma_{\max}(\mathbf{X})^{2}+\mu^{2}\pi_{\max}^{2}}{\lambda}} .
\end{equation}
\end{lemma}

\begin{proof}
For any $\mathbf{v}$, stacking the three row groups of~\eqref{eq:augmented} gives
\begin{equation}
\label{eq:Lv-norm}
    \|\tilde{\mathbf{L}}\mathbf{v}\|^{2}
    =\|\mathbf{L}\mathbf{v}\|^{2}+\mu^{2}\|\mathbf{\Pi}\mathbf{v}\|^{2}+\lambda\|\mathbf{v}\|^{2}.
\end{equation}
\emph{Lower bound.} The first two terms are nonnegative, so
$\|\tilde{\mathbf{L}}\mathbf{v}\|^{2}\ge\lambda\|\mathbf{v}\|^{2}$.

\emph{Upper bound.} Write $\mathbf{v}=\mathrm{vec}(\mathbf{M})$, so that
$(\bar{\mathbf{x}}^{\top}\otimes\mathbf{I})\mathbf{v}=\mathbf{M}\bar{\mathbf{x}}$, and let
$\mathbf{r}_j^{\dagger}$ be the rows of $\mathbf{M}$. Then
\begin{align}
    \|\mathbf{L}\mathbf{v}\|^{2}
    &=\delta t^{2}\sum_{i=0}^{N-1}\|\mathbf{M}\bar{\mathbf{x}}_{t_i}\|^{2}
     =\delta t^{2}\|\mathbf{M}\mathbf{X}\|_F^{2}\\
    &=\delta t^{2}\sum_{j}\mathbf{r}_j^{\dagger}\bigl(\mathbf{X}\mathbf{X}^{\dagger}\bigr)\mathbf{r}_j\\
    &\le\delta t^{2}\,\lambda_{\max}\bigl(\mathbf{X}\mathbf{X}^{\dagger}\bigr)\sum_j\|\mathbf{r}_j\|^{2}
     =\delta t^{2}\sigma_{\max}(\mathbf{X})^{2}\,\|\mathbf{v}\|^{2}.
\end{align}
With $\|\mathbf{\Pi}\|_2\le\pi_{\max}$ from Lemma~\ref{lem:Pi-norm}, Eq~\eqref{eq:Lv-norm} gives
$\|\tilde{\mathbf{L}}\mathbf{v}\|^{2}\le(\delta t^{2}\sigma_{\max}(\mathbf{X})^{2}+\mu^{2}\pi_{\max}^{2}+\lambda)\|\mathbf{v}\|^{2}$.
Dividing the two bounds gives Eq~\eqref{eq:kappa-short}.
\end{proof}

We now state the quantum learning algorithm for preparing a quantum state proportional to the learned vectorized Carleman Matrix. 

\begin{theorem}[Quantum algorithm for the short-horizon resource state]
\label{thm:resource-short}
Suppose we are given a unitary $U_{\tilde{\mathbf{y}}}$ preparing
$\ket{\tilde{\mathbf{y}}}=\tilde{\mathbf{y}}/\|\tilde{\mathbf{y}}\|$ and an
$(\alpha_L,a,0)$-block encoding $U_{\tilde{\mathbf{L}}}$ of $\tilde{\mathbf{L}}$. Then there
is a quantum algorithm that prepares a state $\epsilon$-close to
\begin{equation}
\label{eq:psiA-short}
    \ket{\psi_A}:=\frac{\mathbf{a}^{\star}}{\|\mathbf{a}^{\star}\|}
    =\frac{\mathrm{vec}(\bar{\mathbf{A}})}{\|\bar{\mathbf{A}}\|_F}
\end{equation}
using $\mathcal{O}\bigl(\alpha_L\,\kappa_L^{2}\log(\kappa_L/\epsilon)\bigr)$ queries to
$U_{\tilde{\mathbf{L}}}$ and $U_{\tilde{\mathbf{y}}}$ and $2n_C$ qubits for the solution register,
where $n_C:=\log_2D_C=\log_2k+kn$ and $\kappa_L:=\kappa(\tilde{\mathbf{L}})$ is bounded by
Lemma~\ref{lem:kappa-short}. Here $\bar{\mathbf{A}}$ denotes the learned Carleman matrix,
$\mathbf{a}^{\star}=\mathrm{vec}(\bar{\mathbf{A}})$.
\end{theorem}

\begin{proof}
The quantum singular value transformation implementation of the pseudoinverse applies an odd
polynomial approximation of $1/x$ of degree
$\mathcal{O}(\kappa_L\log(\kappa_L/\epsilon))$ to the singular values of $\tilde{\mathbf{L}}$,
one query to $U_{\tilde{\mathbf{L}}}$ per degree, and amplitude amplification of the normalized
output adds a factor $\mathcal{O}(\alpha_L\kappa_L)$. Applied to $\ket{\tilde{\mathbf{y}}}$ this
prepares $\tilde{\mathbf{L}}^{+}\tilde{\mathbf{y}}/\|\tilde{\mathbf{L}}^{+}\tilde{\mathbf{y}}\|$. The solution vector has
$D_C^{2}$ entries and hence occupies $\mathcal{O}(2n_C)$ qubits.
\end{proof}
From the prepared quantum state, the pauli coefficients of the carlemann matrix can be learned using shadow tomography. We discuss this in detail in the next section, where we focus on the learning problem in the general case. 
\subsection{Learning From long Time Horizon Data (General Case)}
\label{sec:long-horizon}
Having developed solutions to the learning problem in simpler settings, we now turn to the fully general case: learning the generator matrices of quadratic nonlinear neural ODEs from a dataset containing tensor products of the initial state and the corresponding state at time $t$. We assume that the Carleman linearization of the quadratic nonlinear teacher ODE converges. In contrast to the setting considered in the previous section, a first-order Taylor approximation is not applicable here, since the evolution time $t$ may be arbitrarily large. We therefore state the general learning problem formally below.
\begin{problem}[Nonlinear Neural ODE learning, exact form, long time horizon]
\label{prblm:exact}
Let the teacher ODE be of the form: 
\begin{equation}
    \dot{\mathbf{x}} = \mathbf{A}_1\mathbf{x} + \mathbf{A}_2(\mathbf{x}\otimes\mathbf{x}),
    \qquad
    \mathbf{A}_1 \in \mathbb{C}^{D\times D},\quad
    \mathbf{A}_2 \in \mathbb{C}^{D\times D^2},
    \qquad D=2^{n},
\end{equation}
For a Carleman Truncation order $k$, define the input vectors: $\bar{\mathbf{x}}_i = [\mathbf{x}_i(0),\mathbf{x}_i(0)^{\otimes 2},\ldots,\mathbf{x}_i(0)^{\otimes k}]^{\top}$, and for some time $t$,  the output vectors be: $\bar{\mathbf{y}}_i = [\mathbf{x}_i(t),\mathbf{x}_i(t)^{\otimes 2},\ldots,\mathbf{x}_i(t)^{\otimes k}]^{\top}$. 
Let $\mathcal{D}=\{(\bar{\mathbf{x}}_i,\bar{\mathbf{y}}_i)\}_{i=1}^{N}$ be a collection of such input output pairs, and let
\begin{equation}
\label{eq:target-coeffs}
    \mathbf{A}_1=\sum_{j=1}^{L}\theta_j\,\mathbf{P}_j,\quad \mathbf{P}_j\in\mathcal{P}_n,
    \qquad
    \ket{0}\otimes{\mathbf{A}}_2=\sum_{j=1}^{L'}\varphi_j\,\widetilde{\mathbf{P}}_j,
    \quad \widetilde{\mathbf{P}}_j\in\mathcal{P}_{2n},
\end{equation}
be the Pauli expansions of the unknown coefficient matrices, with
$\boldsymbol\theta\in\mathbb{C}^{L}$, $\boldsymbol\varphi\in\mathbb{C}^{L'}$. Let $ \mathbf{A}_C\in\mathcal{S}$ be Carleman Matrix constructed from the matrices $\mathbf{A}_1$, and $\mathbf{A}_2$. Solve
\begin{equation}
\label{eq:exact-problem}
    \min_{\mathbf{A}_C\in\mathbb{C}^{D_C\times D_C}}\
    \mathcal{L}(\mathbf{A}_C)
    :=\frac{1}{N}\sum_{i=1}^{N}
      \bigl\|e^{\mathbf{A}_C t}\bar{\mathbf{x}}_i-\bar{\mathbf{y}}_i\bigr\|_2^{2}
    \qquad\text{subject to}\qquad
    \mathbf{A}_C\in\mathcal{S},
\end{equation}
and return estimates $\hat{\boldsymbol\theta},\hat{\boldsymbol\varphi}$ to prescribed
accuracy $\varepsilon>0$.
\end{problem}
Note that Problem~\ref{prblm:exact} is harder than the linear problems treated earlier. This is due to the fact that we have a constraint on the generator matrix \(\mathbf{A}_C\), which means that we cannot directly apply the algorithm we developed for learning linear neural ODEs. If we were to ignore this constraint and treat the problem as a higher-dimensional linear ODE learning problem, then the learned generator need not generalize well outside the training distribution. Furthermore, the learned generator need not admit a sparse Pauli representation, which would also make learning the Pauli coefficients more difficult. Therefore, we need to find a way to enforce the Carleman Structure to the solution matrix. 

To enforce the constraint, we will first formulate a relaxed version of Problem~\ref{prblm:exact}, to make it easier for us to derive a closed form solution. For this relaxation procedure, first focus on the term $e^{{\mathbf{A}_C}t}\bar{\mathbf{x}}_i -\bar{\mathbf{y}}_i$. Replacing matrix exponential with taylor expansion upto order m, we get:
\begin{equation}
\label{eq:taylor-expansion}
    e^{{\mathbf{A}_C}t}\bar{\mathbf{x}}_i -\bar{\mathbf{y}}_i \approx  \left(\mathbf{I} + {\mathbf{A}_C}t + \frac{{\mathbf{A}_C}^2t^2}{2!} + \cdots \frac{{\mathbf{A}_C}^mt^m}{m!}\right)\bar{\mathbf{x}}_i -\bar{\mathbf{y}}_i
\end{equation}
The truncation error can be bounded as:
\begin{lemma}[Taylor Truncation error]
\label{lem:taylor-error}
Let $\nu:=\|\mathbf{A}_Ct\|$. Then for every $\bar{\mathbf{x}}$,
\begin{equation}
    \Bigl\|e^{\mathbf{A}_Ct}\bar{\mathbf{x}}
      -\sum_{p=0}^{m}\frac{(\mathbf{A}_Ct)^{p}}{p!}\bar{\mathbf{x}}\Bigr\|
    \le \frac{\nu^{m+1}}{(m+1)!}e^{\nu}\|\bar{\mathbf{x}}\| .
\end{equation}
\end{lemma}
\begin{proof}
The remainder is $\sum_{p>m}(\mathbf{A}_Ct)^{p}/p!$, of norm at most
$\sum_{p>m}\nu^{p}/p!\le\frac{\nu^{m+1}}{(m+1)!}\sum_{q\ge0}\nu^{q}/q!$.
\end{proof}
The relaxed and exact objectives therefore differ by
$\mathcal{O}\bigl(\nu^{m+1}e^{\nu}/(m+1)!\bigr)$ uniformly over the dataset, which is
below any target $\varepsilon$ once $m=\mathcal{O}\bigl(\log(1/\varepsilon)/\log\log(1/\varepsilon)\bigr)$ for bounded $\nu$.

Now we write vectorized version of Eq~\eqref{eq:taylor-expansion}. We use column-stacking vectorization, for which
$\operatorname{vec}(\mathbf{A}\mathbf{B}\mathbf{C})=(\mathbf{C}^{\top}\otimes\mathbf{A})\operatorname{vec}(\mathbf{B})$;
taking $\mathbf{A}=\mathbf{I}$ and $\mathbf{C}=\bar{\mathbf{x}}_i$ gives
$\mathbf{M}\bar{\mathbf{x}}_i=(\bar{\mathbf{x}}_i^{\top}\otimes\mathbf{I})\operatorname{vec}(\mathbf{M})$
for any matrix $\mathbf{M}$. Using this identity, we can write the right-hand side of
Eq~\eqref{eq:taylor-expansion} as:
\begin{align}
\label{eq:vec-taylor}
    \left( \mathbf{A}_C t + \frac{\mathbf{A}_C^2 t^2}{2!} + \cdots + \frac{\mathbf{A}_C^m t^m}{m!} \right)\bar{\mathbf{x}}_i
    &=
    (\bar{\mathbf{x}}_i^{\top} \otimes \mathbf{I})
    \operatorname{vec}\left(
    \mathbf{A}_C t + \frac{\mathbf{A}_C^2 t^2}{2!} + \cdots + \frac{\mathbf{A}_C^m t^m}{m!}
    \right)
\end{align}
Now, we can write: 
\begin{equation}
\label{eq:commutation}
\operatorname{vec}(\mathbf{A}_C^k) 
= \mathbf{C}_k \operatorname{vec}(\mathbf{A}_C)^{\otimes k},
\end{equation}
where $\mathbf{C}_k \in \mathbb{R}^{D_C^2 \times D_C^{2k}}$ is a coefficient matrix consisting of binary entries. If the generator $\mathbf{A}_c$ is $d_C$ sparse, and if we know the sparsity pattern of $\mathbf{A}_c$ then the number of nonzero entries in the coefficient matrix $\mathbf{C}_k$ can be reduced. The spectral norm of the the coefficient matrix $\mathbf{C}_k$ can be upper bounded by:
\begin{equation}
   \| \mathbf{C}_k \| \leq d_C^k
\end{equation}
To see why this is true, recall that each row of $\mathbf{C}_k$ corresponds to one entry of $\mathrm{vec}(\mathbf{A}_c^k)$, labelled by a pair of indices $(i_0, i_k)$ identifying the row and column of $\mathbf{A}_c^k$. Each column of $\mathbf{C}_k$ corresponds to one entry of the Kronecker power $\mathbf{a}_c^{\otimes k}$, which is a specific product of $k$ entries of $\mathbf{A}_c$. The binary entries of $\mathbf{C}_k$ record which products contribute to which entry of $\mathbf{A}_c^k$: by the standard walk-sum expansion of a matrix power, the entry $(i_0, i_k)$ of $\mathbf{A}_c^k$ is a sum over all length-$k$ paths of intermediate indices $i_0 \to i_1 \to i_2 \to \cdots \to i_k$, with each path contributing the product of the corresponding entries of $\mathbf{A}_c$. Hence each nonzero column of $\mathbf{C}_k$ corresponds to one such path, and places a single $1$ in the row $(i_0, i_k)$ matching that path's endpoints.

Once the sparsity pattern of $\mathbf{A}_c$ is known, any path that uses a structurally-zero entry of $\mathbf{A}_c$ contributes nothing and can be discarded, so only paths whose consecutive index pairs lie in the sparsity pattern survive. Because each surviving column of $\mathbf{C}_k$ carries exactly one $1$, columns with distinct endpoint pairs are mutually orthogonal, and the only overlap between rows comes from paths sharing the same endpoints. The spectral norm of $\mathbf{C}_k$ is therefore controlled by the largest number of admissible paths connecting any single pair of endpoints.

To bound this path count, fix a starting index $i_0$ and consider building a path forward one step at a time. At each step, the next index must correspond to a nonzero entry of $\mathbf{A}_c$ in the current row, and because $\mathbf{A}_c$ is $d_C$ sparse there are at most $d_C$ such choices. Over $k$ steps this yields at most $d_C^k$ admissible paths from $i_0$ to any endpoint. Since this bound holds uniformly over all starting indices and all target endpoints, the maximum path count between any single pair of endpoints is likewise at most $d_C^k$, which translates directly into the spectral norm bound $\|\mathbf{C}_k\| \leq d_C^k$ stated above.

Now we subsitute the commutation equation Eq~\eqref{eq:commutation} in Eq~\eqref{eq:vec-taylor} to get: 
\begin{equation}
    (\bar{\mathbf{x}}_i^{\top} \otimes \mathbf{I})
    \operatorname{vec}\left(
    \mathbf{A}_C t 
    + \frac{\mathbf{A}_C^2 t^2}{2!} 
    + \cdots 
    + \frac{\mathbf{A}_C^m t^m}{m!}
    \right)
    =
    (\bar{\mathbf{x}}_i^{\top} \otimes \mathbf{I})
    \left(
    t \operatorname{vec}(\mathbf{A}_C)
    + \cdots
    + \frac{t^m}{m!}\mathbf{C}_m
    \operatorname{vec}(\mathbf{A}_C)^{\otimes m}
    \right).
\end{equation}

The Carleman constraint $\mathbf{\Pi}\operatorname{vec}(\mathbf{A}_C)=\mathbf{0}$ lifts to the
tensor powers: for every $p\ge2$,
\begin{align}
   \mathbf{\Pi}^{(p)}\operatorname{vec}(\mathbf{A}_C)^{\otimes p}
   = \mathbf{0},
   \qquad
   \mathbf{\Pi}^{(p)}:=\sum_{l=1}^{p}
   \mathbf{I}^{\otimes(l-1)}\otimes\mathbf{\Pi}\otimes\mathbf{I}^{\otimes(p-l)},
\end{align}
since each term of $\mathbf{\Pi}^{(p)}\operatorname{vec}(\mathbf{A}_C)^{\otimes p}$ contains the factor $\mathbf{\Pi}\operatorname{vec}(\mathbf{A}_C)=\mathbf{0}$. For example, $\mathbf{\Pi}^{(2)}=\mathbf{I}\otimes\mathbf{\Pi}+\mathbf{\Pi}\otimes\mathbf{I}$.

Now, we can write a larger linear systems problem incorporating both the data constraints and the Carleman matrix constraints. For any data vector pairs 
$\{\bar{\mathbf{x}}_i,\bar{\mathbf{y}}_i\}$, we require:
\begin{equation}
\begin{bmatrix}
(\bar{\mathbf{x}}_i^{\top} \otimes \mathbf{I})t 
& (\bar{\mathbf{x}}_i^{\top} \otimes \mathbf{I})\dfrac{\mathbf{C}_2t^2}{2!} 
& \cdots 
& (\bar{\mathbf{x}}_i^{\top} \otimes \mathbf{I})\dfrac{\mathbf{C}_mt^m}{m!}
\\[6pt]
\mathbf{\Pi} 
& 0 
& \cdots 
& 0
\\
0 
& \mathbf{\Pi}^{(2)} 
& \cdots 
& 0
\\
\vdots 
& \vdots 
& \ddots 
& \vdots
\\
0 
& 0 
& \cdots 
& \mathbf{\Pi}^{(m)}
\end{bmatrix}
\begin{bmatrix}
\operatorname{vec}(\mathbf{A}_C)\\
\operatorname{vec}(\mathbf{A}_C)^{\otimes 2} \\
\vdots \\
\vdots \\
\operatorname{vec}(\mathbf{A}_C)^{\otimes m}
\end{bmatrix}
\approx
\begin{bmatrix}
\bar{\mathbf{y}}_i-\bar{\mathbf{x}}_i \\
\mathbf{0} \\
\vdots \\
\vdots \\ 
\mathbf{0}
\end{bmatrix}.
\end{equation}

Stacking all $N$ data points, the full augmented system becomes:
\begin{equation}
\label{eq:master-system}
\underbrace{
\begin{bmatrix}
(\bar{\mathbf{x}}_1^{\top} \otimes \mathbf{I}) 
& (\bar{\mathbf{x}}_1^{\top} \otimes \mathbf{I})\dfrac{\mathbf{C}_2}{2!} 
& \cdots 
& (\bar{\mathbf{x}}_1^{\top} \otimes \mathbf{I})\dfrac{\mathbf{C}_m}{m!}
\\[4pt]
\vdots & \vdots & \ddots & \vdots
\\[4pt]
(\bar{\mathbf{x}}_N^{\top} \otimes \mathbf{I})
& (\bar{\mathbf{x}}_N^{\top} \otimes \mathbf{I})\dfrac{\mathbf{C}_2}{2!} 
& \cdots 
& (\bar{\mathbf{x}}_N^{\top} \otimes \mathbf{I})\dfrac{\mathbf{C}_m}{m!}
\\
\hline
\mathbf{\Pi} & \mathbf{0} & \cdots & \mathbf{0}
\\
\mathbf{0} & \mathbf{\Pi}^{(2)} & \cdots & \mathbf{0}
\\
\vdots & \vdots & \ddots & \vdots
\\
\mathbf{0} & \mathbf{0} & \cdots & \mathbf{\Pi}^{(m)}
\end{bmatrix}
}_{\displaystyle \tilde{\mathbf{F}}}
\underbrace{
\begin{bmatrix}
\operatorname{vec}(\mathbf{A}_Ct)\\
\operatorname{vec}(\mathbf{A}_Ct)^{\otimes 2} \\
\vdots \\
\vdots \\
\operatorname{vec}(\mathbf{A}_Ct)^{\otimes m}
\end{bmatrix}
}_{\displaystyle \tilde{\mathbf{a}}}
\approx
\underbrace{
\begin{bmatrix}
\bar{\mathbf{y}}_1-\bar{\mathbf{x}}_1\\
\vdots\\
\bar{\mathbf{y}}_N-\bar{\mathbf{x}}_N\\
\hline
\mathbf{0}\\
\vdots\\
\mathbf{0}
\end{bmatrix}
}_{\displaystyle \tilde{\mathbf{b}}}.
\end{equation}
The lifted parameter vector $\tilde{\mathbf{a}} \in \mathbb{R}^{D_m}$ with $D_m = \sum_{p=1}^m D_C^{2p}$ collects all tensor powers, and the system matrix $\tilde{\mathbf{F}}$ has dimension $(ND_C + r_\Pi) \times D_m$, where $r_\Pi$ is the total number of Carleman constraint rows. The upper block in the equation above corresponds to the dataset constraints, while the lower block is due to Carleman consistency constraint requirements. For sufficiently large taylor truncation order $m$, the generator of the teacher ODE satisfies both the constraint equations. 

To solve for the unknown generator $\mathbf{A}_C$, we can now formulate a relaxed objective function which has terms corresponding to the data constraints, carlemann constraints and an extra norm penalty to penalize for large norm solutions. The relaxed training objective is given by: 

\begin{equation}
\label{eq:relaxed-objective}
    J_{m,\mu,\mathbf{\Lambda}}(\tilde{\mathbf{a}})
    :=\sum_{i=1}^{N}\Bigl\|\sum_{p=1}^{m}
       (\bar{\mathbf{x}}_i^{\top}\otimes\mathbf{I})\mathbf{\Phi}_p\tilde{\mathbf{a}}_p
       -(\bar{\mathbf{y}}_i-\bar{\mathbf{x}}_i)\Bigr\|_2^{2}
    +\mu^{2}\sum_{p=1}^{m}\bigl\|\mathbf{\Pi}^{(p)}\tilde{\mathbf{a}}_p\bigr\|_2^{2}
    +\tilde{\mathbf{a}}^{\dagger}\mathbf{\Lambda}\tilde{\mathbf{a}},
\end{equation}
with $\mathbf{\Phi}_p:=\mathbf{C}_p/p!$, $\mathbf{\Phi}_1=\mathbf{I}$ and
$\mathbf{\Pi}^{(1)}:=\mathbf{\Pi}$, and $\mathbf{\Lambda}=\mathrm{blkdiag}(\lambda_1\mathbf{I},\ldots,\lambda_m\mathbf{I})$,
$\lambda_p>0$. 
\\
Now, we state the main theorem deriving a closed form solution of the relaxed problem. 

\begin{theorem}[Closed-form solution of the relaxed problem]
\label{thm:closed-form}
Define the data block, the constraint block and the augmented system
\begin{equation}
\label{eq:blocks}
    \mathbf{G}:=\begin{bmatrix}
      (\bar{\mathbf{x}}_1^{\top}\otimes\mathbf{I})\mathbf{\Phi}_1 & \cdots &
      (\bar{\mathbf{x}}_1^{\top}\otimes\mathbf{I})\mathbf{\Phi}_m\\
      \vdots & \ddots & \vdots\\
      (\bar{\mathbf{x}}_N^{\top}\otimes\mathbf{I})\mathbf{\Phi}_1 & \cdots &
      (\bar{\mathbf{x}}_N^{\top}\otimes\mathbf{I})\mathbf{\Phi}_m
    \end{bmatrix},
    \quad
    \mathbf{\Pi}_{\mathrm{blk}}:=\mathrm{blkdiag}\bigl(\mathbf{\Pi},\mathbf{\Pi}^{(2)},
      \ldots,\mathbf{\Pi}^{(m)}\bigr),
\end{equation}

\begin{equation}
\label{eq:Ftilde}
    \tilde{\mathbf{F}}:=\begin{bmatrix}\mathbf{G}\\ \mu\mathbf{\Pi}_{\mathrm{blk}}\\
      \mathbf{\Lambda}^{1/2}\end{bmatrix},
    \qquad
    \tilde{\mathbf{b}}:=\begin{bmatrix}\bar{\mathbf{y}}_1-\bar{\mathbf{x}}_1\\ \vdots\\
      \bar{\mathbf{y}}_N-\bar{\mathbf{x}}_N\\ \mathbf{0}\\ \mathbf{0}\end{bmatrix}.
\end{equation}
Then $J_{m,\mu,\mathbf{\Lambda}}(\tilde{\mathbf{a}})
=\|\tilde{\mathbf{F}}\tilde{\mathbf{a}}-\tilde{\mathbf{b}}\|_2^{2}$ is a convex
quadratic, and for any $\mathbf{\Lambda}\succ0$ it has the unique minimizer
\begin{equation}
\label{eq:closed-form}
    \tilde{\mathbf{a}}^{\star}=\tilde{\mathbf{F}}^{+}\tilde{\mathbf{b}}
    =\bigl(\mathbf{G}^{\dagger}\mathbf{G}
      +\mu^{2}\mathbf{\Pi}_{\mathrm{blk}}^{\dagger}\mathbf{\Pi}_{\mathrm{blk}}
      +\mathbf{\Lambda}\bigr)^{-1}\mathbf{G}^{\dagger}\mathbf{b},
\end{equation}
where $\mathbf{b}$ is the data portion of $\tilde{\mathbf{b}}$. 
\end{theorem}

\begin{proof}
Stacking the three groups of rows in~\eqref{eq:Ftilde} reproduces the three terms
of~\eqref{eq:relaxed-objective}, since $\tilde{\mathbf{b}}$ vanishes on the constraint
and regularization rows. A sum of squares is convex, and its Hessian
$2(\mathbf{G}^{\dagger}\mathbf{G}+\mu^{2}\mathbf{\Pi}_{\mathrm{blk}}^{\dagger}
\mathbf{\Pi}_{\mathrm{blk}}+\mathbf{\Lambda})$ is positive definite whenever
$\mathbf{\Lambda}\succ0$, so the stationarity condition
$\tilde{\mathbf{F}}^{\dagger}\tilde{\mathbf{F}}\tilde{\mathbf{a}}
=\tilde{\mathbf{F}}^{\dagger}\tilde{\mathbf{b}}$ has the unique
solution~\eqref{eq:closed-form}.
\end{proof}

The cost of implementing~\eqref{eq:closed-form} on a quantum computer is governed by
the condition number of $\tilde{\mathbf{F}}$. Therefore, let us bound the condition number which will govern the complexity of quantum algorithm later in this section. 
 
\begin{lemma}[Condition number of the augmented system]
\label{lem:kappa}
Let $\mathbf{\Lambda}=\lambda\mathbf{I}$ with $\lambda>0$, let
$\mathbf{X}:=[\bar{\mathbf{x}}_1,\ldots,\bar{\mathbf{x}}_N]$ be the lifted data matrix,
and set
\begin{equation}
\label{eq:kappa-constants}
    \Gamma_G:=\sigma_{\max}(\mathbf{X})\,\Phi_{\Sigma},
    \qquad
    \Phi_\Sigma^{2}:=\sum_{p=1}^{m}\frac{\|\mathbf{C}_p\|^{2}}{(p!)^{2}},
    \qquad
    \pi_{\max}:=\bigl\|\mathbf{\Pi}_{\mathrm{blk}}\bigr\| .
\end{equation}
Then
\begin{equation}
\label{eq:sigma-bounds}
    \sigma_{\min}(\tilde{\mathbf{F}})\ \ge\ \sqrt{\lambda},
    \qquad
    \sigma_{\max}(\tilde{\mathbf{F}})\ \le\ \sqrt{\Gamma_G^{2}+\mu^{2}\pi_{\max}^{2}+\lambda},
\end{equation}
and consequently
\begin{equation}
\label{eq:kappaF-bound}
    \kappa(\tilde{\mathbf{F}})\ \le\
      \sqrt{1+\frac{\sigma_{\max}(\mathbf{X})^{2}\,\Phi_{\Sigma}^{2}+\mu^{2}\pi_{\max}^{2}}{\lambda}}
\end{equation}
\end{lemma}
 
\begin{proof}
For any $\mathbf{v}$, stacking the three row groups of~\eqref{eq:Ftilde} gives
\begin{equation}
\label{eq:Fv-norm}
    \|\tilde{\mathbf{F}}\mathbf{v}\|^{2}
    =\|\mathbf{G}\mathbf{v}\|^{2}+\mu^{2}\|\mathbf{\Pi}_{\mathrm{blk}}\mathbf{v}\|^{2}
      +\lambda\|\mathbf{v}\|^{2}.
\end{equation}
\emph{Lower bound.} The first two terms are nonnegative, so
$\|\tilde{\mathbf{F}}\mathbf{v}\|^{2}\ge\lambda\|\mathbf{v}\|^{2}$, i.e.\
$\sigma_{\min}(\tilde{\mathbf{F}})\ge\sqrt\lambda$.
 \emph{Upper bound.} 
 The $(i,p)$ block of $\mathbf{G}$ in~\eqref{eq:blocks} is the $i$-th
block of a stacked data matrix times the $p$-th block of a concatenated coefficient
matrix, so
\begin{equation}
\label{eq:G-factorized}
    \mathbf{G}=\mathbf{Z}\mathbf{\Phi},
    \qquad
    \mathbf{Z}:=\begin{bmatrix}\bar{\mathbf{x}}_1^{\top}\otimes\mathbf{I}\\ \vdots\\
      \bar{\mathbf{x}}_N^{\top}\otimes\mathbf{I}\end{bmatrix},
    \qquad
    \mathbf{\Phi}:=\begin{bmatrix}\mathbf{\Phi}_1 & \cdots & \mathbf{\Phi}_m\end{bmatrix}.
\end{equation}
 Now, we need to upper bound the norm of the matrix $\mathbf{G}$. Since $\mathbf{G} = \mathbf{Z}\mathbf{\Phi}$,from triangle inequality, we have  $\|\mathbf{G}\| \leq \|\mathbf{Z}\| \|\mathbf{\Phi}\|$. Now, we will bound the norm of the matrix $\mathbf{Z}$. 
 For $\mathbf{v}=\mathrm{vec}(\mathbf{M})$ we have
$(\bar{\mathbf{x}}_i^{\top}\otimes\mathbf{I})\mathrm{vec}(\mathbf{M})=\mathbf{M}\bar{\mathbf{x}}_i$.
Writing $\mathbf{r}_j^{\dagger}$ for the rows of $\mathbf{M}$, so that
$\|\mathbf{M}\|_F^{2}=\sum_j\|\mathbf{r}_j\|^{2}$, we obtain
\begin{align}
    \|\mathbf{Z}\mathbf{v}\|^{2}
    &=\sum_{i=1}^{N}\|\mathbf{M}\bar{\mathbf{x}}_i\|^{2}
      =\|\mathbf{M}\mathbf{X}\|_F^{2}
      \label{eq:Z-norm-1}\\
    &=\operatorname{tr}\bigl(\mathbf{M}\mathbf{X}\mathbf{X}^{\dagger}\mathbf{M}^{\dagger}\bigr)
      =\sum_{j}\mathbf{r}_j^{\dagger}\bigl(\mathbf{X}\mathbf{X}^{\dagger}\bigr)\mathbf{r}_j
      \label{eq:Z-norm-2}\\
    &\le\lambda_{\max}\bigl(\mathbf{X}\mathbf{X}^{\dagger}\bigr)\sum_{j}\|\mathbf{r}_j\|^{2}
      \label{eq:Z-norm-3}\\
    &=\sigma_{\max}(\mathbf{X})^{2}\,\|\mathbf{M}\|_F^{2}
      =\sigma_{\max}(\mathbf{X})^{2}\,\|\mathbf{v}\|^{2}.
      \label{eq:Z-norm}
\end{align}

so $\|\mathbf{Z}\|\le\sigma_{\max}(\mathbf{X})$. For the horizontal concatenation
$\mathbf{\Phi}=[\mathbf{\Phi}_1\cdots\mathbf{\Phi}_m]$,
$\|\mathbf{\Phi}\|^{2}=\|\sum_p\mathbf{\Phi}_p\mathbf{\Phi}_p^{\dagger}\|
\le\sum_p\|\mathbf{\Phi}_p\|^{2}=\Phi_\Sigma^{2}$. Hence
$\|\mathbf{G}\|\le\|\mathbf{Z}\|\|\mathbf{\Phi}\|\le\Gamma_G$, and Eq~\eqref{eq:Fv-norm}
gives $\|\tilde{\mathbf{F}}\mathbf{v}\|^{2}\le(\Gamma_G^{2}+\mu^{2}\pi_{\max}^{2}+\lambda)\|\mathbf{v}\|^{2}$. Dividing the two bounds gives Eq~\eqref{eq:kappaF-bound}.
\end{proof}

Now, we apply quantum linear systems solver algorithms for solving the matrix pseudo inverse problem, and prepare a quantum state containing information about the unknown generator. 

\begin{theorem}[Quantum Algorithm for Preparing the Carleman Propagator Resource State]
\label{thm:resource-prep}
Let $\dot{\mathbf{x}} = \mathbf{A}_1 \mathbf{x} + \mathbf{A}_2\,(\mathbf{x} \otimes \mathbf{x})$
be a quadratic nonlinear ODE whose Carleman linearization $\bar{\mathbf{A}}$ satisfies
the constraints $\mathbf{\Pi}\,\mathrm{vec}(\bar{\mathbf{A}}) = \mathbf{0}$, and consider
the relaxed version of Problem~\ref{prblm:exact} with lifted
system matrix $\tilde{\mathbf{F}} = [\mathbf{G};\,\mathbf{\Pi}_{\mathrm{blk}}]$ as defined in
Eqs.~\eqref{eq:blocks}--\eqref{eq:Ftilde}, Taylor truncation order $m$, and lifted
dimension $D_m = \sum_{p=1}^m n^{2p}$. Suppose we are given query access to the dataset $\{(\bar{\mathbf{x}}_i, \bar{\mathbf{y}}_i)\}_{i=1}^N$
generated by the dynamics, providing a unitary $U_{\tilde{\mathbf{b}}}$ that prepares
the normalized right-hand side $\ket{\tilde{\mathbf{b}}}$ and an
$(\alpha_F, a, 0)$-block encoding $U_{\tilde{\mathbf{F}}}$ of $\tilde{\mathbf{F}}$ with
$\alpha_F = \mathcal{O}(\|\tilde{\mathbf{F}}\|)$. Then there exists a quantum algorithm that prepares a state $\epsilon$-close to the normalized Carleman propagator resource state
\begin{equation}
    \ket{\tilde{\mathbf{a}}^\star}
    = \frac{\tilde{\mathbf{F}}^{+}\tilde{\mathbf{b}}}{\|\tilde{\mathbf{F}}^{+}\tilde{\mathbf{b}}\|}
\end{equation}
using
\begin{equation}
    \mathcal{O}\!\left(
        \alpha_F\,\kappa_F^{2}\,
        \log\!\left(\frac{\kappa_F}{\epsilon}\right)
    \right)
\end{equation}
queries to $U_{\tilde{\mathbf{F}}}$ and $U_{\tilde{\mathbf{b}}}$, and
$\mathcal{O}(m\log n)$ qubits. Here the condition number is bounded by
\begin{equation}
    \kappa_F = \kappa(\tilde{\mathbf{F}})
    \le  \sqrt{1+\frac{\sigma_{\max}(\mathbf{X})^{2}\,\Phi_{\Sigma}^{2}+\mu^{2}\pi_{\max}^{2}}{\lambda}}
\end{equation}
where $\sigma_{\max}(\mathbf{X})$ is the largest singular value of the data matrix
$\mathbf{X}$,
$\Phi_{\Sigma}^2 = \sum_{p=1}^m \|\mathbf{C}_p\|^2/(p!)^2$ is the Carleman lifting norm,
and $\pi_{\max} = \|\mathbf{\Pi}_{\mathrm{blk}}\|$. 
\end{theorem}
\begin{proof}
The resource state we wish to prepare is the normalized lifted solution
\begin{equation}
\label{eq:target-resource-state}
    \ket{\tilde{\mathbf{a}}^\star} = \frac{\tilde{\mathbf{a}}^\star}{\|\tilde{\mathbf{a}}^\star\|}
    = \frac{\tilde{\mathbf{F}}^+\tilde{\mathbf{b}}}{\|\tilde{\mathbf{F}}^+\tilde{\mathbf{b}}\|},
\end{equation}
with $\tilde{\mathbf{a}}^\star$ the least-squares solution of Eq.~\eqref{eq:closed-form}. Inorder to prepare the quantum state $\ket{\tilde{\mathbf{a}}^\star}$, we assume access to the following oracles, all of which can be constructed from query access to
the dataset $\{(\bar{\mathbf{x}}_i,\bar{\mathbf{y}}_i)\}_{i=1}^N$:
\begin{enumerate}
    \item A unitary $U_{\tilde{\mathbf{b}}}$ that prepares
    $\ket{\tilde{\mathbf{b}}} = \tilde{\mathbf{b}}/\|\tilde{\mathbf{b}}\|$. 
    \item An $(\alpha_F, a, 0)$-block encoding $U_{\tilde{\mathbf{F}}}$ of
    $\tilde{\mathbf{F}}$. The block $\mathbf{G}$ couples the data registers
    $(\mathbf{I}\otimes\bar{\mathbf{x}}_i^\top)$ to the fixed, sparse coefficient
    matrices $\mathbf{\Phi}_p = \mathbf{C}_p/p!$; the block
    $\mathbf{\Pi}_{\mathrm{blk}}$ is the block-diagonal Carleman-constraint operator
   . Both $\mathbf{C}_p$ (binary entries) and
    $\mathbf{\Pi}^{(p)}$ are row/column sparse and independent of the data, so they
    admit efficient block encodings; combining these with the data oracle through
    a linear-combination-of-unitaries yields $U_{\tilde{\mathbf{F}}}$ with
    subnormalization $\alpha_F = \mathcal{O}\!\left(\|\tilde{\mathbf{F}}\|\right)$.
\end{enumerate}
Given these, the quantum singular value transformation (QSVT) implementation of the
Moore--Penrose pseudoinverse~\cite{gilyen2019quantum} prepares
a state $\epsilon$-close to $\ket{\tilde{\mathbf{a}}^\star}$ by applying an odd
polynomial approximation of $1/x$ on the singular values of $\tilde{\mathbf{F}}$.
The polynomial that approximates $1/x$ to accuracy $\epsilon$ over the spectral
interval $[\sigma_{\min}^+(\tilde{\mathbf{F}}),\,\sigma_{\max}(\tilde{\mathbf{F}})]$
has degree
$\mathcal{O}\!\left(\kappa(\tilde{\mathbf{F}})\log(\kappa(\tilde{\mathbf{F}})/\epsilon)\right)$,
and each degree increment costs one query to $U_{\tilde{\mathbf{F}}}$. Recovering the
normalized output requires amplitude amplification, adding a
multiplicative factor $\mathcal{O}\!\left(\alpha_F\,\kappa(\tilde{\mathbf{F}})\right)$.
Hence the total cost is
\begin{equation}
\label{eq:proof-cost-in-kappa}
    \mathcal{O}\!\left(\alpha_F\,\kappa(\tilde{\mathbf{F}})^2
    \log\!\left(\frac{\kappa(\tilde{\mathbf{F}})}{\epsilon}\right)\right)
\end{equation}
queries to $U_{\tilde{\mathbf{F}}}$ and $U_{\tilde{\mathbf{b}}}$. From Lemma~\ref{lem:kappa}, the condition number
$\kappa(\tilde{\mathbf{F}})$ is upper bounded by:
\begin{equation}
\label{eq:kappa-bound}
    \kappa(\tilde{\mathbf{F}})
    =  \sqrt{1+\frac{\sigma_{\max}(\mathbf{X})^{2}\,\Phi_{\Sigma}^{2}+\mu^{2}\pi_{\max}^{2}}{\lambda}}
\end{equation}
Thus the condition number is governed by the data spectrum
$\sigma_{\max}(\mathbf{X})$, the Carleman lifting norms $\Phi_\Sigma$ and
$\pi_{\max}$, and the  hyperparameter $\lambda$, all of which are independent
of the ambient dimension $D$. The algorithm require $\mathcal{O}\!\left(\log D_m\right)=\mathcal{O}\!\left(m\log n\right)$ qubits to
index the $D_m=\sum_{p=1}^m n^{2p}$ lifted coordinates. This completes the proof.
\end{proof}
After padding with zeroes, the prepared quantum state is proportional to the quantum state given below: 
\begin{equation}
\label{eq:psiA}
    \ket{\psi_A}=\frac{1}{\sqrt{N_A}}\sum_{\ell=1}^{m}
      \ket{\ell-1}_{\mathsf{idx}}\otimes\ket{0^{2n_C}}^{\otimes(m-\ell)}\otimes
      \mathbf{a}^{\otimes\ell},
    \qquad
   ,
    \quad N_A:=\sum_{\ell=1}^{m}\|\mathbf{A}_Ct\|_F^{2l},
\end{equation}
which is normalized because the blocks are orthogonal and
$\|\mathbf{a}^{\otimes\ell}\|^{2}=s^{\ell}$. Note that the learned resource state need not exactly follow this tensor decomposition, as in, there could be some error between the learned Carleman state and the optimal solution. To simplify further analysis of the decoding algorithm, we ignore this error, and assume it can be controlled by tuning the hyperparameters in the objective function. 

To estimate pauli coefficients out of $\ket{\psi_A}$ and estimate the norm of the solution, we prepare a superposition of it against a reference of the same
shape built from maximally mixed states. First, let us define the state $\ket{\phi}$:
\begin{equation}
    \ket{\phi}:=D_C^{-1/2}\,\mathrm{vec}(\mathbf{I}_{D_C})
    =D_C^{-1/2}\sum_{j=0}^{D_C-1}\ket{j}\ket{j}
\end{equation}
on $2n_C$ qubits. Now, we define the propagator resource state:
\begin{definition}[Carlemann Propagator Resource State]
\label{def:xi}
With one ancilla qubit $\mathsf{a}$,
\begin{align}
    \ket{\Phi}&:=\frac{1}{\sqrt{m}}\sum_{\ell=1}^{m}
      \ket{\ell-1}_{\mathsf{idx}}\otimes\ket{0^{2n_C}}^{\otimes(m-\ell)}\otimes\ket{\phi}^{\otimes\ell},
    \label{eq:Phi}\\
    \ket{\xi}&:=\tfrac{1}{\sqrt2}\bigl(\ket{0}_{\mathsf a}\ket{\psi_A}
      +\ket{1}_{\mathsf a}\ket{\Phi}\bigr),
    \qquad \rho_\xi:=\ketbra{\xi}{\xi} .
    \label{eq:xi}
\end{align}
We write $U_\xi$ for the unitary preparing a state close to $\ket{\xi}$. Constructing the unitary $U_\xi$  require one call to
Theorem~\ref{thm:resource-prep} plus $\mathcal{O}(mn_C)$ gates for the Bell pairs. The
total register is
\begin{equation}
\label{eq:qubits}
    1+n_{\mathrm{idx}}+2mn_C
    =1+\lceil\log_2m\rceil+2m\bigl(\log_2k+kn\bigr)\ \text{qubits}.
\end{equation}
\end{definition}

From the resource state, we can extract Pauli Coefficients of the generator matrices $\mathbf{A}_1$, and $\mathbf{A}_2$ using Shadow Tomography. To do that, let us first construct decoding operators that lets us estimate functions of the pauli coefficients of the matrices $\mathbf{A}_1$, and $\mathbf{A}_2$. 
\begin{definition}[Block and total readout observables]
\label{def:obs}
With $\mathbf{E}_\ell:=\ketbra{\ell-1}{\ell-1}_{\mathsf{idx}}$, define for any
operator $O$ on $n_C$ qubits and each block $\ell\in\{1,\ldots,m\}$
\begin{equation}
\label{eq:obs}
    O_{\ell}:=\mathbf{E}_\ell\otimes\mathbf{I}^{\otimes(m-\ell)}\otimes
      (\mathbf{I}_{D_C}\otimes O)^{\otimes\ell},
    \qquad
    \widehat{O}_{\ell}:=\ketbra{0}{1}_{\mathsf a}\otimes O_{\ell}\ketbra{\Phi}{\Phi},
\end{equation}
and the total readout observable obtained by summing over all blocks,
\begin{equation}
\label{eq:Otot}
    O_{\mathrm{tot}}:=\sum_{\ell=1}^{m}O_{\ell},
    \qquad
    \widehat{O}_{\mathrm{tot}}:=\sum_{\ell=1}^{m}\widehat{O}_{\ell}
    =\ketbra{0}{1}_{\mathsf a}\otimes O_{\mathrm{tot}}\ketbra{\Phi}{\Phi},
\end{equation}
together with the block-weight projectors
$W_\ell:=\ketbra{0}{0}_{\mathsf a}\otimes\mathbf{E}_\ell$. Here
$(\mathbf{I}_{D_C}\otimes O)$ acts on one $2n_C$-qubit data register, on its second
$n_C$-qubit half, and $\ket{\Phi}$ is the reference state of Eq~\eqref{eq:Phi}.
\end{definition}
The projector $\ketbra{\Phi}{\Phi}$ on the right of each readout observable is the only
difference from the naive choice $\ketbra{0}{1}_{\mathsf a}\otimes O_{\ell}$. Since
$\ket{\Phi}$ is a known state, this projector does not change any of the expectation values
below, because the $\ket{1}_{\mathsf a}$ term of $\ket{\xi}$ is exactly $\ket{\Phi}$. However,
it makes every readout observable a rank one operator, and we will see that this makes
their shadow norm a constant.
These readout observables help us to estimate the functions of Pauli coefficients of the Carlemann Matrix $\mathbf{A}_C$. We formulate this in the lemma below.

\begin{lemma}[Estimating functions of pauli coefficients]
\label{lem:obs}
For every operator $O$ on $n_C$ qubits and every $\ell$,
\begin{equation}
\label{eq:identities}
    \tr\bigl(\widehat{O}_{\ell}\,\rho_\xi\bigr)=\frac{x_O^{\ell}}{2\sqrt{mN_A}},
    \qquad
    x_O:=\bra{\mathbf{a}}(\mathbf{I}_{D_C}\otimes O)\ket{\phi}
       =\frac{\tr\bigl(\mathbf{A}_C^{\dagger}t\,O\bigr)}{\sqrt{D_C}},
\end{equation}
and $\tr(W_\ell\rho_\xi)=s^{\ell}/(2N_A)$. The real and imaginary parts of
$\tr(\widehat{O}_{\ell}\rho_\xi)$ are the expectation values of the Hermitian
observables
\begin{equation}
\label{eq:reim}
    M^{re}_{\ell}:=\tfrac12\bigl(\widehat{O}_\ell+\widehat{O}_\ell^{\dagger}\bigr),
    \qquad
    M^{im}_{\ell}:=\tfrac{1}{2\mathrm{i}}\bigl(\widehat{O}_\ell-\widehat{O}_\ell^{\dagger}\bigr).
\end{equation}
\end{lemma}

\begin{proof}
First, we write down the carlemann propagator resource state from Definition~\ref{def:xi}.

\begin{equation}
\label{eq:xi-explicit}
\begin{aligned}
\ket{\xi}
=
\frac{1}{\sqrt{2}}
\Bigg[
&\ket{0}_{\mathsf a}\otimes\frac{1}{\sqrt{N_A}}
\sum_{\ell=1}^{m}
\ket{\ell-1}\otimes
\ket{0^{2n_C}}^{\otimes(m-\ell)}
\otimes \mathbf{a}^{\otimes\ell}
\\
&+
\ket{1}_{\mathsf a}\otimes\frac{1}{\sqrt{m}}
\sum_{\ell'=1}^{m}
\ket{\ell'-1}\otimes
\ket{0^{2n_C}}^{\otimes(m-\ell')}
\otimes \ket{\phi}^{\otimes\ell'}
\Bigg].
\end{aligned}
\end{equation}

i.e.\ the $\ket{0}_{\mathsf a}$ term is
$\frac{1}{\sqrt{2N_A}}\bigl[\ket{0}\ket{0^{2n_C}}^{\otimes(m-1)}\!\otimes\mathbf{a}
+\ket{1}\ket{0^{2n_C}}^{\otimes(m-2)}\!\otimes\mathbf{a}^{\otimes2}+\cdots
+\ket{m-1}\otimes\mathbf{a}^{\otimes m}\bigr]$,
and the $\ket{1}_{\mathsf a}$ term the same with
$\mathbf{a}\mapsto\ket{\phi}$, $N_A\mapsto m$.\\

Since $\widehat{O}_\ell=\ketbra{0}{1}_{\mathsf a}\otimes O_\ell\ketbra{\Phi}{\Phi}$ annihilates
$\ket{0}_{\mathsf a}$ on the right, only the $\ket{1}_{\mathsf a}$ term of $\ket{\xi}$
survives, and on this term the projector acts trivially since $\braket{\Phi}{\Phi}=1$,
\begin{align}
    \widehat{O}_\ell\ket{\xi}
    &=\tfrac{1}{\sqrt2}\Bigl(\ket{0}_{\mathsf a}\underbrace{\braket{1}{0}}_{=\,0}\otimes O_\ell\ket{\Phi}\braket{\Phi}{\psi_A}
      +\ket{0}_{\mathsf a}\underbrace{\braket{1}{1}}_{=\,1}\otimes O_\ell\ket{\Phi}\underbrace{\braket{\Phi}{\Phi}}_{=\,1}\Bigr)
    \nonumber\\
    &=\tfrac{1}{\sqrt2}\ket{0}_{\mathsf a}\otimes O_\ell\ket{\Phi}.
\end{align}
Taking the inner product with $\ket{\xi}$, only its $\ket{0}_{\mathsf a}$ term contributes,
\begin{equation}
\label{eq:cross}
    \tr\bigl(\widehat{O}_\ell\rho_\xi\bigr)=\bra{\xi}\widehat{O}_\ell\ket{\xi}
      =\tfrac12\bra{\psi_A}O_\ell\ket{\Phi} .
\end{equation}
Now, we see that: 
\begin{equation}
\label{eq:OonPhi}
    O_\ell\ket{\Phi}=\frac{1}{\sqrt m}\ket{\ell-1}\otimes\ket{0^{2n_C}}^{\otimes(m-\ell)}
      \otimes\bigl[(\mathbf{I}_{D_C}\otimes O)\ket{\phi}\bigr]^{\otimes\ell},
\end{equation}
Taking the inner product with $\ket{\psi_A}$, we get the below result:
\begin{equation}
\label{eq:overlap}
    \bra{\psi_A}O_\ell\ket{\Phi}
    =\frac{1}{\sqrt{mN_A}}\Bigl\langle\mathbf{a}^{\otimes\ell}\Bigm|
      \bigl[(\mathbf{I}_{D_C}\otimes O)\ket{\phi}\bigr]^{\otimes\ell}\Bigr\rangle
    =\frac{1}{\sqrt{mN_A}}
      \Bigl(\underbrace{\bra{\mathbf{a}}(\mathbf{I}_{D_C}\otimes O)\ket{\phi}}_{=\,x_O}\Bigr)^{\!\ell}.
\end{equation}

With $\mathbf{a}=\mathrm{vec}(\mathbf{A}_Ct)$, $\ket{\phi}=D_C^{-1/2}\mathrm{vec}(\mathbf{I})$
and $(\mathbf{I}_{D_C}\otimes O)\mathrm{vec}(\mathbf{I})=\mathrm{vec}(O)$,
\begin{equation}
\label{eq:xO}
    x_O=\frac{1}{\sqrt{D_C}}\bigl\langle\mathrm{vec}(\mathbf{A}_Ct),\mathrm{vec}(O)\bigr\rangle
      =\frac{\tr(\mathbf{A}_C^{\dagger}t\,O)}{\sqrt{D_C}} .
\end{equation}
For the block weights,
$\tr(W_\ell\rho_\xi)=\tfrac12\|\mathbf{E}_\ell\ket{\psi_A}\|^{2}=\tfrac12 s^{\ell}/N_A$.
Finally $M^{re}_\ell,M^{im}_\ell$ are Hermitian with
$\tr(M^{re}_\ell\rho_\xi)=\operatorname{Re}(\tr(\widehat{O}_\ell\rho_\xi))$ and
$\tr(M^{im}_\ell\rho_\xi)=\operatorname{Im}(\tr(\widehat{O}_\ell\rho_\xi))$.
\end{proof}

Each term of the resource state thus returns a different power of the same scalar
$x_O$, and the total observable of Eq~\eqref{eq:Otot} returns their sum, which is a
geometric series in $x_O$. We will estimate this quantity and compute the value of the coefficients by finding the roots of the resultant polynomial equation. In order to guarantee that we can estimate this quantity efficiently, we need to show that the magnitude of this quantity is not exponentially small in general. We show this in the lemma below: 

\begin{lemma}[Total readout observable]
\label{lem:total}
Let $O$ be any operator on $n_C$ qubits, and define
\begin{equation}
\label{eq:vartheta}
    \vartheta_O:=\frac{|x_O|}{\sqrt s}
    =\frac{\bigl|\tr(\mathbf{A}_C^{\dagger}O)\bigr|}{\sqrt{D_C}\;\|\mathbf{A}_C\|_F}
    \ \in[0,1].
\end{equation}
In particular, if $O=S$ is a Pauli string and
$\mathbf{A}_C=\sum_{S'}\alpha_{S'}S'$ is the Pauli expansion of the Carleman matrix on
$n_C$ qubits, then $x_S=t\sqrt{D_C}\,\bar\alpha_S$ and
\begin{equation}
\label{eq:vartheta-pauli}
    \vartheta_S=\frac{|\alpha_S|}{\|\boldsymbol\alpha\|_2},
    \qquad
    \|\boldsymbol\alpha\|_2^{2}:=\sum_{S'}|\alpha_{S'}|^{2}=\frac{\|\mathbf{A}_C\|_F^{2}}{D_C}.
\end{equation}
The total readout observable measures the geometric series
\begin{equation}
\label{eq:geometric-series}
    \tr\bigl(\widehat{O}_{\mathrm{tot}}\,\rho_\xi\bigr)
    =\frac{1}{2\sqrt{mN_A}}\sum_{\ell=1}^{m}x_O^{\ell}.
\end{equation}
If $|x_O|\ge3$, then its magnitude, and that of its top block $\ell=m$, are bounded below
independently of $D_C$,
\begin{equation}
\label{eq:lower-large}
    \bigl|\tr(\widehat{O}_{\mathrm{tot}}\rho_\xi)\bigr|\ \ge\ \frac{\vartheta_O^{\,m}}{4m},
    \qquad
    \bigl|\tr(\widehat{O}_{m}\rho_\xi)\bigr|\ \ge\ \frac{\vartheta_O^{\,m}}{2m}.
\end{equation}
\end{lemma}

\begin{proof}
The identity~\eqref{eq:geometric-series} follows from Lemma~\ref{lem:obs} and linearity of
the trace,
\begin{align}
    \tr\bigl(\widehat{O}_{\mathrm{tot}}\rho_\xi\bigr)
    =\sum_{\ell=1}^{m}\tr\bigl(\widehat{O}_{\ell}\rho_\xi\bigr)
    =\sum_{\ell=1}^{m}\frac{x_O^{\ell}}{2\sqrt{mN_A}} .
\end{align}

 By~\eqref{eq:xO}, $x_O=t\,\tr(\mathbf{A}_C^{\dagger}O)/\sqrt{D_C}$,
and $\sqrt s=\|\mathbf{A}_Ct\|_F=t\|\mathbf{A}_C\|_F$, so $t$ cancels in the ratio.
By Cauchy--Schwarz, $|\tr(\mathbf{A}_C^{\dagger}O)|\le\|\mathbf{A}_C\|_F\|O\|_F$, so
$\vartheta_O\le\|O\|_F/\sqrt{D_C}\le1$. For a Pauli string $S$,
$\tr(\mathbf{A}_C^{\dagger}S)=D_C\,\bar\alpha_S$ by trace
orthogonality, hence
\begin{align}
    x_S=\frac{t\,D_C\,\bar\alpha_S}{\sqrt{D_C}}=t\sqrt{D_C}\,\bar\alpha_S,
    \qquad
    \|\mathbf{A}_C\|_F^{2}=\tr(\mathbf{A}_C^{\dagger}\mathbf{A}_C)=D_C\sum_{S'}|\alpha_{S'}|^{2},
\end{align}
and dividing gives~\eqref{eq:vartheta-pauli}: both $t$ and $\sqrt{D_C}$ cancel.

 Since $|x_O|\ge3$, the top term of the series dominates the others,
\begin{align}
    \Bigl|\sum_{\ell=1}^{m}x_O^{\ell}\Bigr|
    \ \ge\ |x_O|^{m}-\sum_{\ell=1}^{m-1}|x_O|^{\ell}
    \ \ge\ |x_O|^{m}-\frac{|x_O|^{m}}{|x_O|-1}
    \ \ge\ \frac{|x_O|^{m}}{2}.
\end{align}

Since $\vartheta_O\le1$, we have $s\ge|x_O|^{2}\ge9$, so every term of
$N_A=\sum_{\ell=1}^{m}s^{\ell}$ is at most $s^{m}$, and the product bound
\begin{align}
    N_A\ \le\ m\,s^{m}
\end{align}
holds. Dividing the two bounds, we get:
\begin{align}
    \bigl|\tr(\widehat{O}_{\mathrm{tot}}\rho_\xi)\bigr|
    \ \ge\ \frac{|x_O|^{m}/2}{2\sqrt m\,\sqrt{m\,s^{m}}}
    =\frac{1}{4m}\Bigl(\frac{|x_O|}{\sqrt s}\Bigr)^{m}
    =\frac{\vartheta_O^{\,m}}{4m} .
\end{align}
For a Pauli string this is $\frac{1}{4m}(|\alpha_S|/\|\boldsymbol\alpha\|_2)^{m}$; the factors
$(t\sqrt{D_C})^{m}$ in numerator and denominator have cancelled. The top block alone gives,
by Lemma~\ref{lem:obs} and the same bound on $N_A$,
$|\tr(\widehat{O}_m\rho_\xi)|=|x_O|^{m}/(2\sqrt{mN_A})\ge\vartheta_O^{\,m}/(2m)$.
\end{proof}

\subsubsection*{Decoding operators for the coefficient matrices}

We now choose the operator $O$ so that the ratio $\vartheta_O$ is a fixed multiple of a
target Pauli coefficient. For ease of derivation, we consider a padded version of the Carleman matrix, where every block of $\mathbf{A}_C$ is a square matrix of dimension
$D^{k}\times D^{k}$. Following the convention of Eq.~\eqref{eq:psiA}, a level-$j$ vector
occupies the last $j$ data registers and the first $k-j$ are padded with zeros. The
coefficient matrices are embedded accordingly,
\begin{equation}
\label{eq:padded-blocks}
    \mathrm{pad}(\mathbf{A}_1)=\bigl(\ket{0}\bra{0}\bigr)^{\otimes(k-1)}\otimes\mathbf{A}_1,
    \qquad
    \mathrm{pad}(\widehat{\mathbf{A}}_2)=\bigl(\ket{0}\bra{0}\bigr)^{\otimes(k-2)}\otimes\widehat{\mathbf{A}}_2,
    \qquad
    \widehat{\mathbf{A}}_2:=\ket{0}\otimes\mathbf{A}_2,
\end{equation}
where $\widehat{\mathbf{A}}_2$ is the square $D^{2}\times D^{2}$ version of $\mathbf{A}_2$
whose sparse Pauli decomposition $\widehat{\mathbf{A}}_2=\sum_j\varphi_j\widetilde{\mathbf{P}}_j$
we wish to extract. More generally, the level-$j$ diagonal block of $\mathbf{A}_C$ is
$(\ket{0}\bra{0})^{\otimes(k-j)}\otimes\sum_{l=1}^{j}\mathbf{I}^{\otimes(l-1)}\otimes\mathbf{A}_1\otimes\mathbf{I}^{\otimes(j-l)}$,
and the level-$j$ super-diagonal block is
$(\ket{0}\bra{0})^{\otimes(k-j-1)}\otimes\bigl(\ket{0}\otimes\sum_{l=1}^{j}\mathbf{I}^{\otimes(l-1)}\otimes\mathbf{A}_2\otimes\mathbf{I}^{\otimes(j-l)}\bigr)$.

\paragraph{Extracting the coefficients of $\mathbf{A}_1$.}
The level-$1$ block from Eq~\eqref{eq:padded-blocks} is a single, zero-padded copy of
$\mathbf{A}_1$. We now define the following decoding operator: 
\begin{equation}
\label{eq:decoding-A1}
    S_{\mathbf{A}_1,j}:=\mathbf{I}_{\mathrm{idx}}\otimes\mathbf{I}^{\otimes(k-1)}\otimes\mathbf{P}_j^{\dagger},
\end{equation}
 We now show that this matrix picks up the coefficient
$\theta_j$ from every level, and nothing from $\mathbf{A}_2$. Write $\mathbf{A}_C$ as a sum
over its diagonal and super-diagonal blocks, labelling the levels by $r=1,\ldots,k$ and
the corresponding index states by $\ket{r-1}_{\mathrm{idx}}$,
\begin{equation}
\label{eq:AC-blocks}
    \mathbf{A}_C=\sum_{r=1}^{k}\ket{r-1}\bra{r-1}_{\mathrm{idx}}\otimes\mathbf{D}_r
      +\sum_{r=1}^{k-1}\ket{r-1}\bra{r}_{\mathrm{idx}}\otimes\mathbf{U}_r ,
\end{equation}
where the diagonal blocks contain only $\mathbf{A}_1$ and the super-diagonal blocks
contain only $\mathbf{A}_2$,
\begin{align}
    \mathbf{D}_r&=\bigl(\ket{0}\bra{0}\bigr)^{\otimes(k-r)}\otimes
      \sum_{l=1}^{r}\mathbf{I}^{\otimes(l-1)}\otimes\mathbf{A}_1\otimes\mathbf{I}^{\otimes(r-l)},
      \label{eq:Dr}\\
    \mathbf{U}_r&=\bigl(\ket{0}\bra{0}\bigr)^{\otimes(k-r-1)}\otimes
      \Bigl(\ket{0}\otimes\sum_{l=1}^{r}\mathbf{I}^{\otimes(l-1)}\otimes\mathbf{A}_2\otimes\mathbf{I}^{\otimes(r-l)}\Bigr).
      \label{eq:Ur}
\end{align}
Since $\mathbf{P}_j$ is Hermitian,
$S_{\mathbf{A}_1,j}^{\dagger}=\mathbf{I}_{\mathrm{idx}}\otimes\mathbf{R}_j$ with
$\mathbf{R}_j:=\mathbf{I}^{\otimes(k-1)}\otimes\mathbf{P}_j$ the data-register part of the string.
Using linearity of the trace and
$\tr(\mathbf{X}\otimes\mathbf{Y})=\tr(\mathbf{X})\tr(\mathbf{Y})$ to separate the Carleman
index register from the data registers,
\begin{align}
    \tr\bigl(S_{\mathbf{A}_1,j}^{\dagger}\mathbf{A}_C\bigr)
    &=\sum_{r=1}^{k}\tr\bigl(\ket{r-1}\bra{r-1}\bigr)\,
       \tr\bigl(\mathbf{R}_j\mathbf{D}_r\bigr)
     +\sum_{r=1}^{k-1}\tr\bigl(\ket{r-1}\bra{r}\bigr)\,
       \tr\bigl(\mathbf{R}_j\mathbf{U}_r\bigr)
     \label{eq:A1-step1}\\
    &=\sum_{r=1}^{k}1\cdot
       \tr\bigl(\mathbf{R}_j\mathbf{D}_r\bigr)
     +\sum_{r=1}^{k-1}\underbrace{\langle r|r-1\rangle}_{=\,0}\cdot
       \tr\bigl(\mathbf{R}_j\mathbf{U}_r\bigr)
     \label{eq:A1-step2}\\
    &=\sum_{r=1}^{k}
       \tr\bigl(\mathbf{R}_j\mathbf{D}_r\bigr).
     \label{eq:A1-step3}
\end{align}
The second sum in~\eqref{eq:A1-step2} vanishes because the trace of the matrix
$\ket{r-1}\bra{r}$ is zero. Therefore, the coefficients of
$\mathbf{A}_2$ do not contribute to the sum. Only the diagonal blocks, which contain
$\mathbf{A}_1$ alone, remain. Next we evaluate a single diagonal block. The first $k-r$ data registers carry the
padding $(\ket{0}\bra{0})^{\otimes(k-r)}$, against which the string has identities, and the
last $r$ registers carry the Kronecker sum. Substituting~\eqref{eq:Dr},
\begin{align}
    \tr\bigl(\mathbf{R}_j\mathbf{D}_r\bigr)
    &=\underbrace{\tr\Bigl(\bigl(\ket{0}\bra{0}\bigr)^{\otimes(k-r)}\Bigr)}_{=\,1}
      \sum_{l=1}^{r}
      \tr\Bigl(\bigl(\mathbf{I}^{\otimes(r-1)}\!\otimes\mathbf{P}_j\bigr)
      \bigl(\mathbf{I}^{\otimes(l-1)}\!\otimes\mathbf{A}_1\!\otimes\mathbf{I}^{\otimes(r-l)}\bigr)\Bigr)
     \label{eq:A1-step4}\\
    &=\sum_{l=1}^{r-1}\underbrace{D^{r-2}\,\tr(\mathbf{A}_1)\,\tr(\mathbf{P}_j)}_{=\,0}
     \;+\;\tr\bigl(\mathbf{I}^{\otimes(r-1)}\bigr)\,\tr\bigl(\mathbf{P}_j\mathbf{A}_1\bigr)
     \label{eq:A1-step5}\\
    &=D^{r-1}\cdot D\,\theta_j\ =\ D^{r}\,\theta_j .
     \label{eq:A1-step6}
\end{align}
In Eq~\eqref{eq:A1-step5} we split the Kronecker sum. For $l<r$, $\mathbf{A}_1$ sits on an
earlier register and the last register carries only $\mathbf{P}_j$, so the trace factorizes
into $\tr(\mathbf{I})^{r-2}=D^{r-2}$ from the remaining identities, times $\tr(\mathbf{A}_1)$,
times $\tr(\mathbf{P}_j)=0$ for $\mathbf{P}_j\ne\mathbf{I}$. For $l=r$, $\mathbf{A}_1$
sits on the last register, the same register as $\mathbf{P}_j$, and the Pauli expansion
gives $\tr(\mathbf{P}_j\mathbf{A}_1)=D\theta_j$. Each level therefore contributes exactly one
copy of $\theta_j$, weighted by the dimension $D^{r}$ of the registers it occupies.
Substituting Eq~\eqref{eq:A1-step6} into Eq~\eqref{eq:A1-step3},
\begin{equation}
\label{eq:trace-A1}
    \tr\bigl(S_{\mathbf{A}_1,j}^{\dagger}\mathbf{A}_C\bigr)=\theta_j\sum_{r=1}^{k}D^{r},
\end{equation}
so that the Pauli coefficient of $\mathbf{A}_C$ on this string is
\begin{equation}
\label{eq:alpha-A1}
    \alpha_{S_{\mathbf{A}_1,j}}=\frac{\tr(S_{\mathbf{A}_1,j}^{\dagger}\mathbf{A}_C)}{D_C}
    =c_k\,\theta_j,
    \qquad
    c_k:=\frac1k\sum_{j'=1}^{k}D^{j'-k}=\frac{1-D^{-k}}{k\,(1-D^{-1})}\ \in\Bigl[\frac1k,\frac{2}{k}\Bigr].
\end{equation}

The same idea applies to $\widehat{\mathbf{A}}_2$, which is in the super-diagonal blocks
$\mathbf{U}_r$ of~\eqref{eq:Ur}. In block $r$, the Kronecker term $l=1$ is an unshifted copy of
$\widehat{\mathbf{A}}_2$: it acts on the first two of the last $r+1$ data registers, that is on
registers $(k-r,\,k-r+1)$, with identities on the $r-1$ registers after them. We collect these
copies from every super-diagonal block with
\begin{equation}
\label{eq:decoding-A2}
    S_{\widehat{\mathbf{A}}_2,j}
    :=\sum_{r=1}^{k-1}\ket{r-1}\bra{r}_{\mathrm{idx}}\otimes\mathbf{I}^{\otimes(k-r-1)}
      \otimes\widetilde{\mathbf{P}}_j^{\dagger}\otimes\mathbf{I}^{\otimes(r-1)} ,
\end{equation}
whose index factors match those of the blocks $\mathbf{U}_r$ in~\eqref{eq:AC-blocks}. Write
$\widetilde{\mathbf{R}}_{j,r}:=\mathbf{I}^{\otimes(k-r-1)}\otimes\widetilde{\mathbf{P}}_j\otimes\mathbf{I}^{\otimes(r-1)}$
for the data-register part of the $r$-th term, so that
$S_{\widehat{\mathbf{A}}_2,j}^{\dagger}=\sum_r\ket{r}\bra{r-1}\otimes\widetilde{\mathbf{R}}_{j,r}$.
Substituting~\eqref{eq:AC-blocks} and separating the index register as before,
\begin{align}
    \tr\bigl(S_{\widehat{\mathbf{A}}_2,j}^{\dagger}\mathbf{A}_C\bigr)
    &=\sum_{r=1}^{k-1}\sum_{r'=1}^{k}\tr\bigl(\ket{r}\bra{r-1}\,\ket{r'-1}\bra{r'-1}\bigr)\,
       \tr\bigl(\widetilde{\mathbf{R}}_{j,r}\mathbf{D}_{r'}\bigr)
     \nonumber\\
    &\quad+\sum_{r=1}^{k-1}\sum_{r'=1}^{k-1}\tr\bigl(\ket{r}\bra{r-1}\,\ket{r'-1}\bra{r'}\bigr)\,
       \tr\bigl(\widetilde{\mathbf{R}}_{j,r}\mathbf{U}_{r'}\bigr)
     \label{eq:A2-step1}\\
    &=\sum_{r=1}^{k-1}\sum_{r'=1}^{k}\underbrace{\delta_{r,r'}\,\langle r'-1|r\rangle}_{=\,0}\,
       \tr\bigl(\widetilde{\mathbf{R}}_{j,r}\mathbf{D}_{r'}\bigr)
     \nonumber\\
    &\quad+\sum_{r=1}^{k-1}\sum_{r'=1}^{k-1}\underbrace{\delta_{r,r'}\,\langle r'|r\rangle}_{=\,\delta_{r,r'}}\,
       \tr\bigl(\widetilde{\mathbf{R}}_{j,r}\mathbf{U}_{r'}\bigr)
     \label{eq:A2-step2}\\
    &=\sum_{r=1}^{k-1}\tr\bigl(\widetilde{\mathbf{R}}_{j,r}\mathbf{U}_{r}\bigr).
     \label{eq:A2-step3}
\end{align}
The diagonal blocks, and with them $\mathbf{A}_1$, drop out because the index operators do not
match, and each term of Eq~\eqref{eq:decoding-A2} picks out exactly one super-diagonal block. Within
block $r$, only the Kronecker term $l=1$ is an unpermuted copy of $\widehat{\mathbf{A}}_2$; the
terms $l\ge2$ carry a register permutation that moves the fresh $\ket{0}$ to the front, and their
overlap with $\widetilde{\mathbf{R}}_{j,r}$ depends only on the coefficients of
$\widehat{\mathbf{A}}_2$ whose Pauli string has the form $P_a\otimes\mathbf{I}$. For $k\ge3$ we
therefore assume that the sparse Pauli decomposition of $\widehat{\mathbf{A}}_2$ contains no such
strings, so that only the term $l=1$ contributes, and, using
$\tr\bigl((\ket{0}\bra{0})^{\otimes(k-r-1)}\bigr)=1$,
\begin{align}
    \tr\bigl(\widetilde{\mathbf{R}}_{j,r}\mathbf{U}_{r}\bigr)
    &=\tr\Bigl(\bigl(\ket{0}\bra{0}\bigr)^{\otimes(k-r-1)}\Bigr)\cdot
      \tr\bigl(\widetilde{\mathbf{P}}_j\widehat{\mathbf{A}}_2\bigr)\cdot
      \tr\bigl(\mathbf{I}^{\otimes(r-1)}\bigr)
     \label{eq:A2-step4}\\
    &=1\cdot D^{2}\varphi_j\cdot D^{r-1}=D^{r+1}\varphi_j .
     \label{eq:A2-step5}
\end{align}
Substituting into Eq~\eqref{eq:A2-step3},
\begin{equation}
\label{eq:trace-A2}
    \tr\bigl(S_{\widehat{\mathbf{A}}_2,j}^{\dagger}\mathbf{A}_C\bigr)
    =\varphi_j\sum_{r=1}^{k-1}D^{r+1}
    =e_k\,D^{k}\varphi_j,
    \qquad
    e_k:=\sum_{r=1}^{k-1}D^{r+1-k}\ \in[1,2),
\end{equation}
where, as for $\mathbf{A}_1$, the top block $r=k-1$ dominates and $e_k$ is a known constant.

\subsubsection*{Estimating the decoding observables with classical shadows}

The quantities we need are the expectation values in $\rho_\xi$ of the total observables
$\widehat{O}_{\mathrm{tot}}$ built from the decoding operators from Eq~\eqref{eq:decoding-A1}
and Eq~\eqref{eq:decoding-A2}, one per Pauli coefficient of the model. To estimate the total observables, we use classical shadow tomography with random Clifford
measurements~\cite{huang2020predicting}. Let $n_{\xi}:=1+n_{\mathrm{idx}}+2mn_C$ be the number of
qubits of $\ket{\xi}$. On each copy of $\ket{\xi}$ we apply an $n_{\xi}$-qubit Clifford unitary $C$
drawn uniformly at random, measure every qubit in the computational basis with outcome
$b\in\{0,1\}^{n_{\xi}}$, and store the classical snapshot
\begin{equation}
\label{eq:snapshot}
    \hat\rho:=\bigl(2^{n_{\xi}}+1\bigr)\,C^{\dagger}\ketbra{b}{b}C-\mathbf{I}.
\end{equation}
The same set of snapshots is post-processed to estimate every observable, so the
measurement does not depend on which coefficients are being read out. For a traceless Hermitian
observable $M$, the shadow norm for the random Clifford ensemble obeys~\cite{huang2020predicting}
\begin{equation}
\label{eq:clifford-shadow}
    \|M\|_{\mathrm{sh}}^{2}\ \le\ 3\,\tr\bigl(M^{2}\bigr),
\end{equation}
so it is set by the Frobenius norm of the observable rather than by its Pauli weight. This is
where the projector $\ketbra{\Phi}{\Phi}$ of Definition~\ref{def:obs} is useful: without it,
$\tr(M^2)$ would grow with the dimension of the data registers. Before bounding the shadow
norm, note that $\widehat{O}_{\mathrm{tot}}$ is not Hermitian, since
$\ket{0}\bra{1}$ is not, so it is not directly measurable. We therefore define the two
Hermitian observables
\begin{equation}
\label{eq:reim-tot}
    M^{re}_{\mathrm{tot}}
      :=\tfrac12\bigl(\widehat{O}_{\mathrm{tot}}+\widehat{O}_{\mathrm{tot}}^{\dagger}\bigr),
    \qquad
    M^{im}_{\mathrm{tot}}
      :=\tfrac{1}{2\mathrm{i}}\bigl(\widehat{O}_{\mathrm{tot}}-\widehat{O}_{\mathrm{tot}}^{\dagger}\bigr),
\end{equation}
whose expectation values are, by the argument of Lemma~\ref{lem:obs}, the real and
imaginary parts of $\tr(\widehat{O}_{\mathrm{tot}}\rho_\xi)$. Now we bound the shadow norm of these observables.

\begin{lemma}[Shadow norm of the total readout observable]
\label{lem:shadow}
Let $O$ be an operator on $n_C$ qubits with $\|O\|_F\le\sqrt{D_C}$. Then, for the random
Clifford measurement ensemble, the Hermitian observables Eq~\eqref{eq:reim-tot} satisfy
\begin{equation}
\label{eq:shadow-bound}
    \bigl\|M^{re}_{\mathrm{tot}}\bigr\|_{\mathrm{sh}}^{2},\;
    \bigl\|M^{im}_{\mathrm{tot}}\bigr\|_{\mathrm{sh}}^{2}
    \ \le\ \frac32 ,
\end{equation}
independently of $m$, $k$, $n$ and the Pauli weight of $O$. 
\end{lemma}

\begin{proof}
First, we write the total observable as a rank one operator. Let
$\ket{U}:=O_{\mathrm{tot}}\ket{\Phi}$. By Eq~\eqref{eq:Otot},
\begin{align}
    \widehat{O}_{\mathrm{tot}}
    =\ket{0}\bra{1}_{\mathsf a}\otimes\ket{U}\bra{\Phi},
    \qquad
    \widehat{O}_{\mathrm{tot}}^{2}
    =\underbrace{\braket{1}{0}}_{=\,0}\,\braket{\Phi}{U}\;\ket{0}\bra{1}_{\mathsf a}\otimes\ket{U}\bra{\Phi}
    =0 .
    \label{eq:Otot-rank1}
\end{align}
Both $M^{re}_{\mathrm{tot}}$ and $M^{im}_{\mathrm{tot}}$ are off-diagonal on the ancilla, so they
are traceless and Eq~\eqref{eq:clifford-shadow} applies. Expanding the square and using
$\widehat{O}_{\mathrm{tot}}^{2}=0$,
\begin{align}
    \tr\bigl((M^{re}_{\mathrm{tot}})^{2}\bigr)
    &=\tfrac14\tr\bigl(\widehat{O}_{\mathrm{tot}}^{2}
      +\widehat{O}_{\mathrm{tot}}\widehat{O}_{\mathrm{tot}}^{\dagger}
      +\widehat{O}_{\mathrm{tot}}^{\dagger}\widehat{O}_{\mathrm{tot}}
      +(\widehat{O}_{\mathrm{tot}}^{\dagger})^{2}\bigr)
    \label{eq:sh-step1}\\
    &=\tfrac12\tr\bigl(\widehat{O}_{\mathrm{tot}}^{\dagger}\widehat{O}_{\mathrm{tot}}\bigr)
    \label{eq:sh-step2}\\
    &=\tfrac12\tr\bigl(\ket{1}\bra{1}_{\mathsf a}\otimes\ket{\Phi}\braket{U}{U}\bra{\Phi}\bigr)
     =\frac12
    \label{eq:sh-step3}
\end{align}
The same holds for $M^{im}_{\mathrm{tot}}$, whose expansion differs only in the signs of the
two vanishing terms $\widehat{O}_{\mathrm{tot}}^{2}$ and $(\widehat{O}_{\mathrm{tot}}^{\dagger})^{2}$.

Combining Eq~\eqref{eq:sh-step3} and Eq~\eqref{eq:clifford-shadow}, we get:
\begin{align}
    \bigl\|M^{re}_{\mathrm{tot}}\bigr\|_{\mathrm{sh}}^{2}
    \ \le\ 3\,\tr\bigl((M^{re}_{\mathrm{tot}})^{2}\bigr)
     \le\ \frac32 ,
\end{align}
and the same steps apply to $M^{im}_{\mathrm{tot}}$.

Finally, we check the condition on the decoding operators. $S_{\mathbf{A}_1,j}$ is a Pauli
string on $n_C$ qubits, so $\|S_{\mathbf{A}_1,j}\|_F^{2}=\tr(\mathbf{I}_{D_C})=D_C$. The $k-1$
terms of $S_{\widehat{\mathbf{A}}_2,j}$ in Eq~\eqref{eq:decoding-A2} have orthogonal index factors
$\ket{r-1}\bra{r}$, each with squared Frobenius norm one, tensored with a Pauli string on the $k$
data registers, with squared Frobenius norm $D^{k}$. Hence
\begin{align}
    \|S_{\widehat{\mathbf{A}}_2,j}\|_F^{2}=(k-1)\,D^{k}\ \le\ k\,D^{k}=D_C .
\end{align}
\end{proof}

The classical post-processing of a snapshot only requires overlaps between stabilizer states.
Since $\tr(\widehat{O}_{\mathrm{tot}})=0$, Eq~\eqref{eq:snapshot} and Eq~\eqref{eq:Otot-rank1} give
\begin{align}
    \tr\bigl(\widehat{O}_{\mathrm{tot}}\hat\rho\bigr)
    &=\bigl(2^{n_{\xi}}+1\bigr)\bra{b}C\,\widehat{O}_{\mathrm{tot}}\,C^{\dagger}\ket{b}\\
    &=\bigl(2^{n_{\xi}}+1\bigr)\,\bra{b}C\bigl(\ket{0}_{\mathsf a}\ket{U}\bigr)\;
      \overline{\bra{b}C\bigl(\ket{1}_{\mathsf a}\ket{\Phi}\bigr)}.
\end{align}
Because $\hat\rho$ is Hermitian, the real and imaginary parts of this quantity give
$\tr(M^{re}_{\mathrm{tot}}\hat\rho)$ and $\tr(M^{im}_{\mathrm{tot}}\hat\rho)$, and the two
amplitudes can be computed independently.
The state $\ket{\Phi}$ is a sum of $m$ stabilizer states,
one per block, each a computational basis state on the index and padding registers times Bell
pairs. By Eq~\eqref{eq:OonPhi}, block $\ell$ of $\ket{U}$ is
$\frac{1}{\sqrt m}\ket{\ell-1}\otimes\ket{0^{2n_C}}^{\otimes(m-\ell)}\otimes\ket{u}^{\otimes\ell}$
with $\ket{u}:=(\mathbf{I}_{D_C}\otimes O)\ket{\phi}$. For $O=S_{\mathbf{A}_1,j}$, the Pauli string
maps the Bell pairs of $\ket{\phi}$ to Bell pairs, so $\ket{u}$ is a stabilizer state. For
$O=S_{\widehat{\mathbf{A}}_2,j}$, $\ket{u}$ is a sum of $k-1$ stabilizer states, one per term of
Eq~\eqref{eq:decoding-A2}, and $\ket{u}^{\otimes\ell}$ is a sum of $(k-1)^{\ell}$ stabilizer states.
Hence $\ket{U}$ is a sum of at most $\sum_{\ell=1}^{m}(k-1)^{\ell}\le m(k-1)^{m}$ stabilizer states.
Because these terms are added coherently, each must be stored with its global phase fixed,
not just up to a phase as in~\cite{aaronson2004improved}.
We therefore represent each term in the CH-form of~\cite{bravyi2016improved,bravyi2019simulation},
which keeps the global phase. 
Compiled in canonical form, the random Clifford unitary $C$ has $\mathcal{O}(n_{\xi}^{2}/\log n_{\xi})$ gates,
of which $\mathcal{O}(n_{\xi})$ are Hadamards~\cite{aaronson2004improved,patel2008optimal}.
Each amplitude $\bra{b}C\ket{s}$ therefore costs $\mathcal{O}(n_{\xi}^{3})$ classical time.
Each snapshot and each observable then cost
$\mathcal{O}\bigl((m(k-1)^{m}+m)\,n_{\xi}^{3}\bigr)\in\mathcal{O}(mk^{m}n_{\xi}^{3})$ classical time.

\subsubsection*{End to end complexity of learning the coefficient matrices}

\begin{algorithm}[H]
\caption{Learning a nonlinear neural ODE}
\label{alg:learn}
\begin{algorithmic}[1]
\Require Oracles $U_{\tilde{\mathbf{b}}}$, $U_{\tilde{\mathbf{F}}}$; Carleman order $k$; Taylor order $m$; norm $\|\mathbf{A}_Ct\|_F$; target error $\epsilon$; failure probability $\delta_s$.
\Ensure Estimates $\hat{\boldsymbol\theta},\hat{\boldsymbol\varphi}$ of the Pauli coefficients of $\mathbf{A}_1$ and $\widehat{\mathbf{A}}_2$.
\State Choose $\mu$ with $\mu\pi_{\max}\le\sigma_{\max}(\mathbf{X})\Phi_\Sigma$, and set $N_s$ as in Eq~\eqref{eq:Nsh-copies}.
\For{$r=1,\ldots,N_s$}
  \State Prepare $\ket{\xi}$ to precision $\epsilon_s/8$ by Theorem~\ref{thm:resource-prep}.
  \State Apply a uniformly random Clifford $C_r$, measure in the computational basis, and store $(C_r,b_r)$.
\EndFor
\For{each decoding operator $O\in\{S_{\mathbf{A}_1,j}\}_j\cup\{S_{\widehat{\mathbf{A}}_2,j}\}_j$}
  \State Compute $g_r=\tr(\widehat{O}_{\mathrm{tot}}\hat\rho_r)$ for every snapshot from stabilizer overlaps.
  \State $\hat F_O\gets\operatorname{MedianOfMeans}(\{\operatorname{Re}g_r\})+\mathrm{i}\,\operatorname{MedianOfMeans}(\{\operatorname{Im}g_r\})$.
  \State Solve $p_m(\hat x_O)=2\sqrt{mN_A}\,\hat F_O$ for the root $\hat x_O$ near $x_O$.
\EndFor
\State \Return $\hat\theta_j$, $\hat\varphi_j$ from Eq~\eqref{eq:final-estimates} with $x_O$ replaced by $\hat x_O$.
\end{algorithmic}
\end{algorithm}

We now put the pieces together for the learning algorithm. For each decoding operator $O$, the measurement returns the
geometric sum
\begin{equation}
\label{eq:F-def}
    F_O:=\tr\bigl(\widehat{O}_{\mathrm{tot}}\rho_\xi\bigr)=\frac{p_m(x_O)}{2\sqrt{mN_A}},
    \qquad p_m(x):=\sum_{\ell=1}^{m}x^{\ell},
\end{equation}
by Lemma~\ref{lem:total}. To keep the analysis simple, we assume that the norm
$\|\mathbf{A}_Ct\|_F$ is known. Then $s=\|\mathbf{A}_Ct\|_F^{2}$ and the normalization
$N_A=\sum_{\ell=1}^{m}s^{\ell}$ are known, and no further quantities need to be estimated. Recovering $x_O$ from $F_O$ is then a
classical problem, the solution of the polynomial equation
$p_m(x_O)=2\sqrt{mN_A}\,F_O$, and we assume that a classical solver returns the root
corresponding to the target coefficient. The coefficients are:
\begin{equation}
\label{eq:final-estimates}
    \theta_j=\frac{\overline{x_{S_{\mathbf{A}_1,j}}}}{t\sqrt{D_C}\,c_k},
    \qquad
    \varphi_j=\frac{\sqrt k\;\overline{x_{S_{\widehat{\mathbf{A}}_2,j}}}}{t\,e_k\,D^{k/2}}.
\end{equation}
The quantum cost therefore lies entirely in estimating the geometric sums $F_O$, which the
following theorem bounds.

\begin{theorem}[Learning the Pauli coefficients of $\mathbf{A}_1$ and $\widehat{\mathbf{A}}_2$]
\label{thm:endtoend}
Let $0<\delta_s<1$ be the target probability of failure, and let $\epsilon>0$ be the target relative error. Let the hypotheses of
Theorem~\ref{thm:resource-prep} hold with Taylor order $m\ge2$, let $\|\mathbf{A}_Ct\|_F$ be
known, let $\zeta:=(\|\boldsymbol\theta\|_2^{2}+\|\boldsymbol\varphi\|_2^{2})^{1/2}$, and let $\tau\in(0,1]$ satisfy $|\theta_j|\ge\tau\zeta$
and $|\varphi_j|\ge\tau\zeta$ for the coefficients to be learned. Let $\vartheta_{\min}:=\tau/(\sqrt2\,k^{3/2})$, and assume the time condition $\|\mathbf{A}_Ct\|_F\ge3/\vartheta_{\min}$.
Assume that, given an estimate $\hat F_O$ of $F_O$, a classical solver returns a
root $\hat x_O$ of $p_m(x)=2\sqrt{mN_A}\,\hat F_O$ with $|\hat x_O-x_O|\le|x_O|/(8m)$. Then there exists a quantum
algorithm which solves the relaxed version of Problem~\ref{prblm:exact}, returning estimates with
\begin{equation}
\label{eq:coef-accuracy}
    |\hat\theta_j-\theta_j|\le\epsilon\,|\theta_j|,
    \qquad
    |\hat\varphi_j-\varphi_j|\le\epsilon\,|\varphi_j|
\end{equation}
for all $j$, using
\begin{equation}
\label{eq:total-cost}
    Q\in\mathcal{O}\left(\Bigl(\frac{2k^{3}}{\tau^{2}}\Bigr)^{m}\frac{\alpha_F\,\kappa_F^{2}}{\epsilon^{2}}\,
      \log\frac{L+L'}{\delta_s}\,\log\frac{\kappa_F}{\epsilon\,\vartheta_{\min}^{m}}\right)
\end{equation}
queries to $U_{\tilde{\mathbf{F}}}$ and $U_{\tilde{\mathbf{b}}}$.
\end{theorem}

\begin{proof}
Fix a coefficient to be learned, and let $O$ be its decoding operator: $O=S_{\mathbf{A}_1,j}$ for $\theta_j$ and $O=S_{\widehat{\mathbf{A}}_2,j}$ for $\varphi_j$. Let $s:=\|\mathbf{A}_Ct\|_F^{2}$, so that $N_A=\sum_{\ell=1}^{m}s^{\ell}$ is known, and let $\vartheta_O=|x_O|/\sqrt s$ as in Lemma~\ref{lem:total}. From Eq~\eqref{eq:F-def}, the geometric sum is
\begin{equation}
\label{eq:pf-F}
    F_O=\frac{p_m(x_O)}{2\sqrt{mN_A}},
    \qquad
    p_m(x)=\sum_{\ell=1}^{m}x^{\ell}.
\end{equation}

We first show that $\vartheta_O\ge\vartheta_{\min}$. The blocks of $\mathbf{A}_C$ have orthogonal index factors, and each of the $r$ Kronecker terms of $\mathbf{D}_r$ and $\mathbf{U}_r$ has Frobenius norm $D^{r/2}\|\boldsymbol\theta\|_2$ and $D^{(r+1)/2}\|\boldsymbol\varphi\|_2$, respectively. By the triangle inequality and $\sum_{r\le k}D^{r}\le2D^{k}$,
\begin{equation}
    \|\mathbf{A}_C\|_F^{2}\le k^{2}\sum_{r=1}^{k}D^{r}\|\boldsymbol\theta\|_2^{2}+k^{2}\sum_{r=1}^{k-1}D^{r+1}\|\boldsymbol\varphi\|_2^{2}\le2k^{2}D^{k}\zeta^{2}.
\end{equation}
By Eq~\eqref{eq:final-estimates}, $|x_{S_{\mathbf{A}_1,j}}|=t\sqrt{D_C}\,c_k|\theta_j|$ and $|x_{S_{\widehat{\mathbf{A}}_2,j}}|=t\sqrt{D_C}\,(e_k/k)|\varphi_j|$. With $c_k\ge1/k$, $e_k\ge1$, $D_C=kD^{k}$ and $|\theta_j|,|\varphi_j|\ge\tau\zeta$,
\begin{equation}
    \vartheta_O=\frac{|x_O|}{t\,\|\mathbf{A}_C\|_F}\ \ge\ \frac{\sqrt{kD^{k}}\,\tau\zeta}{k\cdot\sqrt2\,kD^{k/2}\zeta}=\frac{\tau}{\sqrt2\,k^{3/2}}=\vartheta_{\min}.
\end{equation}
The time condition then gives $|x_O|=\vartheta_O\sqrt s\ge3$, and since $\vartheta_O\le1$, also $s\ge9$.

In order to estimate the coefficients to relative error $\epsilon$, we estimate every $F_O$ to the target error
\begin{equation}
\label{eq:pf-eps-s}
    \epsilon_s:=\frac{\vartheta_{\min}^{m}}{8}\,\epsilon ,
\end{equation}
and we now show that this suffices. Suppose that $|\hat F_O-F_O|\le\epsilon_s$, and let $\hat y:=2\sqrt{mN_A}\,\hat F_O$. Since $s\ge1$, every term of $N_A$ is at most $s^{m}$, so $N_A\le ms^{m}$ and
\begin{equation}
    |\hat y-p_m(x_O)|\le2\sqrt{mN_A}\,\epsilon_s\le2m\,s^{m/2}\,\epsilon_s .
\end{equation}
Now we need to quantify this error relative to the size of $x_O^{m}$. Since $|x_O|^{m}=\vartheta_O^{m}s^{m/2}\ge\vartheta_{\min}^{m}s^{m/2}$, the factor $s^{m/2}$ cancels and
\begin{equation}
\label{eq:pf-rel}
    |\hat y-p_m(x_O)|\le\frac{2m\,\epsilon_s}{\vartheta_{\min}^{m}}\,|x_O|^{m}=\frac{m\,\epsilon}{4}\,|x_O|^{m}.
\end{equation}

Next we convert this into an error in the root. Write $x:=x_O$, and let $\hat x:=\hat x_O$ be the root returned by the solver, so that $p_m(\hat x)=\hat y$ and $|\hat x-x|\le|x|/(8m)$. Factoring the difference of the two polynomial values,
\begin{equation}
    p_m(\hat x)-p_m(x)=(\hat x-x)\,q,
    \qquad
    q:=\sum_{\ell=1}^{m}\sum_{i=0}^{\ell-1}\hat x^{\,i}x^{\ell-1-i}.
\end{equation}
The top-degree terms dominate $q$: the $m$ terms with $\ell=m$ each differ from $x^{m-1}$ by at most $\bigl((1+\tfrac1{8m})^{m-1}-1\bigr)|x|^{m-1}<0.14\,|x|^{m-1}$, and since $|x|\ge3$ the remaining terms sum to at most $0.57\,(m-1)|x|^{m-1}$. Hence $|q|\ge\tfrac m4|x|^{m-1}$, and with Eq~\eqref{eq:pf-rel},
\begin{equation}
\label{eq:pf-root}
    |\hat x-x|=\frac{|\hat y-p_m(x)|}{|q|}\le\frac{4\,|\hat y-p_m(x)|}{m\,|x|^{m-1}}\le\frac4m\cdot\frac{m\,\epsilon}{4}\,|x|=\epsilon\,|x| .
\end{equation}
By Eq~\eqref{eq:final-estimates}, each coefficient is a known constant times $\overline{x_O}$, so it has the same relative error, which proves Eq~\eqref{eq:coef-accuracy}.

Since $F_O$ is complex, both
Hermitian observables $M^{re}_{\mathrm{tot}}$ and $M^{im}_{\mathrm{tot}}$ of Eq~\eqref{eq:reim-tot}
need to be estimated, so there are $2(L+L')$ observables in total. We estimate each of their expectation values to within $\epsilon_s/2$, so that $|\hat F_O-F_O|\le\epsilon_s/\sqrt2\le\epsilon_s$. The number of copies of the state needed to estimate all of them to within $\epsilon_s/4$
with Clifford shadow tomography~\cite{huang2020predicting}, with probability at least $1-\delta_s$, scales like
\begin{equation}
    N_s\in\mathcal{O}\left(\frac{\max_O\|M^{re}_{\mathrm{tot}}\|_{\mathrm{sh}}^{2}\,\log((L+L')/\delta_s)}{\epsilon_s^{2}}\right),
\end{equation}
where the maximum also covers $M^{im}_{\mathrm{tot}}$. By Lemma~\ref{lem:shadow}, the shadow norms
of these observables are upper bounded by the constant $3/2$. Substituting the expression~\eqref{eq:pf-eps-s} for $\epsilon_s$ and $\vartheta_{\min}^{-2m}=(2k^{3}/\tau^{2})^{m}$,
\begin{equation}
\label{eq:Nsh-copies}
    N_s\in\mathcal{O}\left(\Bigl(\frac{2k^{3}}{\tau^{2}}\Bigr)^{m}\frac{\log((L+L')/\delta_s)}{\epsilon^{2}}\right).
\end{equation}
To keep the error from imperfect state preparation below the same scale, the resource state
$\ket{\xi}$ is prepared to precision $\epsilon_s/8$. Since the observables have operator norm at
most $\|\widehat{O}_{\mathrm{tot}}\|=\|U\|\,\|\Phi\|\le1$, this shifts every expectation value by at most $\epsilon_s/4$, so the total error in each is at most $\epsilon_s/2$. One
preparation then requires $\mathcal{O}\bigl(\alpha_F\kappa_F^{2}\log(\kappa_F/\epsilon_s)\bigr)$
queries to $U_{\tilde{\mathbf{F}}}$ and $U_{\tilde{\mathbf{b}}}$ (Theorem~\ref{thm:resource-prep}), where $\log(\kappa_F/\epsilon_s)=\log(8\kappa_F/(\epsilon\,\vartheta_{\min}^{m}))$. Multiplying by $N_s$,
the total query complexity is
\begin{equation}
    Q\in\mathcal{O}\left(\Bigl(\frac{2k^{3}}{\tau^{2}}\Bigr)^{m}\frac{\alpha_F\,\kappa_F^{2}}{\epsilon^{2}}\,
      \log\frac{L+L'}{\delta_s}\,\log\frac{\kappa_F}{\epsilon\,\vartheta_{\min}^{m}}\right).
\end{equation}
\end{proof}

Let us now see how the cost in Eq~\eqref{eq:total-cost} scales. It has two parts: the number of copies $N_s$ of $\ket{\xi}$ in Eq~\eqref{eq:Nsh-copies}, and the cost $\alpha_F\kappa_F^{2}$ of one preparation. Both depend on the Taylor order $m$. By Lemma~\ref{lem:taylor-error}, the truncation error is at most $\nu^{m+1}e^{\nu}/(m+1)!$ with $\nu=\|\mathbf{A}_Ct\|$, so for a bounded operator norm a Taylor order $m=\mathcal{O}(\log(1/\epsilon))$ suffices. The Carleman order grows as $k=\mathcal{O}(\log(t/\epsilon))$ for dissipative systems. The shadow norm of every readout observable is a constant, so the number of copies depends on $m$ and $k$ only through the factor $(2k^{3}/\tau^{2})^{m}$, which comes from recovering the coefficients from the geometric sums. With the orders above,
\begin{equation}
    \Bigl(\frac{2k^{3}}{\tau^{2}}\Bigr)^{m}
    =\exp\Bigl(m\log\frac{2k^{3}}{\tau^{2}}\Bigr)
    =\Bigl(\frac{1}{\epsilon}\Bigr)^{\mathcal{O}(\log\log(t/\epsilon)+\log(1/\tau))}.
\end{equation}
By Lemma~\ref{lem:kappa}, the condition number has three terms: the largest singular value
$\sigma_{\max}(\mathbf{X})$ of the lifted data, the Carleman lifting norm $\Phi_\Sigma$, and the
constraint term $\mu\pi_{\max}$, all relative to the regularization $\lambda$. The data term is a property of the dataset, and it is polynomial for well-conditioned
data. The lifting norm is the only place where the Taylor order enters and it contains the norms
$\|\mathbf{C}_p\|\le d_C^{p}$ up to $p=m$, and with the factorials it is at most
$\sqrt m\,(e\,d_C/m)^{m}$, where the sparsity satisfies $d_C\le k(L+L')$. For $m=\mathcal{O}(\log(1/\epsilon))$ this is
\begin{equation}
    \Phi_\Sigma\le\Bigl(\frac{1}{\epsilon}\Bigr)^{\mathcal{O}(\log d_C)}
    =\Bigl(\frac{1}{\epsilon}\Bigr)^{\mathcal{O}(\log\log(t/\epsilon)+\log(L+L'))}.
\end{equation}
Both factors therefore have the form $(1/\epsilon)^{\mathcal{O}(\log x)}=x^{\mathcal{O}(\log(1/\epsilon))}$, with $x$ equal to $\log(t/\epsilon)$, $L+L'$ or $1/\tau$. Hence, for a bounded operator norm, a polynomial number of Pauli terms and
well-conditioned data, the total cost at a fixed accuracy is polynomial in $n$ and $1/\tau$, and grows only polylogarithmically with
the evolution time.

\section{Discussion}
\label{sec:discussion}
 We provide quantum algorithms for learning a differential equation from input data. This naturally leads to quantum algorithms for training Neural ODEs and performing inference using these models. 
 Quantum Neural ODEs are a framework in which the forward pass of a residual neural network is recast as the evolution of a quadratic nonlinear dynamical system that a quantum computer can simulate. Using Carleman linearization, we showed that whenever the model satisfies standard convergence criteria, its forward pass requires only a polynomial number of operations in the logarithm of the size of the network, so that exponentially large residual architectures can be simulated using polynomial quantum resources. For training, we avoid the quantum-classical optimization loop of variational methods by formulating learning as a structured regression problem with a closed-form solution. For unitary neural ODEs, the optimal generator is computed from the data correlation matrix, by a singular value transformation followed by a matrix logarithm. For general linear models we gave a quantum algorithm for block-encoding the principal logarithm of an arbitrary square matrix, which may be of independent interest, and for nonlinear models we showed that the Carleman consistency relations can be appended as linear constraints, so that the entire learning problem reduces to a single pseudoinverse whose condition number depends only on the data spectrum, the lifting norms and the optimization hyperparameters. The learned parameters are encoded in a resource state from which the coefficients of the generator can be estimated.

Finally, we provide strong evidence for an exponential advantage of this framework over its classical algorithms by showing that both the simulation problem and the unitary learning problem are hard for bounded-error quantum polynomial time, so that no efficient classical algorithm can exist for either unless \BQP=\BPP. Taken together, these results identify continuous-time deep learning as a setting in which the usual obstacles to quantum advantage in machine learning, namely quantum-classical optimization loops and classical readout, can in favourable cases be circumvented, while leaving open the questions of how far the convergence conditions can be relaxed, how to enforce the tensor structure relating different Carleman blocks within the solution, and how the paradigm works for realistic data distributions and neural network architectures.

A number of significant questions remain surrounding this work.  Firstly, the methods provided here firmly use Carlemann linearization ideas to address problems on non-linearity.  Other ideas have recently been proposed that reduce the problem to a stochastic differential equation to avoid the issues faced when trying to use Carlemann linearization under strong non-linearity~\cite{bravyi2025quantum}.  These methods are complementary to Carlemann linearization (as they require non-negligible noise in the simulation), but suggest a significant new direction for future work.  Additionally, generalizations of these ideas to explicit stochastic differential equations which can be much more challenging owing to their lack of continuity of the forcing function and would be needed to learn models for the stock market and other systems~\cite{li2026efficient}.

More broadly, though a fundamental challenge in these settings that remains unsolved involves not just tackling this learning problem for a fixed data set but also identifying how to best select a new training vector to improve the generalization ability of quantum neural ODE models.  As the generation of the data from a ground truth differential equation may be computationally expensive, finding algorithms to optimize the selection of this data may allow substantial reductions in the cost of generating the training data.  This in turn may be especially significant for a quantum computer as such data could be generated using quantum algorithms for differential equation solving exponentially faster than their classical brethren and thereby provide further advantage for the strategy laid out in this paper.

\section{Acknowledgments}
We would like to thank Juan Castaneda and Romi Lifshitz for helpful discusssions.  NW and AM acknowledge support by the Co-design Center for Quantum Advantage (C2QA) under Contract No. DE-SC0012704, NSERC and the National Research Council of Canada under AQC-308-1. 

\textbf{AI Use:}The main ideas of this work were developed by human authors, and
Generative AI tools were used to polish the writing, improve the presentation of the manuscript (including figures and diagrams), and assist in
transcribing written notes and checking parts of the technical derivations. All AI-assisted
material was reviewed, edited and verified by the authors, who take full
responsibility for the content of this paper.
\bibliographystyle{unsrt}
\bibliography{references} 
\end{document}